%% file: main.tex
\pdfoutput=1
\ifdefined\anonbuild
\documentclass[a4paper,UKenglish,cleveref,autoref,thm-restate,anonymous]{lipics-v2021}
\else
\documentclass[a4paper,UKenglish,cleveref,autoref,thm-restate]{lipics-v2021}
\fi
\hideLIPIcs
\input{header}

\title{Quantum Query Complexity of Minimum Weight Cycles}
\titlerunning{Quantum Query Complexity of Minimum Weight Cycles}
\author{Naman Goyal}{Indian Institute of Technology Delhi, India}{ee3240913@iitd.ac.in}{https://orcid.org/0009-0007-3300-6213}{}
\authorrunning{N. Goyal}
\Copyright{Naman Goyal}
\relatedversion{}
\funding{}
\ifdefined\anonbuild\else\acknowledgements{The author thanks Prof.\ Rajendra Kumar (IIT Delhi) for posing the problem of the quantum complexity of minimum weight cycle and triangle.}\fi

\EventEditors{}
\EventNoEds{0}
\EventLongTitle{}
\EventShortTitle{}
\EventAcronym{}
\EventYear{}
\EventDate{}
\EventLocation{}
\EventLogo{}
\SeriesVolume{}
\ArticleNo{}

\ifdefined\anonbuild
\hypersetup{pdfauthor={Anonymous},pdftitle={Quantum Query Complexity of Minimum Weight Cycles},pdfsubject={},pdfkeywords={}}
\AtBeginDocument{\hypersetup{pdfauthor={Anonymous}}}
\else
\hypersetup{pdfauthor={Naman Goyal},pdftitle={Quantum Query Complexity of Minimum Weight Cycles},pdfsubject={},pdfkeywords={}}
\AtBeginDocument{\hypersetup{pdfauthor={Naman Goyal}}}
\fi

\begin{document}
\nolinenumbers
\maketitle
\begin{abstract}
\input{sections/abstract}
\end{abstract}

\input{sections/introduction}
\input{sections/preliminaries}
\input{sections/mwc}
\input{sections/approx}
\input{sections/directed}
\input{sections/conclusion}
\input{sections/code}
\input{sections/ai-use}

\bibliography{references}

\clearpage
\appendix
\input{sections/appendix-prelim}

\input{sections/appendix-mwc}
\input{sections/appendix-approx}
\input{sections/appendix-lower}
\input{sections/appendix-cycles-barrier}
\input{sections/appendix-code}
\end{document}

%% file: header.tex
\usepackage{mathtools}
\usepackage{booktabs}
\usepackage{enumitem}
\usepackage{microtype}
\usepackage{xspace}

\definecolor{nature_blue}{RGB}{0,114,178}
\definecolor{nature_blueish_green}{RGB}{0,158,115}
\definecolor{nature_vermillion}{RGB}{213,94,0}

\theoremstyle{plain}
\newtheorem{fact}[theorem]{Fact}

\crefname{fact}{Fact}{Facts}
\Crefname{fact}{Fact}{Facts}
\crefname{problem}{Problem}{Problems}
\Crefname{problem}{Problem}{Problems}
\crefname{conjecture}{Conjecture}{Conjectures}
\Crefname{conjecture}{Conjecture}{Conjectures}

\newif\ifarxiv \arxivtrue
\newif\ifanon \anonfalse
\ifdefined\anonbuild \anontrue \arxivfalse \fi
\newcommand{\Companion}{\ifanon Recent work~\cite{anon2026triangle}\else A companion paper~\cite{goyal2026triangle}\fi}

\newcommand{\MWC}{\textup{\textsc{MWC}}\xspace}          
\newcommand{\MWT}{\textup{\textsc{MWT}}\xspace}          
\newcommand{\Lk}[1][\ell]{\ensuremath{\textsc{L}_{#1}}}  
\newcommand{\BT}{\textsc{BT}}

\newcommand{\Q}{\mathrm{Q}}
\newcommand{\Ot}{\widetilde{O}}
\newcommand{\Omt}{\widetilde{\Omega}}
\newcommand{\poly}{\operatorname{poly}}
\newcommand{\polylog}{\operatorname{polylog}}
\newcommand{\RVW}{Roditty and Vassilevska Williams}

%% file: sections/abstract.tex
We study the minimum weight cycle problem (\MWC) on undirected $n$-vertex graphs with integer edge weights in $\{1,\dots,M\}$, given by quantum queries to the adjacency matrix.
Classical algorithms need $\Theta(n^2)$ queries, already for unit weights, and the best lower bound is $\Omega(n^{3/2})$, from the acyclicity bound of Childs and Kothari.
Known tools give $\Ot(n^{7/4})$ queries: learn the lightest edges, so that the Moore bound leaves at most three heavier edges on a lightest cycle, and search for them.
We give a quantum algorithm that finds a minimum weight cycle with $n^{833/528}\polylog(nM)$ queries for every $M$, where $833/528\approx1.578$.
Most of the gain comes from one idea, counting the heavier weight classes instead of learning them, which alone gives $n^{19/12}$.
Minimum weight triangles cost $\Ot(n^{9/7})$ queries by the learning graphs of Lee, Magniez and Santha, so the two problems are polynomially separated in this model, although they are equivalent for classical running time.
For directed graphs, where the Moore bound fails, we extend the lower-bound method of Belovs and Rosmanis from triangles to cycles of a prescribed total weight.

%% file: sections/introduction.tex
\section{Introduction}
\label{sec:intro}

Finding a lightest cycle in an edge-weighted graph costs, for classical running time, as much as finding a lightest triangle: Roditty and Vassilevska Williams~\cite{roditty2011minimum} reduce the cycle problem to the triangle problem, and Vassilevska Williams and Williams~\cite{vassilevska2018subcubic} give the converse.
With quantum queries the two problems come apart already for unit weights.
A triangle can be found with $O(n^{5/4})$ quantum queries~\cite{carette2020extended}, while deciding whether a graph has any cycle at all needs $\Theta(n^{3/2})$~\cite{childs2012minor}.
This paper asks what weights do to the cycle side.
In the \emph{minimum weight cycle} problem (\MWC) the edge weights are integers in $[M]=\{1,\dots,M\}$, and with unit weights the answer is the girth.
Reading the input takes $\binom n2$ queries, and classical randomized algorithms need $\Theta(n^2)$, already for unit weights: a star plus at most one edge between two leaves has a cycle exactly when that edge is present.
Is exact \MWC{} polynomially cheaper than reading the input for every $M$, and where between $n^{3/2}$ and $n^2$ does it lie?

\subparagraph*{The quantum query model.}
The input is a weight function $w$ on the $\binom n2$ \emph{slots} of the adjacency matrix, the unordered pairs of distinct vertices: $w(u,v)\in[M]$ if $\{u,v\}$ is an edge and $w(u,v)=\infty$ otherwise.
A quantum query is the unitary $O_w\colon|u,v\rangle|b\rangle\mapsto|u,v\rangle|b\oplus w(u,v)\rangle$, where $w(u,v)$ is written in binary and $\oplus$ is the bitwise exclusive or, so a single query can act on a superposition of slots.
A quantum query algorithm applies unitaries that do not depend on $w$, interleaved with applications of $O_w$, to a fixed initial state and then measures.
Its cost is the number of applications of $O_w$, and it must be correct with probability at least $2/3$ on every input.
In this paper ``queries'' are always quantum queries in this sense, and $\Ot$ and $\Omt$ hide factors polylogarithmic in $n$ and $M$.

\subparagraph*{What was known.}
D\"urr, Heiligman, H{\o}yer and Mhalla~\cite{durr2006quantum} started the study of graph problems in this model with connectivity, spanning trees and shortest paths.
Childs and Kothari~\cite[Theorem~3.4]{childs2012minor} showed that deciding whether a graph is a forest needs $\Theta(n^{3/2})$ quantum queries; a forest is a graph without cycles, so this lower bound holds for the girth and for \MWC{} with every $M$.
For triangles, a line of work~\cite{magniez2007triangle,belovs2012learning,lee2013triangle,legall2014triangle} led to the $O(n^{5/4})$ of Carette, Lauri\`ere and Magniez~\cite{carette2020extended}, and Cornelissen, Gilani and Zhou recently proved the lower bound $\Omega(n^{13/12})$~\cite[Theorem~1.1]{cornelissen2026triangle}.
For weights, the useful remark is due to Lee, Magniez and Santha~\cite[Section~1 and Lemma~12]{lee2013triangle}.
Their algorithm for detecting a fixed subgraph, a \emph{learning graph}, depends only on where a copy of the subgraph could lie and not on the values it reads, so the same algorithm decides whether some copy has total weight at most $t$.
With a binary search over $t$ this gives the minimum weight triangle (\MWT) with $\Ot(n^{9/7})$ queries, and the minimum weight cycle of a fixed length $\ell$ with $\Ot(n^{2-(3\ell+2)/(\ell+1)^2})$~\cite[Theorem~9]{lee2013constantsize}.
Together with the bound of Childs and Kothari, this already separates \MWC{} from \MWT{} polynomially in the query model, although the two are equivalent for classical running time.
\Companion{} sharpens the triangle side to $O(n^{5/4}\log M)$ and shows that the reduction of Roditty and Vassilevska Williams has no query-efficient form, which is why we do not reduce to triangles here.
Exact sums behave differently: Belovs and Rosmanis~\cite{belovs2014power} proved that when the weights range over a large set, deciding whether some triangle has total weight $0$ modulo $q$ needs $\Omega(n^{9/7}/\sqrt{\log n})$ queries.

For \MWC{} itself no bound below $n^2$ has been stated, but two follow quickly from known tools.
For a constant $M$, if more than $n^{3/2}+n$ slots are edges, the Moore bound gives a cycle with at most four edges and weight at most $4M$, so a lightest cycle has at most $4M$ edges and the learning graphs above find it; otherwise reading all edges costs $O(n^{7/4})$.
This gives $n^{2-\Omega(1/M)}$, a saving that vanishes as $M$ grows.
For every $M$, learning the $n^{3/2}+n$ lightest slots leaves at most three heavier edges on a lightest cycle, and a search for them gives $\Ot(n^{7/4})$ (\Cref{prop:light}).
We did not find either bound stated, so we prove the second.

\subparagraph*{Our results.}
Our main result is an algorithm for exact \MWC{} whose exponent is below $7/4$ for every $M$.

\begin{restatable}{theorem}{thmmwcbest}
\label{thm:mwc-best}
There is a bounded-error quantum algorithm that, given quantum query access to the adjacency matrix of an undirected graph on $n$ vertices with integer edge weights in $[M]$, outputs a minimum weight cycle, or reports that the graph is acyclic, using $O(n^{833/528}\polylog(nM))$ quantum queries.
\end{restatable}

Here $833/528=19/12-1/176\approx1.5777$.
\Cref{thm:mwc-best} counts queries only, as do all our bounds except one time bound for approximation.\footnote{The algorithm computes all-pairs distances of a learned subgraph classically, and the checking steps of its quantum walks read classical tables of size $n^2$, which requires quantum random access memory. We claim no running time below $n^2$ for exact \MWC{}.}
Positive-weight adversaries cannot prove more than $2n^{3/2}$ for \MWC{} (\Cref{app:barrier}), so a better lower bound would need the negative-weight adversary or the polynomial method, and for now the progress has come from above.

Most of the gain over $n^{7/4}$ comes from one idea: count the heavier weight classes instead of learning them.

\begin{restatable}{theorem}{thmastar}
\label{thm:astar}
There is a bounded-error quantum algorithm that, given $G$ as in \Cref{thm:mwc-best}, outputs a minimum weight cycle, or reports that $G$ is acyclic, using $\Ot(n^{19/12})$ quantum queries.
\end{restatable}

\Cref{thm:mwc-best} improves \Cref{thm:astar} by $1/176$ in the exponent.
The gain is small, and we include it for what it shows: $19/12$ is not the limit of counting.
In the proof of \Cref{thm:astar} the worst weight patterns cost exactly as much as learning the light slots, so $19/12$ looks like the end of the method.
One more counted level leaves only five of the $3048$ feasible patterns above $n^{833/528}$, and for those the search stops treating the test ``some candidate has value at most $t$'' as a black box.
The step that moves the bound stores some heavy slots in the data of a quantum walk and turns each of them, together with the light paths at its ends, into a constant arc of a threshold function that a learning graph decides; the corners next to a stored slot then cost nothing.
The final exponent is the value of a max-min game over ball sizes in the learned graph, certified by a solver for linear real arithmetic, and a single pattern sets it.
With this number of levels no search goes below $11/7$, so the method has room left.

For $M=2,3,4$ the counted classes give $\Ot(n^{31/20})$, $\Ot(n^{281/180})$ and $\Ot(n^{113/72})$ (\Cref{thm:small-m}).
Learning the lightest slots alone gives an $O(\log n)$-approximation with the optimal $O(n^{3/2})$ queries for every $M$, and the girth with $O(n^{3/2+\varepsilon})$ (\Cref{sec:approx}).
A $10/9$-approximation costs $\Ot(n^{11/7})$, slightly less than exact search, and a $5/2$-approximation costs $\Ot(n^{31/20})$, the same as exact search with $M=2$.

For directed graphs the Moore bound fails, since a transitive tournament has $\binom n2$ arcs and no cycle.
For cycles of a constant length we solve the linear program of the learning-graph framework of Lee, Magniez and Santha~\cite[Theorem~8]{lee2013triangle}, which gives the minimum weight $5$-cycle in a layered digraph with $\Ot(n^{125/83})$ queries against their general $\Ot(n^{55/36})$ (\Cref{prop:exponents}).
For exact weights the saving below $n^2$ cannot grow much.
We extend the method of Belovs and Rosmanis from triangles to longer cycles: deciding whether some $\ell$-cycle has total weight exactly zero needs $\Omega(n^{2-2/(\lfloor \ell/2\rfloor+1)})$ queries for every constant $\ell\ge4$ (\Cref{thm:exact-weight}).
Deciding whether the directed girth is at most $\log n$ needs $n^{13/12-o(1)}$ queries by the triangle bound of Cornelissen, Gilani and Zhou (\Cref{cor:girth-cgz}), and we believe the truth is near $n^2$ (\Cref{sec:open}).
\Cref{tab:results} lists the bounds, and \Cref{fig:landscape} in the appendix draws them.

\begin{table}[t]
\caption{Bounds on the quantum query complexity in the adjacency-matrix model, for undirected graphs unless stated, with weights in $[M]$ except in the zero-weight row, where they lie in $[-M,M]$ with $M$ polynomial in $n$, and $\Lk[5]$ is the minimum weight $5$-cycle in a $5$-layered digraph (\Cref{sec:barrier}); $\Ot$ hides factors polylogarithmic in $nM$. Each bound names its source: ``new'' for results of this paper, ``known tools'' for bounds that follow directly from known results and that we prove because we did not find them stated, ``from [x]'' for a consequence of the cited theorem, and a citation alone for a bound stated there. The bounds from~\cite{cornelissen2026triangle} rest on its proof, which we use as a black box. Before this paper no bound below $n^2$ was stated for any exact \MWC{} row.}
\label{tab:results}
\centering
\renewcommand{\arraystretch}{1.12}
\footnotesize
\setlength{\tabcolsep}{2.5pt}
\begin{tabular}{@{}lllll@{}}
\toprule
Problem & Upper bound & Source & Lower bound & Source\\
\midrule
\MWT{} & $\Ot(n^{9/7})$ & from \cite{lee2013triangle} & $\Omega(n^{13/12})$ & \cite{cornelissen2026triangle}\\
\MWC{}, exact & $\Ot(n^{833/528})$ & new, Thm~\ref{thm:mwc-best} & $\Omega(n^{3/2})$ & \cite{childs2012minor}\\
 & $\Ot(n^{19/12})$ & new, Thm~\ref{thm:astar} & & \\
 & $\Ot(n^{7/4})$ & known tools, Prop~\ref{prop:light} & & \\
\MWC{}, exact, $M=2$ & $\Ot(n^{31/20})$ & new, Thm~\ref{thm:small-m} & $\Omega(n^{3/2})$ & \cite{childs2012minor}\\
\MWC{}, exact, $M=3$ & $\Ot(n^{281/180})$ & new, Thm~\ref{thm:small-m} & $\Omega(n^{3/2})$ & \cite{childs2012minor}\\
\MWC{}, exact, $M=4$ & $\Ot(n^{113/72})$ & new, Thm~\ref{thm:small-m} & $\Omega(n^{3/2})$ & \cite{childs2012minor}\\
\MWC{}, $O(\log n)$-apx. & $O(n^{3/2})$ & known tools, Prop~\ref{prop:light} & $\Omega(n^{3/2})$ & from \cite{childs2012minor}, Cor~\ref{cor:mwc-lower}\\
Girth & $O(n^{3/2+\varepsilon})$ & known tools, \S\ref{sec:approx} & $\Omega(n^{3/2})$ & \cite{childs2012minor}\\
\MWC{}, directed & $O(n^2)$ & input size & $\Omega(n^{3/2})$ & from \cite{childs2012minor}, Cor~\ref{cor:mwc-lower}\\
$\Lk[5]$ & $\Ot(n^{125/83})$ & new, Prop~\ref{prop:exponents} & $\Omega(n^{13/12})$ & from \cite{cornelissen2026triangle}, Cor~\ref{cor:girth-cgz}\\
Zero-weight $C_5$ & $O(n^{125/83})$ & new, Prop~\ref{prop:exponents} & $\Omega(n^{4/3})$ & new, Thm~\ref{thm:exact-weight}\\
Dir.\ girth $\le\lceil\log_2n\rceil$ & $O(n^2\sqrt{\frac{\log\log n}{\log n}})$ & known tools, \S\ref{sec:barrier} & $n^{13/12-o(1)}$ & from \cite{cornelissen2026triangle}, Cor~\ref{cor:girth-cgz}\\
\bottomrule
\end{tabular}
\end{table}

\subparagraph*{What is new.}
The main contribution is the exact algorithm for undirected \MWC{}: \Cref{thm:mwc-best,thm:astar}, and \Cref{thm:small-m} for small weights.
Counting weight classes instead of learning them is new as far as we know; Childs and Kothari~\cite[Theorem~4.12]{childs2012minor} count edges to certify a dense subgraph in their $\Ot(n^{5/4})$ algorithm for $4$-cycles, and light edges with the Moore bound are standard in classical girth approximation~\cite{lingas2009efficient,roditty2013approximating,kadria2023girth}.
Inside \Cref{thm:mwc-best}, the learning graphs are those of Lee, Magniez and Santha, used through their Lemma~12, and the nested walks extend those of Jeffery, Kothari and Magniez~\cite{jeffery2013nested}.
The new ingredients there are the stored slots as constant arcs, hub labels under large girth, and the computer-certified game values, each checked by two or three encodings.
\Cref{thm:exact-weight} extends the method of Belovs and Rosmanis, and the linear programs behind \Cref{prop:exponents} are solved here for their framework.
The rest follows from known work: the $\Omega(n^{3/2})$ bounds from Childs and Kothari, the directed-girth lower bound from Cornelissen, Gilani and Zhou, and the bounds marked ``known tools'' in \Cref{tab:results}, which are folklore as far as we know.

\begin{figure}[t]
\centering
\includegraphics[width=0.9\linewidth]{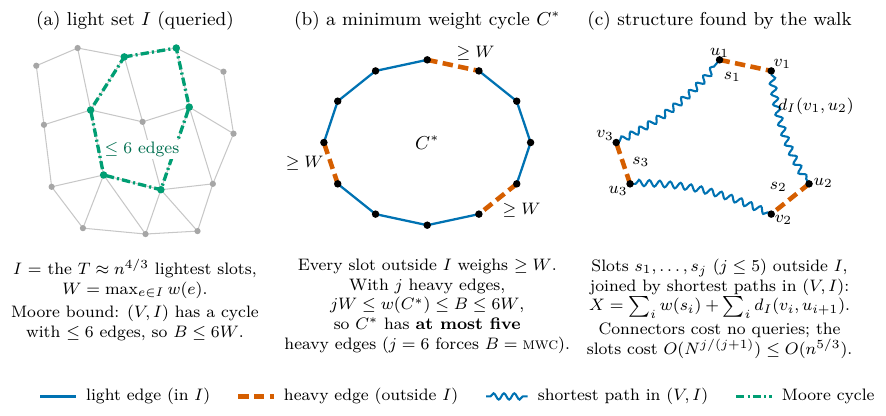}
\caption{The light/heavy decomposition. (a) The algorithm learns the set $I$ of the $T\approx n^{4/3}$ lightest slots; by the Moore bound, $(V,I)$ has a cycle with at most six edges, so its lightest cycle weighs $B\le6W$. (b) Every slot outside $I$ weighs at least $W$, so a minimum weight cycle has at most five heavy edges unless $B$ is optimal. (c) The walk searches for the heavy slots $s_1,\dots,s_j$; consecutive slots are joined by shortest paths in $(V,I)$, which cost no queries. \Cref{thm:astar,thm:mwc-best} keep (c) but learn fewer slots in (a) and sort the heavy slots of (b) into counted weight classes.}
\label{fig:heavy-light}
\end{figure}

\subparagraph*{The technique.}
We start from a \emph{light/heavy decomposition}.
The algorithm of D\"urr et al.~\cite[Theorem~6]{durr2006quantum} finds the $T$ lightest slots with $O(\sqrt{T}\,n)$ queries, and we query them all.
For a concrete case, suppose that the $T\approx n^{4/3}$ lightest slots all weigh at most $W=10$ (\Cref{fig:heavy-light}).
The Moore bound says that a graph with more than about $n^{1+1/3}$ edges has a cycle with at most six edges, so the learned graph has a cycle of weight at most $60$, and a lighter cycle can use at most five edges of weight $10$ or more.
Such a cycle is determined by its heavy edges, because its light parts can be replaced by shortest paths in the learned graph, which cost no queries.
A walk for subset finding~\cite{childs2005subset,magniez2011search}, which looks for a few marked elements among many, then finds the at most five heavy edges with $O(n^{5/3})$ queries, and both stages cost $n^{5/3}$ (\Cref{thm:exact}).
Learning $n^{3/2}$ slots instead leaves three heavy edges and gives the $n^{7/4}$ above; learning fewer leaves more heavy edges, and the search for them gets dearer.

To go further we learn fewer slots and use the heavier ones through numbers that we \emph{count} but do not learn.
Continuing the example, suppose that quantum counting~\cite{brassard2002amplitude} finds a weight $Z_2=25$ with at least $n^{3/2}+n$ slots below it.
Then the Moore bound gives a cycle lighter than $4Z_2=100$, so a lightest cycle has at most three slots of weight $25$ or more.
The slots of weight between $10$ and $25$ form a class of only $O(n^{3/2})$ elements that we never read.
Hashing the slots into about $n^{3/2}$ buckets puts polylogarithmically many class members in each bucket, and Grover search lists the members of one bucket with about $n^{1/4}$ queries, so a quantum walk over sets of buckets searches the class almost as if it had been learned; walks for several classes are nested inside each other~\cite{jeffery2013nested}.
The inequalities must be strict, which we obtain by perturbing the weights to be distinct; with the non-strict Moore bound the analysis gives only $n^{8/5}$.
A \emph{pattern} records how many heavy edges of a lightest cycle fall in each class.
With four counted levels, a computer enumeration of the $823$ feasible patterns shows that the worst one costs $n^{19/12}$, the cost of learning $n^{7/6}$ slots, which is \Cref{thm:astar}.

\subparagraph*{Other related work.}
Classically, the girth can be approximated within an additive one in $O(n^2)$ time~\cite{itai1978girth}.
For weighted undirected graphs Lingas and Lundell~\cite{lingas2009efficient} find a $2$-approximation in $\Ot(n^2\log M)$ time and Roditty and Tov~\cite{roditty2013approximating} a $4/3$-approximation in $\Ot(n^2)$, and the work of Kadria, Roditty, Sidford, Vassilevska Williams and Zwick~\cite{kadria2022tradeoffs,kadria2023girth,kadria2026tighter} trades the factor against the running time, with a deterministic $(2k/3)$-approximation by Kadria~\cite{kadria2026deterministic}; our time-efficient algorithm in \Cref{sec:approx} is a quantum version of this trade-off.
For directed graphs constant-factor approximations of the girth run in subquadratic time~\cite{chechik2020constant,dalirrooyfard2020conditionally,harbuzova2024roundtrip}, and Agarwal and Ramachandran~\cite{agarwal2018sparse} conjecture that exact directed \MWC{} on $m$ edges has no algorithm with running time $O(m^{a}n^{b})$ for $a+b<2$.
In the quantum setting, Cade, Montanaro and Belovs~\cite{cade2018cycles} detect cycles time-efficiently in the adjacency-matrix and adjacency-list models, Gilani, Wang, Wu and Zhou~\cite{gilani2026edgelists} give near-tight bounds for finding a cycle of fixed length in an edge list, the input model of our adjacency-list remark, Beigi and Taghavi~\cite{beigi2020decision} find the shortest directed cycle through a given vertex with $\Theta(n^{3/2})$ queries, Cornelissen, Gilani and Patro~\cite{cornelissen2026cycle} solve a class of path and cycle problems of constant length $\ell$ with polynomially fewer than $n^{3/2}$ queries, saving an exponent that is exponentially small in $\ell$, and Weso{\l}owski and Bao~\cite{wesolowski2025radius} compute eccentricities, the radius and the diameter.
In the CONGEST model, van Apeldoorn and de Vos~\cite{apeldoorn2022congest} give a quantum speed-up for the girth, Fraigniaud, Luce, Magniez and Todinca~\cite{fraigniaud2024even} detect even cycles, and Manoharan and Ramachandran~\cite{manoharan2024congest} approximate \MWC{}; their trade-offs, with lower bounds from the Erd\H{o}s girth conjecture, are the distributed analogue of the Moore-bound trade-off used here.

%% file: sections/preliminaries.tex
\section{Preliminaries}
\label{sec:prelim}

\subparagraph*{Graphs and queries.}
All graphs in this paper are simple, and a graph $G=(V,E,w)$ has $n=|V|$ vertices and weights $w(i,j)\in[M]\cup\{\infty\}$, where $\infty$ marks a non-edge.
A cycle in an undirected graph has at least three vertices, while a directed cycle may have two.
\MWC{} asks for the minimum weight $W^\ast$ of a cycle ($W^\ast=\infty$ for an acyclic graph), \MWT{} asks for the minimum weight of a triangle, and the girth is \MWC{} with $M=1$.
We call an unordered pair of distinct vertices a \emph{slot}; a slot holds a weight in $[M]$ if it is an edge and $\infty$ otherwise, and $N=\binom n2$ is the number of slots. An edge is a slot of finite weight.
In the adjacency-matrix model the input is accessed by the quantum query $O_w|i,j\rangle|b\rangle=|i,j\rangle|b\oplus w(i,j)\rangle$ of \Cref{sec:intro}, and every query in this paper is a quantum query of this kind.
The quantity $\Q(f)$ is the bounded-error quantum query complexity of $f$, with error at most $1/3$. We write $\log M$ for $\max\{1,\log_2M\}$ and apply the same convention to $\log\log M$, so both are at least $1$ for every $M\ge1$.
We assume familiarity with quantum query algorithms; theorem numbers in citations refer to the arXiv versions listed in the references.

\subparagraph*{Search and counting.}
We use the following known results as black boxes.

\begin{fact}[Minimum finding~\cite{durr1996minimum}; search with bounded-error inputs~\cite{hoyer2003search}]
\label{lem:min-finding}
Given query access to $f\colon[N]\to\mathbb{Z}\cup\{\infty\}$, an index of a minimum of $f$ can be found with $O(\sqrt N)$ quantum queries.
Given $N$ bounded-error procedures that each compute a bit, an index whose bit is $1$ can be found, or its absence reported, with $O(\sqrt N)$ invocations.
\end{fact}

\begin{fact}[The $d$ smallest values~{\cite[Problem~1, Theorem~6, Remark~1]{durr2006quantum}}]
\label{lem:d-smallest}
Given query access to $f\colon[N]\to\mathbb{Z}\cup\{\infty\}$ and $d\le N/2$, a quantum algorithm outputs, with probability at least $1/2$, a set $I$ of $d$ indices with $f(i)\le f(j)$ for all $i\in I$ and $j\notin I$, using $O(\sqrt{dN})$ quantum queries.
\end{fact}

\begin{fact}[Counting~{\cite[Theorem~13]{brassard2002amplitude}}; finding all~{\cite[Lemma~4.1]{childs2012minor}}]
\label{lem:count}
Let $f\colon[N]\to\{0,1\}$ have $t$ ones.
For every $P\ge1$, a quantum algorithm makes $P$ evaluations of $f$ and outputs $t'$ with $|t'-t|\le2\pi\sqrt{t(N-t)}/P+\pi^2N/P^2$ with probability at least $8/\pi^2$.
All ones of $f$ can be found with bounded error using $O(\sqrt{Nt})$ quantum queries if $t>0$ and $O(\sqrt N)$ quantum queries if $t=0$.
\end{fact}

\begin{fact}[Quantum walk search~{\cite[Theorem~3]{magniez2011search}}]
\label{lem:mnrs}
Let $P$ be a reversible ergodic Markov chain with eigenvalue gap $\delta$, and let $\varepsilon$ be a lower bound on the stationary probability of the marked set whenever it is non-empty.
A quantum algorithm finds a marked element with high probability, or reports that there is none, at cost $O(S+\varepsilon^{-1/2}(\delta^{-1/2}U+C))$, where $S$, $U$ and $C$ are the costs of setting up, updating and checking the data of a state.
\end{fact}

The theorem makes no uniqueness assumption, and our searches can have many solutions.
Walks whose checking step is itself a bounded-error quantum algorithm are \emph{nested} walks~\cite{jeffery2013nested}; each of a constant number of nesting levels costs a factor $O(\log n)$ (\Cref{app:prelim}).

\begin{restatable}[Subset finding~\cite{childs2005subset,magniez2011search}]{lemma}{lemsubset}
\label{lem:subset}
Let $D$ be a set of $N'$ slots, let $j\ge1$ be an integer, and let $P$ be a property of $j$-sets of pairs (slot, value) that is fixed before the search.
A quantum algorithm finds $j$ distinct slots whose pairs satisfy $P$, or reports that none exist, with one-sided error at most $1/3$ and $O(2^{j/2}N'^{\,j/(j+1)})$ quantum queries; an output is never wrong.
\end{restatable}

The proof applies \Cref{lem:mnrs} to the walk of Childs and Eisenberg~\cite{childs2005subset} on $N'^{\,j/(j+1)}$-subsets of $D$ and re-queries a returned set (\Cref{app:prelim}).

\subparagraph*{Two graph facts.}
Both are classical (Bondy and Simonovits~\cite{bondy1974cycles} prove a variant of the first), and we prove them in \Cref{app:prelim}.

\begin{restatable}[Moore bound]{lemma}{lemmoore}
\label{lem:moore}
For every integer $k\ge1$, every simple graph on $n\ge1$ vertices with at least $n^{1+1/k}+n$ edges contains a cycle with at most $2k$ edges.
\end{restatable}

\begin{restatable}[Closed walks]{lemma}{lemclosedwalk}
\label{lem:closed-walk}
If a closed walk in a simple graph with positive weights traverses an edge $e$ exactly once, then its edges contain a simple cycle through $e$ of no greater weight.
\end{restatable}

\subparagraph*{Learning graphs and a lower bound.}
A learning graph~\cite{belovs2012learning} is a rooted acyclic graph on sets of input positions, with arc weights fixed before the input is seen and, for every positive input, a unit flow ending in sets that contain a $1$-certificate (\Cref{def:learning-graph}).
A learning graph of complexity $C$ gives $\Q(f)=O(C)$ with a constant independent of the alphabet size~\cite[Theorems~4 and~9]{belovslee2011}.
We use one statement about them, Lemma~12 of Lee, Magniez and Santha~\cite{lee2013triangle}: if every minimal $1$-certificate of $f$, viewed as a graph on the slots it fixes, is isomorphic to one directed graph $H$, then $\Q(f)$ is at most a constant times the complexity of their learning graph for detecting $H$.
For instance, the minimal $1$-certificates of ``some $\ell$-cycle has total weight at most $t$'' are the slot sets of the light $\ell$-cycles, so this property costs as much as detecting an $\ell$-cycle.
Our lower bounds start from the following fact.

\begin{fact}[Acyclicity~{\cite[Theorem~3.4]{childs2012minor}}]
\label{lem:ck-forest}
Deciding whether an undirected $n$-vertex graph is a forest requires $\Omega(n^{3/2})$ quantum queries in the adjacency-matrix model; the hard inputs are Hamiltonian paths and disjoint unions of a path and a cycle that each have more than $n/3$ vertices.
\end{fact}

%% file: sections/mwc.tex
\section{Exact minimum weight cycles}
\label{sec:mwc}

This section proves \Cref{thm:mwc-best} in three stages.
\Cref{sec:mwc-exact} gives a simple algorithm with $\Ot(n^{5/3})$ quantum queries, which introduces the light/heavy decomposition, and \Cref{sec:mwc-astar} refines its second stage with counted weight classes, which gives $\Ot(n^{19/12})$.
\Cref{sec:mwc-best} sketches how one more counted class and searches that use the metric of the learned graph give $833/528$, and \Cref{sec:mwc-small} treats small weights.
Throughout, $G=(V,E,w)$ is an undirected graph with weights in $[M]$, $N=\binom n2$ is the number of slots, $W^\ast$ is the minimum weight of a cycle and $C^\ast$ is a fixed cycle of weight $W^\ast$; there may be several such cycles, and the proofs use only that $C^\ast$ is one of them.

\subsection{Warm-up: the light/heavy decomposition}
\label{sec:mwc-exact}

\begin{restatable}{theorem}{thmexact}
\label{thm:exact}
There is a bounded-error quantum algorithm that, given $G$ as in \Cref{thm:mwc-best}, makes $O(n^{5/3}\log M\log\log M)$ quantum queries and outputs a minimum weight cycle, or reports that $G$ is acyclic.
\end{restatable}

For $n\ge15$ the algorithm sets $T=\lceil n^{4/3}\rceil+n$ and proceeds in three steps (smaller graphs are read in full).

\begin{enumerate}[label=\textbf{Step~\arabic*.},leftmargin=*,itemsep=1pt]
\item Run \Cref{lem:d-smallest} with $d=T$ three times, query the values of the union of the outputs, and let $I$ be its $T$ smallest slots.
If some slot of $I$ has weight $\infty$, then every edge of $G$ lies in $I$, and the algorithm solves the problem classically.
Otherwise let $W=\max_{e\in I}w(e)$, and compute classically the minimum weight $B$ of a cycle in $(V,I)$, a cycle attaining it, and all distances $d_I$ in $(V,I)$.
\item For $1\le j\le5$ and an integer $t$, let $P_{j,t}$ hold for $j$ distinct finite slots $s_1,\dots,s_j$ outside $I$ if some cyclic order and orientations $s_i=(u_i,v_i)$ give
\begin{equation}
\label{eq:structure}
X(s_1,\dots,s_j)\;=\;\sum_{i=1}^{j}w(s_i)+\sum_{i=1}^{j}d_I(v_i,u_{i+1})\;\le\;t,\qquad u_{j+1}=u_1 .
\end{equation}
Binary-search the least $t\in[W,B-1]$ for which \Cref{lem:subset} finds a $j$-set satisfying $P_{j,t}$ for some $j\le5$; accept only $j$-sets whose values are confirmed by $j$ fresh queries, and repeat each call $O(\log\log M)$ times.
\item If such a least $t$ exists, output the cycle that \Cref{lem:closed-walk} extracts from the closed walk of an accepted $j$-set of value $t$; otherwise output the cycle of weight $B$.
\end{enumerate}

\begin{proof}[Proof sketch]
If one of the three runs of \Cref{lem:d-smallest} succeeds, which happens with probability at least $7/8$, then every slot outside $I$ weighs at least $W$.
The graph $(V,I)$ has $T\ge n^{4/3}+n$ edges of weight at most $W$, so by \Cref{lem:moore} with $k=3$ it has a cycle with at most six edges, and $B\le6W$.
A minimum weight cycle $C^\ast$ with $j$ edges outside $I$ therefore satisfies
\begin{equation}
\label{eq:heavy-count}
jW\;\le\;W^\ast\;\le\;B\;\le\;6W ,
\end{equation}
so $j\le6$, and $B=W^\ast$ if $j\in\{0,6\}$; only ``outside $I$ implies weight at least $W$'' is used, so ties at $W$ need no care.
\emph{Soundness:} the closed walk of a $j$-set satisfying $P_{j,t}$ traverses $s_1$ exactly once, because the connectors use only slots of $I$, so by \Cref{lem:closed-walk} it contains a simple cycle of weight at most $t$.
\emph{Completeness:} if $1\le j\le5$, cutting $C^\ast$ at its heavy edges, oriented along the cycle, leaves runs of $I$-edges that weigh at least the $d_I$-distances between their ends, so $P_{j,t}$ holds at $t=W^\ast\in[W,B-1]$.
Step~1 costs $O(\sqrt{TN}+T)=O(n^{5/3})$ queries, and each of the $O(\log M)$ rounds of the binary search makes five calls of \Cref{lem:subset} with $O(N^{5/6})=O(n^{5/3})$ queries each, repeated $O(\log\log M)$ times so that a union bound keeps the total error below $1/8+1/6<1/3$ (\Cref{app:mwc}).
\end{proof}

Both stages cost $n^{5/3}$, and with this two-stage design no choice of $T$ does better (\Cref{app:mwc}): $T=n^{3/2}$ leaves three heavy edges and gives $n^{7/4}$, which is \Cref{prop:light}, and smaller $T$ leaves more heavy edges.

\subsection{Counting heavier weight classes}
\label{sec:mwc-astar}

This subsection proves \Cref{thm:astar}.
To spend less on Step~1, the algorithm learns only $T\approx n^{1+\chi}$ slots with $\chi<1/3$, at cost $O(\sqrt T\,n)=O(n^{3/2+\chi/2})$.
The Moore bound then allows more heavy edges, and we compensate with thresholds above $W$ at which we \emph{count} the lighter slots without learning them.
Their analysis needs strict inequalities, so we first make the weights distinct.

\begin{lemma}[Tie-breaking]
\label{lem:perturb}
Fix an injection $\pi$ from the slots to $[N]$, let $K=n^3+1$ and $w'(e)=K\cdot w(e)+\pi(e)$, with $w'(e)=\infty$ for non-edges.
Then all finite values of $w'$ are distinct and lie in $[1,M']$ with $M'=(M+1)(n^3+1)$, a query to $w'$ costs one query to $w$, and every $w'$-minimum cycle is a $w$-minimum cycle.
\end{lemma}

\begin{proof}
Distinctness holds because $\pi$ is injective and $\pi<K$, and $KM+N\le(M+1)(n^3+1)$ gives the range.
A cycle $C$ has at most $n$ edges and $nN<n^3$, so $K\,w(C)<w'(C)<K(w(C)+1)$.
Hence $w(C_1)<w(C_2)$ implies $w'(C_1)<K(w(C_1)+1)\le K\,w(C_2)<w'(C_2)$.
\end{proof}

\begin{lemma}[Strict Moore bound]
\label{lem:strict-moore}
If all weights are distinct integers and at least $n^{1+1/k}+n$ edges have weight at most $Z$, then $W^\ast<2kZ$.
\end{lemma}

\begin{proof}
By \Cref{lem:moore} these edges contain a cycle with $p\le2k$ edges, and its weight is at most $Z+(Z-1)+\dots+(Z-p+1)<pZ\le2kZ$.
\end{proof}

From now on all weights are the values $w'$, written $w$, and $C^\ast$ is a fixed $w'$-minimum cycle, which is also $w$-minimum. The weights of slots are distinct, but two cycles may still have the same weight, so $C^\ast$ need not be unique; the analysis never uses uniqueness.
Fix an integer $k\ge4$ and a real $\chi$ with $1/k\le\chi<1/(k-1)$.
Let $T=\lceil n^{1+\chi}\rceil+n$, let $\theta_{k'}=\lceil n^{1+1/k'}\rceil+n$ for $2\le k'\le k-1$, and let $c(z)$ be the number of slots of finite weight at most $z$.
The algorithm has four steps (the details, including the case of small $n$, are in \Cref{app:astar}).

\begin{enumerate}[label=\textbf{Step~\arabic*.},leftmargin=*,itemsep=1pt]
\item \emph{Light set.}
As in \Cref{thm:exact}, but with $d=T$: compute $I$, $W=\max_{e\in I}w(e)$, the minimum cycle weight $B$ of $(V,I)$ with a cycle attaining it, and the distance table $d_I$.
By \Cref{lem:strict-moore}, $B<2kW$.
\item \emph{Counted thresholds.}
For $k'=k-1,\dots,2$, quantum counting (\Cref{lem:count}) and a binary search over $z\ge W$ find a weight $z_{k'}$ with $c(z_{k'})<4\theta_{k'}$ and, unless $z_{k'}$ is the largest weight $M'$, $c(z_{k'}+1)\ge\theta_{k'}$; a running maximum makes $z_{k-1}\le\dots\le z_2$.
Let $Z_{k'}=z_{k'}+1$, or $Z_{k'}=\infty$ if $z_{k'}=M'$.
\item \emph{Classes.}
Let $D'$ be the set of slots outside $I$.
For $k'=k-1,\dots,2$, the class $C_{k'}$ consists of the finite slots of $D'$ with weight in $(z_{k'+1},z_{k'}]$, where $z_k=W$, and the top class is $C_{\mathrm{top}}=D'$.
The class lower bounds are $\underline w_{k-1}=W$, $\underline w_{k'}=Z_{k'+1}$ for $2\le k'\le k-2$, and $\underline w_{\mathrm{top}}=Z_2$.
Let $U'=\min\{B,\min_{k'}2k'Z_{k'}\}$.
\item \emph{Patterns.}
A \emph{pattern} is a vector $a=(a_{k-1},\dots,a_2,a_{\mathrm{top}})$ of non-negative integers with $1\le\sum_ca_c\le2k-1$, and it is \emph{feasible} if $\lambda(a)=\sum_ca_c\underline w_c<U'$.
A \emph{structure} is a sequence of $j\ge1$ distinct finite slots of $D'$ with orientations, and its value $X$ is defined as in~\eqref{eq:structure}.
For every feasible pattern $a$, binary-search the least $t\in[W,U'-1]$ for which a residual search for $a$ (\Cref{def:residual}) returns a structure of value at most $t$.
\end{enumerate}
\emph{Output.} If the least value $X^\ast$ returned in Step~4 is below $B$, output the simple cycle that \Cref{lem:closed-walk} extracts from the closed walk of the returned structure; otherwise output the cycle attaining $B$.

For instance, with $k=4$ the count at level $2$ certifies that at least $n^{3/2}+n$ slots weigh at most $Z_2$, so a cycle lighter than $4Z_2$ exists, and $C^\ast$ has at most three slots of weight $Z_2$ or more; these are the top slots, and the class $C_2$ below them has only $O(n^{3/2})$ slots, which the algorithm never reads but can search.

\begin{definition}[Residual search]
\label{def:residual}
Given the data of Steps~1 to~3 and an integer $t$, a \emph{residual search} for a pattern $a$ is a quantum procedure that returns a structure of value at most $t$, all of whose slots it has queried afresh, or reports ``none''.
It is \emph{complete} if it returns a structure with probability at least $2/3$ whenever $C^\ast$ has $j\ge1$ edges outside $I$ whose numbers in the classes are given by $a$, $W^\ast<B$ and $W^\ast\le t$; we then say that $C^\ast$ \emph{has pattern} $a$.
\end{definition}

A residual search never returns a wrong value, so its errors are false negatives only.
The algorithm is correct whenever each search it uses is complete, and only its cost depends on the searches.

\begin{restatable}[The counted hierarchy]{lemma}{lemframework}
\label{lem:framework}
Let $k\ge4$ and $1/k\le\chi<1/(k-1)$, and suppose that for every pattern $a$ a complete residual search with at most $Q_a$ quantum queries on every input is given.
Then the algorithm above outputs a minimum weight cycle, or reports that $G$ is acyclic, with probability at least $2/3$, and it makes
\[
O\Bigl(n^{3/2+\chi/2}+\bigl(n+\max_aQ_a\bigr)\log(nM)\log\log(nM)\Bigr)
\]
quantum queries, where the maximum is over the patterns that are feasible for some input.
\end{restatable}

\begin{proof}[Proof sketch]
The proof of \Cref{thm:exact} gives the light set and the soundness of every returned structure.
A correct count certifies (1) $W^\ast<2k'Z_{k'}$ whenever $Z_{k'}<\infty$, by \Cref{lem:strict-moore}, and (2) $|C_{k'}|<4\theta_{k'}$.
If $W^\ast<B$, every heavy edge of $C^\ast$ lies in exactly one class and weighs at least its lower bound, so by~(1) the class counts of $C^\ast$ form a feasible pattern, and the complete search for that pattern finds value $W^\ast$; no value below $W^\ast$ is ever returned.
Step~1 costs $O(n^{3/2+\chi/2})$, Step~2 costs $O(n\log(nM)\log\log(nM))$, and Step~4 makes $O(\log M')$ rounds of $O(1)$ searches, each amplified (\Cref{app:astar}).
\end{proof}

The \emph{generic} residual search treats ``value at most $t$'' as a black box.
It hashes each class into buckets of logarithmic size and runs nested quantum walks~\cite{magniez2011search,jeffery2013nested} over the classes, one level per class, each level a walk on subsets of buckets whose checking step is the next level (\Cref{lem:multiclass} in \Cref{app:astar}).
Classes may be merged, and the search uses the cheapest merge and order.
Write $b=\Theta(n^\nu)$ for the size bound of a class with $a$ slots of the pattern, and $g=(2-\nu)/2$: a bucket spans $n^{2-\nu}$ slots, of which polylogarithmically many lie in the class, so Grover search lists them with $\Ot(n^g)$ queries.
A level that holds $n^\rho$ of the $n^\nu$ buckets has set-up exponent $\rho+g$ (\Cref{lem:mnrs}); its walk must catch all $a$ buckets of the pattern, so $\varepsilon^{-1/2}$ contributes $a(\nu-\rho)/2$, and each step either updates one bucket, at $\rho/2+g$ with the spectral gap, or runs the inner check, at exponent $F'$.
Up to polylogarithmic factors, the exponent of the cost of a level is therefore
\begin{equation}
\label{eq:level}
F=\min_{0\le\rho\le\nu}\max\bigl\{\rho+g,\ \tfrac a2(\nu-\rho)+\max\{\rho/2+g,\,F'\}\bigr\}=\max\Bigl\{g+\frac{a\nu}{1+a},\ \frac{a+a\nu/2+2F'}{2+a},\ F'\Bigr\},
\end{equation}
where the walk holds $n^\rho$ buckets, and $F'=0$ for the innermost level (\Cref{lem:one-level}).
The class $C_{k'}$ has $\nu=1+1/k'$, because $|C_{k'}|=O(n^{1+1/k'})$ by~(2), and the top class has $\nu=2$ and $g=0$.
The \emph{generic cost} $F(a)$ of a pattern is the least exponent over its merges and orders.

\begin{lemma}[The worst pattern for $k=6$]
\label{lem:patterns}
Normalise $W=1$ and write $Y_{k'}=Z_{k'}/W$.
Let $a$ be a pattern with $1\le\sum_ca_c\le11$ for which some $1\le Y_5\le Y_4\le Y_3\le Y_2\le\infty$ satisfy
\[
a_5+a_4Y_5+a_3Y_4+a_2Y_3+a_{\mathrm{top}}Y_2\;<\;\min\{12,\,10Y_5,\,8Y_4,\,6Y_3,\,4Y_2\}.
\]
Then $F(a)\le19/12$.
\end{lemma}

\begin{proof}[Proof (computer-assisted)]
We enumerated all $4367$ patterns with $1\le\sum_ca_c\le11$, decided feasibility of the strict system by Fourier--Motzkin elimination over the rationals, and computed $F$ exactly for every merge and order.
Exactly $823$ patterns are feasible, and the maximum of $F$ is $19/12$, attained at $(0,0,0,1,3)$ and $(0,0,1,2,2)$; an independent second implementation reproduced both numbers (\Cref{app:astar}).
For $(0,0,0,1,3)$ by hand: with $C_2$ outside ($\nu=3/2$, $g=1/4$, $a=1$) and three top slots inside ($F=3/2$), $F=\min_\rho\max\{\rho+1/4,\,9/4-\rho/2\}=19/12$ at $\rho=4/3$.
\end{proof}

Strictness matters: four top slots weigh at least $4Z_2>W^\ast$, so the pattern $(0,0,0,0,4)$, of cost $n^{8/5}$, never occurs; with non-strict inequalities the maximum is $8/5$.

\begin{proof}[Proof sketch of \Cref{thm:astar}]
Take $k=6$ and $\chi=1/6$, so that Step~1 costs $O(n^{19/12})$, and use the generic search for every pattern.
A pattern feasible for some input satisfies the hypothesis of \Cref{lem:patterns}, so each search costs $O(n^{19/12}\log^5n)$ queries, and \Cref{lem:framework} gives $O(n^{19/12}\log^5n\,\log(nM)\log\log(nM))$ queries in total (\Cref{app:astar}).
\end{proof}

\subsection{Below \texorpdfstring{$19/12$}{19/12} for every \texorpdfstring{$M$}{M}}
\label{sec:mwc-best}

\Cref{thm:mwc-best} runs the same algorithm with $k=7$ and $\chi=41/264$, so that Step~1 costs $n^{833/528}$.
A computer enumeration shows that all but five of the $3048$ feasible patterns have generic cost at most $7667/4860<833/528$; the five, $\Pi_1,\dots,\Pi_5$, cost between $683/432$ and $19/12$.
For them the strict Moore caps force the light paths between consecutive heavy edges, the \emph{corners}, to be short, and any two candidates for a heavy edge to be far apart in the light metric $d_I$.
Three searches use this at no query cost, since $d_I$ is known: hub labels in a light graph of large girth for $\Pi_1$; for $\Pi_2$ and $\Pi_3$, a learning graph of Lee, Magniez and Santha on an auxiliary layered digraph in which a corner may become a \emph{known arc} with constant value, so that the certificates become paths and the layers shrink; and for $\Pi_4$ and $\Pi_5$, a nested walk whose stored slots become known arcs of the innermost learning graph.
For every guess of the ball sizes the algorithm runs the cheapest search, and a solver for linear real arithmetic shows that the worst guess costs at most $n^{833/528}$, attained by $\Pi_4$ alone (\Cref{app:best}).

\subsection{Small weights and further consequences}
\label{sec:mwc-small}

For $M\le4$ we skip the tie-breaking of \Cref{lem:perturb} and use integrality instead.

\begin{restatable}{theorem}{thmsmallm}
\label{thm:small-m}
Exact undirected \MWC{} with weights in $[M]$ can be solved with bounded error using $\Ot(n^{31/20})$ quantum queries for $M=2$, $\Ot(n^{281/180})$ quantum queries for $M=3$ and $\Ot(n^{113/72})$ quantum queries for $M=4$.
\end{restatable}

Here $31/20=1.55$, $281/180\approx1.5611$ and $113/72\approx1.5694$.
The algorithm is the counted hierarchy with $k=10$ on the integer weights, with non-strict Moore caps, with the binary search over $[W,A-1]$ for the lightest held cycle $A$ (the range $[W,U'-1]$ of \Cref{thm:astar} would miss some minimum cycles), and with the two-corner search of \Cref{lem:two-corner} for patterns of four heavy slots whose corners weigh at most $3$ in total.
A program enumerates the finitely many configurations of thresholds for each $M$ and computes every generic cost exactly (\Cref{app:small}).
The same decomposition also counts and lists minimum weight cycles, uses promises on the cycle length, and gives a polynomial saving in the adjacency-list model (\Cref{app:ext}).

%% file: sections/approx.tex
\section{Lower bounds, approximation and the girth}
\label{sec:approx}

This section collects the lower bounds that frame \Cref{thm:mwc-best} and the bounds that light edges give without counting.
For $\varphi\ge1$, a $\varphi$-approximation outputs a cycle $\hat C$ with $W^\ast\le w(\hat C)\le\varphi W^\ast$, or reports that $G$ is a forest.
Full proofs are in \Cref{app:approx,app:lower}.

\subparagraph*{Lower bounds.}
The classical reduction from \MWT{} to \MWC{}~\cite{vassilevska2018subcubic} needs no precomputation, so it works in the query model: adding $3M$ to every weight makes every triangle lighter than every longer cycle, so \MWT{} costs at most as much as \MWC{} (\Cref{app:lower}).
The acyclicity bound of Childs and Kothari gives the rest, since the girth is $\infty$ exactly on forests; for directed graphs, where symmetrising the undirected instances would create cycles of length two, we adapt their adversary.

\begin{restatable}{corollary}{cormwclower}
\label{cor:mwc-lower}
The girth, exact \MWC{} and ``$\MWC\le t$'' for every $t\ge n$ require $\Omega(n^{3/2})$ quantum queries, for every $M\ge1$, for undirected and for directed graphs.
The same holds for every finite approximation factor, already for undirected graphs with $M=1$.
\end{restatable}

An algorithm with a finite factor must tell forests from graphs with a cycle, which gives the second sentence.
The hardness comes from long cycles, since ``a cycle of length at most $\ell$, or a forest'' costs $\Theta(n)$ for constant $\ell$~\cite[Corollary~3.25]{cornelissen2026cycle}.

\subparagraph*{Light edges.}
The simplest form of the light/heavy decomposition learns the $n^{3/2}+n$ lightest slots.

\begin{restatable}{proposition}{proplight}
\label{prop:light}
Let $G$ be as in \Cref{thm:mwc-best}.
\textup{(a)} A minimum weight cycle of $G$ can be found with $O(n^{7/4}+n^{3/2}\log M\log\log M)$ quantum queries.
\textup{(b)} An $O(\log n)$-approximate minimum weight cycle can be found with $O(n^{3/2})$ quantum queries, for every $M$; by \Cref{cor:mwc-lower} this is optimal.
\end{restatable}

\begin{proof}[Proof sketch]
For (a), learn the set $I$ of the $T=\lceil n^{3/2}\rceil+n$ lightest slots with $O(n\sqrt T)=O(n^{7/4})$ queries and let $W$ be their largest weight.
By the Moore bound $(V,I)$ has a cycle with at most four edges, so its lightest cycle weighs $B\le4W$.
A minimum weight cycle with $j$ edges outside $I$ has $jW\le W^\ast\le B\le4W$, so $j\le4$, and $j\in\{0,4\}$ forces $B=W^\ast$.
For $1\le j\le3$ a binary search over the value, with subset finding over $j$ heavy slots joined by distances in $(V,I)$ at $O(n^{3/2})$ queries per call, finds $W^\ast$, as in \Cref{thm:exact}.
For (b), learn the $n^{1+1/k}+n$ lightest slots with $k=\lceil\log_2n\rceil$, at cost $O(n^{3/2+1/(2k)})=O(n^{3/2})$, and output the lightest cycle of the learned graph: it weighs at most $2kW$, while every cycle that leaves the learned set weighs at least $W$.
Both parts are the cases $k=2$ and $k=\lceil\log_2n\rceil$ of a trade-off between $k$ and the factor (\Cref{app:approx}).
\end{proof}

For unweighted graphs, testing for cycles of length at most $2k$ with known algorithms and otherwise reading the at most $n^{1+1/k}+n$ edges gives the girth with $\Ot(n^{3/2+1/(2k)})$ queries for every constant $k$, so its query complexity is $\Omega(n^{3/2})$ and $O(n^{3/2+\varepsilon})$ for every $\varepsilon>0$ (\Cref{app:approx}).

\subparagraph*{Counted approximation and time.}
The counted thresholds of \Cref{sec:mwc-astar} also certify short cycles, which gives approximation factors close to $1$ below the exact exponent.
A $10/9$-approximation costs $\Ot(n^{11/7})$, slightly less than exact search ($11/7\approx1.571$ against $833/528\approx1.578$), and a $5/2$-approximation costs $\Ot(n^{31/20})$, the same as exact search with $M=2$ (\Cref{app:approx-counted}).
With quantum random access gates, a $(2k/3)$-approximation can be found in time $\Ot(n^{3/2+1/(2k)})$ for every $k\ge2$, a quantum version of the trade-off of Kadria, Roditty, Sidford, Vassilevska Williams and Zwick~\cite{kadria2022tradeoffs} (\Cref{app:approx-time}); it is the only time bound in this paper.

%% file: sections/directed.tex
\section{Cycles of given length and directed graphs}
\label{sec:barrier}

The algorithms of \Cref{sec:mwc} use the undirected structure only through the Moore bound, which fails for directed graphs: a transitive tournament has $\binom n2$ arcs and no cycle.
This section studies cycles of a given length, where the Moore bound is not needed, and directed girth at length about $\log n$.
Full proofs are in \Cref{app:barrier}.

\subparagraph*{Problems.}
For integers $\ell\ge3$ and $t$, let $P^{(\ell)}_t$ be the predicate ``some simple $\ell$-cycle has total weight at most $t$''.
In the \emph{layered} problem $\Lk$, the vertex set is $V_0\cup\dots\cup V_{\ell-1}$ with $|V_i|=n/\ell$, the input consists of the $n^2/\ell$ arcs from each $V_i$ to $V_{i+1\bmod \ell}$ with positive integer weights or $\infty$, and the output is the minimum weight of an $\ell$-cycle.
Every closed walk with $\ell$ arcs in such a digraph meets each layer once, so it is an $\ell$-cycle.
We write $\BT_\ell$ for the Boolean version ``the layered digraph has an $\ell$-cycle'', which is the question whether an $\ell$-layered digraph has directed girth at most $\ell$.

\subsection{Constant length}
\label{sec:barrier-constant}

By Lemma~12 of Lee, Magniez and Santha (\Cref{sec:prelim}), $\Q(P^{(\ell)}_t)=O(D_\ell(n))$, where $D_\ell(n)$ is the complexity of their learning graph for $C_\ell$, with a constant independent of $M$ and $t$.
Choosing the free parameters of their framework~\cite[Theorem~8]{lee2013triangle} is a linear program, which we solve for $\ell\le6$.

\begin{restatable}{proposition}{propexponents}
\label{prop:exponents}
\cite[Theorem~8]{lee2013triangle} gives learning graphs for $C_4$, $C_5$ and $C_6$ of complexity $O(n^{41/29})$, $O(n^{125/83})$ and $O(n^{329/209})$, that is, $D_\ell(n)=O(n^{2-c_\ell})$ with $c_4=17/29\approx0.586$, $c_5=41/83\approx0.494$ and $c_6=89/209\approx0.426$.
\end{restatable}

\begin{restatable}{corollary}{corkcycle}
\label{cor:kcycle}
For constant $\ell\ge3$, the minimum weight of a simple $\ell$-cycle in an undirected or directed graph, and the value of $\Lk$, can be computed with $O(n^{2-c_\ell}\log(\ell M)\log\log(\ell M))$ quantum queries, where $c_3=5/7$~\cite{lee2013triangle}, $c_4,c_5,c_6$ are as in \Cref{prop:exponents}, and $c_\ell\ge(3\ell+2)/(\ell+1)^2$~\cite[Theorem~9]{lee2013constantsize}.
In particular, $\Lk[5]$ costs $O(n^{125/83}\log M\log\log M)$ quantum queries.
\end{restatable}

The bound for $\Lk[5]$ improves the $\Ot(n^{55/36})$ that the general bound of Lee, Magniez and Santha~\cite[Theorem~9]{lee2013constantsize} gives, and the weighted exponent $41/29$ for $C_4$ compares with the $\Ot(n^{5/4})$ of Childs and Kothari for unweighted $4$-cycles~\cite[Theorem~4.12]{childs2012minor}.

\subsection{Exact weights}
\label{sec:barrier-exact}

For an exact target weight the saving below $n^2$ is $\Theta(1/\ell)$.
Let $\mathrm{ZW}_\ell$ be the problem of deciding whether a graph with integer weights in $[-M,M]\cup\{\infty\}$ has an $\ell$-cycle of total weight exactly $0$.
Belovs and Rosmanis~\cite{belovs2014power} proved the bound $\Omega(n^{9/7}/\sqrt{\log n})$ for triangles whose weights sum to zero, and we extend their approach to cycles of every constant length $\ell\ge4$.

\begin{restatable}[Exact-weight cycles]{theorem}{thmexactweight}
\label{thm:exact-weight}
For every constant $\ell\ge4$ there are constants $C_\ell,C'_\ell>0$ such that, for undirected and for directed graphs, already on complete graphs, $\mathrm{ZW}_\ell$ with $M=C_\ell n^{2\lfloor \ell/2\rfloor}$ requires $C'_\ell\,n^{2-2/(\lfloor \ell/2\rfloor+1)}$ quantum queries; this is $n^{4/3}$ for $\ell\in\{4,5\}$ and $n^{3/2}$ for $\ell\in\{6,7\}$.
\end{restatable}

The same bound holds for deciding whether a graph with weights in $[M]\cup\{\infty\}$ has an $\ell$-cycle of total weight exactly $t$, for a suitable target $t$.

\begin{proof}[Proof sketch]
Belovs and Rosmanis~\cite[Theorem~5]{belovs2014power} prove $\Q(f)=\Omega(\mathrm{LG})$ for functions whose positive inputs are orthogonal arrays over a large alphabet, for instance ``some certificate's values sum to $0$ modulo $q$''.
Their proof uses the bounded certificate size $\ell$ only through a final factor $\ell$~\cite[Section~5.4]{belovs2014power}, so every feasible solution $\psi$ of their dual program gives $\Q(f)\ge c\,A(\psi)/(4\ell)$, where $A(\psi)$ is its objective.
For $\ell^\ast=2\lfloor \ell/2\rfloor$, an explicit dual solution for layered $\ell^\ast$-cycles has objective $\Theta((n/\ell)^{2\ell^\ast/(\ell^\ast+2)})$, and $2\ell^\ast/(\ell^\ast+2)=2-2/(\lfloor \ell/2\rfloor+1)$.
Query-local reductions move the zero-sum problem modulo $q=2(n/\ell)^{\ell^\ast}$ to integer weights, to odd $\ell$ by subdividing one layer, and to complete graphs by offsets that force every $\ell$-cycle of the target weight to visit the layers in order.
\end{proof}

The theorem says nothing about minimum weights or thresholds, for which the inputs do not form orthogonal arrays.
The learning graphs of \Cref{prop:exponents} work for exact weights as well, so $\mathrm{ZW}_5$, for instance, costs between $n^{4/3}$ and $n^{125/83}$.
The same dual solution shows that non-adaptive learning graphs for $\ell$-cycles have complexity $\Omega(n^2)$ once $\log_2n\le \ell\le n/2$ (\Cref{app:barrier}); the algorithms of \Cref{sec:mwc} escape this by reading values early, which non-adaptive learning graphs cannot do.

\subsection{Directed girth}
\label{sec:barrier-lower}

The lower bound that grows beyond $n$ comes from the triangle bound of Cornelissen, Gilani and Zhou~\cite[Theorem~1.1]{cornelissen2026triangle}, who show that finding a triangle in an $n$-vertex graph needs $\Omega(n^{13/12})$ quantum queries; the next corollary rests on their proof.

\begin{restatable}[Directed girth above linear, via~\cite{cornelissen2026triangle}]{corollary}{corgirthcgz}
\label{cor:girth-cgz}
For every $\ell\ge3$, $\Q(\BT_\ell)=\Omega((n/\ell)^{13/12})$, and the same holds for $\Lk$ and $\Lk^{\le \ell M}$ with weights in $\{M,M+1\}\cup\{\infty\}$.
In particular, deciding whether an $n$-vertex digraph has directed girth at most $\lceil\log_2n\rceil$ needs $n^{13/12-o(1)}$ quantum queries.
\end{restatable}

\begin{proof}[Proof sketch]
Given an undirected graph $H$ on $n/\ell$ vertices, put a copy of $V(H)$ in every layer, let the arcs $V_0\to V_1$, $V_1\to V_2$ and $V_{\ell-1}\to V_0$ follow the adjacency matrix of $H$, and let all other layers carry the identity matching.
Since $H$ has no loops, the $\ell$-cycles are exactly the triangles of $H$, and each queried arc is one entry of $H$; detection costs as much as finding up to a constant~\cite[Lemma~3.4]{cornelissen2026cycle}.
\end{proof}

On the upper side, a learning graph for cycles with at most $\ln n/\ln\ln n$ arcs and the test of Beigi and Taghavi for the shortest cycle through a vertex~\cite[Proposition~9(iv)]{beigi2020decision}, run on a random set of vertices, decide whether the directed girth is at most $\ell$ with $O(n^2\sqrt{\log\log n/\log n})$ queries for every $\ell$ (\Cref{app:girth-upper}).
Positive-weight adversaries give only linear bounds for $\Lk$ and $\BT_\ell$ (\Cref{app:barrier}), and the two superlinear lower-bound methods of 2026~\cite{gilani2026superlinear,cornelissen2026triangle}, in the forms we can analyse, certify about $(n/\ell)^{13/12}$ for $\BT_\ell$ at best, because their hard inputs look like triangle finding on three consecutive layers (\Cref{app:barrier-methods}).

%% file: sections/conclusion.tex
\section{Conclusion and open problems}
\label{sec:open}

Exact undirected \MWC{} costs between $\Omega(n^{3/2})$ and $\Ot(n^{833/528})$ quantum queries, the girth costs $\Omega(n^{3/2})$ and $O(n^{3/2+\varepsilon})$ for every $\varepsilon>0$, an $O(\log n)$-approximation costs $\Theta(n^{3/2})$, and for directed graphs the girth question at length $\log n$ lies between $n^{13/12-o(1)}$ and $O(n^2\sqrt{\log\log n/\log n})$.

\subparagraph*{Exact undirected \MWC.}
Is its query complexity $n^{3/2}$, as for the girth and for an $O(\log n)$-approximation, or does exactness cost more?
The upper bound $833/528$ is set by the pattern $\Pi_4$, with two slots of $C_4$, one each of $C_3$ and $C_2$ and two top slots, at a point where the generic search and the nested search with stored slots cost the same.
There the learning graph pads every layer to the largest one; a learning graph whose layers keep their own sizes might lower $\Pi_4$ until the next pattern, at $7667/4860$, or the cost $11/7$ of the first step with seven levels takes over.
Do more counted levels continue the descent toward $3/2$?
On the other side, positive-weight adversaries cannot prove more than $2n^{3/2}$, so a lower bound above $n^{3/2}$ needs the negative-weight adversary~\cite{hoyer2007negative}, the polynomial method~\cite{beals2001polynomials} or a method of the kind of~\cite{gilani2026superlinear,cornelissen2026triangle}.
By \Cref{thm:mwc-best} and the known bounds for cliques, a reduction from $K_r$ detection could only beat $n^{3/2}$ for $78\le r\le118$ (\Cref{app:barrier-methods}).
Whether a constant-factor approximation costs $\Ot(n^{3/2})$ is also open.

\subparagraph*{From unweighted to weighted.}
With weights in $\{1,\infty\}$ every problem of this paper is a subgraph problem; how does the query complexity grow as the set of weights grows to $M$ values?
For triangles, learning graphs decide a threshold at the cost of detecting a triangle, while for exact sums \Cref{thm:exact-weight} shows that large weight sets eventually cost $n^{2-O(1/\ell)}$; we do not know where between these regimes the cost of minimum weight cycles starts to grow.
Our bounds for $M=2,3,4$ lie between the girth, at $O(n^{3/2+\varepsilon})$, and the general bound.

\subparagraph*{Directed girth.}
We conjecture that $\Lk$ with $\ell=\lceil\log_2n\rceil$, layers of size $\lfloor n/\ell\rfloor$ and weights in $\{M,M+1\}\cup\{\infty\}$ needs $n^{2-o(1)}$ quantum queries.
The conjecture would imply that directed \MWC{} has no algorithm with $O(n^{2-\delta})$ queries for any $\delta>0$, so that \Cref{thm:mwc-best} has no directed counterpart (\Cref{app:barrier}).
Can one decide $\BT_\ell$ for $\ell=\lceil\log_2n\rceil$ with $O(n^{2-\delta})$ queries?
Such an algorithm would refute the stronger conjecture for $\BT_\ell$, though not the one for $\Lk$.
Is there a negative distribution, denser or more structured than planting allows, on which an $\ell$-cycle is hard to find for $\ell\approx\log n$? Cornelissen, Gilani and Zhou name such distributions as the way past $13/12$ for triangles~\cite[Section~1.2]{cornelissen2026triangle}.
Classically, directed girth has constant-factor approximations in subquadratic time~\cite{chechik2020constant,dalirrooyfard2020conditionally}; is approximate directed girth cheap in queries?

\subparagraph*{Time.}
Our exact algorithms are query bounds and use quantum random access memory for classical tables of size $n^2$.
Can exact weighted \MWC{} be solved in quantum time $n^{2-\delta}$?
With random access gates, a time-efficient search for a single pattern, three pairwise vertex-disjoint heavy edges, would already give $\Ot(n^{7/4})$ (\Cref{app:approx-time}).

%% file: sections/code.tex
\section{Code availability}
\label{sec:code}

Every computer-assisted step of this paper is reproduced by programs in the folder \texttt{anc/} of the source archive; \texttt{anc/README.md} lists each computer-assisted number with the command that reproduces it, its running time and its expected output, and \Cref{app:code} gives the same list with the statements they certify.
The programs use exact rational arithmetic, and the satisfiability checks use the solver z3 over the rationals; they need Python~3 with the packages in \texttt{anc/requirements.txt} (\texttt{z3-solver}, \texttt{numpy}, \texttt{scipy}) and Perl~5 with \texttt{Math::BigRat}.
The programs were written by AI agents under the author's direction, each implementation by a separate agent session that did not read the other implementations' folders; ``two or three encodings'' in this paper means that many such implementations, in separate folders, give the same answer.
For the pattern $\Pi_4$, which sets the exponent of \Cref{thm:mwc-best}, \texttt{anc/certificates/} holds the z3 formulas of all $16$ orders in SMT-LIB form, so that any solver can check them, and the Lean~4 sources in \texttt{anc/lean/} check the Moore bound, its strict form and the closed-walk lemma.

%% file: sections/ai-use.tex
\section*{Use of AI tools}
\addcontentsline{toc}{section}{Use of AI tools}
We disclose that large-language-model research agents (Anthropic's Claude models, run as agents with code execution and web access) were used throughout this research.
They surveyed the literature and checked citations against the cited papers. Under the author's direction they also wrote and ran the programs behind the computations of the paper, each independent implementation in a separate agent session: brute-force classical simulations of the combinatorial core of \Cref{thm:exact,thm:astar,thm:mwc-best} on small instances, including adversarial ties at the threshold $W$ and adversarial choices of the counted thresholds; the exact enumeration of weight patterns behind \Cref{lem:patterns,lem:k7-list}; the optimisation behind \Cref{tab:path-prices} and the satisfiability checks behind \Cref{lem:games}; the linear programs behind \Cref{prop:exponents} and \Cref{thm:approx-counted}; and the enumerations for \Cref{thm:small-m}.

\ifanon The combinatorial core of the results was also machine-checked:\else The combinatorial core of the results of the earlier version of this paper was also machine-checked:\fi the Moore bound, its strict form, the closed-walk lemma and the bound on the number of heavy edges in Lean~4 with Mathlib (the sources are in \texttt{anc/lean/}), and the pattern enumeration behind \Cref{lem:patterns} with the solver Z3.
The \ifarxiv author takes\else author(s) take\fi{} full responsibility for every claim and every proof in this paper; no AI system is an author of this paper.

%% file: sections/appendix-prelim.tex
\section{Omitted proofs in Section~\ref{sec:prelim}}
\label{app:prelim}

\begin{figure}[h]
\centering
\includegraphics[width=0.66\linewidth]{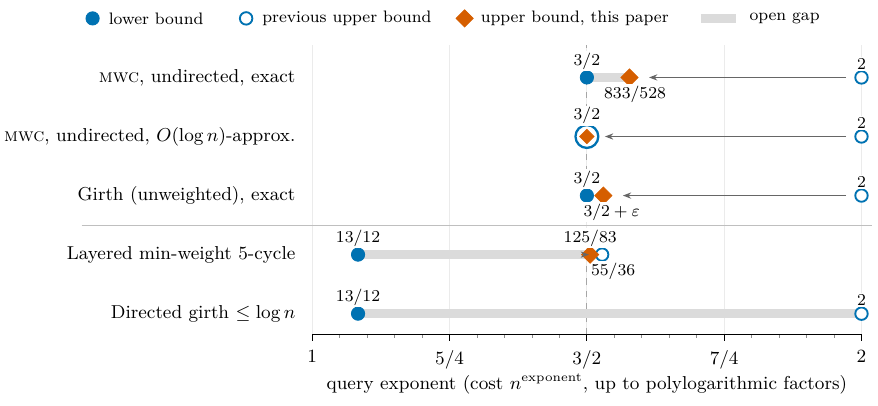}
\caption{Query exponents for five rows of \Cref{tab:results}, up to polylogarithmic factors. Filled circles are lower bounds (those at $13/12$ follow from the triangle bound of Cornelissen, Gilani and Zhou~\cite{cornelissen2026triangle}), hollow circles are previous upper bounds, diamonds are our upper bounds and grey bars are the remaining gaps. The bound $19/12\approx1.5833$ of \Cref{thm:astar} lies too close to $833/528\approx1.5777$ to be drawn apart.}
\label{fig:landscape}
\end{figure}

\Cref{fig:landscape} draws the exponents of \Cref{tab:results}.

\subsection{Subset finding with many solutions}

\lemsubset*

\begin{proof}
Let $\mathcal J$ be the Johnson graph whose vertices are the $r$-subsets of $D$, two subsets being adjacent when they share $r-1$ slots, and let $P_{\mathcal J}$ be the random walk on it.
The data stored with a vertex $R$ are the slots of $R$ together with their values.
A vertex is \emph{marked} if $R$ contains $j$ slots whose pairs satisfy $P$.
We apply~\cite[Theorem~3]{magniez2011search}: for a reversible ergodic Markov chain with spectral gap $\delta$, and $\varepsilon$ a lower bound on the stationary probability of the marked set whenever it is non-empty, a quantum algorithm determines with high probability whether the marked set is empty or finds a marked element, at cost of order $S+\varepsilon^{-1/2}(\delta^{-1/2}U+C)$, where $S$, $U$ and $C$ are the set-up, update and checking costs.
The theorem makes no uniqueness assumption.
\begin{itemize}[leftmargin=*,nosep]
\item \emph{Costs.} Set-up queries the $r$ values, so $S=r$. An update replaces one slot, which takes $O(1)$ queries to compute the new value and uncompute the old one, so $U=O(1)$. Checking evaluates $P$ on the stored pairs, which needs no queries because $P$ is fixed in advance, so $C=0$.
\item \emph{Gap.} The walk on $\mathcal J$ is symmetric and ergodic. The Johnson graph $J(N',r)$ has degree $r(N'-r)$ and second eigenvalue $r(N'-r)-N'$, so the gap of the normalised walk is $N'/(r(N'-r))\ge1/r$; for $r\le N'/2$ its most negative eigenvalue is at least $-1/2$.
\item \emph{Marked fraction.} If some $j$-set $A$ satisfies $P$, a uniform $r$-subset contains $A$ with probability $\prod_{i<j}(r-i)/(N'-i)\ge((r-j)/N')^j\ge(r/(2N'))^j$ for $r\ge2j$.
\end{itemize}
The cost is $O\bigl(r+(2N'/r)^{j/2}\sqrt r\bigr)$, and $r=\lceil N'^{\,j/(j+1)}\rceil$ gives $(N'/r)^{j/2}\sqrt r=N'^{\,j/(j+1)}$, so the total is $O(2^{j/2}N'^{\,j/(j+1)})$ with an absolute constant.
(If $N'$ is too small for $2j\le r\le N'/2$, we query all $N'$ slots.)
A marked vertex comes with its stored values, from which a satisfying $j$-set is read off classically; re-querying its $j$ values confirms it, so the procedure never outputs a wrong set, and only the answer ``none'' can be wrong.
\end{proof}

The walk is the one of Childs and Eisenberg~\cite{childs2005subset}, who allow an arbitrary property $P\subseteq(D\times R)^j$ that may depend on positions; their analysis assumes exactly one satisfying set~\cite[Section~II]{childs2005subset}, and MNRS remark that Theorem~3 gives a single-shot method for walks of this kind in the presence of multiple solutions~\cite[Section~1.4]{magniez2011search}.

\subsection{The graph facts}

\lemmoore*

\begin{proof}
Let $m\ge n^{1+1/k}+n$ be the number of edges.
Repeatedly delete a vertex of current degree below $m/n$.
Each deletion removes fewer than $m/n$ edges, so the process cannot delete every vertex, and it leaves a non-empty subgraph $H$ with minimum degree $\delta\ge m/n\ge n^{1/k}+1$.
Suppose $H$ has no cycle of length at most $2k$, and run a breadth-first search in $H$ from any vertex.
No vertex $x$ at depth $i\le k$ has two neighbours at depth $i-1$: otherwise the two tree paths to those neighbours and the two edges into $x$ form a closed walk of length $2i\le2k$ that traverses one edge into $x$ exactly once, and \Cref{lem:closed-walk} gives a cycle of length at most $2k$.
No vertex at depth $1\le j\le k-1$ has a neighbour at its own depth, since that would give a cycle of length at most $2j+1$.
So every vertex at depths $1,\dots,k-1$ has at least $\delta-1$ children and no child is shared, and depth $k$ holds at least $\delta(\delta-1)^{k-1}>(\delta-1)^k\ge n$ vertices, a contradiction.
\end{proof}

\lemclosedwalk*

\begin{proof}
Let $e=\{a,b\}$.
The rest of the walk goes from $b$ to $a$ without using $e$, and loop erasure turns it into a simple $b$--$a$ path of no greater weight, since weights are positive.
That path has at least two edges, because the graph is simple, so adding $e$ closes a simple cycle.
\end{proof}

\subsection{Further tools}

The subset walk of Childs and Eisenberg~\cite{childs2005subset} is analysed for a unique solution~\cite[Section~II]{childs2005subset}, which is why \Cref{lem:subset} derives its bound from \Cref{lem:mnrs}.
We also run walks whose checking step or data computation is itself a bounded-error quantum algorithm.
Jeffery, Kothari and Magniez~\cite[Section~2 and Theorem~3.2]{jeffery2013nested} show that such a subroutine, used $\poly(n)$ times, can be amplified to error $n^{-c}$ by $O(\log n)$ repetitions with a majority vote and uncomputation, so that by the hybrid argument~\cite{bennett1997strengths} the walk's final state moves by $o(1)$; each of a constant number of nesting levels costs a factor $O(\log n)$.

\begin{lemma}[Nested minimum finding]
\label{lem:nested-min}
Let $F\colon[N]\to\mathbb{Z}\cup\{\infty\}$, and let $A$ be a quantum algorithm that, given $j$, makes at most $Q$ queries and outputs $F(j)$ with probability at least a constant $p>1/2$.
Then $\min_jF(j)$ and a minimiser can be found with $O(\sqrt NQ\log N)$ queries, with bounded error, where ties are broken by comparing the pairs $(F(j),j)$.
\end{lemma}

This is the ``simple search algorithm'' of H{\o}yer, Mosca and de Wolf~\cite[Section~1]{hoyer2003search} combined with minimum finding~\cite{durr1996minimum}: amplify $A$ by a majority vote to error $1/\poly(N)$, copy the answer, and uncompute; by the hybrid argument~\cite{bennett1997strengths}, the $O(\sqrt N)$ faulty calls move the final state by $o(1)$.

\begin{definition}[Learning graph~\cite{belovs2012learning,lee2013triangle}]
\label{def:learning-graph}
A learning graph for $f\colon\Sigma^D\to\{0,1\}$ is a rooted directed acyclic graph whose vertices $v$ carry labels $S(v)\subseteq[D]$, with the root labelled $\emptyset$.
Each arc $e=(u,v)$ has length $\ell(e)=|S(v)\setminus S(u)|$ and a weight $w_e>0$ fixed before the input is seen.
For every positive input $y$ there is a unit flow $p_y$ from the root whose sinks all have labels containing a $1$-certificate of $f$ at $y$.
The complexity is $\sqrt{C_0C_1}$, where $C_0=\sum_e\ell(e)w_e$ and $C_1=\max_y\sum_e\ell(e)p_y(e)^2/w_e$.
\end{definition}

Belovs proved that a learning graph of complexity $C$ gives $\Q(f)=O(C\log|\Sigma|)$~\cite[Theorem~3]{belovs2012learning}, and Belovs and Lee removed the factor $\log|\Sigma|$~\cite[Theorems~4 and~9]{belovslee2011}.

%% file: sections/appendix-mwc.tex
\section{Omitted proofs in Section~\ref{sec:mwc}}
\label{app:mwc}

Throughout, $G$ is a simple undirected graph with weights in $[M]$, $N=\binom n2$, and a slot is an unordered vertex pair; a query returns its weight, or $\infty$ for a non-edge.

\subsection{Proof of Theorem~\ref{thm:exact}}

\thmexact*

\begin{proof}
For $n<15$ the algorithm reads all slots and computes the answer classically.
Assume $n\ge15$ and let $T=\lceil n^{4/3}\rceil+n$.
Then $T\le N/2$: for $n=15$ we have $T=52\le52.5$, and the gap grows with $n$.

\emph{Step~1 and the validity of $I$.}
We run \Cref{lem:d-smallest} with $d=T$ three times.
A run that fails or is cut off may contain the artificial indices $N+1,\dots,N+d$ of~\cite{durr2006quantum}; we discard them.
Let $U$ be the union of the real indices returned, query their values ($3T$ queries), and let $I$ be the $T$ smallest elements of $U$, with ties broken arbitrarily.
Call a set $S$ of $T$ slots \emph{valid} if $w(i)\le w(j)$ for all $i\in S$ and $j\notin S$.
If some run returns a valid set $S$, then $I$ is valid: elements of $U\setminus I$ weigh at least $\max_{e\in I}w(e)$ by construction, elements outside $U$ lie outside $S$ and weigh at least $\max_{e\in S}w(e)$, and $\max_{e\in I}w(e)\le\max_{e\in S}w(e)$ because $S\subseteq U$.
Each run succeeds with probability at least $1/2$~\cite[Remark~1]{durr2006quantum}, so $I$ is valid with probability at least $7/8$.
From now on assume that $I$ is valid.

If some slot of $I$ has weight $\infty$, every slot outside $I$ also has weight $\infty$, so all edges of $G$ lie in $I$ and are known, and we solve the problem classically.
Otherwise every slot of $I$ is an edge.
Let $W=\max_{e\in I}w(e)$, so that every slot outside $I$ has weight at least $W$; this is the only property of $I$ used below, and it holds whatever the ties at $W$.
We compute classically, with no queries, the minimum weight $B$ of a cycle of $(V,I)$ together with a cycle attaining it, and the all-pairs distances $d_I$ in $(V,I)$ (with $d_I(x,x)=0$ and $d_I=\infty$ between components).

\emph{The heavy-edge count.}
The graph $(V,I)$ is simple and has $T\ge n^{4/3}+n$ edges, so \Cref{lem:moore} with $k=3$ gives a cycle with at most six edges, each of weight at most $W$; hence $B\le6W$.
In particular $G$ has a cycle, so $W^\ast<\infty$.
Let $C^\ast$ be a minimum weight cycle of $G$ and $j$ the number of its edges outside $I$.
These edges weigh at least $W$ each and the others at least $1$, so $jW\le W^\ast\le B\le6W$ and $j\le6$.
If $j=6$, then $6W\le W^\ast\le B\le6W$, so $B=W^\ast$; if $j=0$, then $C^\ast\subseteq I$ and $B=W^\ast$.
So $B\ne W^\ast$ implies $1\le j\le5$.

\emph{Structures.}
For $1\le j\le5$, a \emph{$j$-structure} is a set of $j$ distinct slots outside $I$, all of finite weight, together with a cyclic order $s_1,\dots,s_j$ and orientations $s_i=(u_i,v_i)$; its value is $X=\sum_iw(s_i)+\sum_id_I(v_i,u_{i+1})$ with indices modulo $j$.
For an integer $t$, let $P_{j,t}$ be the property of $j$-sets of (slot, value) pairs that holds if all values are finite and some cyclic order and orientations give $X\le t$.
It is checked by enumerating at most $(j-1)!\,2^j\le768$ arrangements against the table $d_I$, with no queries, and it is fixed once Step~1 is over.
It depends on the slots' positions (their endpoints), their values and the classical data $d_I$, which \Cref{lem:subset} allows.

\emph{Soundness.}
Take a $j$-structure of value $X<\infty$.
Its closed walk consists of $s_1$, a shortest $(V,I)$-path from $v_1$ to $u_2$, then $s_2$, and so on; connectors may be empty and may share vertices or edges with each other.
Every connector uses only slots of $I$, and the $s_i$ are distinct slots outside $I$, so the walk traverses $s_1$ exactly once.
By \Cref{lem:closed-walk} its edges contain a simple cycle through $s_1$ of weight at most $X$, which we can extract classically.
Hence every structure has $X\ge W^\ast$.
Also $X\ge w(s_1)\ge W$.

\emph{Completeness.}
Suppose $1\le j\le5$ for $C^\ast$.
Walk around $C^\ast$ and list its edges outside $I$ in cyclic order, each oriented in the direction of travel, as $s_i=(u_i,v_i)$.
Between $v_i$ and $u_{i+1}$ the cycle uses a possibly empty run of $I$-edges, which is a walk in $(V,I)$ and therefore weighs at least $d_I(v_i,u_{i+1})$.
The $s_i$ are distinct, finite and outside $I$, so they form a $j$-structure with $X\le w(C^\ast)=W^\ast$.

\emph{Step~2 and Step~3.}
Let $Q(t)$ be the statement that some $j\le5$ has a $j$-structure with $X\le t$; it is monotone in $t$.
We binary-search the least $t\in[W,B-1]$ with $Q(t)$, where each evaluation runs \Cref{lem:subset} on the slots outside $I$ with property $P_{j,t}$ for $j=1,\dots,5$, and accepts only if a returned $j$-set is confirmed by $j$ fresh queries.
If the range is empty (that is, $B\le W$) or no $t$ is accepted, we output the cycle of weight $B$; otherwise we output the cycle extracted from an accepted structure of the least accepted value $X^\ast$.
If $B=W^\ast$, then every accepted value is at least $W^\ast=B$, which lies outside the range, so the output is the optimal cycle of weight $B$.
If $B\ne W^\ast$, then $1\le j\le5$, completeness gives $Q(W^\ast)$ with $W\le W^\ast\le B-1$, and soundness shows that no value below $W^\ast$ is accepted, so the least accepted value is $W^\ast$ and the extracted cycle has weight exactly $W^\ast$.

\emph{Errors.}
Accepted structures are verified, so the search never accepts a false $t$; only false negatives can occur.
The range has at most $5W\le5M$ values, so the search has $R\le\lceil\log_2(5M)\rceil+1$ rounds with five calls each.
We repeat each call $O(\log R)=O(\log\log M)$ times, so that each call misses an existing structure with probability at most $1/(30R)$, and a union bound over the $5R$ calls gives at most $1/6$.
Together with the failure probability $1/8$ of Step~1, the total error is at most $1/8+1/6<1/3$.

\emph{Queries.}
Step~1 costs $3\cdot O(\sqrt{TN})+3T=O(\sqrt{n^{4/3}\cdot n^2})=O(n^{5/3})$ queries.
Each call of \Cref{lem:subset} uses $O(2^{j/2}N'^{\,j/(j+1)})$ queries with $N'\le N$, which is $O(N^{5/6})=O(n^{5/3})$ for $j\le5$, and the verification adds $j$ queries.
Step~2 therefore costs $O(R\log R\cdot n^{5/3})=O(n^{5/3}\log M\log\log M)$ queries, with the convention $\log M=\max\{1,\log_2M\}$ of \Cref{sec:prelim}, and Step~3 none.
\end{proof}

\paragraph*{Optimality of the parameters within the two-stage design.}
With $T=\lceil n^{1+1/k}\rceil+n$ and structures of up to $2k-1$ slots, the first stage costs $n^{3/2+1/(2k)}$ queries and the subset search for $j=2k-1$ costs $N^{(2k-1)/(2k)}=n^{2-1/k}$ queries; the two exponents are equal exactly at $k=3$, and $k=2$ or $k=4$ give $7/4$.
Forcing a cycle with at most $2k+1$ edges needs the same $T$ and allows $2k$ heavy edges, and a nested Grover search for the last heavy edge gives $N^{5/6}$ again.
These two observations concern the design in which the second stage only searches; \Cref{thm:astar} escapes them because its second stage also counts.

\subsection{The counted hierarchy: proofs of Lemma~\ref{lem:framework} and Theorem~\ref{thm:astar}}
\label{app:astar}

We use the algorithm of \Cref{sec:mwc-astar} and its notation.
By \Cref{lem:perturb} we may work with the distinct weights $w'$, written $w$, which lie in $[1,M']$ with $M'=(M+1)(n^3+1)$; a minimum weight cycle for $w'$ is one for the original weights, and every query to $w'$ is one query to the input.
We first give the closed form of one level of~\eqref{eq:level}, which all computations use, then prove \Cref{lem:multiclass}, \Cref{lem:patterns}, \Cref{lem:framework} and the theorem.

\begin{lemma}[One level]
\label{lem:one-level}
Let $a\ge1$, $\nu\in[0,2]$, $g=1-\nu/2$ and $x\ge0$.
Then $\min_{0\le\rho\le\nu}\max\{\rho+g,\ \frac a2(\nu-\rho)+\frac\rho2+g,\ \frac a2(\nu-\rho)+x\}$ equals $\max\{g+\frac{a\nu}{1+a},\ \frac{a+a\nu/2+2x}{2+a},\ x\}$, and it is non-decreasing in $x$ and in $\nu$.
\end{lemma}

\begin{proof}
The first line increases with slope $1$, and the other two have slopes $(1-a)/2\le0$ and $-a/2<0$.
On $[0,\nu]$ the minimum of the maximum is attained where the first line meets the upper envelope of the other two, at $\rho^\ast=\max\{\rho_2,\rho_3\}$ with $\rho_2=a\nu/(1+a)\in[0,\nu)$ and $\rho_3=(a\nu+2(x-g))/(2+a)$, provided $\rho^\ast\le\nu$; the value is then $g+\rho^\ast$, and $g+\rho_3=(a+a\nu/2+2x)/(2+a)$.
In this case $x\le g+\nu$, so $g+\rho_3-x=a(\nu+g-x)/(2+a)\ge0$ and the maximum of the three terms of the claim is $g+\rho^\ast$.
If $\rho_3>\nu$, that is $x>g+\nu$, then at $\rho=\nu$ the first two terms are $g+\nu=1+\nu/2$ and $g+\nu/2=1$, so only the third exceeds the first. On all of $[0,\nu]$ the third term is at least $x>g+\nu\ge\rho+g$ and exceeds the second by $x-\rho/2-g>\nu/2\ge0$, so the maximum is the third term, whose minimum on $[0,\nu]$ is $x$, at $\rho=\nu$; and $x$ exceeds $g+\rho_2<g+\nu$ and $g+\rho_3=x-a(x-g-\nu)/(2+a)$.
Monotonicity in $x$ is clear from the definition, and in $\nu$ from the closed form, since $g+a\nu/(1+a)$ and $a+a\nu/2$ increase with $\nu$ for $a\ge1$.
\end{proof}

Because a level is non-decreasing in its inner cost, the cheapest order for a fixed outermost block uses a cheapest order of the rest, so the generic cost of a pattern is computed exactly by the recursion $\mathrm{best}(S)=\min_{\emptyset\ne B\subseteq S}\mathrm{level}(B,\mathrm{best}(S\setminus B))$ over sub-multisets $B$ of the remaining slots, with $\nu$ the largest $\nu$ in $B$.

The generic searches are nested walks over the classes, which are hashed into buckets of logarithmic size.

\begin{restatable}[Multi-class subset finding]{lemma}{lemmulticlass}
\label{lem:multiclass}
Let $D'$ be a set of slots and let $q\ge1$ be a constant.
For each of the classes $c_1,\dots,c_q$, either $D_c=D'$ and $b_c=|D'|$, or $D_c\subseteq D'$ has a one-query membership test and $b_c$ is a given number.
Let $a_c\ge1$ be integers, and let $P$ be a property of tuples of pairwise disjoint sets $S_c\subseteq D_c$ with $|S_c|=a_c$, together with their values, that is fixed before the search and is evaluated either without quantum queries ($\Phi_{q+1}=0$) or by a bounded-error procedure with at most $\Phi_{q+1}$ quantum queries.
Let $L=\lceil4\ln n\rceil$, $\gamma_c=\sqrt{\lceil|D'|/b_c\rceil\cdot L}$ if $D_c\ne D'$ and $\gamma_c=1$ otherwise, and
\[
\Phi_i=\min_{2a\le r\le b/2}\Bigl[r\gamma+(2b/r)^{a/2}\bigl(\sqrt r\,\gamma+\Phi_{i+1}\bigr)\Bigr],\qquad(a,b,\gamma)=(a_{c_i},b_{c_i},\gamma_{c_i}).
\]
Then a search with $O(\Phi_1\log^{q'}n)$ quantum queries on every input, where $q'=q$ for a query-free property and $q'=q+1$ otherwise and the constant in the $O$ depends only on $q$ and $\sum_ca_c$, returns a tuple whose values it has re-queried and that satisfies $P$, or reports ``none''; if $P$ is query-free a returned tuple always satisfies $P$, and if $P$ is evaluated by a bounded-error procedure it fails $P$ with probability at most $n^{-c}$, for a constant $c$ of our choice.
If $|D_c|\le b_c$ for every class, it finds a tuple whenever one exists, with probability at least $2/3$.
\end{restatable}

\begin{proof}
\emph{Hashing.}
For each class $c$ with $D_c\ne D'$, choose a uniformly random partition of $D'$ into $b_c$ buckets, each of size at most $\lceil|D'|/b_c\rceil$.
The choice is classical and needs no queries.
The number of $D_c$-slots in a fixed bucket is hypergeometric, and in the case $|D_c|\le b_c$, the only case in which completeness is claimed, its mean is at most $\lceil|D'|/b_c\rceil\cdot|D_c|/|D'|\le2$.
By Hoeffding's comparison of sampling without and with replacement~\cite[Theorem~4]{hoeffding1963}, its upper tail is at most that of the binomial distribution with the same mean, so it exceeds $L=\lceil4\ln n\rceil$ with probability at most $(2e/L)^L=n^{-\omega(1)}$.
There are at most $q$ partitions with at most $n^2$ buckets each, so with probability $1-o(1)$ every bucket holds at most $L$ class slots; we call this event \emph{good hashing}.
For $D_c=D'$ every bucket is a single slot, and nothing is hashed.

\emph{Bucket data.}
For a bucket $\beta$ of class $c$, the data is the sorted list of the pairs (slot, value) of at most $L$ of its $D_c$-slots.
Inside a walk the number of queries must not depend on the bucket, so we compute it by finding all ones (\Cref{lem:count}) of the membership test on the slots of $\beta$, truncated after $L$ outputs; this uses $O(\sqrt{\lceil|D'|/b_c\rceil\cdot L})=O(\gamma_c)$ queries for every bucket, and under good hashing it returns all $D_c$-slots of $\beta$.
Amplification to error $n^{-c}$ by $O(\log n)$ repetitions with a majority vote over the output list, followed by uncomputation of the garbage, turns it into a computation that is clean up to error $n^{-c}$ under good hashing.
Without good hashing the data may be a truncated or mixed list; this affects only completeness, because every tuple the search returns is verified below.

\emph{Walks.}
The search over class $c_i$ is a walk on the Johnson graph $J(b,r)$ of $r$-subsets of the $b=b_{c_i}$ buckets, with the lists of the buckets in the current subset as data.
Setting up costs $S=O(r\gamma)$ queries, an update uncomputes one list and computes another at cost $U=O(\gamma)$, and the eigenvalue gap of $J(b,r)$ is $b/(r(b-r))\ge1/r$.
Given the data fixed by the outer walks, a state is marked if its lists contain $a=a_{c_i}$ slots of $D_{c_i}$ that extend, through slots of the classes $c_{i+1},\dots,c_q$, to a tuple satisfying $P$, with all slots distinct.
If a satisfying tuple exists, its $a$ slots of class $c_i$ lie in at most $a$ buckets, and every $r$-subset that contains those buckets is marked; for $2a\le r\le b$ a uniform $r$-subset contains a fixed set of at most $a$ buckets with probability at least $(r/(2b))^a$, so $\varepsilon\ge(r/(2b))^a$.
The checking step is the search over $c_{i+1},\dots,c_q$ with the outer data held read-only, at cost $\Phi_{i+1}$; the innermost check evaluates $P$ on the stored slots, without queries or by the given procedure.
The checks and the list computations are bounded-error subroutines that are used $\poly(n)$ times.
By the nesting result of Jeffery, Kothari and Magniez~\cite[Section~2 and Theorem~3.2]{jeffery2013nested}, they can be amplified to error $n^{-c}$ at a cost of $O(\log n)$ per level, and by the hybrid argument~\cite{bennett1997strengths} the final state moves by $o(1)$.
\Cref{lem:mnrs} then gives the cost $O(S+\varepsilon^{-1/2}(\delta^{-1/2}U+C))=O(r\gamma+(2b/r)^{a/2}(\sqrt r\gamma+\Phi_{i+1}))$ at level $i$, up to the factor $O(\log n)$, and minimising over $r$ gives $\Phi_i$; over $q$ levels the factors multiply to $O(\log^qn)$, and a procedure that evaluates $P$ adds one more factor.

\emph{Verification.}
A returned tuple is re-queried with $\sum_ca_c$ queries and returned only if it satisfies $P$ (if $P$ is evaluated by a procedure, this check is amplified to error $n^{-c}$), so a returned tuple is never wrong when $P$ is query-free and is wrong with probability at most $n^{-c}$ otherwise; over the $\poly(n)$ calls of the algorithm a union bound keeps the total probability of a wrong return below $n^{-c+O(1)}$, and a constant number of repetitions brings the probability of missing an existing tuple, under $|D_c|\le b_c$ for all classes, below $1/3$.
The query count is fixed in advance and does not depend on whether the size bounds hold.
\end{proof}

\begin{proof}[Proof of \Cref{lem:patterns}]
A pattern $a$ uses the classes $c$ with $a_c\ge1$.
A \emph{merge} is a partition of these classes into groups; a group is searched as one class whose universe is the union, whose size bound is the sum of the size bounds (so its $\nu$ is the largest $\nu$ in the group, and it is the top class if it contains the top class), and whose count $a$ is the sum of the counts.
An \emph{order} is an order of the groups, from the outermost walk to the innermost.
For every pattern, every merge and every order, the exponent $F_1$ is computed exactly from~\eqref{eq:level} with \Cref{lem:one-level}, in rational arithmetic.

Feasibility of the strict system of \Cref{lem:patterns} was decided for each of the $4367$ patterns with $1\le\sum_ca_c\le11$ by Fourier--Motzkin elimination over the rationals, keeping track of which inequalities are strict.
Exactly $823$ patterns are feasible, and the maximum cost over them is exactly $19/12$, attained at $(0,0,0,1,3)$ and $(0,0,1,2,2)$.
A second implementation, written independently, decided feasibility by maximising the slack of the strict inequalities with a linear program, confirmed each of the $823$ feasible patterns with an exact rational witness and each infeasible pattern of zero slack by exact vertex enumeration, and computed the costs with its own derivation of the recursion; it reproduced the same $823$ patterns and the same maximum.
The $k=6$ runs of the programs in \Cref{app:best} give the same numbers again.
The two worst patterns can be checked by hand.
For $(0,0,0,1,3)$, search the three top slots innermost: a single top level with $a=3$ has $F=\min_\rho\max\{\rho,\frac32(2-\rho)+\frac\rho2\}=3/2$.
With $C_2$ outermost ($\nu=3/2$, $g=1/4$, $a=1$) we get $F_1=\min_\rho\max\{\rho+\frac14,\ \frac12(\frac32-\rho)+\max\{\frac\rho2+\frac14,\frac32\}\}=\min_\rho\max\{\rho+\frac14,\frac94-\frac\rho2\}$, which is $19/12$ at $\rho=4/3$.
This pattern is feasible: $Y_5=Y_4=Y_3=2$ and $Y_2=3$ give $2+3\cdot3=11<\min\{12,20,16,12,12\}$.
The pattern $(0,0,0,0,4)$ is infeasible because $4Y_2<4Y_2$ fails; with non-strict inequalities it becomes feasible, $876$ patterns are feasible in total, and the maximum rises to $8/5$.
\end{proof}

\lemframework*

In detail, Step~2 of the algorithm works as follows.
For $k'=k-1,\dots,2$, a \emph{test} at an integer $z$ estimates $c(z)$ by \Cref{lem:count} with $P=\lceil C_0\sqrt N\rceil$ evaluations of ``$w(e)\le z$'', for a large absolute constant $C_0$, takes the median of $O(\log\log M')$ runs, and answers whether the estimate is at least $2\theta_{k'}$.
If the test at $M'$ is false, set $z_{k'}=M'$.
Otherwise binary-search between $\mathit{lo}=W$ and $\mathit{hi}=M'$, keeping the test at $\mathit{hi}$ true and moving $\mathit{lo}$ only to points where the test is false, until $\mathit{hi}=\mathit{lo}+1$, and set $z_{k'}=\mathit{lo}$.
Then, with $z_k=W$, replace $z_{k'}$ by $\max\{z_{k'},z_{k'+1}\}$ for $k'=k-1,\dots,2$ in turn.
In Step~4 each residual search is amplified to false-negative probability at most $1/(100P_k(\lceil\log_2M'\rceil+1))$, where $P_k$ is the number of patterns.

\begin{proof}
There is an $n_0$, depending on $k$ and $\chi$ only, such that for $n\ge n_0$ we have $T\le N/2$, $\theta_2\le N/2$ and $\lceil n^{1+\chi}\rceil<\lceil n^{1+1/(k-1)}\rceil$; for $n<n_0$ the algorithm reads every slot, at cost $O(1)$.
Assume $n\ge n_0$.

\emph{Step~1.}
As in the proof of \Cref{thm:exact}, the set $I$ is valid (every slot outside $I$ weighs at least $W$) with probability at least $7/8$, and if $I$ contains a non-edge then all edges are known and we finish classically.
The $T\ge n^{1+1/k}+n$ edges of $I$ have distinct weights at most $W$, so \Cref{lem:strict-moore} gives $W^\ast\le B<2kW$.
Since the weights are distinct and $I$ is valid, $c(W)=T<\theta_{k'}$ for every $k'\le k-1$.

\emph{Counting tests.}
Fix $C_0\ge16\pi$.
For a test at $z$ let $t=c(z)$.
By \Cref{lem:count} with $P=\lceil C_0\sqrt N\rceil$, one run outputs $t'$ with $|t'-t|\le2\pi\sqrt{tN}/P+\pi^2N/P^2\le(2\pi/C_0)\sqrt t+\pi^2/C_0^2\le t/4$ with probability at least $8/\pi^2>1/2$, for every $t\ge1$ (for $t=0$ the bound gives $|t'|\le\pi^2/C_0^2<1$).
Call a test \emph{correct} if it is true whenever $t\ge4\theta_{k'}$ and false whenever $t<\theta_{k'}$.
A run with $|t'-t|\le t/4$ gives $t'\ge3t/4\ge3\theta_{k'}$ in the first case and $t'<5\theta_{k'}/4$ in the second, so the test answers correctly whenever the median run does.
The median of $O(\log\log M')$ runs is wrong with probability at most $1/(100(k-2)(\lceil\log_2M'\rceil+1))$, and at most $(k-2)(\lceil\log_2M'\rceil+1)$ tests are probed, so all probed tests are correct with probability at least $99/100$.
Each run makes $O(\sqrt N)=O(n)$ queries.

\emph{Thresholds.}
Assume all probed tests are correct.
A false answer at $z$ implies $c(z)<4\theta_{k'}$, and a true answer implies $c(z)\ge\theta_{k'}$.
The binary search keeps a true answer at $\mathit{hi}$ and, at $\mathit{lo}$, either $\mathit{lo}=W$ with $c(W)=T<\theta_{k'}$ or a false answer.
So before the running maximum, either $z_{k'}=M'$ and $c(M')<4\theta_{k'}$, or $c(z_{k'})<4\theta_{k'}$ and $c(z_{k'}+1)\ge\theta_{k'}$.
The running maximum preserves both statements: $c$ is non-decreasing, and if $z_{k'}$ is raised to $z_{k'+1}$, then $c(z_{k'})=c(z_{k'+1})<4\theta_{k'+1}\le4\theta_{k'}$, while $c(z_{k'}+1)$ can only grow.
Afterwards $W=z_k\le z_{k-1}\le\dots\le z_2\le M'$.
\begin{itemize}[leftmargin=*,nosep]
\item \emph{Fact~1.} If $Z_{k'}$ is finite, then $z_{k'}<M'$ and $c(Z_{k'})=c(z_{k'}+1)\ge\theta_{k'}\ge n^{1+1/k'}+n$, so $W^\ast<2k'Z_{k'}$ by \Cref{lem:strict-moore}.
\item \emph{Fact~2.} $|C_{k'}|\le c(z_{k'})<4\theta_{k'}=O(n^{1+1/k'})$, so $b=4\theta_{k'}$ is a valid size bound for $C_{k'}$ in \Cref{lem:multiclass}.
\end{itemize}
In particular $W^\ast\le U'$, with $W^\ast<U'$ whenever $W^\ast<B$.

\emph{Soundness.}
Every structure returned in Step~4 was re-queried, so its value is correct.
Its closed walk consists of $s_1$, a shortest $(V,I)$-path from $v_1$ to $u_2$, then $s_2$, and so on; the connectors use only slots of $I$, and the $s_i$ are distinct slots outside $I$, so the walk traverses $s_1$ exactly once, and \Cref{lem:closed-walk} gives a simple cycle of weight at most $X$, which we extract classically.
Hence every returned value is at least $W^\ast$, and the output is a cycle of weight at least $W^\ast$.

\emph{Completeness.}
If $B=W^\ast$, every returned value is at least $B$, so the output is the cycle attaining $B$, which is optimal.
Assume $W^\ast<B$.
Then $C^\ast$ has $j\ge1$ edges $e_1,\dots,e_j$ outside $I$, each of weight greater than $W$.
All finite weights are at most $M'$, so each $e_i$ lies in exactly one of the ranges $(z_k,z_{k-1}],\dots,(z_3,z_2],(z_2,M']$; we assign it to $C_{k-1},\dots,C_2$ or $C_{\mathrm{top}}$ accordingly, and its weight is at least the lower bound $\underline w_c$ of its class (a class whose lower bound is $\infty$ receives no edge, because no finite weight exceeds $M'$).
Let $a$ count the edges per class.
Then $\lambda(a)\le\sum_iw(e_i)\le W^\ast<U'$, and $jW<W^\ast<B<2kW$ gives $j\le2k-1$, so $a$ is a feasible pattern and $C^\ast$ has pattern $a$ in the sense of \Cref{def:residual}.
Traverse $C^\ast$ and orient each $e_i$ along the traversal; between consecutive heavy edges the cycle uses a possibly empty run of $I$-edges, which weighs at least the $d_I$-distance between its ends, so the heavy edges form a structure with value at most $W^\ast$.
Every structure has $X\ge w(s_1)>W$, and $W^\ast\le U'-1$.
So the binary search for $a$ over $t\in[W,U'-1]$, which never returns a value below $W^\ast$ by soundness and returns a structure at every $t\ge W^\ast$ in the absence of false negatives, ends with the value $W^\ast$.
Hence $X^\ast=W^\ast<B$, and the output is a cycle of weight exactly $W^\ast$.

\emph{Errors.}
Each search in Step~4 is repeated $O(\log(P_k\log M'))=O(\log\log(nM))$ times, which brings its false-negative probability to at most $1/(100P_k(\lceil\log_2M'\rceil+1))$, and there are at most $P_k$ patterns with at most $\lceil\log_2M'\rceil+1$ rounds each, so no search fails with probability at least $99/100$; false positives are impossible because returned structures are re-queried.
Together with Step~1 ($1/8$) and the counting tests ($1/100$), the total failure probability is below $1/3$.

\emph{Queries.}
Step~1 costs $O(\sqrt{TN}+T)=O(n^{3/2+\chi/2})$ queries.
Step~2 costs $(k-2)\cdot O(\log M')\cdot O(\log\log M')\cdot O(n)=O(n\log(nM)\log\log(nM))$ queries.
Step~4 costs at most $P_k\cdot O(\log M')\cdot O(\log\log(nM))\cdot\max_aQ_a$ queries, where only patterns that are feasible for the current input are searched.
\end{proof}

\thmastar*

\begin{proof}
Use \Cref{lem:framework} with $k=6$, $\chi=1/6$ and the generic search for every pattern; Step~1 costs $O(n^{3/2+1/12})=O(n^{19/12})$.
A pattern that is feasible for some input satisfies the hypothesis of \Cref{lem:patterns}: normalising $W=1$, the lower bounds are $\underline w_5=1$, $\underline w_4=Y_5$, $\underline w_3=Y_4$, $\underline w_2=Y_3$ and $\underline w_{\mathrm{top}}=Y_2$, the thresholds satisfy $1<Y_5\le Y_4\le Y_3\le Y_2$, and $U'\le\min\{B,10Z_5,8Z_4,6Z_3,4Z_2\}$ with $B<12W$.
By Fact~2 the classes $C_{k'}$ have size bounds $\Theta(n^{1+1/k'})$, so \Cref{lem:multiclass}, applied to the cheapest merge and order of the pattern with at most five groups and a query-free property, costs $O(n^{19/12}\log^5n)$ queries by \Cref{lem:patterns}; it is complete because the class sizes satisfy the bounds, and its returned tuples are structures of value at most $t$.
\Cref{lem:framework} gives $O(n^{19/12}\log^5n\,\log(nM)\log\log(nM))$ queries in total.
\end{proof}

\subsection{Proof of Theorem~\ref{thm:mwc-best}: below \texorpdfstring{$19/12$}{19/12}}
\label{app:best}

This subsection proves \Cref{thm:mwc-best}.
It first gives the plan, which \Cref{sec:mwc-best} summarises, and then the proofs.
With $k=6$ the worst patterns cost exactly as much as Step~1.
With $k=7$ Step~1 becomes cheaper, and only five patterns stay above the target.

\begin{restatable}[The patterns for $k=7$]{lemma}{lemkseven}
\label{lem:k7-list}
Among the $27131$ patterns with $1\le\sum_ca_c\le13$, exactly $3048$ are feasible for $k=7$.
Exactly three of them have generic cost $19/12$, namely
\[
\Pi_1=(0,0,0,0,1,3),\qquad\Pi_2=(0,0,0,1,2,2),\qquad\Pi_3=(1,0,0,0,1,3).
\]
Exactly two more have generic cost above $7667/4860$, namely
\[
\Pi_4=(0,0,2,1,1,2)\ \text{at}\ 683/432,\qquad\Pi_5=(0,0,1,1,0,3)\ \text{at}\ 341/216,
\]
and every other feasible pattern has generic cost at most $7667/4860$, which $(0,1,1,1,1,2)$ attains.
\end{restatable}

The entries of a pattern count the heavy edges in the classes $C_6,C_5,C_4,C_3,C_2$ and the top class, from the lightest class to the heaviest.
So $\Pi_1$ has one slot of $C_2$ and three top slots, $\Pi_2$ has one slot of $C_3$, two of $C_2$ and two top slots, $\Pi_3$ is $\Pi_1$ with one more slot of the lightest class $C_6$, $\Pi_4$ has two slots of $C_4$, one each of $C_3$ and $C_2$ and two top slots, and $\Pi_5$ has one slot each of $C_4$ and $C_3$ and three top slots.
Since $7667/4860<833/528$, by \Cref{lem:framework} with $\gamma<1/6$ it suffices to give residual searches for $\Pi_1,\dots,\Pi_5$ that cost $\Ot(n^{833/528})$.
The generic search treats ``value at most $t$'' as a black box.
The searches below use what it says: the connectors between heavy edges are distances in the known graph $(V,I)$, and when $C^\ast$ has one of these patterns, these connectors are short and the heavy edges are spread out in the metric $d_I$.

\subparagraph*{Short corners and packing.}
Fix $\Pi\in\{\Pi_1,\dots,\Pi_5\}$ and suppose that $C^\ast$ has pattern $\Pi$.
Its heavy edges, read along the cycle, are slots $e_0,\dots,e_{j-1}$ with $e_i=(u_i,v_i)$, and its \emph{corners} are the pairs $\kappa_i=(v_i,u_{i+1})$, indices modulo $j$.
Let $s=U'-\lambda(\Pi)>0$ be the slack of $\Pi$.
Since $W^\ast<U'$ and the heavy edges weigh at least $\lambda(\Pi)$, the corners satisfy $\sum_id_I(\kappa_i)<s$.
So at most one corner, the \emph{long} one, has $d_I\ge s/2$ (for $\Pi_1$, two opposite corners are both shorter than $s/2$).
Write $B_r(x)=\{z:d_I(x,z)<r\}$ for the ball of radius $r$ in the light metric.

\begin{restatable}[Packing]{lemma}{lempacking}
\label{lem:packing}
Suppose that $C^\ast$ has pattern $\Pi\in\{\Pi_1,\dots,\Pi_5\}$, let $h=s+Z_2$, and let $R$ be the set of finite slots outside $I$ of weight less than $h$.
Then every heavy edge of $C^\ast$ lies in $R$, and every two distinct slots $(a,b),(c,d)$ of $R$ satisfy $d_I(a,c)+d_I(b,d)>\sigma s$, with $\sigma=2,9,39,57,17$ for $\Pi_1,\dots,\Pi_5$.
Consequently, for $r\le\sigma s/4$ the sets $B_r(a)\times B_r(b)$, over the slots $(a,b)\in R$, are pairwise disjoint, and at most $n^2/(\beta\beta')$ slots of $R$ have one end with a ball of radius $r$ of size at least $\beta$ and the other end with one of size at least $\beta'$.
\end{restatable}

The constant $\sigma=2$ for $\Pi_1$ is not tight (the infimum is $3$), but it is all that the search for $\Pi_1$ needs; the other four constants are exact.
The proof follows the closed walk through two slots of $R$, which by \Cref{lem:closed-walk} contains a cycle of weight less than $2h+d_I(a,c)+d_I(b,d)$, and then combines the caps $U'\le4Z_2,6Z_3,8Z_4,10Z_5$.
So candidates for a heavy edge whose ends have large balls are few, and candidates whose ends have small balls have few choices for the corners at their ends.
The searches guess, for each end, the size of its ball up to a factor two (polylogarithmically many guesses), and since $(V,I)$ is known after Step~1, every relation defined from $d_I$ below costs no queries.
Each pattern gets its own search.

\subparagraph*{$\Pi_1$: hub labels under large girth.}
Fix one short corner, read the two rows at its ends, and fold the other two corners into tables; the second short corner is then handled through a \emph{hub labelling}, which assigns each vertex a set of hubs so that every pair at light distance less than $s/2$ shares a hub on a shortest path (\Cref{lem:two-corner}).
Hub labels are small here because whenever $\Pi_1$ needs a search at all, the light graph has girth at least $12s$ (\Cref{lem:girth}), and below that scale shortest paths form trees, which have hub labels of size $O(n^{1+1/12}\log n)$ (\Cref{lem:hub}).
This search alone costs $\Ot(n^{151/96})$.

\subparagraph*{$\Pi_2$ and $\Pi_3$: path-priced learning graphs.}
For these patterns every search that fixes corners still leaves a free heavy slot, and costs at least $n^2$ in that form.
Instead we view the five heavy slots as a weighted $5$-cycle in an auxiliary layered digraph whose layers are the possible corners and whose arcs carry the heavy slots plus the light distances folded into them (\Cref{lem:aux}), and we decide ``some such cycle has value at most $t$'' with the learning graph of Lee, Magniez and Santha for $C_5$ (\Cref{lem:lg}).
A corner can also be split into two vertex layers joined by \emph{known arcs}, whose values $d_I$ cost no queries.
Known arcs are constants of the function, not input variables, so the minimal certificates are no longer $5$-cycles but directed paths; writing $c(F)$ for the exponent of the learning graph for the certificate graph $F$, one known arc gives the path $P_6$.
The exponent itself does not fall: $c(P_6)=62/41$ is slightly larger than $c(C_5)=125/83$.
The gain is in the layer sizes.
The cost of \Cref{lem:lg} is $c(F)(1+\lambda)+\mu/2$, where $n^{1+\lambda}$ bounds a layer of corner pairs and $n^\mu$ the number of slots folded into one arc, and a corner split by a known arc becomes two layers of at most $n$ vertices, so it forces neither a layer of $n^{1+a_i}$ pairs nor a block of folded slots.
The fair comparison for the exponent is the earlier pricing of a split corner as a $6$-cycle, $c(C_6)=329/209\approx1.574$, against which $c(P_6)\approx1.512$ is cheaper.

\subparagraph*{$\Pi_4$ and $\Pi_5$: stored slots as known arcs.}
For $\Pi_4$ the searches above cost exactly $n^{683/432}$, the generic cost, because in the worst case the two corners on either side of the $C_2$ slot have large balls at their ends, so they have many candidates, and every choice of known arcs leaves one of them to pay for.
The last search runs generic walks over some heavy slots, which then sit in the walk's data, and a learning graph only as the innermost check.
Each stored slot, with the light paths at its two ends, becomes one known arc of the auxiliary digraph, so both expensive corners next to it cost nothing (\Cref{lem:nested}).
The algorithm of the check depends on the stored data, but its number of queries does not, because the learning graph depends only on the certificate graph, so it can serve as the check of a quantum walk~\cite[Section~3.3]{jeffery2013nested}.

\subparagraph*{The games.}
Each of these searches has a cost exponent that is an explicit function of the guessed ball sizes, and for each guess the algorithm runs the cheapest search.
Taking the worst ball sizes against the cheapest search gives a finite max-min problem in linear real arithmetic, the \emph{game} of the pattern (\Cref{sec:games} gives the formulas).

\begin{restatable}[Game values]{lemma}{lemgames}
\label{lem:games}
For every guess, the cheapest search costs $\Ot(n^{v})$ queries, with $v=151/96$ for $\Pi_1$, $v=4391/2788$ for $\Pi_2$, $v=6313/4020$ for $\Pi_3$, $v=833/528$ for $\Pi_4$ and $v=1235/792$ for $\Pi_5$.
The values for $\Pi_1$, $\Pi_2$, $\Pi_3$, $\Pi_4$ and $\Pi_5$ are attained, and for $\Pi_4$ without stored slots the value is exactly $683/432$.
\end{restatable}

Each value is the maximum over the cyclic orders of the pattern; \Cref{tab:game-orders} lists the value of every order.
The values for $\Pi_1$ and $\Pi_2$ were checked by two encodings, written by different agents (\Cref{sec:code}), and those for $\Pi_4$ and $\Pi_5$ by three.
For $\Pi_3$ the value $6313/4020$, attained at the order $\mathrm{K2}$, was checked by one encoding; three encodings certify the weaker bound $v\le1075/684$ for $\Pi_3$, which also lies below $833/528$, so \Cref{thm:mwc-best} does not depend on the single encoding.
At the extremal point for $\Pi_4$ three consecutive corners around the $C_2$ and $C_3$ slots and one more corner have large balls.
Storing the $C_2$ slot absorbs two of these corners, the other two remain, and there the generic search and the nested search that stores three slots and checks the path of the other three both cost exactly $833/528$.
So after these searches the bound is set by $\Pi_4$ alone; since Step~1 costs $n^{3/2+\gamma/2}$ with $\gamma\ge1/7$, no search takes the method with $k=7$ below $11/7$.

\begin{table}[t]
\centering
\caption{The game value of every cyclic order of the patterns of \Cref{lem:games}, with the searches of \Cref{thm:mwc-best}. The value of a pattern is the largest value of its orders. For $\Pi_3$ the last column gives the values under the earlier pricing, certified by three encodings; they bound the present values from above.}
\label{tab:game-orders}
\small
\begin{tabular}{@{}llll@{}}
\toprule
pattern & order & value & earlier pricing\\
\midrule
$\Pi_1$ & all orders & $151/96\approx1.572917$ & \\
$\Pi_2$ & $\mathrm{N1}$, $\mathrm{N2}$ & $4391/2788\approx1.574964$ & $21171/13376$\\
 & $\mathrm{A1}$, $\mathrm{A2}$ & $568/363\approx1.564738$ & $47/30$\\
$\Pi_3$ & $\mathrm{K1}$ & $26243/16764\approx1.565438$ & $10885/6948\approx1.566638$\\
 & $\mathrm{K2}$ & $6313/4020\approx1.570398$ & $1075/684\approx1.571637$\\
$\Pi_4$ & $16$ orders, \Cref{tab:pi4-orders} & $833/528\approx1.577652$ & \\
$\Pi_5$ & $(C_4,\mathrm T,C_3,\mathrm T,\mathrm T)$ & $1235/792\approx1.559343$ & \\
 & $(C_4,C_3,\mathrm T,\mathrm T,\mathrm T)$ & $1681/1080\approx1.556481$ & \\
\bottomrule
\end{tabular}
\end{table}

\medskip
Throughout the rest of this subsection $k=7$, the weights are distinct by \Cref{lem:perturb}, and we use the notation above.
All programs mentioned here are in the folder \texttt{anc/mwc\_game} of the ancillary files, with a README that says how to run them; they use exact rational arithmetic, and the satisfiability checks use the solver z3 in linear real arithmetic.

\subsubsection{The list of patterns}

\begin{proof}[Proof of \Cref{lem:k7-list}]
The computer checks two things for every pattern $a$ with $1\le\sum_ca_c\le13$.
\emph{Feasibility.}
Normalise $W=1$.
For each number $j\in\{0,\dots,5\}$ of finite thresholds, the thresholds $Y_6,\dots,Y_{7-j}$ are real variables with $1\le Y_6\le\dots\le Y_{7-j}$ and the others are $\infty$; a class whose lower bound is $\infty$ must have $a_c=0$; and the strict inequality $\lambda(a)<\min\{14,2k'Y_{k'}:Y_{k'}\text{ finite}\}$ is a conjunction of strict linear inequalities.
The pattern is feasible if one of these six systems is satisfiable, which the solver decides exactly.
\emph{Cost.}
The generic cost is computed by the recursion after \Cref{lem:one-level}, over all sub-multisets of the remaining slots, so it covers every merge, every order and every split of a class over several levels, with $\nu_{k'}=1+1/k'$ and $\nu_{\mathrm{top}}=2$.
The programs \texttt{impl\_a/k7\_list.py} and \texttt{impl\_b/k7\_list.py}, the second written without reading the first, both report $27131$ patterns, $3048$ feasible ones, the three patterns $\Pi_1,\Pi_2,\Pi_3$ at $19/12$ and $\Pi_4=(0,0,2,1,1,2)$ next at $683/432$; the second also computes the cost with whole classes only and gets the same top of the list.
The program \texttt{impl\_c/k7\_list.py}, written independently of both, gives the same patterns at cost at least $1.575$.
All three reproduce the $823$ feasible patterns and the maximum $19/12$ of \Cref{lem:patterns} when run with $k=6$.
The program \texttt{impl\_f/klist7.py}, written independently of these, reports $27131$ patterns and $3048$ feasible ones, exactly five feasible patterns of generic cost above $833/528$, namely $\Pi_1,\dots,\Pi_5$ at $19/12$, $19/12$, $19/12$, $683/432$ and $341/216$, then $(0,1,1,1,1,2)$ at $7667/4860$, $(1,0,0,2,1,2)$ at $85/54$, $(1,0,1,1,1,2)$ at $382/243$ and $(0,1,0,1,0,3)$ at $212/135$, and every other feasible pattern at most $113/72<1.57$; with $k=6$ (\texttt{impl\_f/klist6.py}) it gives $823$ feasible patterns and the maximum $19/12$.
The program \texttt{impl\_g/klist7.py}, also written independently, gives the same nine patterns of generic cost at least $1.57$.
\end{proof}

\subsubsection{Packing and girth}

\begin{proof}[Proof of \Cref{lem:packing}]
Let $\lambda=\lambda(\Pi)$, so $U'=\lambda+s$, and recall $W^\ast<U'$ and $W^\ast\ge\lambda$, because each heavy edge of $C^\ast$ weighs at least the lower bound of its class.

\emph{The heavy edges lie in $R$.}
A top edge of $C^\ast$ weighs at most $W^\ast$ minus the lower bounds of the other heavy edges, which is less than $U'-(\lambda-Z_2)=s+Z_2=h$.
The other heavy edges lie in classes $C_{k'}$ and weigh at most $z_2<Z_2\le h$.

\emph{Separation.}
Every slot of $R$ weighs less than $h$.
For distinct slots $e=(a,b)$ and $f=(c,d)$ of $R$, the closed walk that uses $e$, a shortest $(V,I)$-path from $b$ to $d$, then $f$ from $d$ to $c$, and a shortest $(V,I)$-path from $c$ to $a$ traverses $e$ exactly once, since $f\ne e$ and the paths use only slots of $I$.
By \Cref{lem:closed-walk} it contains a cycle of weight less than $2h+d_I(b,d)+d_I(a,c)$, and this weight is at least $W^\ast\ge\lambda$.
Hence $d_I(a,c)+d_I(b,d)>\lambda-2h=\lambda-2Z_2-2s$; since $(c,d)$ may be written either way round, both pairings satisfy the bound.
It remains to show $\lambda-2Z_2-2s\ge\sigma s$, using the caps $U'\le2k'Z_{k'}$ and $U'\le B<14W$.

For $\Pi_1$, $\lambda=Z_3+3Z_2$.
The caps $U'\le4Z_2$ and $U'\le6Z_3$ give $s\le Z_2-Z_3$ and $s\le5Z_3-3Z_2$, so $4s\le3(Z_2-Z_3)+(5Z_3-3Z_2)=2Z_3\le Z_3+Z_2$, that is, $Z_3+Z_2-2s\ge2s$.

For $\Pi_2$, $\lambda=Z_4+2Z_3+2Z_2$.
The caps $U'\le4Z_2$, $U'\le6Z_3$ and $U'\le8Z_4$ give $s\le2Z_2-2Z_3-Z_4$, $s\le4Z_3-2Z_2-Z_4$ and $s\le7Z_4-2Z_3-2Z_2$.
The sum of the first two is $s\le Z_3-Z_4$, and the sum of the first and the third is $s\le3Z_4-2Z_3$.
Then $2Z_3+Z_4=8(Z_3-Z_4)+3(3Z_4-2Z_3)\ge11s$, so $Z_4+2Z_3-2s\ge9s$.

For $\Pi_3$, $\lambda=W+Z_3+3Z_2$.
The cap $U'\le4Z_2$ gives $Z_2\ge W+Z_3+s$, and with it the cap $U'\le6Z_3$ gives $3W+3Z_3+3s\le3Z_2\le5Z_3-W-s$, so $Z_3\ge2W+2s$.
Hence $U'\ge W+Z_3+3(W+Z_3+s)+s\ge12W+12s$, and $U'<14W$ forces $W>6s$.
So $W+Z_3+Z_2-2s\ge2W+2Z_3-s\ge6W+3s>39s$.

For $\Pi_4$, $\lambda=A+2Z_2$ with $A=2Z_5+Z_4+Z_3$, so $U'=A+2Z_2+s$.
The cap $U'\le4Z_2$ gives $2Z_2\ge A+s$, hence $U'\ge2A+2s$.
All of $Z_5,\dots,Z_2$ are finite, since $\Pi_4$ has slots in $C_4$, so the caps $U'\le10Z_5$, $U'\le8Z_4$ and $U'\le6Z_3$ give $A\ge(\frac2{10}+\frac18+\frac16)U'=\frac{59}{120}U'\ge\frac{59}{60}(A+s)$, that is, $A\ge59s$.
So $\lambda-2Z_2-2s=A-2s\ge57s$.

For $\Pi_5$, $\lambda=A+3Z_2$ with $A=Z_5+Z_4$.
The cap $U'\le4Z_2$ gives $Z_2\ge A+s$, hence $U'\ge4A+4s$, and the caps $U'\le10Z_5$ and $U'\le8Z_4$ give $A\ge\frac9{40}U'\ge\frac9{10}(A+s)$, that is, $A\ge9s$ and $Z_2\ge10s$.
So $\lambda-2Z_2-2s=A+Z_2-2s\ge17s$.

\emph{Packing.}
If $(x,y)$ lies in both $B_r(a)\times B_r(b)$ and $B_r(c)\times B_r(d)$ for distinct slots of $R$, then $d_I(a,c)<2r$ and $d_I(b,d)<2r$, so the sum is less than $4r\le\sigma s$, against the separation.
The products are pairwise disjoint subsets of $V\times V$, and a product whose factors have sizes at least $\beta$ and $\beta'$ has at least $\beta\beta'$ elements, which gives the count.
\end{proof}

The constants are exact or safe: for $\Pi_2$ the minimum of $(Z_4+2Z_3-2s)/s$ over the caps is exactly $9$ (at $Z_4=3$, $Z_3=4$, $Z_2=6$, $U'=B=24$, $s=1$), and for $\Pi_3$ the infimum is $39$; both were confirmed by exact linear programs (\texttt{impl\_a/basics\_1222.py}, \texttt{impl\_b/sep\_check.py}, \texttt{impl\_c/packing\_lp.py}).
For $\Pi_4$ the minimum $57$ is attained at $W=Z_6=10$, $Z_5=12$, $Z_4=15$, $Z_3=20$, $Z_2=30$, $U'=B=120$, $s=1$, where every cap is tight, and for $\Pi_5$ the minimum is $17$; both were confirmed by three programs (\texttt{impl\_e/packing.py} and \texttt{impl\_f/packing.py} with z3, and \texttt{impl\_g/packing\_vertices.py} by exact enumeration of the vertices of the linear program).

Hub labels help in the search for $\Pi_1$ because the light graph has large girth whenever $\Pi_1$ is searched at all.

\begin{restatable}[Light girth]{lemma}{lemgirth}
\label{lem:girth}
If $\Pi_1$ is feasible, then $B\ge U'\ge12s=24\rho$.
\end{restatable}

\begin{proof}
By definition $U'=\min\{B,\min_{k'}2k'Z_{k'}\}$, so $B\ge U'$, $U'\le4Z_2$ and $U'\le6Z_3$.
With $s=U'-Z_3-3Z_2>0$ these give $s\le Z_2-Z_3$ and $s\le5Z_3-3Z_2$.
Normalise $Z_3=1$ and write $Z_2=z\ge1$.
For $z\le3/2$ we get $(1+3z)/s\ge(1+3z)/(z-1)$, which decreases in $z$ and equals $11$ at $z=3/2$; for $z\ge3/2$ we get $(1+3z)/s\ge(1+3z)/(5-3z)$, which increases in $z$ and equals $11$ at $z=3/2$.
So $Z_3+3Z_2\ge11s$ and $U'=Z_3+3Z_2+s\ge12s$.
\end{proof}

The bound uses only the caps at levels $2$ and $3$, so it holds for every $k\ge4$; $Z_3=2$, $Z_2=3$, $s=1$ attain it.

\subsubsection{Hub labels and the two-corner search}

A \emph{hub family} for a set $\mathcal M$ of vertex pairs is a family of vertex sets $H(x)$ such that every pair $(p,q)\in\mathcal M$ has some $m\in H(p)\cap H(q)$ on a shortest $(V,I)$-path from $p$ to $q$~\cite{cohen2003reachability,kosowski2019hub}; its size is $\mathrm{HL}=\sum_x|H(x)|$.
The trivial family $H(x)=\{x\}\cup\{q:(x,q)\in\mathcal M\}$ has $\mathrm{HL}\le n+|\mathcal M|$.

\begin{restatable}[Hub labels under large girth]{lemma}{lemhub}
\label{lem:hub}
Let $L\ge2$ be an integer and $\rho>0$, and let $(V,I)$ have positive weights and no cycle of weight less than $2L\rho$.
For every $X\subseteq V$, the set $\{(a,b):a\in X,\ d_I(a,b)<\rho\}$ has a hub family of size $O(n^{1+1/L}\log n)$, with every hub on a shortest path of its pair, and the family can be computed from $(V,I)$ deterministically.
\end{restatable}

The family is built by region growing in the manner of Awerbuch and Peleg~\cite[Section~3]{awerbuch1990sparse}: a cell around a centre grows in shells of width $\rho$ until its $\rho$-neighbourhood is at most $n^{1/L}$ times larger than the cell, which happens within $L-1$ shells; below radius $L\rho$ the shortest paths from the centre form a tree, and the vertices near the cell get centroid labels in this tree~\cite[Theorem~2.4]{gavoille2004distance}.
Vertices whose balls hold fewer than $n^{1/L}$ unremoved vertices are labelled with their balls.
\Cref{lem:girth} and \Cref{lem:hub} with $L=12$ apply to the corner relation at radius $\rho=s/2$.

\begin{proof}
Write $B_r(x)=\{z:d_I(x,z)<r\}$, $N_\rho(C)=\{v:d_I(v,C)<\rho\}$ for a set $C$, and $T_c$ for the union of the shortest paths from $c$ to the vertices of $B_{L\rho}(c)$.
Let $\tau=n^{1/L}$ and $\Gamma=(n/\tau)^{1/(L-1)}=n^{1/L}$, and let $U=V$ be the set of unremoved vertices.

\emph{Algorithm.}
Phase~1: while some $a\in X\cap U$ has $|B_\rho(a)\cap U|\ge\tau$, take such an $a$ as the centre $c$, let $C_j=B_{j\rho}(c)\cap U$, let $j^\ast$ be the least $j\ge1$ with $|N_\rho(C_j)\cap U|\le\Gamma|C_j|$, and call $C=C_{j^\ast}$ a cell; add to $H(v)$, for every $v\in N_\rho(C)\cap U$, the centroid label of $v$ in the tree $T_c$ (defined below), and remove $C$ from $U$.
Phase~2: for every $a\in X\cap U$, add $a$ to $H(a)$ and to $H(b)$ for every $b\in B_\rho(a)\cap U$.

\emph{Trees.}
For $z\in B_{L\rho}(c)$ the shortest $c$--$z$ path is unique, since two of them would have weight less than $L\rho$ each and their union would contain a cycle of weight less than $2L\rho$.
So $T_c$ is a tree on $B_{L\rho}(c)$.

\emph{The stop index.}
Since $N_\rho(B_{j\rho}(c))\subseteq B_{(j+1)\rho}(c)$, we have $N_\rho(C_j)\cap U\subseteq C_{j+1}$.
If the stopping condition failed for $j=1,\dots,L-1$, then $|C_L|>\Gamma^{L-1}|C_1|\ge\Gamma^{L-1}\tau=n$, which is impossible; so $j^\ast\le L-1$.
The centre lies in $C_1\subseteq C$, so every round removes it and Phase~1 ends.
If $v\in N_\rho(C)$, then $d_I(c,v)<(j^\ast+1)\rho\le L\rho$, so $v$ lies in $T_c$.

\emph{Tree paths are shortest paths.}
Let $x\in C$ and $d_I(x,z)<\rho$.
The $x$--$z$ path in $T_c$ weighs at most $d_I(x,c)+d_I(c,z)<(2j^\ast+1)\rho\le(2L-1)\rho$.
If it were not a shortest $x$--$z$ path, the two distinct paths would together contain a cycle of weight less than $(2L-1)\rho+\rho=2L\rho$.

\emph{Centroid labels.}
In a tree on $t$ vertices choose a centroid (each component of the tree minus it has at most $t/2$ vertices), put it into the label of every vertex of the current component, and recurse on the components.
Each vertex gets at most $\log_2t+1$ hubs, and for two vertices $u,u'$ the first chosen centroid on their tree path lies in both labels; this is the tree case of Gavoille, Peleg, P\'erennes and Raz~\cite[Theorem~2.4]{gavoille2004distance}.

\emph{Coverage.}
Let $a\in X$ and $d_I(a,b)<\rho$.
If $a$ and $b$ both survive Phase~1, Phase~2 puts $a$ into $H(a)$ and $H(b)$, and $a$ lies on every $a$--$b$ path.
Otherwise let $C$ be the first cell that contains $a$ or $b$, with centre $c$, let $x$ be the end in $C$ and $z$ the other end.
When $C$ was created, $z$ was still in $U$ and $d_I(z,x)<\rho$, so both $x$ and $z$ lie in $N_\rho(C)\cap U$ and received their centroid labels in $T_c$.
Their tree path is a shortest path, and their labels share a centroid on it.

\emph{Size.}
Cells are disjoint, each $v\in N_\rho(C)\cap U$ receives at most $\log_2n+1$ hubs from the cell $C$, and $|N_\rho(C)\cap U|\le\Gamma|C|$; so Phase~1 adds at most $(\log_2n+1)\Gamma n$ hubs.
In Phase~2 every remaining $a$ has $|B_\rho(a)\cap U|<\tau$ and adds at most $\tau+1$ hubs.
The total is $O(n^{1+1/L}\log n)$, and every step uses only $(V,I)$.
\end{proof}

The cell growth is the stopping rule of the sparse covers of Awerbuch and Peleg~\cite[Section~3]{awerbuch1990sparse}; the covering requirement here is on pairs rather than balls, which allows shells of width $\rho$.
A brute-force check of the construction on graphs whose girth is exactly $2L\rho$ found no uncovered pair, while graphs of girth $L\rho$ produced uncovered pairs, so the girth condition cannot be halved.

The first search for $\Pi_1$ fixes one short corner, reads two rows, and folds the other two corners into tables; the second short corner is then handled through a hub family.

\begin{restatable}[Two-corner search]{lemma}{lemtwocorner}
\label{lem:two-corner}
Let $D_1,\dots,D_4$ be sets of slots outside $I$ with one-query membership tests, let $\mathcal O$ and $\mathcal M$ be known sets of ordered vertex pairs, and let $(H(x))$ be a known hub family for $\mathcal M$ of size $\mathrm{HL}$.
Consider the structures $e_1,\dots,e_4$ of distinct slots with $e_i\in D_i$, $\kappa_4\in\mathcal O$ and $\kappa_2\in\mathcal M$.
A bounded-error procedure with $\Ot(\sqrt{|\mathcal O|}\,(n+\sqrt{n\cdot\mathrm{HL}}))$ quantum queries returns a structure of distinct slots outside $I$, re-queried, whose value is at most the least value of these structures; the same holds with the opposite pair $\{\kappa_1,\kappa_3\}$ in place of $\{\kappa_4,\kappa_2\}$.
\end{restatable}

With the trivial family this is a search with $\Ot(\sqrt{|\mathcal O|}(n+\sqrt{|\mathcal M|n}))$ queries. Its special case without connectors is the folklore $\Ot(n^{3/2})$ search for a weighted $4$-cycle.
Hub labels help because the light graph has large girth whenever $\Pi_1$ is searched at all.

\begin{proof}
Colour every slot outside $I$ uniformly at random with a colour in $\{1,2,3,4\}$ and require $e_i$ to have colour $i$; a fixed structure survives with probability $4^{-4}$, so $O(1)$ independent colourings give constant success probability, and the slots of a coloured structure are distinct.

\emph{Outer level.}
Run minimum finding~\cite{durr1996minimum} over $\kappa_4=(v_4,u_1)\in\mathcal O$.
For a fixed $\kappa_4$, query the rows of $u_1$ and $v_4$ ($2n$ queries).
Then
\[
P(y)=\min_{v_1}\bigl[w(u_1,v_1)+d_I(v_1,y)\bigr],\qquad Q(y)=\min_{u_4}\bigl[d_I(y,u_4)+w(u_4,v_4)\bigr],
\]
over the slots $(u_1,v_1)\in D_1$ of colour $1$ and $(u_4,v_4)\in D_4$ of colour $4$, are known for every $y$ with no further queries; the membership tests are single queries of slots in the two rows.

\emph{Inner level.}
For a hub $m$ let $S_m=\{x:m\in H(x)\}$, so $\sum_m|S_m|=\mathrm{HL}$.
The inner value is
\begin{multline*}
d_I(v_4,u_1)+\min_m\Bigl[\min_{u_2,\,v_2\in S_m}\bigl(P(u_2)+w(u_2,v_2)+d_I(v_2,m)\bigr)\\
+\min_{v_3,\,u_3\in S_m}\bigl(d_I(m,u_3)+w(u_3,v_3)+Q(v_3)\bigr)\Bigr],
\end{multline*}
over slots $(u_2,v_2)\in D_2$ of colour $2$ and $(u_3,v_3)\in D_3$ of colour $3$.
For a fixed $m$ each bracket is a minimum over $|S_m|\cdot n$ slots with known offsets, found with $O(\sqrt{|S_m|n})$ queries.
Group the hubs by $\lfloor\log_2|S_m|\rfloor$ and run minimum finding over each group; a group of $c_g$ hubs of size less than $2^{g+1}$ costs $O(\sqrt{c_g}\sqrt{2^{g+1}n})=O(\sqrt{n\,\mathrm{HL}})$, and there are $O(\log n)$ groups.
The bounded-error inner minima are amplified to error $n^{-c}$ with $O(\log n)$ repetitions and used inside the outer minimum finding as in \Cref{lem:multiclass}~\cite{jeffery2013nested,bennett1997strengths}, so the total is $\Ot(\sqrt{|\mathcal O|}(n+\sqrt{n\,\mathrm{HL}}))$.

\emph{Correctness.}
A candidate attaining the computed minimum names slots $e_1,\dots,e_4$ of colours $1,\dots,4$ outside $I$ and a hub $m$; its value is the weight of the closed walk that joins them by shortest paths, with the corner $\kappa_2$ replaced by the walk $v_2\to m\to u_3$ of weight at least $d_I(v_2,u_3)$.
So the structure $e_1,\dots,e_4$ has value at most the computed minimum; the procedure re-queries its four slots and returns it.
Conversely, a structure with $\kappa_4\in\mathcal O$ and $\kappa_2\in\mathcal M$ that survives the colouring has a hub $m\in H(v_2)\cap H(u_3)$ on a shortest $v_2$--$u_3$ path, where $d_I(v_2,m)+d_I(m,u_3)=d_I(v_2,u_3)$, so the computed minimum is at most its value.
For the pair $\{\kappa_1,\kappa_3\}$, rotate the labels by one position.
\end{proof}

\subsubsection{The search for \texorpdfstring{$\Pi_1$}{Pi1}}

The residual search for $\Pi_1$ guesses which pair of opposite corners is short and, after relabelling, takes it to be $\{\kappa_4,\kappa_2\}$; the other case is its mirror image.
It guesses the buckets, at radius $\rho=s/2$, of the four ends $u_1,v_4$ of $\kappa_4$ and $v_2,u_3$ of $\kappa_2$, with exponents $y_1,y_4,y_2,y_3$; this is $O(\log^4n)$ guesses.
Let $a_1=\min\{y_1,y_4\}$ and $a_2=\min\{y_2,y_3\}$.
The corner sets $\mathcal R_4$ and $\mathcal R_2$ are the pairs at light distance less than $\rho$ between the two guessed buckets; since a vertex in bucket $t$ has fewer than $2^{t+1}$ vertices within $\rho$, they have at most $2n^{1+a_1}$ and $2n^{1+a_2}$ elements.
The search runs the cheapest of the following options.
\begin{itemize}[leftmargin=*,nosep]
\item $\mathrm{H}_4$: \Cref{lem:two-corner} with $\mathcal O=\mathcal R_4$, $\mathcal M=\mathcal R_2$, $D_1=C_2$, $D_2=D_3=D_4=R$, and the smaller of the trivial hub family and the family of \Cref{lem:hub} with $L=12$ and $X$ the bucket of $v_2$; its exponent is $\frac{1+a_1}2+1+\frac{\eta_2}2$ with $\eta_2=\min\{a_2,1/12\}$.
\item $\mathrm{H}_2$: the same with the roles of the two corners exchanged, of exponent $\frac{1+a_2}2+1+\frac{\eta_4}2$ with $\eta_4=\min\{a_1,1/12\}$.
\item $\mathrm{G}$: \Cref{lem:multiclass} with four classes, one per slot: $D_1$ is the set of slots of $C_2$ of colour $1$ whose end $u_1$ is in the guessed bucket, and $D_i$ for $i=2,3,4$ is the set of slots of $R$ of colour $i$ whose named end ($v_2$, $u_3$ or $v_4$) is in its guessed bucket; the size bounds are $\min\{4\theta_2,2n^{2-y_1}\}$ and $2n^{2-y_i}$, so the exponents are $\nu=(\min\{3/2,2-y_1\},2-y_2,2-y_3,2-y_4)$, and every merge and order of the four classes is allowed.
\end{itemize}
Each of these is a residual search: every structure it returns is re-queried, and its value is at most $t$ by the threshold applied to the returned minimum.
The hub family of \Cref{lem:hub} is valid because \Cref{lem:girth} gives girth at least $24\rho$ whenever $\Pi_1$ is feasible, whatever $C^\ast$ is.
Under the correct guess, with $C^\ast$ of pattern $\Pi_1$, the corners of $C^\ast$ lie in $\mathcal R_4$ and $\mathcal R_2$, and \Cref{lem:packing} with $r=\rho$ bounds the classes of~$\mathrm G$, so each option is complete.

\subsubsection{The searches for \texorpdfstring{$\Pi_2$}{Pi2} and \texorpdfstring{$\Pi_3$}{Pi3}}

Let $\Pi\in\{\Pi_2,\Pi_3\}$, write the five heavy slots as $e_0,\dots,e_4$ and the corners as $\kappa_i=(v_i,u_{i+1})$, indices modulo $5$, and let $\rho=s/2$.
The residual search guesses the cyclic order of the classes along the cycle, up to rotation and reflection: for $\Pi_2$ these are $\mathrm{N1}=(\mathrm T,C_3,\mathrm T,C_2,C_2)$ and $\mathrm{N2}=(\mathrm T,C_2,\mathrm T,C_3,C_2)$, with non-adjacent top slots, and $\mathrm{A1}=(\mathrm T,\mathrm T,C_3,C_2,C_2)$ and $\mathrm{A2}=(\mathrm T,\mathrm T,C_2,C_3,C_2)$, with adjacent ones; for $\Pi_3$ they are $\mathrm{K1}=(C_6,C_2,\mathrm T,\mathrm T,\mathrm T)$ and $\mathrm{K2}=(C_6,\mathrm T,C_2,\mathrm T,\mathrm T)$.
It also guesses the index of the long corner or that there is none, and the buckets of the ten ends at the radii $\rho$, $s$ and $9s/4$, with exponents $y\le\sigma\le Y$ at each end; guesses that violate $y\le\sigma\le Y$ are skipped, since balls grow with the radius.
The number of guesses is $O(\log^{30}n)$.
For each guess it draws $O(1)$ random colourings of the slots outside $I$ with colours $0,\dots,4$, and $e_i$ must have colour $i$.

The corner exponents are $(c_v(\kappa_i),c_u(\kappa_i))=(y(v_i),y(u_{i+1}))$ for a short corner and $(\sigma(v_i),\sigma(u_{i+1}))$ for the long one, and $a_i=\min\{c_v(\kappa_i),c_u(\kappa_i)\}$.
The corner relation $\mathcal R_i$ is the set of pairs $(v,u)$ in the guessed buckets of $v_i$ and $u_{i+1}$ with $d_I(v,u)<\rho$, or $<s$ for the long corner; it has at most $2n^{1+a_i}$ elements, and a vertex has at most $2n^{c_v(\kappa_i)}$ (respectively $2n^{c_u(\kappa_i)}$) partners in it.
A structure is \emph{admissible} if its five slots lie outside $I$, have the colours $0,\dots,4$ and the classes of the guessed order, have their ends in the guessed buckets, the top slots weigh less than $h$, and every corner lies in its relation.
Under the correct guess and a good colouring, the structure of $C^\ast$ is admissible.

\emph{Modes and the auxiliary digraph.}
A \emph{mode vector} gives each corner a mode in $\{\mathsf P,\mathsf V,\mathsf U,\mathsf S\}$; there are $4^5=1024$ of them, and any number of corners may be in mode $\mathsf S$.
The digraph $H$ has one layer for each corner in mode $\mathsf P$, $\mathsf V$ or $\mathsf U$, and two for each corner in mode $\mathsf S$, with arcs only from each layer to the next in cyclic order.
In mode $\mathsf P$ the layer is $\mathcal R_i$; in mode $\mathsf V$ it is the set of vertices of the bucket of $v_i$; in mode $\mathsf U$ it is the set of vertices of the bucket of $u_{i+1}$; in mode $\mathsf S$ there are two layers, the buckets of $v_i$ and of $u_{i+1}$, joined by \emph{known} arcs of value $d_I(v,u)$ for $(v,u)\in\mathcal R_i$ and $\infty$ otherwise.
The arc from a node of the layer of $\kappa_{i-1}$ to a node of the layer of $\kappa_i$ carries the slot $e_i=(u_i,v_i)$: the two nodes fix $u_i$ (unless $\kappa_{i-1}$ is in mode $\mathsf V$) and $v_i$ (unless $\kappa_i$ is in mode $\mathsf U$), the missing ends range over the partners in the corner relation, and the arc value is the minimum over these choices of
\[
w(u_i,v_i)+\bigl[d_I(v_{i-1},u_i)\text{ if }\kappa_{i-1}\text{ is in mode }\mathsf V\bigr]+\bigl[d_I(v_i,u_{i+1})\text{ if }\kappa_i\text{ is in mode }\mathsf P\text{ or }\mathsf U\bigr],
\]
taken over the slots $(u_i,v_i)$ that satisfy the conditions of admissibility for position $i$, and $\infty$ if there is none.
So the light distance of a corner is charged exactly once: on the arc into its layer in modes $\mathsf P$ and $\mathsf U$, on the arc out of its layer in mode $\mathsf V$, and on its known arc in mode $\mathsf S$.
The number of slots folded into the arc of $e_i$ is at most $4n^{\mu_i}$ with $\mu_i=[c_v(\kappa_{i-1})\text{ if }\kappa_{i-1}\in\mathsf V]+[c_u(\kappa_i)\text{ if }\kappa_i\in\mathsf U]$, and every layer has at most $2n^{1+\lambda}$ nodes with $\lambda=\max(\{0\}\cup\{a_i:\kappa_i\in\mathsf P\})$.

\begin{restatable}[Auxiliary layered graph]{lemma}{lemaux}
\label{lem:aux}
Under a fixed guess and modes, the minimum weight of a directed cycle of the auxiliary digraph $H$ that meets every layer once equals the least value of an admissible structure (distinct slots of the guessed classes, colours and buckets, with corners in the corner relations), and from such a cycle the structure can be read off.
\end{restatable}

\begin{proof}
A directed cycle of $H$ that meets each layer once picks one node in each layer and, on each arc, one slot of its block; together they name $v_i$ and $u_{i+1}$ for every corner and one slot $e_i$ for every position, and by the bookkeeping above its value is $\sum_iw(e_i)+\sum_id_I(\kappa_i)$, which is the value of the structure $e_0,\dots,e_4$.
The slots are distinct because their colours differ, they lie outside $I$, and the corners lie in their relations, so the structure is admissible.
Conversely, an admissible structure gives such a cycle of value at most the value of the structure, because each corner pair lies in its relation, so its nodes exist and its slots lie in the blocks of their arcs, and each arc weighs the least value over its block. The two directions together show that the minima are equal.
\end{proof}

\begin{restatable}[Learning-graph residual search]{lemma}{lemlg}
\label{lem:lg}
Under a fixed guess and modes, there is a bounded-error procedure that decides whether some admissible structure has value at most $t$, with
\[
\Ot\bigl(n^{c(1+\lambda)+\mu/2}\bigr)\quad\text{quantum queries},
\]
where $n^{1+\lambda}$ bounds the size of the $\mathsf P$ layers ($\lambda=0$ if there are none), $n^\mu$ bounds the number of slots folded into one arc, and $c$ is the exponent $c(F)$ of \Cref{tab:path-prices} for the certificate graph $F$, which depends only on the gaps between cyclically consecutive corners in mode $\mathsf S$: $c=125/83$ with no such corner, $c=62/41$ with one, $c\le23/15$ with two (the largest two-path price, at $(1,4)$), $c\le8/5$ with three or four (at $(1,1,3)$, $(1,2,3)$ and $(1,1,1,2)$) and $c\le5/3$ with five.
With $O(\log n)$ further calls of the decision procedure and minimum finding over the blocks, it returns an admissible structure of value at most $t$ whenever one exists.
\end{restatable}

\begin{table}[t]
\centering
\caption{The exponent $c(F)$ of the learning graph of~\cite[Theorem~8]{lee2013triangle} for the certificate graphs $F$ of \Cref{lem:lg,lem:nested}: the directed cycles $C_5$, $C_6$ and the forests of directed paths, each forest listed by the numbers of arcs of its paths. For \Cref{lem:lg}, corners in mode $\mathsf S$ with gaps $g_1,\dots,g_r$ give the forest $(g_1,\dots,g_r)$; for instance one $\mathsf S$ corner gives the path $(5)$, which is $P_6$. Each value is the exact optimum over all parameters and loading orders of that theorem, computed in exact arithmetic with an unsatisfiability certificate below it (\Cref{app:best}), except the two marked ${}^\dagger$: for $C_6$ the value is that of an explicit admissible point (\Cref{prop:exponents}) and no value below $3/2$ is possible, and for $(6)$ an explicit admissible point gives $41/26$, a mixed-integer solver reports it optimal, and an unsatisfiability certificate proves only $c\ge3/2$; \Cref{thm:mwc-best} does not use the price of $(6)$, only the bound $c\ge3/2$. Every forest with four or more paths and at most six arcs not listed here has $c\ge683/432$.}
\label{tab:path-prices}
\small
\setlength{\tabcolsep}{4pt}
\begin{tabular}{@{}lc@{\qquad}lc@{\qquad}lc@{\qquad}lc@{}}
\toprule
\(F\) & $c(F)$ & $F$ & $c(F)$ & $F$ & $c(F)$ & $F$ & $c(F)$\\
\midrule
\(C_5\) & $125/83$ & $(1)$ & $1$ & $(1,1)$ & $4/3$ & $(1,1,1)$ & $3/2$\\
\(C_6\) & $329/209^\dagger$ & $(2)$ & $7/6$ & $(1,2)$ & $11/8$ & $(1,1,2)$ & $3/2$\\
& & $(3)$ & $4/3$ & $(2,2)$ & $29/20$ & $(1,2,2)$ & $17/11$\\
\((1,1,1,2)\) & $8/5$ & $(4)$ & $10/7$ & $(1,3)$ & $3/2$ & $(1,1,3)$ & $8/5$\\
\((1,1,1,1,1)\) & $5/3$ & $(5)$ & $62/41$ & $(1,4)$ & $23/15$ & $(1,2,3)$ & $8/5$\\
& & $(6)$ & $41/26^\dagger$ & $(2,3)$ & $35/23$ & $(1,1,4)$ & $29/18$\\
& & & & $(1,5)$, $(3,3)$ & $8/5$ & $(2,2,2)$ & $43/27$\\
& & & & $(2,4)$ & $87/55$ & & \\
\bottomrule
\end{tabular}
\end{table}

\begin{proof}
Let $N_H\le2n^{1+\lambda}$ be the largest layer, and pad every layer to $N_H$ nodes with nodes whose arcs are $\infty$.
Let $\mathcal S$ be the set of corners in mode $\mathsf S$ and $p=5+|\mathcal S|$ the number of layers.
Call an arc between consecutive layers a \emph{slot arc} if it carries a slot $e_i$, and a \emph{known arc} if it joins the two layers of a corner $\kappa\in\mathcal S$; a known arc $(v,u)$ has the number $c(v,u)=d_I(v,u)$ if $(v,u)\in\mathcal R_\kappa$ and $c(v,u)=\infty$ otherwise, and these numbers are fixed by Step~1 before the search starts.
Let $g$ be the Boolean function of the slot-arc values of a $p$-layered digraph with $N_H$ nodes per layer that is $1$ if there are nodes $z_0,\dots,z_{p-1}$, one in each layer in cyclic order, such that the values of the slot arcs $(z_j,z_{j+1})$ plus the numbers $c$ of the known arcs $(z_j,z_{j+1})$ sum to at most $t$.
So the known arcs are constants in the definition of $g$, not input variables, and all positions that are neither slot arcs nor known arcs are ignored.

\emph{Certificates.}
If a partial assignment forces $g=1$, setting every free slot arc to $\infty$ leaves a positive input, whose light cyclic sequence uses only fixed slot arcs; so the assignment contains the five slot arcs of a light sequence, and these five arcs alone already form a certificate.
Conversely, an assignment of only four of them is not a certificate, since setting every other slot arc to $\infty$ gives a zero input: every cyclic sequence uses one slot arc for each of the five slots.
So every minimal $1$-certificate is the set of five slot arcs of a light sequence, and its certificate graph is the same for all of them up to isomorphism: the directed cycle $C_5$ if $\mathcal S=\emptyset$, and otherwise the disjoint union $H_{\mathcal S}$ of directed paths whose numbers of arcs are the numbers of slots between cyclically consecutive corners of $\mathcal S$; for instance $|\mathcal S|=1$ gives the path $P_6$ with five arcs.
Lemma~12 of Lee, Magniez and Santha~\cite{lee2013triangle} applies to a function on the arcs of a layered digraph whose minimal $1$-certificate graphs are all isomorphic to one directed graph $H$, and bounds its query complexity by the complexity of their Lemma~11 learning graph for detecting $H$.
The previous paragraph verifies exactly this hypothesis for $g$, with $H=C_5$ or $H=H_{\mathcal S}$.
So $g$ costs at most a constant times the complexity of their learning graph for $H$ on $pN_H$ vertices, which is $O(N_H^{c})$ with $c$ the optimum of~\cite[Theorem~8]{lee2013triangle} for $H$ listed in \Cref{tab:path-prices}.
Theorem~8 is stated for parameters that satisfy the conditions of their Definition~7; the third condition asks that each vertex $i$ of $H$ have a neighbour $j$ with $d_{ij}(2r_j+1)/(2r_i+1)\ge1$, which in particular needs an incident edge at every vertex, and our optimiser enforces it for every forest of \Cref{tab:path-prices} (the scripts print \texttt{cond3: True}); connectivity of $H$ is not required.
The values of \Cref{tab:path-prices} were computed by an exact optimiser over all parameters and loading orders of Theorem~8, with an independent stage-by-stage evaluation in rational arithmetic and an unsatisfiability certificate below each optimum (\texttt{impl\_d/thm8.py}); the optimiser \texttt{impl\_c/forest\_opt.py}, written independently, gives the same values for the forests with two or more paths, and \texttt{impl\_d/thm8.py} reproduces the published values $9/7$ for the triangle~\cite[Theorem~7]{lee2013triangle} and $10/7$ for the path with four arcs~\cite[Section~1 and Theorem~16]{lee2013triangle}, and $41/29$ and $125/83$ for $C_4$ and $C_5$ (\Cref{prop:exponents}).
For example, $P_6$ attains $62/41$ with the parameters and loading order printed in \texttt{impl\_d/out\_thm8\_P6.txt}.
A learning graph may load positions that $g$ ignores, such as known arcs; in the simulation below such a position is answered from known data without a query.
A learning graph of complexity $C$ gives a bounded-error algorithm with $O(C)$ queries for every alphabet: Belovs and Lee~\cite[Theorem~9]{belovslee2011} bound the general adversary bound by $C$ with no dependence on the alphabet, and, since the general adversary bound characterises the query complexity~\cite[Theorem~4]{belovslee2011}, a result of Reichardt and of Lee, Mittal, Reichardt, \v{S}palek and Szegedy as quoted there, they state the consequence $Q(f)=O(C)$ at the start of their Section~3.2~\cite[p.~6]{belovslee2011}.
So the bound holds with the alphabet $\{1,\dots,M'\}\cup\{\infty\}$, whatever $M$ is.

\emph{Simulation.}
Our input determines the input of $g$ by a known map: a padding arc or a known arc costs no query, and an arc with a block of at most $4n^\mu$ slots is a minimum of slot values with known offsets.
We run the algorithm for $g$ and answer each of its oracle calls by minimum finding over the block~\cite{durr1996minimum}, repeated $O(\log n)$ times with the least verified value kept, so that it errs with probability at most $n^{-10}$; then we copy the value and uncompute.
Each call costs $O(n^{\mu/2}\log n)$ queries and is $O(n^{-5})$-close to an exact oracle, and there are $O(N_H^{c})\le n^{4}$ calls, so by the hybrid argument~\cite{bennett1997strengths} the final state moves by $o(1)$.
This decides, with two-sided bounded error, whether an admissible structure of value at most $t$ exists (\Cref{lem:aux}), with $\Ot(n^{c(1+\lambda)+\mu/2})$ queries.

\emph{Amplification and a witness.}
The decision has two-sided error and returns no structure, so the re-querying of \Cref{lem:multiclass} does not apply to it.
We amplify each use by a majority vote over $O(\log D)$ runs, where $D$ is the number of decisions made in the whole algorithm, which is polylogarithmic in $nM$.
To return a structure, take the layers one at a time and halve the current node set of the layer, keeping a half on which the decision at $t$ is still positive; arcs at removed nodes are set to $\infty$, which is a restriction of the same function and costs no more.
If an admissible structure of value at most $t$ exists, its cycle keeps a node in one of the two halves, so after $O(\log n)$ halvings per layer one node is left in every layer and these nodes carry a cycle of value at most $t$.
Minimum finding over the block of each of its arcs returns the slots, and the structure is read off by \Cref{lem:aux}, re-queried and returned only if its value is at most $t$.
This uses $O(p\log n)$ further decisions, so the cost grows by a polylogarithmic factor, and the output is never wrong.
\end{proof}

The last search, the \emph{wedge} at a corner $\kappa_i$, runs the generic nested walk over the three slots $e_{i+2},e_{i+3},e_{i+4}$ and checks the other two inside: Grover search over the pairs $(v_i,u_{i+1})\in\mathcal R_i$, then $2$-subset finding over the $2n$ slots at $v_i$ and $u_{i+1}$.

\begin{restatable}[Wedge]{lemma}{lemwedge}
\label{lem:wedge}
Under a fixed guess, with $|\mathcal R_i|\le2n^{1+a_i}$, the check ``some admissible structure that extends the stored slots $e_{i+2},e_{i+3},e_{i+4}$ has value at most $t$'' can be decided with bounded error using $\Ot(n^{7/6+a_i/2})$ quantum queries, so the wedge search is \Cref{lem:multiclass} over three classes with $F_4=7/6+a_i/2$.
\end{restatable}

\begin{proof}
Given the stored slots $e_{i+2},e_{i+3},e_{i+4}$ with their values, and $t$, the check is an OR over the at most $2n^{1+a_i}$ pairs $(v_i,u_{i+1})\in\mathcal R_i$ of the following test: among the $2n$ slots $\{x,v_i\}$ and $\{u_{i+1},y\}$, are there $e_i=(u_i,v_i)$ and $e_{i+1}=(u_{i+1},v_{i+1})$, admissible for their positions, that complete the stored slots to a structure of value at most $t$?
Once the values of the two candidate slots are known, this needs no query, since all corner distances are known.
So the test is $2$-subset finding on an explicit universe of $2n$ slots: a walk (\Cref{lem:mnrs}) on $r$-subsets with $S=r$, $U=1$, $C=0$, $\delta\ge1/r$ and $\varepsilon\ge(r/(4n))^2$ costs $O(r+(n/r)\sqrt r)=O(n^{2/3})$ at $r=n^{2/3}$.
Grover search over the pairs with this test amplified to error $n^{-10}$~\cite{hoyer2003search} costs $O(n^{(1+a_i)/2}n^{2/3}\log n)=\Ot(n^{7/6+a_i/2})$ queries.
As the innermost check of \Cref{lem:multiclass} over the classes of $e_{i+2},e_{i+3},e_{i+4}$ (the same classes as in the generic option below), it is a bounded-error procedure, and the returned tuple of five slots is re-queried.
\end{proof}

\subsubsection{The searches for \texorpdfstring{$\Pi_4$}{Pi4} and \texorpdfstring{$\Pi_5$}{Pi5}}

Let $\Pi\in\{\Pi_4,\Pi_5\}$, let $j=6$ for $\Pi_4$ and $j=5$ for $\Pi_5$, write the heavy slots as $e_0,\dots,e_{j-1}$ and the corners as $\kappa_i=(v_i,u_{i+1})$, indices modulo $j$, and let $\rho=s/2$.
The residual search guesses the cyclic order of the classes along the cycle, up to rotation and reflection (there are $16$ orders for $\Pi_4$, and two for $\Pi_5$, namely $(C_4,C_3,\mathrm T,\mathrm T,\mathrm T)$ and $(C_4,\mathrm T,C_3,\mathrm T,\mathrm T)$), the index of the long corner or that there is none, and the buckets of the $2j$ ends at the radii $\rho$ and $s$, with exponents $y\le Y$ at each end; this is a polylogarithmic number of guesses.
For each guess it draws $O(1)$ random colourings of the slots outside $I$ with colours $0,\dots,j-1$, and $e_i$ must have colour $i$.
The corner relations $\mathcal R_i$, the corner exponents and $a_i$ are as for $\Pi_2$, with $y$ for a short corner and $Y$ for the long one, and admissibility is defined in the same way: the slots lie outside $I$, have the right colours and classes, have their ends in the guessed buckets, the top slots weigh less than $h$, and every corner lies in its relation.
The class $D_i$ of position $i$ is the set of slots of the class of that position, of colour $i$, with both ends in the guessed buckets of radius $s$; for a top position it contains only slots of weight less than $h$.
Membership in $D_i$ costs one query.
Since $s\le\sigma s/4$ for $\sigma=57$ and $\sigma=17$, \Cref{lem:packing} with $r=s$ and Fact~2 give $|D_i|=O(n^{\nu_i})$ with $\nu_i=\max\{0,\min\{\nu_{c_i},2-Y(u_i)-Y(v_i)\}\}$ whenever $C^\ast$ has pattern $\Pi$ and the guess is correct.
Under the correct guess and a good colouring, the structure of $C^\ast$ is admissible and its slot at position $i$ lies in $D_i$.

\emph{The digraph $H_K$.}
For a set $K$ of stored positions with lists $\Sigma_p\subseteq D_p$, the digraph $H_K$ has the layers of \Cref{lem:aux} for the free corners, two vertex layers for every corner in mode $\mathsf S$ joined by the known arcs of \Cref{lem:aux}, and for every maximal cyclic run $p,\dots,q$ of $K$ two vertex layers $X$ (the vertices of the bucket of $v_{p-1}$) and $Y$ (those of the bucket of $u_{q+1}$) joined by known arcs.
The known arc from $x\in X$ to $y\in Y$ has the value
\[
\mathrm{run}_{p,q}(x,y)=\min\Bigl[d_I(x,u_p)+\sum_{i=p}^{q}w(e_i)+\sum_{i=p}^{q-1}d_I(v_i,u_{i+1})+d_I(v_q,y)\Bigr],
\]
where the minimum is over the stored slots $e_p=(u_p,v_p)\in\Sigma_p,\dots,e_q=(u_q,v_q)\in\Sigma_q$, in both orientations, whose corners all lie in their corner relations: the inner corners $(v_i,u_{i+1})\in\mathcal R_i$ for $p\le i<q$, and the outer corners $(x,u_p)\in\mathcal R_{p-1}$ and $(v_q,y)\in\mathcal R_q$; it is $\infty$ if there are no such slots.
The values of the stored slots are in the data of the walk, so $\mathrm{run}_{p,q}$ is known and costs no query.
Requiring the absorbed corners to lie in their relations is not needed for soundness, since every returned structure is re-queried and its closed walk is a genuine walk, but it makes the cycles of $H_K$ correspond exactly to the admissible structures in part~(a) below.
The slot arc of an open position $i$ is defined as in \Cref{lem:aux}, with the free corners booked as there; an absorbed corner adds nothing to the arc of $e_i$.
So the light distance of every corner is charged exactly once: a free corner as in \Cref{lem:aux}, and an absorbed corner inside the one known arc of its run, where a run $p,\dots,q$ holds its left corner $\kappa_{p-1}$ as $d_I(x,u_p)$, its inner corners $\kappa_p,\dots,\kappa_{q-1}$, and its right corner $\kappa_q$ as $d_I(v_q,y)$.

\begin{restatable}[Stored slots as known arcs]{lemma}{lemnested}
\label{lem:nested}
Fix a guess, a set $K$ of stored positions with lists $\Sigma_p$, and modes of the free corners.
\begin{enumerate}[label=(\alph*),leftmargin=*,nosep]
\item The least value of a directed cycle of $H_K$ that meets every layer once equals the least value of an admissible structure whose slot at each stored position $p$ lies in $\Sigma_p$.
\item Let $F$ be the forest of directed paths formed by the maximal runs of open positions between cuts, where a cut is a stored position or a corner in mode $\mathsf S$, with one arc for each open position; if there is no cut, $F$ is the directed cycle $C_j$. Whether some cycle as in~(a) has value at most $t$ can be decided with bounded error using
\[
\Ot\bigl(n^{c(F)(1+\lambda)+\mu/2}\bigr)\quad\text{quantum queries},
\]
with $c(F)$ from \Cref{tab:path-prices} and $\lambda,\mu$ as in \Cref{lem:lg}, absorbed corners adding nothing to $\mu$. The number of queries is the same for every value of the stored lists, so the procedure can serve as the check $\Phi_{q+1}$ of \Cref{lem:multiclass} over the classes of the stored positions.
\end{enumerate}
\end{restatable}

The saving comes from the certificate graph in~(b): a stored position takes both of its corners into a known arc, so blurred corners next to it cost nothing.
The procedure of~(b) is a different algorithm for each value of the stored data, because the function it decides has the known arcs as constants, but its number of queries is not: the learning graph of~\cite[Lemma~12]{lee2013triangle} for $F$ depends only on $F$, and running the algorithm controlled on the data register costs no more queries~\cite[Section~3.3, p.~10]{jeffery2013nested}.
With $K=\emptyset$ the lemma is \Cref{lem:lg}, and with only two open positions $i,i+1$ and $\kappa_i$ in mode $\mathsf V$ or $\mathsf U$ it costs $c((2))+a_i/2=7/6+a_i/2$, which is the wedge of \Cref{lem:wedge}.
Nesting a bounded-error check inside a quantum walk is the method of Jeffery, Kothari and Magniez~\cite{jeffery2013nested}; we did not find stored data folded into constant arcs of a threshold function stated before.

\begin{proof}
(a) A directed cycle of $H_K$ that meets every layer once picks one node in each layer, one slot of the block of each slot arc, and, inside each known arc of a stored run, the stored slots that attain $\mathrm{run}_{p,q}$.
Together these name a slot $e_i$ for every position and both ends of every corner, and by the bookkeeping above the value of the cycle is $\sum_iw(e_i)+\sum_id_I(\kappa_i)$, the value of the structure.
The slots are distinct because their colours differ, they lie outside $I$, the stored ones lie in their lists, and every corner lies in its relation, so the structure is admissible.
Conversely, an admissible structure whose stored slots lie in the lists gives such a cycle, because its corner pairs lie in their relations, so its nodes exist, its open slots lie in the blocks of their arcs, and its stored slots, whose corners lie in their relations, are among the choices of $\mathrm{run}_{p,q}$. Since each arc takes the least value over its block of choices, this cycle has value at most the value of the structure, and the two directions together show that the minima are equal.

(b) \emph{The function.}
Pad every layer to the largest size $N_K\le2n^{1+\lambda}$; the layers $X$ and $Y$ are vertex sets, so they have at most $n$ nodes.
Let $g_\Sigma$ be the Boolean function of the slot-arc values of the open positions that is $1$ if some cyclic sequence of nodes, one per layer, has total value at most $t$, where the known arcs of $\mathsf S$ corners and of stored runs enter as constants.
So $g_\Sigma$ is a different function for each value of the stored lists, but all of them have the same input variables.

\emph{Certificates.}
The argument in the proof of \Cref{lem:lg} applies word for word: if a partial assignment forces $g_\Sigma=1$, setting every free slot arc to $\infty$ leaves a positive input, so the assignment contains the slot arcs of one light sequence, one for each open position, and these alone form a certificate; removing one of them leaves a zero extension, because every cyclic sequence uses one slot arc for each open position.
Known arcs are never part of a certificate, and a cut separates consecutive runs of open positions, so every minimal $1$-certificate graph is $F$.
If $g_\Sigma$ is identically $0$, for instance because some $\kappa$ is $\infty$ everywhere, there is nothing to decide.

\emph{Price.}
The previous paragraph shows that every minimal $1$-certificate graph of $g_\Sigma$ is isomorphic to $F$, which is the hypothesis of Lemma~12 of Lee, Magniez and Santha~\cite{lee2013triangle}.
So, as in the proof of \Cref{lem:lg}, their Lemmas~11 and~12 and Theorem~8 give a learning graph for $g_\Sigma$ of complexity at most a constant times $N_K^{c(F)}$, and this learning graph is their Lemma~11 graph for $F$: its vertices, labels and weights depend only on $F$, and only the flows depend on $g_\Sigma$.
So one bound $T=O(N_K^{c(F)})$ holds for every value $\Sigma$ of the stored lists and every $t$, and by Belovs and Lee~\cite[Section~3.2, p.~6]{belovslee2011} each $g_\Sigma$ has a bounded-error algorithm $A_\Sigma$ with at most $T$ queries, for every alphabet.

\emph{One algorithm for all stored data.}
The algorithm $A_\Sigma$ depends on $\Sigma$, but its number of queries does not.
Pad every $A_\Sigma$ with idle queries to exactly $T$ queries and write it as $U^\Sigma_TO\,U^\Sigma_{T-1}\cdots O\,U^\Sigma_0$; the algorithm that applies $\sum_\Sigma|\Sigma\rangle\langle\Sigma|\otimes U^\Sigma_i$ between its queries runs $A_\Sigma$ on every branch of the data register and makes $T$ queries.
Jeffery, Kothari and Magniez note this at the start of their Section~3.3~\cite[p.~10]{jeffery2013nested}: a controlled family of unitaries implemented with $c_i$ queries each costs $\max_ic_i$ queries.
The unitaries between queries are free in the query model, so the non-uniformity of the family costs nothing.

\emph{Simulation.}
Each slot-arc value is a minimum over a block of at most $4n^{\mu}$ slots with known offsets, supplied by minimum finding as in the proof of \Cref{lem:lg} at $O(n^{\mu/2}\log n)$ queries per oracle call; the blocks depend only on the modes and the guess, not on the stored data, and padding nodes and known arcs cost no query.
Together these steps give the stated cost.

\emph{Use as a check.}
In the walk of \Cref{lem:multiclass} over the classes of the stored positions, a state is marked if its lists contain slots that extend to an admissible structure of value at most $t$, which by~(a) is $g_\Sigma=1$; this is a fixed predicate of each basis state.
The procedure above decides it with two-sided bounded error, and \Cref{lem:multiclass} allows such a check: amplified to error $n^{-c}$ by a majority vote over $O(\log n)$ runs and uncomputed, it costs $O(\log n)$ times more~\cite[Section~2 and Theorem~3.2]{jeffery2013nested}, and by the hybrid argument~\cite{bennett1997strengths} the state of the walk moves by $o(1)$.
\end{proof}

\emph{The nested search.}
For a set $S$ of open positions let $\mathrm{best}(\emptyset)=0$ and, for $S\ne\emptyset$, let $\mathrm{best}(S)$ be the least of the following costs: a level of~\eqref{eq:level} over a non-empty block $B\subseteq S$, with $a=|B|$, $\nu=\max_{p\in B}\nu_p$ and inner cost $\mathrm{best}(S\setminus B)$; and the cost of \Cref{lem:nested} with open set $S$, for each mode vector of the free corners of $S$.
The \emph{nested search} stores the blocks chosen by $\mathrm{best}$ in walks of \Cref{lem:multiclass}, checks the remaining open set by \Cref{lem:nested}, and costs $\Ot(n^{\mathrm{best}(S_0)})$, where $S_0$ is the set of all positions.
It contains the generic search, the search of \Cref{lem:lg} and the wedge as special cases.
For a guess, the search computes $\mathrm{best}(S)$ for every set $S$ of positions from the guessed exponents, which needs no query, and follows the choices that attain $\mathrm{best}(S_0)$: a level over a block $B$ is a walk of \Cref{lem:multiclass} over the classes $D_p$, $p\in B$, merged, whose check is the search for $S\setminus B$, and a learning-graph choice is the check of \Cref{lem:nested} with the current stored lists.
By induction on $|S|$, using \Cref{lem:multiclass} and \Cref{lem:one-level}, the search for $S$ costs $\Ot(n^{\mathrm{best}(S)})$ queries for every input, since every level of~\eqref{eq:level} is non-decreasing in its inner cost.
To return a structure, the search takes the stored slots returned by the outermost walk, re-queried, and recovers the open slots by the halving step of the proof of \Cref{lem:lg} applied to $H_K$ with these lists; it re-queries all $j$ slots and returns the structure only if its value is at most $t$, so every returned structure is admissible, of value at most $t$, and its closed walk traverses each heavy slot once.
Under the correct guess and a good colouring, the walks have a marked state that holds the slots of $C^\ast$, and by \Cref{lem:nested}(a) the check is positive there for every $t\ge W^\ast$; the sets searched do not depend on $t$, so the search is complete.
With $K=\emptyset$ the search is \Cref{lem:lg}, with no learning-graph choice it is the generic search over the classes $D_i$, and with $S=\{i,i+1\}$ and $\kappa_i$ in mode $\mathsf V$ or $\mathsf U$ the check costs $c((2))+a_i/2=7/6+a_i/2$, the cost of the wedge.

\subsubsection{The games and their values}
\label{sec:games}

For a guess of $\Pi_2$ or $\Pi_3$ the algorithm can run the following options, each of which is a residual search under every guess and complete under the correct guess with a good colouring.
\begin{itemize}[leftmargin=*,nosep]
\item $\mathrm G$: \Cref{lem:multiclass} with one class per position, the slots of the class of position $i$ (restricted to $R$ for a top slot) of colour $i$ with both ends in the guessed buckets of radius $9s/4$; by \Cref{lem:packing} with $r=9s/4$ and Fact~2, the class of position $i$ has exponent $\nu_i=\max\{0,\min\{\nu_{c_i},2-Y(u_i)-Y(v_i)\}\}$, with $\nu_{c}=7/6,4/3,3/2,2$ for $C_6,C_3,C_2,\mathrm T$. Every merge and order of the five classes is allowed; a merged block has $a$ equal to its size and $\nu$ equal to its largest $\nu_i$.
\item $\mathrm{LG}_m$ for each of the $1024$ mode vectors $m$: \Cref{lem:lg}, of exponent $c(1+\lambda)+\mu/2$ with $\mu=\max_i\mu_i$.
\item $\mathrm W_i$ for each corner $\kappa_i$: the wedge, which is \Cref{lem:multiclass} over the classes of $\mathrm G$ at positions $i+2,i+3,i+4$, every merge and order, with innermost cost $7/6+a_i/2$ (\Cref{lem:wedge}).
\end{itemize}
The cost exponent of each option is given by~\eqref{eq:level}, \Cref{lem:one-level} and the formula above as a function of the thirty exponents $(y,\sigma,Y)$, and the cost of the option is $\Ot(n^{\text{exponent}})$ for every input; the class sizes may exceed their bounds only when the guess is wrong or $C^\ast$ has another pattern, and then \Cref{lem:multiclass} truncates and stays sound.
The \emph{game} of an order and a long corner asks for the maximum, over all exponents with $0\le y\le\sigma\le Y\le1$ at the ten ends, of the minimum exponent over the options.
For $\Pi_1$ the game has the four exponents $y_1,\dots,y_4\in[0,1]$ and the options $\mathrm H_4$, $\mathrm H_2$ and $\mathrm G$ above.
For $\Pi_4$ and $\Pi_5$ the only option is the nested search, whose exponent $\mathrm{best}(S_0)$ is the least over all its choices of blocks, open sets and mode vectors.
Every level of~\eqref{eq:level} is non-decreasing in $\nu$, every learning-graph cost is non-decreasing in the corner exponents, and $\nu_i$ is non-increasing in $Y$; since $y\le Y$, replacing every $y$ by $Y$ can only raise $\mathrm{best}(S_0)$.
So the game of an order asks for the maximum, over one exponent $c(x)\in[0,1]$ at each of the $2j$ ends $x$, of $\mathrm{best}(S_0)$ with corner exponents $(c(v_i),c(u_{i+1}))$ and $\nu_i=\max\{0,\min\{\nu_{c_i},2-c(u_i)-c(v_i)\}\}$; it covers every choice of the long corner.

\begin{proof}[Proof of \Cref{lem:games}]
Each game is a statement in linear real arithmetic: a level of~\eqref{eq:level} is a maximum of three linear functions of $\nu$ and of the inner cost (\Cref{lem:one-level}), the universes are maxima and minima of linear functions of the exponents, and the minimum over options and over merges and orders is a finite disjunction.
For a value $v$, the formula ``every option has exponent greater than $v$'' is therefore a quantifier-free formula of linear real arithmetic over the exponents, and its unsatisfiability shows that the game value is at most $v$.

\emph{What the computer checks.}
For $\Pi_2$, for each of the orders $\mathrm{N1},\mathrm{N2}$ (top slots not adjacent) and $\mathrm{A1},\mathrm{A2}$ (adjacent) and each of the six choices of the long corner, z3 reports that the formula is unsatisfiable for $v=4391/2788$ ($\mathrm{N1}$, $\mathrm{N2}$) and $v=568/363$ ($\mathrm{A1}$, $\mathrm{A2}$), with the learning-graph options priced by \Cref{tab:path-prices}.
Two encodings, written by separate agent sessions (\texttt{impl\_c/game5.py} with \texttt{impl\_c/run\_forest\_unsat.py}, and \texttt{impl\_d/game.py} with \texttt{impl\_d/run\_max.py} and \texttt{impl\_d/run\_full.py}), give these answers.
The first uses one real variable per subset of positions for the generic search; the second encodes ``some merge and order costs more than $v$'' by lower-bound variables for every subset of positions, which is exact because a level is non-decreasing in its inner cost and in $\nu$.
The encoding in \texttt{impl\_d} was compared with an exact rational evaluator of the options at $480$ random points, at the evaluator's value and strictly above it, with no disagreement (\texttt{impl\_d/check\_encoding.py}).
For $\Pi_3$, with the orders $\mathrm{K1}$ (the $C_2$ slot next to the $C_6$ slot) and $\mathrm{K2}$, the encoding in \texttt{impl\_d} reports unsatisfiability for $v=26243/16764$ and $v=6313/4020$.
With the earlier pricing, in which at most one corner is in mode $\mathsf S$ and it is priced by $C_6$ at $329/209$, three encodings written by separate agent sessions (\texttt{impl\_a/z3game122.py} and \texttt{impl\_a/verify122.py}, \texttt{impl\_b/game\_z3.py}, \texttt{impl\_c/run\_unsat.py}) report unsatisfiability for $v=10885/6948$ ($\mathrm{K1}$) and $v=1075/684$ ($\mathrm{K2}$); since the earlier options are a subset of the present ones at no lower price, these are also upper bounds, and they too are below $833/528$.
The same three encodings give $21171/13376$ for $\mathrm{N1},\mathrm{N2}$ and $47/30$ for $\mathrm{A1},\mathrm{A2}$ with the earlier pricing, and the encoding in \texttt{impl\_d} reproduces all six of these values, which checks that the two pricings are encoded alike.
For $\Pi_1$, the encoding \texttt{core/game\_z3.py}, run by \texttt{core/certify\_core.py}, reports unsatisfiability for $v=151/96$ with the hub exponent $\min\{a,1/12\}$, for exponents in $[0,1]^4$, and a second, independent encoding gives the same value; without hub labels it returns $19/12$, as it should.

For $\Pi_4$ and $\Pi_5$ the formula uses one real variable $b_S$ for every set $S$ of positions and asserts that $b_S$ is at most every candidate of $\mathrm{best}(S)$ and that $b_{S_0}>v$; this is exact because every candidate is non-decreasing in the inner values.
Three encodings were written by separate agent sessions: \texttt{impl\_e/game8.py}, \texttt{impl\_f/game.py}, and \texttt{impl\_g/game33.py} with \texttt{impl\_g/z3game.py}.
For each of the $16$ orders of $\Pi_4$ all three report unsatisfiability for $v=833/528$ (\texttt{impl\_e/run\_00211\_2.py}; \texttt{impl\_f/run\_game.py C4,C4,C3,C2,T,T 833/528 full}; \texttt{impl\_g/run\_check.py} for each order, collected in \texttt{impl\_g/out\_check\_833\_all.txt}, five of the orders with another random seed of z3).
These runs use only prices of \Cref{tab:path-prices} that have explicit admissible points, and not the price of the path $(6)$; a missing price only removes options, so the bounds hold as they stand.
The first two encodings also maximise the game for each order, re-evaluate the optimum with an exact rational evaluator, and report unsatisfiability strictly above it; both give the values of \Cref{tab:pi4-orders}.
With the learning graph only at $K=\emptyset$, which is the option set of $\Pi_2$ and $\Pi_3$, the first encoding gives the value $683/432$, attained at the same two orders, and the second reports unsatisfiability above $683/432$ for all $16$ orders (\texttt{impl\_f/run\_game.py C4,C4,C3,C2,T,T 683/432 plain}) and the value $683/432$ at an explicit point (\texttt{impl\_f/point.py}).
For $\Pi_5$ the first two encodings give the values $1235/792$ for the order $(C_4,\mathrm T,C_3,\mathrm T,\mathrm T)$ and $1681/1080$ for $(C_4,C_3,\mathrm T,\mathrm T,\mathrm T)$ (\texttt{impl\_e/run\_pattern.py C4,C3,T,T,T nested}, \texttt{impl\_f/run\_values.py C4,C3,T,T,T}), and the third reports unsatisfiability above both (\texttt{impl\_g/run\_order.py}).
Each encoding was compared with its exact evaluator at random rational points, $52$ for the first and $64$ for the second, with no disagreement (\texttt{impl\_e/check\_encoding8.py}, \texttt{impl\_f/check\_encoding.py}); the third re-evaluates every satisfying point exactly and stops on a disagreement, and reproduces the six values of $\Pi_2$ and $\Pi_3$ above (\texttt{impl\_g/calib.py}); the first reproduces $4391/2788$ and $568/363$ (\texttt{impl\_e/calib.py}).
With the stored-slot learning graphs the $\Pi_2$ and $\Pi_3$ games fall further, to $1037/660$ and $1121/720$, by the first two encodings (\texttt{impl\_e/run\_pattern.py}, \texttt{impl\_f/run\_values.py}); \Cref{thm:mwc-best} does not need this.

\begin{table}[t]
\centering
\caption{The game of $\Pi_4=(0,0,2,1,1,2)$ for each of its $16$ cyclic orders, up to rotation and reflection, with the nested search of \Cref{lem:nested}. Each value is a maximum found by z3, evaluated exactly, with unsatisfiability strictly above it, in two independent encodings; the third encoding confirms that no order exceeds $833/528$.}
\label{tab:pi4-orders}
\small
\begin{tabular}{@{}ll@{}}
\toprule
orders & value\\
\midrule
\(C_2C_3\mathrm TC_4\mathrm TC_4\), $C_2C_4\mathrm TC_3\mathrm TC_4$ & $833/528\approx1.577652$\\
\(C_2C_3C_4\mathrm TC_4\mathrm T\), $C_2C_3\mathrm TC_4C_4\mathrm T$, $C_2C_4C_3\mathrm TC_4\mathrm T$, & $2495/1584\approx1.575126$\\
\quad \(C_2C_4\mathrm TC_3C_4\mathrm T\), $C_2\mathrm TC_4C_3C_4\mathrm T$ & \\
\(C_2C_4C_4\mathrm TC_3\mathrm T\), $C_2C_4\mathrm TC_4C_3\mathrm T$, $C_2\mathrm TC_3C_4C_4\mathrm T$ & $151/96\approx1.572917$\\
\(C_2C_3C_4\mathrm T\mathrm TC_4\) & $1583/1008\approx1.570437$\\
\(C_2C_3\mathrm T\mathrm TC_4C_4\), $C_2C_4C_3\mathrm T\mathrm TC_4$ & $2033/1296\approx1.568673$\\
\(C_2C_3C_4C_4\mathrm T\mathrm T\), $C_2C_4C_3C_4\mathrm T\mathrm T$ & $2029/1296\approx1.565586$\\
\(C_2C_4C_4C_3\mathrm T\mathrm T\) & $9391/6000\approx1.565167$\\
\bottomrule
\end{tabular}
\end{table}

\emph{Lower bounds.}
The values are attained, so the analysis cannot give less.
For $\mathrm{N1}=(\mathrm T,C_3,\mathrm T,C_2,C_2)$ take no long corner, $y=\sigma=Y$ at every end, and
\[
d=\tfrac{175}{1394},\qquad c=\tfrac{15953}{115702},\qquad b=\tfrac{1741}{20910};
\]
put $y(v_4)=y(u_0)=d$, $y(v_3)=y(u_4)=c$ and $y(v_2)=y(u_3)=b$, so that the corners $\kappa_4,\kappa_3,\kappa_2$ are blurred on both sides, and put $0$ at the four ends of the two corners $\kappa_0,\kappa_1$ at the $C_3$ slot.
The universes are $(2-d,4/3,2-b,3/2,3/2)$, and the cheapest generic strategy searches the three slots $e_1,e_3,e_4$ outermost as one block, then $e_0$, then $e_2$.
By \Cref{lem:one-level} the innermost level is $1$, the middle one is $1+(2-d)/6=4/3-d/6$, and the outer one is $(3+9/4+2(4/3-d/6))/5=19/12-d/15$.
Among the learning-graph options, the cheapest without an $\mathsf S$ corner costs $125/83+c/2$, the cheapest with one $\mathsf S$ corner (at $\kappa_3$) costs $62/41+d/2$, and the cheapest with two (at $\kappa_3$ and $\kappa_4$, gaps $1$ and $4$) costs $23/15+b/2$; the other mode vectors cost no less, and the best wedge costs $39815/25092$.
The point is chosen so that
\[
\tfrac{19}{12}-\tfrac{d}{15}=\tfrac{62}{41}+\tfrac d2=\tfrac{125}{83}+\tfrac c2=\tfrac{23}{15}+\tfrac b2=\tfrac{4391}{2788};
\]
the first equality gives $\frac{17}{30}d=\frac{19}{12}-\frac{62}{41}=\frac{35}{492}$, so $d=175/1394$.
For $\mathrm{A1}$, $\mathrm{A2}$, $\mathrm{K1}$ and $\mathrm{K2}$ the maximising points that z3 returns evaluate exactly to the stated values.
For $\Pi_1$ the point $(y_1,y_2,y_3,y_4)=(1/12,1/16,1/16,1/12)$ gives $\mathrm H_4=\mathrm H_2=\frac{151}{96}$ and $\mathrm G=\frac{151}{96}$, the latter by the strategy $(e_1)>(e_2,e_3)>(e_4)$.
\begin{sloppypar}
These evaluations are in \texttt{impl\_d/clean\_point.py}, \texttt{impl\_d/strategy.py} and \texttt{impl\_d/run\_max.py}, with outputs \texttt{impl\_d/out\_clean\_N1.txt}, \texttt{impl\_d/out\_clean\_A1.txt} and \texttt{impl\_d/out\_max\_*\_path.txt}, and for $\Pi_1$ in \texttt{core/certify\_core.py}.
\end{sloppypar}

For $\Pi_4$ take the order $(C_2,C_3,\mathrm T,C_4,\mathrm T,C_4)$, so that $e_0\in C_2$, $e_1\in C_3$, $e_2$ and $e_4$ are top slots and $e_3,e_5\in C_4$, and put $\beta=41/264$.
Put the exponent $\beta$ at the four ends $v_5,u_0,v_0,u_1$ of the corners $\kappa_5,\kappa_0$ at the $C_2$ slot, $1/11$ at the ends $v_1,u_2$ of $\kappa_1$, $161/2112$ at the ends $v_3,u_4$ of $\kappa_3$, and $0$ at the other ends.
The universes are $(3/2,4/3,21/11,5/4,4063/2112,5/4)$.
The generic strategy that searches $e_3,e_5$ outermost as one block ($a=2$, $\nu=5/4$), then $e_1$, $e_0$, $e_2$ and $e_4$ has, by \Cref{lem:one-level}, the levels $1$, $29/22$, $193/132$, $101/66$ and
\[
\tfrac14\bigl(2+\tfrac54+2\cdot\tfrac{101}{66}\bigr)=\tfrac{833}{528}
\]
from the inside out.
The nested search that stores $e_5$, then $e_1$, then $e_0$ and checks the open positions $2,3,4$ with $\kappa_2$ in mode $\mathsf P$ ($\lambda=0$) and $\kappa_3$ in mode $\mathsf V$ ($\mu=161/2112$) has the certificate graph $(3)$, so the check costs $4/3+161/4224=1931/1408$, and the levels are $(7/4+1931/704)/3=3163/2112$, $(5/3+3163/1056)/3=547/352$ and $(13/8+547/176)/3=833/528$.
The plain learning graph with one corner in mode $\mathsf S$ leaves another blurred corner and costs at least $c((6))+\beta/2\ge3/2+41/528=833/528$.
The exact evaluators of the three encodings return $833/528$ at this point, with the certified lower bounds $3/2$ for $(6)$ and $C_6$ and $683/432$ for forests with four or more paths in place of the prices that are not exact (\texttt{impl\_e/analyse.py}, \texttt{impl\_f/point.py}, \texttt{impl\_g/points.py}), so $833/528$ is attained.
For the other orders and for $\Pi_5$ the maximising points that z3 returns evaluate exactly to the stated values (\texttt{impl\_e/out\_00211\_2\_noP7.txt}, \texttt{impl\_e/out\_pat\_001103.txt}, \texttt{impl\_f/out\_values\_*.txt}).
\end{proof}

\subsubsection{Proof of Theorem~\ref{thm:mwc-best}}

\thmmwcbest*

\begin{proof}
Let $\chi=2(833/528-3/2)=41/264$.
Then $1/7\le\chi<1/6$, since $264/7<41<264/6$, so \Cref{lem:framework} applies with $k=7$, and Step~1 costs $O(n^{3/2+\chi/2})=O(n^{833/528})$.

For a pattern other than $\Pi_1,\dots,\Pi_5$ we use the generic search, which is complete and costs $O(n^{7667/4860}\log^6n)$ queries by \Cref{lem:k7-list} and \Cref{lem:multiclass}, and $7667/4860<833/528$ because $7667\cdot528<833\cdot4860$.

For $\Pi\in\{\Pi_1,\dots,\Pi_5\}$ the residual search, given $t$, runs over all guesses described above and, for each, over its colourings.
For each guess it computes the exponents of the options from the guessed bucket exponents, which needs no query, and runs the cheapest option at threshold $t$; it returns the first structure that some run returns, after re-querying it.
Every option returns only admissible structures of value at most $t$ whose slots were re-queried (for the learning-graph options this is the witness step of \Cref{lem:lg}, and for the nested search the witness step described after \Cref{lem:nested}), so the search is a residual search in the sense of \Cref{def:residual}.
If $C^\ast$ has pattern $\Pi$ and $t\ge W^\ast$, the correct guess exists: the corners of $C^\ast$ satisfy the bounds of \Cref{sec:mwc-best}, its ends lie in some buckets, and the long corner, if there is one, is one of the corners.
With constant probability a colouring makes its structure admissible, and then every option is complete: the class sizes satisfy the bounds of \Cref{lem:packing}, the hub families are valid by \Cref{lem:girth,lem:hub}, the learning-graph and wedge options need no size assumption, and the nested search of $\Pi_4$ and $\Pi_5$ is complete by the argument after \Cref{lem:nested}.
Repeating over $O(1)$ colourings and amplifying each option, the search is complete.

The cost of one option is $\Ot(n^{f})$, where $f$ is its exponent at the guessed bucket exponents, whatever the input.
The guessed exponents are of the form $t/\log_2n$ in $[0,1]$ and satisfy $y\le\sigma\le Y$, and rounding an exponent up to the next multiple of $1/\log_2n$ changes a cost by a constant factor, so by \Cref{lem:games} the cheapest option costs $\Ot(n^{833/528})$: the game of $\Pi_4$ has value exactly $833/528$, and the other four games have values at most $151/96$, $4391/2788$, $10885/6948$ and $1235/792$, all below $833/528$.
The number of guesses and colourings is polylogarithmic, the walks of the nested search have constant depth, and the learning-graph decisions are amplified to error $1/\poly\log(nM)$ by majority votes over $O(\log\log(nM))$ runs, so with the union bound of \Cref{lem:framework} the decisions are all correct with probability $1-o(1)$, and each residual search costs $\Ot(n^{833/528})$; all the logarithmic factors come from a constant number of nesting levels, the polylogarithmically many guesses and colourings, and the amplification, so the total overhead is a constant power of $\log(nM)$.
\Cref{lem:framework} gives the theorem.
\end{proof}

\paragraph*{Prior work.}
The cost exponent of the learning graph for $C_5$ is that of \Cref{prop:exponents}, the values for path forests are optima of~\cite[Theorem~8]{lee2013triangle}, and the transfer from detection to minimal certificates is Lee, Magniez and Santha's~\cite[Lemma~12]{lee2013triangle}; we did not find the use of this transfer for a threshold function with constant arcs, the auxiliary layered graph for structures with light connectors, the folding of stored slots into known arcs of \Cref{lem:nested}, the two-corner search with hub labels, or the hub bound of \Cref{lem:hub} stated before.
Nesting a bounded-error check inside a quantum walk, at any constant depth, is the method of Jeffery, Kothari and Magniez~\cite[Theorem~3.2]{jeffery2013nested}, who also implement the learning graphs of Lee, Magniez and Santha for subgraph containment as nested walks~\cite[Section~4.2]{jeffery2013nested}; \Cref{lem:nested} uses their composition, with a learning graph for a weighted threshold function as the innermost check.
Replacing variables by minima over blocks is a standard composition step.

\subsection{Proofs for Section~\ref{sec:mwc-small}}
\label{app:small}

\begin{lemma}[Small budget]
\label{lem:budget}
In the algorithm of \Cref{thm:small-m}, suppose that $W^\ast<A$ and $C^\ast$ has four heavy edges in a pattern $a$ with $U^\ast-\lambda(a)\le3$.
Then one pair of opposite corners of $C^\ast$ consists of a corner of light distance $0$ (a shared vertex) and a corner of light distance at most $1$.
\end{lemma}

\begin{proof}
If $W^\ast<U$ then $W^\ast\le U-1\le U^\ast$ by integrality, and if $W^\ast=U<A$ then $U^\ast=U$; $W^\ast>U$ is impossible because $U$ is the weight bound of a Moore cap or of $B$.
So $W^\ast\le U^\ast$, and the four corners of $C^\ast$ weigh at most $U^\ast-\lambda(a)\le3$ in total.
One of the two opposite pairs weighs at most $1$, and since weights are integers of at least $1$, one of its corners is empty and the other is empty or a single light edge of weight $1$.
\end{proof}

\thmsmallm*

\begin{proof}
\emph{Algorithm.}
Take $k=10$ and run the counted hierarchy of \Cref{sec:mwc-astar} on the original integer weights, without \Cref{lem:perturb}, with the following changes.
Step~1 uses $T=\lceil n^{1+1/10}\rceil+n$, which gives $B\le20W$ by \Cref{lem:moore}.
In Step~2 the binary search for $z_{k'}$ starts at $\mathit{lo}=W-1$, where $c(W-1)\le T$ because every slot outside $I$ weighs at least $W$, and the running maximum is applied as before; the threshold at level~2 uses $\theta_2=\lceil2n^{3/2}\rceil+n$.
The classes are $C_9=$ the slots outside $I$ of weight in $[W,z_9]$ and $C_{k'}=(z_{k'+1},z_{k'}]$ for $k'\le8$, with lower bounds $W$, $Z_{k'+1}$ and $Z_2$; a class whose interval contains no integer of $[W,M]$ is empty and is dropped.
Facts~1 and~2 hold with the same proofs, except that \Cref{lem:moore} gives $W^\ast\le2k'Z_{k'}$ instead of a strict bound.
If $Z_2<\infty$, \Cref{lem:c4-find} applied to the slots of weight at most $Z_2$, which are at least $\theta_2\ge2n^{3/2}$, finds a $4$-cycle of weight at most $4Z_2$ with $O(n)$ queries.
Let $U=\min\{B,\min_{k'}2k'Z_{k'}\}$, let $A=\min\{B,4Z_2\}$ be the weight of the lightest cycle held, and let $U^\ast=U$ if $U<A$ and $U^\ast=U-1$ otherwise.
A pattern $a$ \emph{needs a search} if $\lambda(a)\le U^\ast$.
For every pattern with four heavy slots and $U^\ast-\lambda(a)\le3$, run \Cref{lem:two-corner} with the trivial hub family, all four classes equal to the finite slots outside $I$, and $(\mathcal O,\mathcal M)$ equal to $(\mathcal O_0,\mathcal O_1)$ and $(\mathcal O_1,\mathcal O_0)$ for both pairs of opposite corners, where $\mathcal O_0$ is the diagonal and $\mathcal O_1$ the pairs at light distance at most $1$; these four runs do not depend on the pattern.
For every other pattern that needs a search, use the generic search.
Each search is binary-searched over $t\in[W,A-1]$, and the output is the lightest of the held cycles and the cycles extracted from the returned structures.

\emph{Correctness.}
If $W^\ast=A$, a held cycle is optimal.
Otherwise $W^\ast<A$, and the pattern $a^\ast$ of $C^\ast$ needs a search: if $W^\ast<U$ then $\lambda(a^\ast)\le W^\ast\le U-1\le U^\ast$, and if $W^\ast=U<A$ then $\lambda(a^\ast)\le U=U^\ast$.
If $a^\ast$ has four slots and budget at most $3$, \Cref{lem:budget} puts the structure of $C^\ast$ into one of the four two-corner searches, which returns a structure of value at most $W^\ast$; otherwise the generic search for $a^\ast$ finds value $W^\ast$ at $t=W^\ast\in[W,A-1]$.
Every returned structure has value at least $W^\ast$ by soundness, so the output is optimal.
The range $[W,A-1]$ is needed: with $[W,U-1]$, a graph made of a girth-$6$ graph on half of the vertices and a girth-$8$ graph with exactly $T$ edges on the other half, with unit weights and the light set equal to the second part, has $W^\ast=U=6<A$, and no value of the search range is attained.

\emph{Cost.}
Step~1 costs $O(n^{31/20})$, the counting costs $\Ot(n)$, and the two-corner searches cost $\Ot(n^{1/2}(n+\sqrt{(n+2T)n}))=\Ot(n^{31/20})$.
The generic searches are bounded by a finite game.
A program (\texttt{smallM/smallgame.py}, written independently of the search) enumerates every configuration $W\in[M]$, $W\le Z_9\le\dots\le Z_2$ with values in $\{W,\dots,M\}\cup\{\infty\}$, computes $U$ and $A$ with $2kW$ in place of $B$ and the must-search set, removes the patterns with four slots and budget at most $3$, and computes the generic cost of every remaining pattern exactly over all merges, orders and splits.
Replacing $B$ by $2kW$ only enlarges the set of searched patterns and their budgets: if the actual $U$ is smaller, then the actual $U^\ast$ is at most the game's, and if they are equal, the actual $A$ is at most the game's.
The maxima are $31/20$ for $M=2$, $281/180$ for $M=3$ and $113/72$ for $M=4$, and the number of patterns is constant, so the theorem follows.
\end{proof}

The value $31/20$ is also the floor of this algorithm for $M=2$: for $k=9,11,12,13$ the worst remaining pattern costs $31/20$ as well, and Step~1 costs more for $k\le9$.

\subsection{Counting, listing, length promises and adjacency lists}
\label{app:ext}

Fix the light set $I$ of \Cref{thm:exact} and let $\sigma_I(x,y)$ be the number of shortest $(V,I)$-paths from $x$ to $y$, which is known after Step~1.
For a cycle $C$ let $S(C)$ be its set of edges outside $I$.

\begin{restatable}[Optimal structures]{lemma}{lemoptstruct}
\label{lem:opt-struct}
If a structure $s_1,\dots,s_j$ of distinct slots outside $I$ has value $W^\ast$, then its closed walk, with any choice of shortest $(V,I)$-paths as connectors, is a simple cycle.
Conversely, every minimum weight cycle $C$ with $S(C)\neq\emptyset$ arises in this way from $S(C)$, and the number of minimum weight cycles is
\[
K_0+\sum_S\frac12\sum_{\text{arrangements of }S\text{ with }X=W^\ast}\ \prod_i\sigma_I(v_i,u_{i+1}),
\]
where $K_0$ is the number of minimum weight cycles inside $I$ and the arrangements fix the first slot and range over the cyclic orders and orientations of the others.
\end{restatable}

\begin{proof}
Let $\Omega$ be the closed walk and $R$ the walk $\Omega$ minus $s_1$, from $v_1$ to $u_1$, which does not use $s_1$.
If $R$ is not a simple path, loop erasure removes closed sub-walks of positive weight and leaves a simple $v_1$--$u_1$ path $R'$ with $w(R')<w(R)$ and at least two edges, since $s_1$ is the only edge between $v_1$ and $u_1$; then $s_1+R'$ is a cycle lighter than $W^\ast$, which is impossible.
So $\Omega$ is a simple cycle.
Conversely, cut a minimum weight cycle $C$ with $S(C)\ne\emptyset$ at its heavy edges; each run of $I$-edges is a shortest path, because otherwise a shorter run gives a closed walk with an edge traversed once and weight below $W^\ast$, against \Cref{lem:closed-walk}.
So $C$ arises from $S(C)$, its cyclic order and orientation and its runs.
With the first slot fixed, each cycle arises once in each direction of traversal and in no other way, which gives the factor $\frac12$ and the formula.
\end{proof}

\begin{restatable}[Counting, listing and the $K$ lightest cycles]{proposition}{propcount}
\label{prop:count}
Let $s$ be the number of sets $S(C)\ne\emptyset$ over the minimum weight cycles $C$ of $G$.
\begin{enumerate}[label=(\alph*),leftmargin=*,nosep]
\item A bounded-error quantum algorithm outputs $W^\ast$, the number of minimum weight cycles and the sets $S(C)$ with their optimal arrangements, using $\Ot((s+1)n^{12/7})$ quantum queries, and $\Ot((s+1)n^{5/3})$ quantum queries if $W^\ast$ is less than the light girth $B$. In particular, whether the minimum weight cycle is unique can be decided with $\Ot(n^{12/7})$ quantum queries.
\item For $K\ge1$, a bounded-error quantum algorithm outputs $K$ distinct cycles such that no other cycle is lighter than the heaviest of them, using $\Ot(K\,n^{12/7})$ quantum queries, or $\Ot(n^{7/4}+K\,n^{8/5})$ quantum queries.
\end{enumerate}
\end{restatable}

For~(a) the algorithm finds the heavy sets one at a time by subset finding for ``a new heavy set with an arrangement of value $W^\ast$'', which is a fixed property once the sets found so far are known. Round $i$ is amplified to error $1/(20i^2)$, since $s$ is not known in advance.
Part~(b) is of interest only for $K\ge2$: for $K=1$ it asks for one minimum weight cycle, which \Cref{thm:mwc-best} finds with fewer queries.
For~(b) it learns $n^{1+1/k}+n+K-1$ light slots with $k\in\{3,2\}$. Removing one edge from each of $K-1$ short cycles still leaves enough edges for the Moore bound, so $(V,I)$ has $K$ distinct cycles of weight at most $2kW$, and heavy sets are then found in increasing order of their lightest cycle.

\begin{proof}
(a) Run \Cref{thm:exact} to obtain $I$, $B$ and $W^\ast$.
Every minimum cycle has at most six heavy edges, and six only if $W^\ast=B$.
Keep a family $\mathcal F$ of heavy sets found so far, and in round $i$ run \Cref{lem:subset} for each $j\le5$ (and $j=6$ if $W^\ast=B$) with the property ``$j$ distinct slots outside $I$, not a member of $\mathcal F$, with an arrangement of value $W^\ast$'', which is fixed once $\mathcal F$, $I$ and $W^\ast$ are known, and amplify round $i$ to error $1/(20i^2)$ with $O(\log i)$ repetitions; the errors sum to less than $1/12$.
Each call costs $O(N^{5/6})=O(n^{5/3})$ for $j\le5$ and $O(N^{6/7})=O(n^{12/7})$ for $j=6$, and a returned set is new and verified.
Stop at the first round in which every call reports none; there are $s+1$ rounds, and \Cref{lem:opt-struct} gives the count with no further queries, since $\sigma_I$ and $K_0$ are classical.
For uniqueness, stop as soon as the count reaches $2$.

(b) Let $k\in\{3,2\}$ and learn the $T=\lceil n^{1+1/k}\rceil+n+K-1$ lightest slots as $I$, which costs $O(\sqrt{TN})$.
For $i=1,\dots,K$, the graph $I$ minus edges $e_1,\dots,e_{i-1}$ still has at least $n^{1+1/k}+n$ edges, so it has a cycle $C'_i$ with at most $2k$ edges by \Cref{lem:moore}; pick $e_i\in C'_i$.
For $i<i'$ the cycle $C'_i$ contains $e_i$ and $C'_{i'}$ does not, so these $K$ cycles are distinct, and each weighs at most $2kW$; hence the $K$-th lightest cycle of $I$ weighs at most $2kW$.
For a heavy set $S$ let $\mu(S)$ be the least weight of a simple cycle whose edges outside $I$ are exactly $S$, a query-free function of the values of $S$.
Start with the candidates formed by the cycles inside $I$, and repeatedly find, by binary search on $t$ and \Cref{lem:subset}, an unfound set $S$ with at most $2k$ slots and least $\mu(S)$, adding the cycles with heavy set $S$ to the candidates; stop when the $K$-th lightest candidate is at most the least $\mu$ of the unfound sets.
Sets are found in increasing order of $\mu$ and each adds at least one candidate, so there are at most $K$ rounds.
A cycle that is not a candidate either has an unfound heavy set $S$ with at most $2k$ slots, and then weighs at least $\mu(S)$, or has at least $2k+1$ heavy edges, and then weighs at least $(2k+1)W$, which exceeds the $K$-th candidate.
Each round makes $O(\log M)$ calls of $O(N^{2k/(2k+1)})$ queries, which gives the two bounds.
\end{proof}

\begin{restatable}[Length promises]{proposition}{proplength}
\label{prop:length}
Let $L\ge3$ be an integer.
\begin{enumerate}[label=(\alph*),leftmargin=*,nosep]
\item If every cycle of $G$ has at least $L\ge5$ edges, exact \MWC{} costs $O(n^{3/2+1/(2k)})$ quantum queries with $k=\lfloor(L-1)/2\rfloor$, and $O(n^{3/2})$ quantum queries if $L\ge2\lceil\log_2n\rceil+1$, which is optimal~\cite[Theorem~3.4]{childs2012minor}.
\item If some minimum weight cycle has at most $L$ edges, exact \MWC{} costs $\Ot(n^{9/7})$, $\Ot(n^{41/29})$, $\Ot(n^{125/83})$ and $\Ot(n^{329/209})$ quantum queries for $L=3,4,5,6$; for $L\ge7$ we know nothing better than \Cref{thm:mwc-best}.
\item If some minimum weight cycle has at least $L$ edges, exact \MWC{} costs $\Ot(n^2/\sqrt L)$ quantum queries, which beats \Cref{thm:mwc-best} when $L>n^{223/264}$.
\end{enumerate}
\end{restatable}

In~(a) the promise bounds the number of edges by the Moore bound, so the algorithm learns all of them.
Part~(b) takes the least of the minimum weight $\ell$-cycles for $3\le\ell\le L$ (\Cref{cor:kcycle}). Since $329/209<833/528$, a short promise helps exactly up to $L=6$.
For~(c), a random set of $O((n/L)\log n)$ vertices meets a long minimum cycle, and the lightest cycle through each of them is found from a shortest-path tree~\cite[Theorem~18]{durr2006quantum}. The hitting-set idea is Yuster's~\cite{yuster2011shortest}.

\begin{proof}
(a) With $k=\lfloor(L-1)/2\rfloor\ge2$, $G$ has no cycle with at most $2k\le L-1$ edges, so by \Cref{lem:moore} it has fewer than $n^{1+1/k}+n$ edges.
Three runs of \Cref{lem:d-smallest} with $d=\lceil n^{1+1/k}\rceil+n$ return a set that contains every edge, because some returned slot has weight $\infty$, so all edges are learned with $O(n^{3/2+1/(2k)})$ queries and $W^\ast$ is computed classically.
For $k\ge\log_2n$ we have $n^{1/(2k)}\le\sqrt2$.
The hard instances of Childs and Kothari~\cite[Theorem~3.4]{childs2012minor} are paths and disjoint unions of a path and a cycle with more than $n/3$ vertices each, so they satisfy the promise for $L\le n/3$, and exact \MWC{} with $M=1$ distinguishes them.

(b) Under the promise $W^\ast$ is the least of the minimum weights of simple $\ell$-cycles for $3\le\ell\le L$, which \Cref{cor:kcycle} gives with $c_3=5/7$ and the exponents of \Cref{prop:exponents}.

(c) Let $R$ be a random set of $\lceil3(n/L)\ln n\rceil$ vertices; it misses the vertices of a fixed cycle with at least $L$ vertices with probability at most $(1-L/n)^{|R|}\le n^{-3}$.
For a vertex $r$, compute a shortest-path tree from $r$ with $O(n^{3/2}\log^2n)$ queries~\cite[Theorem~18]{durr2006quantum}, and call the subtrees of the children of $r$ its branches, with $r$ in its own branch.
The least weight of a cycle through $r$ is the minimum, over edges $uv$ not in the tree whose ends lie in different branches, of $d(u)+w(u,v)+d(v)$.
Such an edge closes a simple cycle through $r$ with the two tree paths.
Conversely, walk around a minimum cycle through $r$ from $r$, and take the first edge that leaves the branch of the first vertex after $r$, or the closing edge at $r$ if there is none; the two tree paths to its ends are no heavier than the cycle's arcs, so the minimum is attained.
This minimum is found with $O(\sqrt N)=O(n)$ further queries.
Minimum finding over $r\in R$ with these bounded-error subroutines costs $\Ot(\sqrt{|R|}\,n^{3/2})=\Ot(n^2/\sqrt L)$ queries, and it outputs a cycle of weight at least $W^\ast$, equal to $W^\ast$ if the promise holds.
Running this or the algorithm of \Cref{thm:mwc-best}, whichever bound is smaller, gives the claim; the hitting-set idea is Yuster's~\cite{yuster2011shortest}.
\end{proof}

In the adjacency-list model a query returns the degree of a vertex, or its $i$-th neighbour with the weight of the edge, and $m=n^{1+\mu}$ is the number of edges.
Reading everything costs $O(n+m)$, and the light/heavy decomposition beats this whenever the graph is polynomially denser than $n$.

\begin{restatable}[Adjacency lists]{proposition}{proplist}
\label{prop:list}
Let $m=n^{1+\mu}$ with $0<\mu\le1$.
For every integer $k\ge2$ with $2(\lceil n^{1+1/k}\rceil+n)\le m$, exact undirected \MWC{} in the adjacency-list model costs
\[
O\bigl(n+\sqrt{m\,n^{1+1/k}}+m^{1-1/(2k)}\log(kM)\log\log(kM)\bigr)
\]
quantum queries.
In particular it costs $O(n^{e(\mu)})$ quantum queries with $e(\mu)<1+\mu$ for every constant $\mu>0$, and $e(\mu)=1+\mu/2+\mu/(2(2+\mu))$ whenever $1+2/\mu$ is an integer.
\end{restatable}

The keys (weight, smaller end, larger end, side) make the two slots of an edge adjacent in the order of keys, so the $2T$ smallest slots form $T$ whole edges, and the rest of \Cref{thm:exact} goes through with the $2m$ list slots in place of the $N$ matrix slots.
The counted hierarchy transfers as well, with tie-breaking defined on edges so that both slots of an edge get the same weight. For instance it gives $\Ot(n^{3/2})$ at $\mu=5/6$, $\Ot(n^{17/12})$ at $\mu=2/3$ and $\Ot(n^{53/40})$ at $\mu=1/2$ (\Cref{app:ext}).

\begin{proof}
Query all $n$ degrees and index the $2m$ list slots $(v,i)$ by prefix sums.
Give the slot $(v,i)$, which holds the edge $\{v,u\}$ of weight $w$, the key $(w,\min\{u,v\},\max\{u,v\},[v=\min\{u,v\}])$.
Keys are distinct, and the two slots of an edge have adjacent keys, so every prefix of even length of the key order consists of whole edges.
Run \Cref{lem:d-smallest} on the $2m$ slots with $d=2T$, $T=\lceil n^{1+1/k}\rceil+n$, three times, and keep the $2T$ smallest keys of the union; the hypothesis $2T\le m$ is the condition $d\le2m/2$.
This costs $O(\sqrt{Tm})$ queries, and every edge outside the resulting set $I$ of $T$ edges weighs at least $W=\max_Iw$.
The proof of \Cref{thm:exact} now goes through with ``slot outside $I$'' replaced by ``list slot of an edge outside $I$'': $B\le2kW$ by \Cref{lem:moore}, an optimal cycle has $j\le2k$ edges outside $I$ and $j=2k$ forces $W^\ast=B$, and the property additionally requires the $j$ slots to belong to $j$ distinct edges, which their values show.
\Cref{lem:subset} on the $2m-2T$ outside slots costs $O(2^{j/2}(2m)^{j/(j+1)})=O(m^{1-1/(2k)})$ for $j\le2k-1$, and the binary search over $t\in[W,B-1]\subseteq[1,2kM]$ costs $O(\log(kM)\log\log(kM))$ rounds and repetitions.
With $m=n^{1+\mu}$ the two terms are $n^{1+\mu/2+1/(2k)}$ and $n^{(1+\mu)(1-1/(2k))}$; the first is below $1+\mu$ exactly when $k>1/\mu$, and equating them gives $1/(2k)=\mu/(2(2+\mu))$.
\end{proof}

\paragraph*{The counted hierarchy in the list model.}
The algorithm of \Cref{lem:framework} transfers to the list model with the $2m$ list slots in place of the $N$ matrix slots, and with three changes: the injection $\pi$ of \Cref{lem:perturb} is defined on edges, so that both slots of an edge get the same weight; thresholds count slots, two per edge; and a class of exponent $\nu$ is hashed into $n^\nu$ buckets of $m/n^\nu$ slots, so $g=(1+\mu-\nu)/2$, while the top class has $\nu=1+\mu$ and $g=0$.
Only levels with $1/k'<\mu$ are usable, and Step~1 costs $n^{(2+\mu+1/k)/2}$.
For each row of \Cref{tab:list}, a program (\texttt{listmodel/listmodel.pl}, written independently of the search) enumerates every pattern with at most $2k-1$ slots over the stated levels, computes its exact generic cost, and decides by an exact linear program that every pattern whose cost exceeds the stated exponent is infeasible.

\begin{table}[ht]
\caption{Exact undirected \MWC{} in the adjacency-list model with $m=n^{1+\mu}$: exponents of \Cref{prop:list} and of the counted hierarchy with step parameter $k$ and counted levels $L$.}
\label{tab:list}
\centering
\small
\begin{tabular}{@{}lllll@{}}
\toprule
\(\mu\) & \Cref{prop:list} & counted hierarchy & $(k,L)$ & trivial $1+\mu$\\
\midrule
\(5/6\) & $19/12$ & $3/2$ & $(6,\{3,2\})$ & $11/6$\\
\(3/4\) & $49/32$ & $35/24$ & $(6,\{3,2\})$ & $7/4$\\
\(2/3\) & $35/24$ & $17/12$ & $(6,\{3,2\})$ & $5/3$\\
\(1/2\) & $27/20$ & $53/40$ & $(7,\{4,3\})$ & $3/2$\\
\(2/5\) & $77/60$ & $19/15$ & $(8,\{5,3\})$ & $7/5$\\
\(1/3\) & $26/21$ & $103/84$ & $(9,\{6,4\})$ & $4/3$\\
\(1/4\) & $85/72$ & $1015/864$ & $(11,\{9,6\})$ & $5/4$\\
\(1/5\) & $63/55$ & $137/120$ & $(12,\{9,6\})$ & $6/5$\\
\bottomrule
\end{tabular}
\end{table}

\paragraph*{Running time.}
All bounds in \Cref{sec:mwc} are query bounds.
The algorithms compute $d_I$, the buckets, the hub families and the pattern data classically, the walks read the table $d_I$ and the bucket lists through quantum random access memory, and the classical part of \Cref{prop:count} may take exponential time; we claim no running time below $n^2$.

%% file: sections/appendix-approx.tex
\section{Omitted proofs in Section~\ref{sec:approx}}
\label{app:approx}

\subsection{The light-edge trade-off}

The following theorem contains \Cref{prop:light}: part~(a) is its second statement with $k=2$, and part~(b) its first statement with $k=\lceil\log_2n\rceil$.
It learns the $n^{1+1/k}+n$ lightest slots, whose graph has a cycle with at most $2k$ edges by the Moore bound, and the second statement also searches for an optimal cycle with at most three edges outside the learned set.

\begin{theorem}
\label{thm:tradeoff}
Let $k\ge2$ be an integer, which may depend on $n$, and let $G$ be an undirected graph as in \Cref{thm:mwc-best}.
A $2k$-approximate minimum weight cycle of $G$ can be found with $O(n^{3/2+1/(2k)})$ quantum queries, and a $\max\{1,k/2\}$-approximate one with $O(n^{3/2+1/(2k)}+n^{3/2}\log(kM)\log\log(kM))$ quantum queries.
\end{theorem}

Both parts follow directly from the Moore bound and known search algorithms.
The first is dominated for $k\le14$ by the other results of this paper, and it matters for factors that grow with $n$.

We prove a slightly more general statement, with a second parameter $J$; the theorem is the case $J=0$ and the case $J=3$.

\begin{lemma}
\label{lem:tradeoff-general}
Let $k\ge2$ and $0\le J\le2k-1$ be integers, where $k$ may depend on $n$.
A $\max\{1,\frac{2k}{J+1}\}$-approximate minimum weight cycle of $G$ can be found with $O(n^{3/2+1/(2k)})$ queries if $J=0$, and with $O(n^{3/2+1/(2k)}+2^{J/2}n^{2J/(J+1)}\log(kM)\log\log(kM))$ queries if $J\ge1$.
\end{lemma}

\begin{proof}
Run the algorithm of \Cref{thm:exact} with $T=\lceil n^{1+1/k}\rceil+n$ and with $j\le J$ in Step~2, so the binary search uses the properties $P_{j,t}$ for $j\le J$ only; for $J=0$ there is no Step~2, and the output is the lightest cycle of $(V,I)$.
The condition $T\le N/2$ holds for large $n$ when $k\ge2$, and for small $n$ we read everything.
Soundness is unchanged, so the output weighs at least $W^\ast$.
By \Cref{lem:moore}, $(V,I)$ has a cycle with at most $2k$ edges, so $B\le2kW$.
If $C^\ast$ has no edge outside $I$, then $B=W^\ast$.
If $C^\ast$ has $1\le j\le J$ edges outside $I$, completeness gives an exact answer as before.
If $J=2k-1$ and $j=2k$, then $2kW\le W^\ast\le B\le2kW$, so $B=W^\ast$; and $j>2k$ is impossible.
Otherwise $j\ge J+1$, so $W^\ast\ge(J+1)W$, and the output weighs at most $B\le2kW\le\frac{2k}{J+1}W^\ast$.
The first step costs $O(\sqrt{TN})=O(n\cdot n^{(1+1/k)/2})=O(n^{3/2+1/(2k)})$ queries, independently of $M$.
For $J\ge1$, the binary search runs over $t\in[W,B-1]\subseteq[1,2kM]$, so it has $R=O(\log(kM))$ rounds, each of which runs \Cref{lem:subset} for $j=1,\dots,J$, at total cost $\sum_{j\le J}O(2^{j/2}N^{j/(j+1)})=O(2^{J/2}N^{J/(J+1)})$, since consecutive terms grow by a factor of at least $\sqrt2$.
Accepted sets are verified, so only false negatives occur, and the binary search is correct as soon as, in every round with $t\ge W^\ast$, the call for the number $j\le J$ of heavy edges of $C^\ast$ succeeds; so $O(\log R)=O(\log\log(kM))$ repetitions per call suffice, and the total is $O(2^{J/2}n^{2J/(J+1)}\log(kM)\log\log(kM))$ queries.
\end{proof}

\begin{proof}[Proof of \Cref{thm:tradeoff}]
With $J=0$, \Cref{lem:tradeoff-general} gives the factor $2k$ with $O(n^{3/2+1/(2k)})$ queries.
With $J=3\le2k-1$, it gives the factor $\max\{1,k/2\}$ with $O(n^{3/2+1/(2k)}+n^{3/2}\log(kM)\log\log(kM))$ queries, since $2^{3/2}n^{6/4}=O(n^{3/2})$.
\end{proof}

The other values of $J$ are of no use: $J\in\{1,2\}$ has the same cost exponent as $J=3$ and a larger factor, and $J\ge4$ costs at least $n^{2\cdot4/5}=n^{8/5}$, more than the exact algorithm of \Cref{thm:mwc-best}.

\subsection{Two heavy edges by nested minimum finding}

\begin{proposition}
\label{prop:twoheavy}
Let $k\ge2$ be an integer, which may depend on $n$.
A $(2k/3)$-approximate minimum weight cycle of $G$ can be found with $O(n^{3/2+1/(2k)}+n^{3/2}\log n)$ queries.
\end{proposition}

\begin{proof}
Let $T=\lceil n^{1+1/k}\rceil+n$, and compute $I$ and $W$ as in Step~1 of \Cref{thm:exact}, with the same treatment of the case where $I$ contains a non-edge.
Call an edge \emph{light} if its weight is below $W$, and let $L$ be the set of light edges; every light edge lies in $I$, so $L$ is known.
Compute classically the distances $d_L$ in $(V,L)$, the minimum cycle weight $A_0$ of $(V,L)$ and the minimum cycle weight $B$ of $(V,I)$.
Next, by minimum finding over all slots, compute $A_1=\min\{w(u,v)+d_L(u,v):\{u,v\}\text{ heavy}\}$.
Finally, let $h(a,b)=\min\{w(a,v)+d_L(v,b):\{a,v\}\text{ heavy}\}$ and let $h^{\ne b}(a,b)$ be the same minimum restricted to $v\ne b$, and compute by nested minimum finding (\Cref{lem:nested-min}) over ordered pairs $u\ne x$ the value $A_2=\min_{u\ne x}\min\{h^{\ne x}(u,x)+h(x,u),\,h(u,x)+h^{\ne u}(x,u)\}$.
Output a cycle attaining $\min\{A_0,A_1,A_2,B\}$.

\emph{Soundness.}
The values $A_0$ and $B$ are cycle weights of subgraphs.
For $A_1$, a shortest $u$--$v$ path in $L$ cannot be the heavy edge $\{u,v\}$, so it closes a simple cycle with it.
For $A_2$, a branch value at $(u,x)$ is the weight of a closed walk $e_1P_1e_2P_2$ with heavy edges $e_1=\{u,v\}$, $e_2=\{x,y\}$ and shortest paths $P_1,P_2$ in $L$.
Since $u\ne x$, the equality $e_1=e_2$ would force $v=x$ and $y=u$; the first branch excludes $v=x$ and the second excludes $y=u$.
So $e_1$ is traversed exactly once, and \Cref{lem:closed-walk} gives a cycle of no greater weight.

\emph{Completeness.}
Let $C^\ast$ have $r$ heavy edges.
If $r=0$ then $A_0=W^\ast$, and if $r=1$ then $A_1\le W^\ast$.
If $r=2$, traverse $C^\ast$ as $u\,e_1\,v\rightsquigarrow x\,e_2\,y\rightsquigarrow u$; simplicity gives $u\ne x$ and rules out $v=x$ together with $y=u$, so one branch at $(u,x)$ is at most $W^\ast$ (if $v=x$, the unrestricted $h(u,x)$ uses $d_L(x,x)=0$).
If $r\ge3$, then $W^\ast\ge3W$ while \Cref{lem:moore} gives $B\le2kW\le\frac{2k}3W^\ast$.

\emph{Queries.}
The first step costs $O(n^{3/2+1/(2k)})$ queries and $A_1$ costs $O(n)$.
For $A_2$, the outer minimum finding over $O(n^2)$ pairs makes $O(n)$ calls, each evaluating four inner minima over $n$ values with $O(\sqrt n)$ queries; amplifying the inner procedure to error $1/\poly(n)$ costs a factor $O(\log n)$, for $O(n^{3/2}\log n)$ in total.
\end{proof}

For $M=1$ we have $W=1$ and $L=\emptyset$, so only $B$ matters and the cost is $O(n^{3/2+1/(2k)})$; with $k=\lceil\log_2n\rceil$ this is a $\frac23\lceil\log_2n\rceil$-approximation with $O(n^{3/2})$ queries.
The idea of keeping the $n^{1+1/k}$ lightest edges and using the density fact is classical~\cite{kadria2023girth}.

\subsection{Approximation lower bound and the girth}

\begin{proposition}
\label{prop:approx-lb}
Every bounded-error quantum algorithm that achieves a finite approximation factor for \MWC{} needs $\Omega(n^{3/2})$ quantum queries, already for $M=1$ and under the promise that $G$ is a forest or has girth greater than $n/3$.
\end{proposition}

\begin{proof}
An algorithm with a finite factor $c$ outputs a cycle whenever one exists and reports ``forest'' otherwise, so it decides acyclicity.
In the adversary bound of Childs and Kothari for acyclicity~\cite[Theorem~3.4]{childs2012minor}, the negative inputs are the graphs isomorphic to a path on $n$ vertices and the positive inputs are disjoint unions of a path and a cycle, without isolated vertices, where both have more than $n/3$ vertices.
Each positive input has exactly one cycle, of length greater than $n/3$, so the promise holds and the $\Omega(n^{3/2})$ bound applies.
\end{proof}

\begin{proposition}
\label{prop:girth}
For every constant $k\ge2$, the girth of an unweighted undirected graph can be computed with $\Ot(n^{3/2+1/(2k)})$ quantum queries.
Hence the query complexity of the girth is $\Omega(n^{3/2})$ and $O(n^{3/2+\varepsilon})$ for every constant $\varepsilon>0$.
\end{proposition}

\begin{proof}
For $j=3,\dots,2k$ we decide whether $G$ has a cycle of length at most $j$, each test with error at most $1/(20k)$.
For $j=3$ we use triangle finding with $O(n^{5/4})$ queries~\cite{carette2020extended}; for $4\le j\le2k$ we use $\Q(\mathrm{Cycle}_{\le j})\in\Ot(n^{3/2-\gamma(j)})$ with $\gamma(j)\ge0$~\cite[Theorem~5.5]{cornelissen2026cycle}, and for $j=4$ also Childs and Kothari's $\Ot(n^{5/4})$ bound for $C_4$~\cite[Theorem~4.12]{childs2012minor}.
If some test accepts, we output the least accepting $j$, which is the girth.
If none accepts, the girth exceeds $2k$, so by \Cref{lem:moore} the graph has fewer than $n^{1+1/k}+n\le T$ edges, and the search for the $T$ smallest values (with non-edges as $\infty$) returns all of them with $O(n\sqrt T)=O(n^{3/2+1/(2k)})$ queries~\cite[Theorem~6]{durr2006quantum}; we compute the girth classically.
A union bound over the at most $2k$ tests and the extraction keeps the error below $1/3$.
The girth decides acyclicity, so \Cref{prop:approx-lb} gives $\Omega(n^{3/2})$, and for every $\varepsilon>0$ a constant $k$ with $1/(2k)<\varepsilon$ gives the upper bound.
\end{proof}

\subsection{Approximation from counted thresholds}
\label{app:approx-counted}

\Cref{thm:tradeoff} bounds every cycle that uses many unlearned edges by the Moore cycle $B\le2kW$.
The counted thresholds of \Cref{sec:mwc-astar} give better certificates: at a level $k'$ with finite threshold $Z_{k'}$ a cycle of weight at most $2k'Z_{k'}$ exists, and two sampling lemmas find one (\Cref{lem:c4-find,lem:short-cycle}).
The algorithm runs Step~1 with $T=\lceil n^{1+1/k}\rceil+n$, computes counted thresholds for a set $L$ of levels, finds these short cycles, and runs the class searches only for the patterns whose generic cost is at most a target $e$.
If the minimum cycle has a pattern that is not searched, its weight is at least the sum of the class lower bounds of that pattern, and the lightest cycle found is within a factor that a linear-fractional program bounds.

\begin{theorem}
\label{thm:approx-counted}
For each row of \Cref{tab:approx-counted}, a $\varphi$-approximate minimum weight cycle of an undirected graph with weights in $[M]$ can be found with $\Ot(n^e)$ quantum queries and bounded error.
\end{theorem}

\begin{table}[t]
\centering
\caption{Certified points of \Cref{thm:approx-counted}: Step~1 parameter $k$, cost exponent $e_k=3/2+1/(2k)$, levels $L$, factor $\varphi$, and the number of minimal unsearched patterns that the certificate covers. Every exponent is below the exponent $833/528\approx1.5777$ of \Cref{thm:mwc-best}, and every factor is below the factor $k/2$ that \Cref{thm:tradeoff} gives at the same cost.}
\label{tab:approx-counted}
\begin{tabular}{rcccr}
\toprule
Step~1 $k$ & $e_k$ & levels $L$ & factor $\varphi$ & patterns \\
\midrule
7 & $11/7\approx1.571$ & $\{2,\dots,6\}$ & $10/9$ & $4957$ \\
8 & $25/16=1.5625$ & $\{2,\dots,7\}$ & $7/5$ & $28206$ \\
9 & $14/9\approx1.556$ & $\{2,3\}$ & $9/4$ & $52$ \\
10 & $31/20=1.55$ & $\{2,3\}$ & $5/2$ & $49$ \\
12 & $37/24\approx1.542$ & $\{2,3\}$ & $3$ & $45$ \\
14 & $43/28\approx1.536$ & $\{2,3\}$ & $56/17$ & $45$ \\
\bottomrule
\end{tabular}
\end{table}

Every factor in the table is below the factor $k/2$ that \Cref{thm:tradeoff} gives at the same cost, and \Cref{thm:tradeoff} gives no factor below $7/2$ under the exponent $833/528$; for factors of order $\log n$ the number of patterns grows with $k$, and there \Cref{thm:tradeoff} is optimal.

We first prove the two lemmas, then set up the algorithm and the factor $\varphi(k,L,e)$, and finally describe how the rows of \Cref{tab:approx-counted} were certified.

Two lemmas find the short cycles that the counted thresholds certify.

\begin{restatable}{lemma}{lemcfour}
\label{lem:c4-find}
Let $H$ be a graph on $n$ vertices with at least $2n^{3/2}$ edges, given by a membership oracle on the slots.
Then $H$ has at least $16n^2$ cycles of length four, and one of them can be found with $O(n)$ quantum queries and bounded error.
\end{restatable}

\begin{proof}
Let $m\ge2n^{3/2}$ be the number of edges and $d_v$ the degrees; the hypothesis needs $n\ge18$.
The number of paths with two edges is $P=\sum_v\binom{d_v}2\ge n\binom{2m/n}2=2m^2/n-m$ by convexity, and $n/(2m)\le1/(4\sqrt n)\le1/8$, so $P\ge\frac74m^2/n$.
For a pair $p$ of vertices let $c_p$ be its number of common neighbours, so $\sum_pc_p=P$ over the $Q=\binom n2<n^2/2$ pairs.
Every four-cycle has exactly two diagonals, and the four-cycles with diagonal $p$ correspond to the pairs of common neighbours of $p$, so the number of four-cycles is $\frac12\sum_p\binom{c_p}2$.
By convexity, $\sum_p\binom{c_p}2\ge Q\binom{P/Q}2=\frac P2(\frac PQ-1)$, and $P/Q\ge\frac72m^2/n^3\ge14$, so $\sum_p\binom{c_p}2\ge\frac{13}{28}P^2/Q>2.8\,m^4/n^4$.
Hence $H$ has more than $1.4\,m^4/n^4\ge16n^2$ four-cycles.

Each four-cycle gives $8$ ordered quadruples $(x,u,y,u')$ of distinct vertices whose four slots $\{x,u\},\{u,y\},\{y,u'\},\{u',x\}$ lie in $H$, so a uniform quadruple in $V^4$ is of this kind with probability at least $128/n^2$.
Draw a list of $\lceil n^2/32\rceil$ independent uniform quadruples; with probability at least $1-e^{-4}$ it contains one of this kind.
Search the list for one, checking each candidate with four queries, by \Cref{lem:min-finding}; this costs $O(n)$ queries, and a returned quadruple is verified with four more queries.
\end{proof}

\begin{restatable}{lemma}{lemsample}
\label{lem:short-cycle}
Let $a\ge2$ be real and $b>a$ an integer, and put $\beta=(1-1/a)/(1-1/b)$.
If a graph $H$ on $n$ vertices has at least $n^{1+1/a}$ edges and is given by a membership oracle on the slots, then a cycle of $H$ with at most $2b$ edges can be found with $O(n^{2\beta})$ quantum queries and bounded error, for all large $n$.
\end{restatable}

The first lemma combines the supersaturation count behind $\mathrm{ex}(n,C_4)=O(n^{3/2})$ with Grover search; Childs and Kothari use the same density to decide $C_4$-freeness~\cite[Theorem~4.12]{childs2012minor}, without finding the cycle.
The second samples each vertex with probability about $n^{\beta-1}$, so that the induced subgraph is dense enough for \Cref{lem:moore} with parameter $b$, and reads it.
Both are likely folklore as stated.

\begin{proof}
Let $\lambda=8^{b/(b-1)}$, put each vertex into a set $S$ independently with probability $p=\lambda n^{\beta-1}$, and let $X$ be the number of edges of $H$ inside $S$.
Then $\mathbb{E}X=|H|p^2$.
Edges without a common vertex are independent, and two edges with one common vertex have covariance at most $p^3$, so $\mathrm{Var}X\le\mathbb{E}X+p^3\sum_vd_v^2\le\mathbb{E}X+2n|H|p^3$.
Hence $\mathrm{Var}X/(\mathbb{E}X)^2\le1/(|H|p^2)+2n/(|H|p)$.
With $|H|\ge n^{1+1/a}$ we have $|H|p^2\ge\lambda^2n^{2\beta-1+1/a}\to\infty$, since $2\beta-1+1/a>1-1/a>0$, and $n/(|H|p)\le n^{1-1/a-\beta}/\lambda\to0$, since $\beta>1-1/a$.
By Chebyshev's inequality $X\ge\mathbb{E}X/2$ with probability $1-o(1)$, and $|S|\le2\lambda n^\beta$ with probability $1-o(1)$ by a Chernoff bound.
On both events $X\ge\lambda^2n^{2\beta-1+1/a}/2$, while $|S|^{1+1/b}+|S|\le(2\lambda)^{1+1/b}n^{\beta(1+1/b)}+2\lambda n^\beta$.
The exponents agree, because $2\beta-1+1/a=\beta(1+1/b)$ is the defining equation $\beta(1-1/b)=1-1/a$, and $\lambda^2/2>(2\lambda)^{1+1/b}$ holds because $\lambda^{1-1/b}=8>2^{2+1/b}$.
So for large $n$, with probability at least $1/2$, $H[S]$ has at least $|S|^{1+1/b}+|S|$ edges and hence, by \Cref{lem:moore}, a cycle with at most $2b$ edges.
Reading all slots inside $S$ costs $|S|^2\le4\lambda^2n^{2\beta}$ queries (we resample if $S$ is too large), success is checked classically, and $O(1)$ repetitions give bounded error.
\end{proof}

The instances $a=2$, $b=3$ give a cycle of at most $6$ edges with $O(n^{3/2})$ queries.
The case $a=b=2$ is excluded ($\beta=1$): the density $n^{3/2}$ does not improve under vertex sampling, which is why \Cref{lem:c4-find} is needed for four-cycles.

\subparagraph*{Setting.}
Fix an integer $k\ge3$, a set $L\subseteq\{2,\dots,k-1\}$ of levels, and a target $e\ge3/2+1/(2k)$.
The weights are the original integers; no perturbation is used.
Let $c(z)$ be the number of slots of finite weight at most $z$, let $\theta_{k'}=\lceil n^{1+1/k'}\rceil+n$ for $k'\in L$ with $k'\ge3$, and let $\theta_2=\lceil2n^{3/2}\rceil+n$.
List the levels as $k'_1>\dots>k'_q$.
Given thresholds $z_{k'_1}\le\dots\le z_{k'_q}$, the class $C_{k'_1}$ holds the slots outside $I$ of weight at most $z_{k'_1}$, the class $C_{k'_i}$ for $i\ge2$ those of weight in $(z_{k'_{i-1}},z_{k'_i}]$, and the top class those of weight above $z_{k'_q}$.
With $W=1$ after normalisation and $Y_{k'}=Z_{k'}/W$ for $Z_{k'}=z_{k'}+1$, the class lower bounds are $\underline w_{k'_1}=1$, $\underline w_{k'_i}=Y_{k'_{i-1}}$ and $\ell_{\mathrm{top}}=Y_{k'_q}$.
A \emph{pattern} $a$ counts heavy slots per class, and $\lambda(a,Y)=\sum_ca_c\ell_c$.
The cost of $a$ is the exponent of the search of \Cref{lem:multiclass} for $a$, with class $C_{k'}$ of size $O(n^{1+1/k'})$, minimised over merges and orders as in \Cref{sec:mwc-astar}; the lemma and its proof hold for every constant number of classes.
A pattern is \emph{searched} if its cost is at most $e$, and \emph{minimal unsearched} if it is not searched but every pattern obtained by removing one slot is searched or zero.
For a level $k'\ge3$ let $b_{k'}$ be the least integer $b>k'$ with $2b(k'-1)/(k'(b-1))\le e$, if one exists, so that \Cref{lem:short-cycle} with $a=k'$ and $b=b_{k'}$ costs $O(n^e)$.
Put
\begin{align*}
\mathrm{OUT}(Y)&=\min\bigl\{2k,\ 4Y_2\ (\text{if }2\in L),\ 2b_{k'}Y_{k'}\ (k'\in L,\ k'\ge3,\ b_{k'}\text{ defined})\bigr\},\\
R(a)&=\bigl\{Y:1\le Y_{k'_1}\le\dots\le Y_{k'_q}\le\infty,\ \lambda(a,Y)\le2k,\\
&\hphantom{{}=\bigl\{Y:{}}\lambda(a,Y)\le2k'Y_{k'}\text{ for every }k'\in L\bigr\},
\end{align*}
and let $\varphi(k,L,e)$ be the maximum of $1$ and of $\sup_{Y\in R(a)}\mathrm{OUT}(Y)/\lambda(a,Y)$ over the minimal unsearched patterns $a$.

\subparagraph*{Algorithm.}
\begin{enumerate}[label=\textbf{Step~\arabic*.},leftmargin=*,itemsep=1pt]
\item As Step~1 of \Cref{thm:exact} with $T=\lceil n^{1+1/k}\rceil+n$: learn $I$, $W$, a cycle attaining $B=\MWC(V,I)\le2kW$ and the distances $d_I$; if $I$ contains a non-edge, finish classically.
\item For each $k'\in L$, binary-search an integer $z_{k'}\in[W-1,M]$ with the counting test of \Cref{sec:mwc-astar} at the threshold $\theta_{k'}$, so that $c(z_{k'})<4\theta_{k'}$ and $c(z_{k'}+1)\ge\theta_{k'}$, or set $Z_{k'}=\infty$ when the test at $M$ is false.
The search starts at $W-1$: every slot of weight below $W$ lies in $I$, so $c(W-1)\le T-1<\theta_{k'}$, even when many slots have weight $W$.
Then replace each $z_{k'}$ by the maximum of the values at the levels above it, from the top level down, and put $Z_{k'}=z_{k'}+1$.
\item For each $k'\in L$ with $Z_{k'}<\infty$, find a cycle in the graph of slots of weight at most $Z_{k'}$: by \Cref{lem:c4-find} if $k'=2$, which gives weight at most $4Z_2$, and by \Cref{lem:short-cycle} with $b=b_{k'}$ if $k'\ge3$, which gives weight at most $2b_{k'}Z_{k'}$.
\item Let $U$ be the weight of the lightest cycle found so far.
For every searched pattern, binary-search the least $t\in[W,U-1]$ for which the search of \Cref{lem:multiclass} finds a structure of that pattern with value $X\le t$, as in \Cref{thm:astar}, and verify every returned structure.
\item Output the lightest of the cycle of $B$, the cycles of Step~3 and the cycles extracted from accepted structures.
\end{enumerate}

\begin{proof}[Proof of \Cref{thm:approx-counted}]
We show that the algorithm outputs an $\varphi(k,L,e)$-approximation with $\Ot(n^e)$ queries; the rows of \Cref{tab:approx-counted} give the values of $\varphi(k,L,e)$.

\emph{Thresholds.}
As in the proof of \Cref{thm:astar}, if every probed test is correct, the binary search ends with $c(z_{k'})<4\theta_{k'}$ and with $c(z_{k'}+1)\ge\theta_{k'}$ unless $Z_{k'}=\infty$, and the running maximum keeps both facts and makes the thresholds non-decreasing, so the classes are disjoint weight ranges.
So (F1) if $Z_{k'}<\infty$, at least $\theta_{k'}\ge n^{1+1/k'}+n$ slots weigh at most $Z_{k'}$, and \Cref{lem:moore} gives $W^\ast\le2k'Z_{k'}$; (F2) $|C_{k'}|<4\theta_{k'}=O(n^{1+1/k'})$; and (F3) every slot of a class $c$ weighs at least $\underline w_cW$, since slots outside $I$ weigh at least $W$ and a slot of weight above $z_{k'}$ weighs at least $Z_{k'}$.
Only the non-strict Moore bound is used, and the region $R(a)$ is closed, so ties are allowed.

\emph{Soundness.}
Every candidate is a cycle of $G$: the cycle of $B$, the cycles of Step~3, and the cycles that \Cref{lem:closed-walk} extracts from verified structures.

\emph{Factor.}
Let $C^\ast$ be a minimum weight cycle.
If $C^\ast\subseteq I$, then $B=W^\ast$.
Otherwise let $a^\ast$ be the class pattern of its edges outside $I$.
By (F3), $\lambda(a^\ast,Y)W\le W^\ast$, and by (F1) and $W^\ast\le B\le2kW$, $\lambda(a^\ast,Y)\le\min\{2k,2k'Y_{k'}\}$; so $Y\in R(a^\ast)$.
If $a^\ast$ is searched and $W^\ast<U$, the edges of $C^\ast$ outside $I$ form a structure of pattern $a^\ast$ with $X\le W^\ast$, and the search at $t=W^\ast$ accepts one, so the output is exact; if $W^\ast=U$, the output is exact already.
If $a^\ast$ is not searched, remove slots from $a^\ast$ one at a time while the pattern stays unsearched; this ends at a minimal unsearched pattern $a\le a^\ast$.
Then $\lambda(a,Y)\le\lambda(a^\ast,Y)\le W^\ast/W$, and $Y\in R(a)$ because $\lambda$ is monotone in the pattern.
The output weighs at most the least of $B$ and the cycles of Step~3, which is at most $\mathrm{OUT}(Y)W$, so the factor is at most $\mathrm{OUT}(Y)/\lambda(a,Y)\le\alpha(k,L,e)$.

\emph{Errors and queries.}
Step~1 fails with probability at most $1/8$; the counting tests and the lemmas of Step~3 are amplified to error $1/100$ each, and the searches of Step~4 as in the proof of \Cref{thm:astar}, for a total error below $1/3$.
Step~1 costs $\Ot(n^{3/2+1/(2k)})\le\Ot(n^e)$ queries, Step~2 costs $\Ot(n)$ per level, Step~3 costs $O(n)$ or $O(n^e)$ per level, and Step~4 runs $O(1)$ patterns of cost at most $n^e$, each with $O(\log M)$ values of $t$ and polylogarithmic amplification.
\end{proof}

\subparagraph*{Certification.}
For each minimal unsearched pattern, $\sup_{Y\in R(a)}\mathrm{OUT}(Y)/\lambda(a,Y)$ is a linear-fractional program over a polyhedron, since $\mathrm{OUT}$ is a minimum of linear functions; an infinite $Y_{k'}$ can be replaced by a large finite value without changing the ratio.
We enumerated the minimal unsearched patterns by a breadth-first search from the searched ones, solved each program by bisection with a linear-programming feasibility test, and certified the claimed $\alpha$ exactly: for every such pattern, Fourier--Motzkin elimination over the rationals, started from the support of the dual solution, shows that $\{Y\in R(a):\mathrm{OUT}(Y)>\alpha\lambda(a,Y)\}$ is empty.
An independent second implementation, written in another language, computes the cost of each pattern over all merges and orders by dynamic programming over subsets, solves each program as one linear program after the Charnes--Cooper substitution, re-solves in rational arithmetic every program whose value is within $10^{-6}$ of $\alpha$ or above it, and reproduced the pattern counts and the factor of every row.
Both programs, their outputs and a README are in the ancillary folder \texttt{anc/approx} of the arXiv submission.
In every row the factor is attained, so it is the best that this analysis gives, and slightly smaller values of $\varphi$ fail at the same bottleneck patterns.

For $k=7$ the bottleneck can be checked by hand.
The pattern with one slot in $C_2$ and three in the top class costs $3/2+1/12=19/12>11/7$, so it is not searched, and $\lambda=Y_3+3Y_2$.
For $e=11/7$ only the levels $3$ and $4$ admit Step~3 cycles, with $b_3=7$ and $b_4=22$, so $\mathrm{OUT}=\min\{14,4Y_2,14Y_3,44Y_4\}$.
At $Y_6=Y_5=Y_4=Y_3=1$ and $Y_2=5/3$ all constraints of $R(a)$ hold, with $\lambda=6$, and $\mathrm{OUT}=20/3$, so the ratio is $10/9$.
For $k=9$, the pattern with four slots in $C_3$ and three in $C_2$ has $\lambda=4+3Y_3$, the constraint $\lambda\le6Y_3$ forces $Y_3\ge4/3$, and at $Y_3=4/3$ the ratio $\min\{18,14Y_3\}/\lambda$ is $18/8=9/4$.

\subsection{Time}
\label{app:approx-time}

Our exact algorithms are query bounds: their first step writes a table of $n^2$ distances, and the subset-finding walk of Childs and Eisenberg is analysed for queries only~\cite[Section~II]{childs2005subset}.
For approximation we give algorithms whose time matches the query bound of the $J\le2$ curve.
We count time in the circuit model with \emph{quantum random access gates}, which act at unit cost as $|i,b,z_1\dots z_m\rangle\mapsto|i,z_i,z_1\dots z_{i-1}\,b\,z_{i+1}\dots z_m\rangle$ on a quantum memory $z$, as in Ambainis's model for element distinctness~\cite{ambainis2007distinctness} and in~\cite[Section~2.1]{buhrman2021limits}.

\begin{theorem}
\label{thm:time}
For every integer $k\ge2$, which may depend on $n$, a $(2k/3)$-approximate minimum weight cycle of an undirected graph with weights in $[M]$ can be found, or the graph reported to be a forest, with bounded error in time $\Ot(n^{3/2+1/(2k)})$ with quantum random access gates.
In particular, a $4/3$-approximation takes time $\Ot(n^{7/4})$, a $2$-approximation $\Ot(n^{5/3})$, and a $\frac23\lceil\log_2n\rceil$-approximation $\Ot(n^{3/2})$, which is optimal up to polylogarithmic factors by \Cref{prop:approx-lb}.
\end{theorem}

The algorithm learns the $n^{1+1/k}+n$ lightest pairs without random access memory~\cite[Corollary~1.3]{wang2026rmq} and minimises over sources a coherent Dijkstra-type probe in the style of \RVW{}~\cite[Algorithms~2 and~3]{roditty2011minimum} and Kadria et al.~\cite[Lemma~3.3]{kadria2022tradeoffs} (\Cref{app:approx-time}).
At $k=2$ it is exact except on one pattern of three pairwise vertex-disjoint heavy edges (\Cref{prop:residual}), and with sorted adjacency lists it is exact in time $\Ot(n^{3/2})$ (\Cref{prop:list-time}).
The factor $2k/3$ is the factor of the classical trade-off of Kadria, Roditty, Sidford, Vassilevska Williams and Zwick~\cite{kadria2022tradeoffs}, and the theorem is a quantum version of it.

The rest of this subsection gives the proof.

Throughout, $H$ is a set of pairs whose weights are known classically, and for a source $s$ let $G_s$ be the graph of the edges of $H$ together with all edges of $G$ at $s$.
We use the following known results.

\begin{fact}[Learning without random access memory~{\cite[Corollary~1.3]{wang2026rmq}}]
\label{fact:learn-noqram}
The $T$ pairs of smallest weight, with ties broken by index, can be found with bounded error in time $\Ot(n\sqrt T)$, without random access gates.
\end{fact}

For queries this is the algorithm for the $d$ smallest values of D{\"u}rr et al.\ (\Cref{lem:d-smallest}); its time-efficient implementation there reads a classical data structure in superposition.
Finding $K$ marked elements among $N$ without random access memory, in $\Ot(\sqrt{NK})$ time, is also known~\cite[Theorem~1.1]{vanapeldoorn2024basic}.

\begin{lemma}[Constructive Moore bound]
\label{lem:moore-constructive}
If a simple graph on $n$ vertices has $m\ge n^{1+1/k}+n$ edges, a cycle with at most $2k$ edges can be found in time $O(n+m)$.
\end{lemma}

\begin{proof}
Repeatedly delete a vertex of current degree below $m/n$; each deletion removes fewer than $m/n$ edges, so some vertices survive, with minimum degree $\delta\ge m/n\ge n^{1/k}+1$.
Run breadth-first search in the remaining graph and stop at the first scanned edge $\{x,y\}$ with $y$ already discovered and $y$ not the parent of $x$.
If no stop occurs while scanning depths $0,\dots,k-1$, depth $k$ holds at least $\delta(\delta-1)^{k-1}>n$ vertices, which is impossible.
So the stop is at depth at most $k-1$, the two tree paths and $\{x,y\}$ form a closed walk with at most $2k$ edges that uses $\{x,y\}$ once, and \Cref{lem:closed-walk} gives the cycle.
\end{proof}

The procedure is Algorithm~3 of Kadria et al.~\cite{kadria2022tradeoffs}.
The algorithm rests on a Dijkstra search that stops at its first non-tree edge.

\begin{lemma}[Probe]
\label{lem:probe}
Let $G'$ be a simple graph with positive integer weights, given by adjacency lists sorted by weight, and let $s$ be a vertex.
The procedure $\mathrm{PROBE}(G',s)$ keeps a set of settled vertices $z$ with labels $d(z)$ and parents $p(z)$, a pointer into each settled list, and a priority queue that holds, for every settled $z$ with unread edges, its next unread edge $(z,y)$ with priority $d(z)+w(z,y)$.
Initially only $s$ is settled, with $d(s)=0$.
It repeatedly extracts an entry $(a,b)$ of minimum priority $\kappa$, with a fixed rule for ties, advances the pointer of $a$, and inserts the next edge of $a$; then, if $b$ is unsettled, it settles $b$ with $d(b)=\kappa$ and $p(b)=a$ and inserts the first edge of $b$; else, if $b=p(a)$, it continues; else it stops and returns $\kappa_s=\kappa$ and $(a,b)$.
If the queue empties, $\kappa_s=\infty$.
Then:
\begin{enumerate}[label=(\alph*),leftmargin=*,itemsep=0pt]
\item extracted priorities do not decrease, and every settled $z$ has $d(z)=\mathrm{dist}_{G'}(s,z)$, the weight of its tree path;
\item there are at most $2n-1$ extractions;
\item if $s$ lies on a cycle of $G'$ of weight $W_C$, then $\kappa_s\le W_C$;
\item at a stop, the closed walk formed by the tree path to $a$, the edge $\{a,b\}$ and the tree path from $b$ has weight $f(s)=\kappa_s+d(b)\le2\kappa_s$ and traverses $\{a,b\}$ exactly once;
\item at a stop, every $z$ with $\mathrm{dist}_{G'}(s,z)<\kappa_s$ is settled, and without a stop every vertex reachable from $s$ is settled;
\item the tree edges $\{p(z),z\}$ are the edges whose extraction settled a vertex; every extraction before the stop is a tree edge or the reverse of one.
\end{enumerate}
\end{lemma}

\begin{proof}
(a) A newly inserted entry has priority at least the current one: the next edge of $a$ is at least as heavy as the extracted one, and the first edge of $b$ has priority at least $d(b)=\kappa$.
The label $d(b)=d(a)+w(a,b)$ is the weight of a walk, so $d(b)\ge\mathrm{dist}(s,b)$.
If $b$ were the first vertex settled with $d(b)>\mathrm{dist}(s,b)$, take a shortest path from $s$ to $b$ and its first vertex $z_{j+1}$ that is unsettled just before $b$ is settled; the edge from its settled predecessor $z_j$ has priority at most $\mathrm{dist}(s,b)<d(b)$ and has not been extracted, so the queue held a smaller priority than the one extracted, a contradiction.
(b) An extraction that does not stop either settles a vertex, at most $n-1$ times, or is the reverse $(a,p(a))$ of a tree edge, at most once per non-root vertex.
(e) If $\mathrm{dist}(s,z)<\kappa_s$ and $z$ is unsettled, the argument of (a) gives a queue entry with priority below $\kappa_s$ at the time of the stop; the same argument applies when the queue empties.
(c) Suppose $\kappa_s>W_C$ and write the cycle as $s=c_0,c_1,\dots,c_{\ell-1},c_0$ with prefix weights $A_i<W_C$.
By (e) every $c_i$ is settled, and the edge $(c_i,c_{i+1})$ has priority at most $A_{i+1}\le W_C$, with $A_\ell=W_C$, so it was extracted, and not as a stop.
By (f) every edge of the cycle is then a tree edge, which is impossible.
(d) By (a) the walk weighs $d(a)+w(a,b)+d(b)=\kappa_s+d(b)$, and $d(b)\le\kappa_s$ since $b$ was settled earlier.
The edge $\{a,b\}$ is not a tree edge: $p(a)=b$ is excluded by the rule, and $p(b)=a$ would mean that the edge $(a,b)$ was extracted twice, but the list of $a$ contains $b$ once.
(f) is immediate from the rules.
\end{proof}

The probe is a parameter-free form of the bounded Dijkstra procedures of \RVW{}~\cite[Lemma~2]{roditty2011minimum} and of Kadria et al.~\cite[Lemma~3.3]{kadria2022tradeoffs}: instead of a threshold it processes edges in order of priority, which removes a binary search over the threshold.
Given also the weight oracle of $G\supseteq G'$, put
\[
F(s)=\min\{d(y)+w(y,z)+d(z):\ y\ne z\text{ settled},\ \{y,z\}\in E(G),\ p(y)\ne z,\ p(z)\ne y\}.
\]
For each such pair the closed walk through the tree paths and $\{y,z\}$ traverses the non-tree edge $\{y,z\}$ once, so by \Cref{lem:closed-walk} $F(s)\ge W^\ast$, and $f(s)\ge W^\ast$ as well.
The function $F$ is the triangle step of \RVW{}~\cite[Claim~5]{roditty2011minimum}, where excluding the tree edges replaces their treatment of false triangles.

\begin{proof}
\emph{Algorithm.}
Let $T=\lceil n^{1+1/k}\rceil+n$.
(1) Find the $T$ lightest pairs $H$ by \Cref{fact:learn-noqram}, and let $W$ be the largest weight in $H$; if $H$ contains a non-edge, then $H$ contains every edge, and we put $W=\infty$.
Every edge outside $H$ weighs at least $W$.
(2) If $W<\infty$, find a cycle $Z_0$ with at most $2k$ edges in $H$ by \Cref{lem:moore-constructive}, so $B_0=w(Z_0)\le2kW$; otherwise $B_0=\infty$.
(3) Sort the lists of $H$ by weight and copy them into quantum memory.
(4) Find $s^\ast$ minimising $g(s)=\min\{f(s),F(s)\}$, computed by $\mathrm{PROBE}(G_s,s)$, by minimum finding with a coherent evaluation of $g$.
(5) Recompute the probe for $s^\ast$ classically, extract the cycle behind $g(s^\ast)$ (for $F$ by one more minimum finding over pairs), and output the lighter of it and $Z_0$; if neither exists, report a forest.

\emph{Correctness.}
Every output is a cycle of $G$ of weight at least $W^\ast$.
Fix a minimum cycle $C^\ast$ with $r$ edges outside $H$, each of weight at least $W$, and let $\kappa_{\min}=\min_s\kappa_s$.

Case 1: some vertex $u$ of $C^\ast$ has $C^\ast\subseteq G_u$; this includes $r\le1$ and $r=2$ with a common vertex.
By \Cref{lem:probe}(c), $\kappa_u\le W^\ast$.
If $2\kappa_{\min}\le W^\ast$, then $g\le f\le2\kappa_{\min}\le W^\ast$ at a source attaining $\kappa_{\min}$.
Otherwise $\lfloor W^\ast/2\rfloor<\kappa_{\min}\le\kappa_u$.
By the critical-edge lemma of \RVW{}~\cite[Lemma~1]{roditty2011minimum}, $C^\ast$ has an edge $\{a,b\}$ such that the two arcs of $C^\ast-\{a,b\}$ from $u$ to $a$ and from $b$ to $u$ both weigh at most $\lfloor W^\ast/2\rfloor$.
Every edge of the two arcs, oriented away from $u$, has priority below $\kappa_u$, so by \Cref{lem:probe}(e) and (f) all of them are tree edges, and $a$ and $b$ are settled with their distances.
If an extraction of $\{a,b\}$ had happened before the stop, $C^\ast$ would lie in the tree.
If the stop is an extraction of $\{a,b\}$, then $f(u)\le W^\ast$.
Otherwise $\{a,b\}$ is not a tree edge, and $F(u)\le d(a)+w(a,b)+d(b)\le W^\ast$.
So $\min g=W^\ast$.

Case 2: $r=2$ and the two outside edges $e_1=\{u,v\}$ and $e_2=\{x,y\}$ are vertex-disjoint; write $C^\ast=u\,e_1\,v\,P_1\,x\,e_2\,y\,P_2\,u$ with $P_1,P_2$ in $H$.
If $2\kappa_{\min}\le W^\ast$, then $\min g=W^\ast$ as before.
Otherwise put $t=\kappa_{\min}-1\ge(W^\ast-1)/2$; in every probe, each vertex at distance at most $t$ from the source is settled with its distance.
For the source $u$ the missing edge is $e_2$, with $\mathrm{dist}(u,x)\le w(e_1)+w(P_1)$ and $\mathrm{dist}(u,y)\le w(P_2)$; similarly for $v$, $x$ and $y$, and in each case the two bounds and the weight of the missing edge sum to $W^\ast$.
So if both bounds of some source are at most $t$, its $F$ value is at most $W^\ast$.
If this fails for all four sources and $w(P_1),w(P_2)\le t$, then the failures at $u$ and $x$ give $W^\ast\ge2t+2>W^\ast$; hence $\max\{w(P_1),w(P_2)\}\ge t+1$.
Then $W^\ast\ge2W+1+\kappa_{\min}$ and $W^\ast\ge4W+3$, while the output is at most $\min\{2\kappa_{\min},2kW\}$.
With $\xi=\kappa_{\min}$, the ratio is at most $\min\{2\xi,2kW\}/(2W+\xi+1)<2k/(k+2)\le2k/3$, since $\min\{2\xi,2kW\}/(2W+\xi)$ is largest at $\xi=kW$.

Case 3: $r\ge3$, so $W^\ast\ge3W$ and $B_0\le2kW\le\frac{2k}3W^\ast$.

If $H$ contains every edge, every minimum cycle is in Case 1.
If no cycle is found, $G$ is a forest: otherwise either $W<\infty$ and $Z_0$ exists, or $H$ contains every edge and a vertex $u$ of a cycle has $f(u)<\infty$.

\emph{Time.}
Step~(1) takes time $\Ot(n\sqrt T)=\Ot(n^{3/2+1/(2k)})$, and steps (2) and (3) take $\Ot(T)$.
One coherent evaluation of $g(s)$ writes the row of $s$ into a register with $n$ oracle calls at classical indices, runs the probe reversibly for exactly $2n-1$ iterations with a halting flag, on arrays of $O(n)$ words (labels, parents, settled flags, pointers, one flag per vertex for its edge to $s$, and a binary heap), each iteration costing $O(\log n)$ heap operations of $O(1)$ random access gates on $O(\log(nM))$-bit words; the list of $z\ne s$ is the merge of its sorted list in $H$ with the single edge $\{z,s\}$.
With Bennett's history tape~\cite{bennett1973logical} this uses $O(n\log n\log(nM))$ gates and qubits.
Then $F(s)$ is computed by fixed-length minimum finding over the $n^2$ ordered pairs, with $O(1)$ random access reads and one query per pair, amplified to error $n^{-3}$: $O(n\log n)$ queries and $O(n\log n\log(nM))$ gates.
Finally everything is uncomputed.
The probe is deterministic once the tie rule is fixed, including the position of the edge $\{z,s\}$ among edges of equal weight, so the value of $g(s)$ is a fixed function of $s$, and the outer minimum finding with a bounded-error subroutine (\Cref{lem:nested-min}) costs $O(\sqrt n\log n)$ evaluations, that is, $O(n^{3/2}\log^2n)$ queries and $O(n^{3/2}\log^2n\log(nM))$ gates.
Step~(5) costs $O(n\log n)$ queries and time $O(n\log n\log(nM))$.
\end{proof}

Random access gates are used only in step~(4), for the writable arrays of the coherent probe; without them each access would cost $\Theta(n)$ gates.

\begin{restatable}{proposition}{propresidual}
\label{prop:residual}
For $k=2$ the algorithm of \Cref{thm:time} outputs a minimum weight cycle unless every minimum weight cycle has exactly three edges outside $H$, these three edges are pairwise vertex-disjoint, and $3W+3\le W^\ast\le4W-1$.
\end{restatable}

\begin{proof}
For $k=2$, \Cref{lem:moore-constructive} gives $B_0\le4W$, and $B_0\ge W^\ast$.
Fix a minimum cycle $C^\ast$ with $r$ edges outside $H$.
If $r\le1$, or $r=2$ with a common vertex, the output is exact by Case~1.
If $r=2$ with disjoint edges, Case~2 gives an exact output or $W^\ast\ge4W+3>B_0\ge W^\ast$, which is impossible.
If $r\ge4$, then $W^\ast\ge4W\ge B_0$, so $B_0=W^\ast$.
If $r=3$ and some vertex $u$ meets two of the outside edges, the third edge $\{x,y\}$ avoids $u$, and $C^\ast$ minus it lies in $G_u$ as two arcs from $u$ to $x$ and from $u$ to $y$, each of weight at least $W$.
If $2\kappa_{\min}\le W^\ast$ the output is exact; otherwise, with $t=\kappa_{\min}-1$, if both arcs weigh at most $t$, then $x$ and $y$ are settled and $F(u)\le W^\ast$, and if one arc weighs at least $t+1\ge(W^\ast+1)/2$, the rest of the cycle weighs between $2W$ and $(W^\ast-1)/2$, so $W^\ast\ge4W+1>B_0$, which is impossible.
If $r=3$ and the three outside edges are pairwise disjoint, the three paths between them in $H$ are non-empty, so $W^\ast\ge3W+3$, and $W^\ast\ge4W$ would force $B_0=W^\ast$.
\end{proof}

In the remaining case every connecting path weighs less than $W$ in total and every outside edge lies in $[W,2W)$, and the residual task is to minimise $w(e_1)+w(e_2)+w(e_3)+d_H(v_1,u_2)+d_H(v_2,u_3)+d_H(v_3,u_1)$ over triples of pairwise disjoint edges outside $H$, which is the predicate $P_{3,t}$ of \Cref{thm:exact}.

\begin{restatable}{proposition}{proplisttime}
\label{prop:list-time}
Suppose that the input is given by adjacency lists that can be accessed at the $i$-th lightest edge of a vertex, with its weight.
Then a minimum weight cycle can be found with bounded error in time $O(n^{3/2}\log^2n\log(nM))$ with quantum random access gates.
With ordinary adjacency lists and $m$ edges, the time is $O((m+n^{3/2})\log^2n\log(nM))$.
\end{restatable}

The access model of the first statement is stronger than the ``next sorted edge'' oracle of Kadria et al.~\cite[Section~5]{kadria2023girth}, whose lower bound concerns deterministic classical algorithms.
Without random access gates, learning $H$ and running the classical $4$-approximation of Kadria et al.~\cite[Theorem~1.2]{kadria2022tradeoffs} on it gives a $2k$-approximation in time $\Ot(n^{3/2+1/(2k)})$ (\Cref{rem:noqram}); this is likely folklore, and we could not improve the factor $2k$ without random access memory.
We found no earlier quantum time bound for exact or approximate weighted girth.

\begin{proof}
Run step~(4) of the algorithm of \Cref{thm:time} with $H=E$, so $G_s=G$ for every $s$ and every minimum cycle is in Case~1; no learning step and no Moore cycle are needed.
In the first model each event of the probe reads the next lightest edge of a settled vertex with one query.
The function $F(s)$ is a minimum over the pairs $(y,i)$ with $i\le\deg(y)$, indexed by $[n]\times[n]$ with invalid pairs at $\infty$, each read with one query and $O(1)$ random access reads, so it costs $O(n)$ minimum-finding iterations.
The time is then as in \Cref{thm:time} without the row of $s$.
With ordinary lists, read the $m$ edges with $n+m$ queries, sort the lists in time $O(m\log n)$, load them into quantum memory, and run the first algorithm with random access reads in place of queries.
\end{proof}

\begin{remark}
\label{rem:noqram}
Without random access gates, learn $H$ by \Cref{fact:learn-noqram}, find $Z_0$ by \Cref{lem:moore-constructive}, and run the classical algorithm of Kadria et al.~\cite[Theorem~1.2]{kadria2022tradeoffs}, which for integer weights in $[M]$ and every integer $k'\ge2$ finds a cycle of weight at most $2k'$ times the minimum in time $O((n^{1+1/k'}\log n+m)\log(nM))$, with $k'=2$ on $(V,H)$.
Output the lighter of $Z_0$ and its cycle, and report a forest if there is neither; their algorithm assumes that a cycle exists, so its output must be checked.
If a minimum cycle lies in $H$, the second cycle weighs at most $4W^\ast$; otherwise $W^\ast\ge W$ and $Z_0$ weighs at most $2kW$.
The result is a $2k$-approximation in time $\Ot(n^{3/2+1/(2k)})$, since $|H|=O(n^{3/2})$.
\end{remark}

%% file: sections/appendix-lower.tex
\section{Proofs of the lower bounds in Section~\ref{sec:approx}}
\label{app:lower}

\subsection{\texorpdfstring{Proof of \Cref{prop:mwt-to-mwc}}{Proof of the triangle-to-cycle reduction}}
\label{sec:proof-mwt-to-mwc}

\begin{proposition}
\label{prop:mwt-to-mwc}
\MWT{} on $n$ vertices costs at most as many quantum queries as undirected \MWC{} on $n$ vertices with weights in $[3M+1,4M]$, and as directed \MWC{} on $3n$ vertices with weights in $[M+1,2M]$.
\end{proposition}

More precisely: (a) let $G^+$ have weights $w+3M$; then $\MWC(G^+)=\MWT(G)+9M$ if $G$ has a triangle, and $\MWC(G^+)\ge12M+4$ otherwise; (b) let $D$ be the digraph on $V\times\{1,2,3\}$ with an arc $(x,i)\to(y,i+1\bmod3)$ of weight $w(x,y)+M$ for all $x\ne y$; then its directed $3$-cycles are the triangles of $G$, of weight at most $6M$, and all its other cycles weigh at least $6M+6$.

\begin{proof}
(a) After the shift, every edge weight lies in $[3M+1,4M]$.
A triangle of $G$ weighs at most $3M$, so it weighs at most $12M$ in $G^+$, and the shift adds exactly $9M$ to it.
A cycle with $\ell\ge4$ edges weighs at least $4(3M+1)=12M+4$ in $G^+$.
So if $G$ has a triangle, the minimum cycle of $G^+$ is a triangle, and $\MWC(G^+)=\MWT(G)+9M$.
If $G$ has no triangle, every cycle of $G^+$ has at least four edges, and $\MWC(G^+)\ge12M+4$.
For weights in $[-M,M]$, adding $8M$ moves the weights into $[7M,9M]$, so triangles weigh at most $27M$ and longer cycles at least $28M$.

(b) Every arc of $D$ goes from layer $i$ to layer $i+1\bmod 3$, so every directed cycle has a length divisible by three.
A directed cycle of length three has the form $(x,1)\to(y,2)\to(z,3)\to(x,1)$ with $x\ne y$, $y\ne z$ and $z\ne x$, so it is a triangle of $G$, and every triangle of $G$ arises in this way.
Its weight is $w(x,y)+w(y,z)+w(z,x)+3M\le6M$.
Every other directed cycle has at least six arcs of weight at least $M+1$ each.
For weights in $[-M,M]$, adding $4M$ moves the weights into $[3M,5M]$, so triangles weigh at most $15M$ and longer cycles at least $18M$.

In both constructions, each weight is one weight of $G$ plus a constant, so each query is answered by one query to $G$.
\end{proof}

\subsection{\texorpdfstring{The directed lower bound in \Cref{cor:mwc-lower}}{The directed lower bound}}
\label{sec:proof-directed-lower}

\cormwclower*

For undirected graphs this is \Cref{lem:ck-forest}, since the girth is $\infty$ exactly on forests and is less than $n$ otherwise; Cade, Montanaro and Belovs cite the same bound for cycle detection~\cite{cade2018cycles}.
Symmetrising the undirected instances creates cycles of length two, so for directed graphs we adapt the adversary, using the relational adversary bound.

\begin{fact}[Relational adversary~{\cite[Theorem~6]{ambainis2002adversary}}, {\cite[Theorem~2]{durr2006quantum}}]
\label{lem:ambainis}
Let $X$ and $Y$ be sets of inputs over a finite alphabet with $f(X)=0$ and $f(Y)=1$, and let $R\subseteq X\times Y$.
Suppose every $x\in X$ is related to at least $m$ inputs of $Y$, and every $y\in Y$ to at least $m'$ inputs of $X$.
For a position $i$, let $\ell_{x,i}$ be the number of $y$ related to $x$ with $x_i\ne y_i$, let $\ell'_{y,i}$ be defined symmetrically, and let $\ell_{\max}$ be the maximum of $\ell_{x,i}\ell'_{y,i}$ over related pairs $(x,y)$ and positions $i$ with $x_i\ne y_i$.
Then $\Q(f)=\Omega(\sqrt{mm'/\ell_{\max}})$.
\end{fact}

\begin{proposition}
\label{thm:directed-acyclicity}
In the adjacency-matrix model, deciding whether a directed $n$-vertex graph with weights in $\{1,\infty\}$ has a directed cycle requires $\Omega(n^{3/2})$ queries.
\end{proposition}

\begin{proof}
Let $X$ be the set of directed Hamiltonian paths $v_1\to\dots\to v_n$.
Let $Y$ be the set of graphs that consist of a directed path on at least two vertices and a disjoint directed cycle of length $b\in(n/3,2n/3)$, which together cover all vertices.
Graphs in $X$ are acyclic, and graphs in $Y$ have a cycle of weight $b<n$.

For $x\in X$ and $1\le i<j\le n-1$ with $j-i\in(n/3,2n/3)$, let $y$ be obtained from $x$ by removing the arcs $v_i\to v_{i+1}$ and $v_j\to v_{j+1}$ and adding the arcs $v_j\to v_{i+1}$ and $v_i\to v_{j+1}$.
Then $y$ is the cycle $v_{i+1}\to\dots\to v_j\to v_{i+1}$ together with the path $v_1\dots v_iv_{j+1}\dots v_n$, so $y\in Y$, and we relate $x$ to $y$.
There are about $n/3$ values of $j-i$, and at least $n/3-1$ values of $i$ for each, so every $x$ has $m\ge n^2/10$ partners for large $n$.

Write $y\in Y$ as a path $u_1\dots u_a$ and a cycle $c_1\dots c_b$.
For every $k\in[a-1]$ and $l\in[b]$, the path $u_1\dots u_kc_{l+1}\dots c_lu_{k+1}\dots u_a$ lies in $X$, and the swap with $i=k$ and $j=k+b$ maps it to $y$.
So every $y$ has $m'\ge(a-1)b\ge n^2/10$ partners for large $n$.

Consider a position $(p,q)$ where related $x$ and $y$ differ.
If $(p,q)$ is an arc of $x$ with $p=v_k$, then $y$ differs there only if $i=k$ or $j=k$, so $\ell_{x,(p,q)}\le2n$.
For the same position, $y$ lacks the arc, which $x$ has as $u_k\to c_{l+1}$ or $c_l\to u_{k+1}$; this fixes $(k,l)$, so $\ell'_{y,(p,q)}\le2$.
If $(p,q)$ is an arc of $y$ that $x$ lacks, then it is added as $v_j\to v_{i+1}$ or $v_i\to v_{j+1}$, and each choice fixes $(i,j)$, so $\ell_{x,(p,q)}\le2$.
For the same position, $(p,q)$ is either the path arc $u_k\to u_{k+1}$ with $l$ free, or the cycle arc $c_l\to c_{l+1}$ with $k$ free, so $\ell'_{y,(p,q)}\le n$.
Hence $\ell_{\max}\le4n$, and \Cref{lem:ambainis} gives $\Omega(\sqrt{(n^2/10)^2/(4n)})=\Omega(n^{3/2})$.
\end{proof}

A graph in $X$ has $\MWC=\infty$ and a graph in $Y$ has $\MWC<n$, so exact directed \MWC{}, the directed girth and ``$\MWC\le n$'' all require $\Omega(n^{3/2})$ queries.
This adapts the undirected adversaries of D{\"u}rr et al.~\cite[Theorem~23]{durr2006quantum} and of Childs and Kothari~\cite[Theorem~3.4]{childs2012minor}.
Beigi and Taghavi prove $\Theta(n^{3/2})$ for the shortest directed cycle through a given vertex~\cite[Proposition~9]{beigi2020decision}, which does not imply the global statement.

%% file: sections/appendix-cycles-barrier.tex
\section{Omitted proofs in Section~\ref{sec:barrier}}
\label{app:barrier}

We keep the notation of \Cref{sec:barrier}: $\ell$ is the cycle length, and $\Lk$ has layers $V_0,\dots,V_{\ell-1}$, its input consisting of the $n^2/\ell$ arcs from each layer to the next. In this appendix only, $N=n/\ell$ denotes the layer size, not the number of slots.

\subsection{Cycles of constant length}
\label{app:constant}

\begin{restatable}[\cite{lee2013triangle}]{proposition}{proptransfer}
\label{prop:transfer}
Let $\ell\ge3$ be a constant and let $D_\ell(n)$ be the complexity of the learning graph for $C_\ell$-detection of~\cite[Theorem~8]{lee2013triangle} or~\cite[Theorem~11]{lee2013constantsize}.
Then $\Q(P^{(\ell)}_t)=O(D_\ell(n))$ for undirected and directed graphs, with a constant independent of $M$ and $t$.
\end{restatable}

\begin{proof}
We recall the model~\cite[Definitions~3--5]{lee2013triangle}.
A non-adaptive learning graph is a rooted directed acyclic graph whose vertices $v$ carry labels $S(v)\subseteq[N]$, with arc weights $w(e)>0$ fixed before the input is seen and arc lengths $\mathrm{len}(u,v)=|S(v)\setminus S(u)|$.
For each positive input $y$ it has a unit flow $p_y$ from the root whose sinks $v$ satisfy that $S(v)$ contains the index set of a 1-certificate for $y$.
Its complexity is $\sqrt{C_0C_1}$ with $C_0=\sum_e\mathrm{len}(e)w(e)$ and $C_1=\max_y\sum_e\mathrm{len}(e)p_y(e)^2/w(e)$.
The input enters only through the choice of flow.

Let $g=P^{(\ell)}_t$, and let $\alpha$ be a 1-certificate of $g$ at an input $z$.
Extending $\alpha$ by $\infty$ on every unfixed slot keeps the input positive, and every light cycle of the extension uses only fixed slots, so $\alpha$ fixes all $\ell$ slots of some light $\ell$-cycle.
Conversely, the $\ell$ entries of a light $\ell$-cycle form a 1-certificate, since every input that agrees on them contains that cycle with the same weight.
So the minimal 1-certificates of $g$ are exactly the edge sets of light $\ell$-cycles, and the predicate is non-induced, as are the learning graphs of~\cite{lee2013constantsize,lee2013triangle}.

Let $\mathcal G$ be the learning graph for Boolean $C_\ell$-detection; in the directed case we take the version of~\cite[Lemma~11]{lee2013triangle} for Theorem~8 and~\cite[Proposition~3.6]{cornelissen2026cycle} for the 2012 bound.
Let $z$ be a positive input of $g$ with a light $\ell$-cycle $H$, and let $y$ be the Boolean graph whose only edges are those of $H$.
Every 1-certificate of $y$ for $C_\ell$-detection contains $E(H)$: if an edge of $H$ were unfixed, setting all unfixed slots to $0$ would leave a proper subgraph of $H$, which contains no $C_\ell$.
So the sinks of $p_y$ contain $E(H)$, which is a 1-certificate of $g$ at $z$, and we set $p_z=p_y$.
The labels, lengths and weights are unchanged, so $C_0$ is unchanged, and $C_1$ is a maximum over a subfamily of the original flows, so it does not grow.
So every minimal 1-certificate graph of $g$ is isomorphic to $C_\ell$, which is the hypothesis of~\cite[Lemma~12]{lee2013triangle}, and the flows above are those of its proof.
Belovs and Lee show that a learning graph of complexity $C$ for $f\colon[m]^N\to\{0,1\}$ gives $\mathrm{Adv}^{\pm}(f)\le C$~\cite[Theorem~9]{belovslee2011}, and $\Q(f)=\Theta(\mathrm{Adv}^{\pm}(f))$~\cite[Theorem~4]{belovslee2011}, so the constant does not depend on the alphabet $\{1,\dots,M\}\cup\{\infty\}$ or on $t$.
Long arcs are subdivided into unit-length arcs at no loss~\cite{belovs2012learning}.
\end{proof}

\paragraph*{The exponents.}
\propexponents*

Theorem~8 of~\cite{lee2013triangle} takes, for a pattern graph on vertices $1,\dots,\ell$, set sizes $r_i=n^{\rho_i}$, average degrees $n^{\delta_{ij}}$ between the classes $A_i$ and $A_j$ for each pattern edge $\{i,j\}$, and a loading schedule that loads the vertices and then the edges one at a time.
We write $\delta_{ij}$ for the degree of the smaller class toward the larger one, and $\deg(i\to j)$ for the degree of $A_i$ toward $A_j$, so that $\deg(i\to j)+\rho_i=\deg(j\to i)+\rho_j$.
In exponent form, the stage costs are as follows, where $G$ is the global factor $\sum_u(1-\rho_u)/2+\sum_{\{i,j\}}(\max\{\rho_i,\rho_j\}-\delta_{ij})/2$ summed over the vertices and edges loaded so far.
\begin{itemize}[leftmargin=*]
  \item The setup costs $\max_{\{i,j\}}(\min\{\rho_i,\rho_j\}+\delta_{ij})$.
  \item Loading vertex $i$ costs $G+\frac12+\max_{j\sim i}\deg(i\to j)$.
  \item Loading edge $\{i,j\}$ costs $G+\max\{\rho_i,\rho_j\}$ if it is dense ($\min\{\rho_i,\rho_j\}+\delta_{ij}\ge\max\{\rho_i,\rho_j\}$) and $G+(\rho_i+\rho_j)/2$ if it is sparse.
\end{itemize}
The complexity is $O(n^{c})$, where $c$ is the maximum stage cost and the constant depends on $\ell$.
The parameters are admissible when $0\le\delta_{ij}\le\max\{\rho_i,\rho_j\}$ and every vertex has a neighbour $j$ with $\deg(i\to j)\ge 0$~\cite[Theorem~8]{lee2013triangle}.

\Cref{tab:lp-params} lists the parameters that give \Cref{prop:exponents}.
We ported the authors' linear program to SciPy and reproduced the exponent $9/7$ for the triangle as a sanity check.
We then searched all $272$ loading schedules for $C_4$ and all $7936$ for $C_5$, with vertex $1$ first by symmetry, and all $86{,}400$ vertices-first schedules for $C_6$.
Our program is stricter than the authors' version in three ways: every non-final edge has both side degrees at least $1$ and is dense, the final edge is sparse, and the admissibility conditions are checked afterwards.
The optimum therefore lies in a restricted family, and a better exponent from Theorem~8 may exist; such an exponent would only increase $c_\ell$.
A separate evaluator recomputes every stage from the formulas above and confirms the maxima $41/29$, $125/83$ and $329/209$ with admissible parameters.
The final edge in each row is strictly sparse ($\rho_1+\delta_{\ell1}<\rho_\ell$), so it costs $G+(\rho_1+\rho_\ell)/2$; the other stages in which $\delta_{\ell1}$ appears (the setup and the loading of vertices $1$ and $\ell$) do not attain the maximum. The stage costs of every row were re-checked with exact rational arithmetic in the Z3 solver.
\ifarxiv The code (the linear program and the evaluator) is included as ancillary files of this arXiv submission.\else The code (the linear program and the evaluator) will be made available with the final version.\fi

\begin{table}[t]
  \centering
  \caption{Parameters for \cite[Theorem~8]{lee2013triangle} behind \Cref{prop:exponents}. Exponents are in units of $1/D$. The schedule loads the listed vertices in order and then the edges $\{1,2\},\{2,3\},\dots,\{\ell,1\}$ in order.}
  \label{tab:lp-params}
  \small
  \begin{tabular}{@{}cccllc@{}}
    \toprule
    {$\ell$} & $D$ & vertex order & $(\rho_1,\dots,\rho_\ell)$ & $(\delta_{12},\delta_{23},\dots,\delta_{\ell1})$ & exponent \\
    \midrule
    4 & 29  & 1,3,2,4     & (16, 25, 21, 22)                & (25, 20, 15, 5)                 & $41/29$ \\
    5 & 83  & 1,3,4,2,5   & (48, 77, 59, 71, 68)            & (77, 66, 66, 45, 19)            & $125/83$ \\
    6 & 209 & 1,3,5,4,2,6 & (128, 201, 145, 193, 177, 173)  & (201, 184, 184, 152, 124, 44)   & $329/209$ \\
    \bottomrule
  \end{tabular}
\end{table}

\paragraph*{Hand check for $C_5$.}
In units of $1/83$, the stage costs for the $C_5$ row of \Cref{tab:lp-params} are as follows.
The setup costs $\max(48+77,\,59+66,\,59+66,\,68+45,\,48+19)=125$.
Loading vertex $1$ costs $41.5+77=118.5$.
Loading vertex $3$ costs $17.5+41.5+66=125$, loading vertex $4$ costs $29.5+41.5+54=125$, loading vertex $2$ costs $35.5+41.5+48=125$, and loading vertex $5$ costs $38.5+41.5+45=125$.
After all five vertices are loaded, the global factor is $\sum_u(83-\rho_u)/2=46$.
The dense edges $\{1,2\}$, $\{2,3\}$, $\{3,4\}$ and $\{4,5\}$ cost $123$, $123$, $122.5$ and $125$.
The final edge $\{5,1\}$ is sparse ($48+19<68$) and costs $67+(48+68)/2=125$.
The maximum is $125$, so the exponent is $125/83$ and $c_5=41/83$.

\Cref{tab:exponents} compares the savings.
The 2012 values follow from~\cite[Theorem~11]{lee2013constantsize} with $H=C_\ell$ (so $\ell$ vertices, $\ell$ edges and minimum degree $2$), which gives $c'_\ell=\max\{(3\ell+2)/(\ell+1)^2,\,(8\ell-5)/(3\ell^2)\}$; for $\ell\ge 5$ the first term is the larger.

\begin{table}[t]
  \centering
  \caption{Savings $c$ in the query exponent $2-c$ for $C_\ell$-detection by non-adaptive learning graphs, and hence for $P^{(\ell)}_t$ and the minimum weight $\ell$-cycle up to $\log M$ factors. The last column needs $(4\ell)^{\ell+1}\le\binom n2$.}
  \label{tab:exponents}
  \small
  \begin{tabular}{@{}cccc@{}}
    \toprule
    {$\ell$} & $c'_\ell$, \cite[Thm.~11]{lee2013constantsize} & $c_\ell$, best of \cite[Thm.~8]{lee2013triangle} and \cite{lee2013constantsize} & $2/(\ell+1)$, \Cref{prop:explicit-k} \\
    \midrule
    3 & $19/27\approx 0.704$ & $5/7\approx 0.714$~\cite{lee2013triangle} & $0.5$ \\
    4 & $9/16\approx 0.563$ & $17/29\approx 0.586$ & $0.4$ \\
    5 & $17/36\approx 0.472$ & $41/83\approx 0.494$ & $0.333$ \\
    6 & $20/49\approx 0.408$ & $89/209\approx 0.426$ & $0.286$ \\
    general & $\max\{\frac{3\ell+2}{(\ell+1)^2},\frac{8\ell-5}{3\ell^2}\}$ & $\ge\frac{3\ell+2}{(\ell+1)^2}$ & $\frac{2}{\ell+1}$ \\
    \bottomrule
  \end{tabular}
\end{table}

\corkcycle*

\begin{proof}
The predicate $P^{(\ell)}_t$ is monotone in $t$, and the minimum weight of an $\ell$-cycle lies in $\{\ell,\dots,\ell M\}\cup\{\infty\}$.
Binary search takes $\lceil\log_2(\ell M)\rceil+1$ evaluations of \Cref{prop:transfer}.
A majority vote over $O(\log\log(\ell M))$ runs makes each evaluation fail with probability at most $1/(3(\lceil\log_2(\ell M)\rceil+1))$, and a union bound finishes the argument.
For $\Lk$ we run the directed algorithm; the slots outside the layered arcs are $\infty$ by the promise and cost no queries.

To output a minimum cycle, we split the current vertex set into $\ell+1$ parts.
The cycle has $\ell$ vertices, so it meets at most $\ell$ parts, and some union of $\ell$ parts still contains a minimum cycle.
We find such a union with at most $\ell+1$ threshold tests at the known optimal value and recurse on it.
The vertex count shrinks by a factor $\ell/(\ell+1)$ per level, so the costs form a geometric series dominated by the first level.
There are $O(\ell^2\log n)$ tests in total, so amplifying each to error $O(1/(\ell^2\log n))$ costs an extra $O(\log\log n)$ factor.
When $O(\ell)$ vertices remain, we read all their slots.
\end{proof}

\begin{corollary}
\label{cor:short-mwc}
Let $K\ge 3$ be a constant.
With $O(n^{2-c_K}\log(KM)\log\log(KM))$ queries one can output the minimum weight $W$ of a simple cycle with at most $K$ edges.
Always $W\ge W^\ast$, and $W=W^\ast$ whenever some minimum cycle has at most $K$ edges.
\end{corollary}

\begin{proof}
We run \Cref{cor:kcycle} for every $3\le \ell\le K$, each with error $1/(3K)$, and output the minimum; for directed graphs we also compute the minimum weight $2$-cycle with $O(n)$ queries by minimum finding over pairs~\cite{durr2006quantum}.
The minimum over simple cycles with at most $K$ edges is at least $W^\ast$, and it equals $W^\ast$ when some minimum cycle has at most $K$ edges.
For the cost, the term $\ell=K$ dominates.
For $K\le 6$ this is visible from $5/7>17/29>41/83>89/209$.
For general $K$, the 2012 savings $c'_\ell$ decrease in $\ell$, and the Theorem~8 costs are monotone in $\ell$ by~\cite[Lemma~15]{lee2013triangle}, since $C_\ell$ is a vertex contraction of $C_{\ell+1}$.
\end{proof}

\begin{proposition}
\label{prop:explicit-k}
Let $f\colon[q]^N\to\{0,1\}$ be a function whose positive inputs all have a 1-certificate on at most $\ell$ positions, with $\ell\ge 2$ and $(4\ell)^{\ell+1}\le N$.
Then $f$ has a non-adaptive learning graph of complexity at most $3\sqrt e\,N^{\ell/(\ell+1)}+\sqrt e$, and $\Q(f)\le c_0(5N^{\ell/(\ell+1)}+2)$ for an absolute constant $c_0$.
In particular, $P^{(\ell)}_t$ and its variant for cycles with at most $\ell$ edges cost $O(n^{2-2/(\ell+1)})$ queries, with a constant independent of $\ell$, $M$ and $n$, whenever $(4\ell)^{\ell+1}\le\binom n2$.
\end{proposition}

The bound $N^{\ell/(\ell+1)}$ for certificates of size $\ell$ is known~\cite[Section~4.5]{belovslee2011}; we give the explicit constant, which is routine.
With binary search, \MWC{} restricted to graphs whose minimum cycle has at most $K$ edges costs $O(n^{2-2/(K+1)}\log(KM)\log\log(KM))$ queries when $(4K)^{K+1}\le\binom n2$, which allows $K$ up to about $(2-\varepsilon)\log n/\log\log n$.

\begin{proof}
We pad each certificate to exactly $\ell$ positions $A=\{a_1,\dots,a_\ell\}$, which is allowed because a superset of a certificate is a certificate.
Let $s=\lceil N^{\ell/(\ell+1)}\rceil$ and $r=s+\ell$.
The learning graph has $\ell+1$ stages.
Stage $0$ has an arc $\emptyset\to S$ of length $s$ for every $S$ with $|S|=s$.
Stage $j$, for $1\le j\le \ell$, has an arc $S\to S\cup\{x\}$ for every $S$ with $|S|=s+j-1$ and every $x\notin S$.
For an input with certificate $A$, the flow sends $1/\binom{N-\ell}{s}$ to each $S$ with $S\cap A=\emptyset$ and then along $S\cup\{a_1,\dots,a_{j-1}\}\to S\cup\{a_1,\dots,a_j\}$.
Distinct sets $S$ never merge, since $S$ is the label minus $\{a_1,\dots,a_{j-1}\}$, and the sinks $S\cup A$ contain the certificate.

With uniform weights in each stage, the stage complexities~\cite[Definition~5]{lee2013triangle} are
\[
  C^{(0)}=s\sqrt{\binom Ns\Big/\binom{N-\ell}s}
  \quad\text{and}\quad
  C^{(j)}=\sqrt{\binom N{s_j}(N-s_j)\Big/\binom{N-\ell}s},\quad s_j=s+j-1 .
\]
For the first, $\binom Ns/\binom{N-\ell}s=\prod_{i<\ell}(N-i)/(N-s-i)\le(N/(N-r))^\ell$.
For the second, we expand
\[
  \frac{\binom N{s_j}(N-s_j)}{\binom{N-\ell}s}
  =\frac{N!}{(N-\ell)!}\cdot\frac{s!}{s_j!}\cdot\frac{(N-\ell-s)!}{(N-s-j)!}
  \le N^\ell\cdot s^{-(j-1)}\cdot(N-r)^{-(\ell-j)},
\]
since the last factor is the reciprocal of $\ell-j$ factors, each larger than $N-r$.
This is at most $N\,(N/s)^{j-1}(N/(N-r))^{\ell}$.

The hypothesis gives $r\le N/(2\ell)$ and $s\le N/4$, as shown below.
Hence $(N/(N-r))^\ell\le e^{\ell r/(N-r)}\le e^{2/3}\le e$, so $C^{(0)}\le\sqrt e\,s$ and $C^{(j)}\le\sqrt{eN}\,(N/s)^{(j-1)/2}$.
Summing the geometric series with ratio $\sqrt{N/s}\ge 2$ gives
\[
  \sum_{j=1}^\ell C^{(j)}\le\frac{\sqrt{eN}\,(N/s)^{(\ell-1)/2}}{1-\sqrt{s/N}}\le 2\sqrt e\,N^{\ell/(\ell+1)},
\]
using $N/s\le N^{1/(\ell+1)}$.
Rescaling the weights of each stage by a constant makes both the negative and the positive complexity at most $\sum_iC^{(i)}$~\cite{belovs2012learning}, so the learning-graph complexity is at most $\sqrt e\,(N^{\ell/(\ell+1)}+1)+2\sqrt e\,N^{\ell/(\ell+1)}=3\sqrt e\,N^{\ell/(\ell+1)}+\sqrt e$.
By~\cite[Theorems~4 and~9]{belovslee2011}, $\Q(f)\le c_0(3\sqrt e\,N^{\ell/(\ell+1)}+\sqrt e)\le c_0(5N^{\ell/(\ell+1)}+2)$.

It remains to derive the two size bounds.
From $(4\ell)^{\ell+1}\le N$ we get $N^{1/(\ell+1)}\ge 4\ell$, so $N^{\ell/(\ell+1)}\le N/(4\ell)$ and $s\le N/(4\ell)+1\le N/4$.
Also $N\ge(4\ell)^{\ell+1}\ge 4\ell(\ell+1)$, so $\ell+1\le N/(4\ell)$ and $r=s+\ell\le N/(4\ell)+\ell+1\le N/(2\ell)$.

For the application, $P^{(\ell)}_t$ and its variant for at most $\ell$ edges have certificates on at most $\ell$ of the $N=\binom n2$ slots, and $N^{\ell/(\ell+1)}\le n^{2-2/(\ell+1)}$; for directed graphs $N=n(n-1)$.
\end{proof}

\subsection{Proof of Theorem~\ref{thm:lg-barrier}}

\begin{restatable}[Learning-graph barrier]{theorem}{thmlgbarrier}
\label{thm:lg-barrier}
Let $\ell\ge3$, $m=\lfloor(\ell-1)/2\rfloor$, and let $T$ be the largest integer with $2^mT^{m+2}\le n(n-1)\cdots(n-\ell+1)/(2\ell)$.
\begin{enumerate}[label=(\roman*),leftmargin=*,nosep]
\item Every non-adaptive learning graph for the certificate structure of undirected $\ell$-cycles, for unweighted $\ell$-cycle detection, or for $P^{(\ell)}_t$ with $t\ge \ell$, has complexity at least $T/\sqrt2$.
\item For fixed $\ell$, $T=\Theta(n^{2\ell/(\ell+3)})$ for odd $\ell$ and $T=\Theta(n^{2\ell/(\ell+2)})$ for even $\ell$.
\item If $n\ge64$ and $\log_2n\le \ell\le n/2$, then $T=\Omega(n^2)$, so the complexity is $\Omega(n^2)$, with an absolute constant.
\item For the layered structure of $\Lk$, $\BT_\ell$, and $\Lk^{\le t}$ with weights in $[M]\cup\{\infty\}$ and $t\ge \ell M$, the bound is $T'/\sqrt2$ with $T'$ the largest integer with $T'^{\,m+2}\le N^\ell$, and $T'=\Omega(N^2)$ if $N\ge2$ and $\ell\ge\log_2N$.
\end{enumerate}
\end{restatable}

\paragraph*{The dual program.}
A certificate structure $\mathcal{C}$ on $D$ positions is a family of collections $\mathsf{M}\subseteq 2^{[D]}$, each closed under taking supersets~\cite[Def.~1]{belovs2014power}.
A non-adaptive learning graph for $\mathcal{C}$ puts input-independent weights on the arcs $S\to S\cup\{j\}$ of the Boolean lattice and, for every $\mathsf{M}\in\mathcal{C}$, a unit flow from $\emptyset$ whose sinks lie in $\mathsf{M}$~\cite[Def.~9]{belovs2014power}.
Belovs and Rosmanis show that the learning-graph complexity $\mathrm{LG}(\mathcal{C})$ equals the optimum of the program
\begin{align}
&\text{maximise } \Big(\sum_{\mathsf{M}\in\mathcal{C}}\alpha_\emptyset(\mathsf{M})^2\Big)^{1/2} \nonumber\\
&\text{subject to } \sum_{\mathsf{M}\in\mathcal{C}}\big(\alpha_S(\mathsf{M})-\alpha_{S\cup\{j\}}(\mathsf{M})\big)^2\le 1 \text{ for all } S \text{ and } j\notin S, \nonumber\\
&\phantom{\text{subject to }} \alpha_S(\mathsf{M})=0 \text{ whenever } S\in\mathsf{M}
\label{eq:br-dual}
\end{align}
\cite[Definition~9, Eq.~(2)]{belovs2014power}.
We only use that every feasible $\alpha$ lower-bounds $\mathrm{LG}(\mathcal{C})$.
The learning graphs of Lee, Magniez and Santha~\cite{lee2013triangle} fit this model after subdividing arcs that add several positions~\cite[Prop.~5]{belovs2012learning} and merging parallel arcs, which does not increase the complexity because $(p_1+p_2)^2/(w_1+w_2)\le p_1^2/w_1+p_2^2/w_2$.

\paragraph*{Part (i), the structure.}
The positions are the $\binom{n}{2}$ edge slots.
For each $\ell$-cycle $H$ let $\mathsf{M}_H=\{S : S\supseteq E(H)\}$, and let $\mathcal{C}$ be the set of all $\mathsf{M}_H$, so $|\mathcal{C}|=n(n-1)\cdots(n-\ell+1)/(2\ell)$.
Define $\alpha_S(\mathsf{M}_H)=|\mathcal{C}|^{-1/2}\max(T-|S|,0)$ if $S\notin\mathsf{M}_H$, and $\alpha_S(\mathsf{M}_H)=0$ otherwise.
The last constraint of~\eqref{eq:br-dual} holds by definition.
Fix $S$ and $j\notin S$.
If $|S|\ge T$, every term of the sum vanishes.
Otherwise there are two kinds of cycles $H$ with a nonzero term.
\begin{itemize}[leftmargin=*]
  \item If $S\cup\{j\}\notin\mathsf{M}_H$, the term is $\big(|\mathcal{C}|^{-1/2}\big)^2$, and these terms add up to at most $1$.
  \item If $S\notin\mathsf{M}_H$ but $S\cup\{j\}\in\mathsf{M}_H$, then $j\in E(H)$ and the other $\ell-1$ edges of $H$ lie in $S$, and the term is at most $|\mathcal{C}|^{-1}T^2$.
        Such an $H$ is determined by a path $x_0x_1\cdots x_{\ell-1}$ in the graph $S$ between the endpoints of $j$.
        The path is determined by its $m=\lfloor (\ell-1)/2\rfloor$ edges $x_1x_2, x_3x_4,\dots$ taken as ordered pairs, because these fix $x_1,\dots,x_{2m}$ and $x_0,x_{\ell-1}$ are known.
        So there are at most $(2|S|)^m\le (2T)^m$ such cycles, and their terms add up to at most $2^mT^{m+2}/|\mathcal{C}|\le 1$ by the choice of $T$.
\end{itemize}
Every constraint is therefore at most $2$, and $\alpha/\sqrt{2}$ is feasible.
Since $\emptyset\notin\mathsf{M}_H$ for every $H$, its objective is $\big(|\mathcal{C}|\cdot|\mathcal{C}|^{-1}T^2/2\big)^{1/2}=T/\sqrt{2}$.

\paragraph*{Part (i), the concrete problems.}
Let $f$ be unweighted $\ell$-cycle detection, or the predicate ``some $\ell$-cycle has weight at most $t$'' on weights in $\{1,\dots,M\}\cup\{\infty\}$ with $t\ge \ell$.
Take a non-adaptive learning graph for $f$ in the model above.
For an $\ell$-cycle $H$, let $z_H$ be the input whose present edges are exactly $E(H)$, with weight $1$ each in the weighted case.
Then $f(z_H)=1$, so the learning graph has a unit flow for $z_H$ whose sinks contain a $1$-certificate for $z_H$.
Every such certificate contains all of $E(H)$.
Indeed, if it missed an edge $e\in E(H)$, the input that agrees with $z_H$ on the certificate and is absent everywhere else has only edges of $E(H)\setminus\{e\}$, which contain no cycle, so $f=0$ on it.
Hence the flow for $z_H$ ends in $\mathsf{M}_H$, and the flows $\{p_{z_H}\}$ with the same weights form a learning graph for $\mathcal{C}$.
Its complexity is at most that of the original learning graph, because the arc weights are unchanged and the maximum over flows is taken over a subfamily.
So the original learning graph has complexity at least $\mathrm{LG}(\mathcal{C})\ge T/\sqrt{2}$.

\paragraph*{Part (ii).}
For fixed $\ell$ we have $|\mathcal{C}|=\Theta(n^\ell)$, so $T=\Theta(|\mathcal{C}|^{1/(m+2)})=\Theta(n^{\ell/(m+2)})$.
For odd $\ell$, $m+2=(\ell+3)/2$, and for even $\ell$, $m+2=(\ell+2)/2$.

\paragraph*{Part (iii).}
Write $L=\log_2 n\ge 6$ and assume $L\le \ell\le n/2$.
Every factor $n-i$ with $i<\ell$ is at least $n/2$, so $|\mathcal{C}|\ge (n/2)^\ell/(2\ell)$ and $\log_2|\mathcal{C}|\ge \ell L-\ell-\log_2(2\ell)$.
Let $T_0=(|\mathcal{C}|/2^m)^{1/(m+2)}$, so that $T=\lfloor T_0\rfloor$.
The numerator in $\log_2 T_0=(\log_2|\mathcal{C}|-m)/(m+2)$ is at least $A=\ell L-\ell-m-\log_2(2\ell)$, and $A>0$ because $\ell L\ge 6\ell$.
With $m+2\le (\ell+3)/2$ and $m\le (\ell-1)/2$ this gives
\[
\log_2 T_0\ \ge\ \frac{2A}{\ell+3}\ \ge\ \frac{2\ell L-3\ell+1-2\log_2(2\ell)}{\ell+3}\ =\ 2L-\frac{6L+3\ell-1+2\log_2(2\ell)}{\ell+3}.
\]
For $\ell\ge L$ we have $6L/(\ell+3)<6$ and $(3\ell-1)/(\ell+3)<3$, and $2\log_2(2\ell)/(\ell+3)<1$ holds for every $\ell\ge 1$.
So $\log_2 T_0>2L-10$, that is, $T_0>n^2/2^{10}\ge 4$.
Then $T\ge T_0-1\ge T_0/2>n^2/2^{11}$, and part (i) gives complexity at least $n^2/2^{11.5}=\Omega(n^2)$.

\paragraph*{Part (iv).}
The positions are the $\ell N^2$ layered arcs, and $\mathcal{C}'$ has one member $\mathsf{M}_H$ for each of the $N^\ell$ layered $\ell$-cycles $H$.
Use the same $\alpha$ with $T'$ in place of $T$.
If an arc $j$ from $V_i$ to $V_{i+1}$ completes $H$, the other $\ell-1$ arcs of $H$ form a directed path in $S$ from the head of $j$ to its tail.
The $m$ arcs at even positions of that path determine it, and each is one of the $|S|$ arcs of $S$, so there are at most $T'^{\,m}$ such cycles.
The constraint is therefore at most $1+T'^{\,m+2}/N^\ell\le 2$, and the objective is $T'/\sqrt{2}$.
For $\BT_\ell$ and for $\Lk^{\le t}$ with weights in $[M]\cup\{\infty\}$ and $t\ge \ell M$ (the hypothesis of part~(iv)), the argument for the concrete problems applies with $z_H$ the input whose present arcs are exactly $E(H)$, of weight $M$ each.
For the bound, let $T'_0=N^{\ell/(m+2)}$, so $T'=\lfloor T'_0\rfloor$.
Since $\ell/(m+2)\ge 2\ell/(\ell+3)$, we get $\log_2 T'_0\ge 2\log_2 N-6\log_2 N/(\ell+3)>2\log_2 N-6$ whenever $\ell\ge\log_2 N$.
Also $T'_0\ge N^{2\ell/(\ell+3)}\ge N\ge 2$, so $T'\ge T'_0/2>N^2/2^7=\Omega(N^2)$.
\qed

\subsection{Proof of Theorem~\ref{thm:exact-weight}}
\label{app:exact-weight}

\thmexactweight*

The proof has three parts: an explicit form of the lower bound of Belovs and Rosmanis, the layered dual solution of \Cref{thm:lg-barrier}(iv), and three query-local reductions.
A reduction is \emph{query-local} if every entry of the target instance is a constant or a fixed function of one entry of the source instance; then the target problem needs at least as many queries as the source problem.

\paragraph*{Orthogonal arrays.}
Let $\mathcal{C}$ be a certificate structure in which every $\mathsf{M}\in\mathcal{C}$ is the up-set of a set $A_{\mathsf{M}}$ of at most $\ell$ positions, and let $q\ge2|\mathcal{C}|$.
Let $\mathrm{ZS}_{\mathcal{C}}$ be the function on $\mathbb{Z}_q^D$ that is $1$ exactly when $\sum_{j\in A_{\mathsf{M}}}x_j\equiv0\pmod q$ for some $\mathsf{M}\in\mathcal{C}$.
The set of $z\in\mathbb{Z}_q^{A_{\mathsf{M}}}$ with $\sum z\equiv0$ has $q^{|A_{\mathsf{M}}|-1}$ elements and exactly one completion for every choice of all but one coordinate, so it is an orthogonal array of the kind required by Belovs and Rosmanis~\cite[Definition~4 and Theorem~5]{belovs2014power}, who give this sum problem as their example.
Their Theorem~5 assumes $|A_{\mathsf{M}}|=O(1)$, but their proof~\cite[Sections~5.1--5.4]{belovs2014power} uses this assumption only once: to bound $\|\Gamma\circ\Delta_j\|\le2\|\Gamma'\|$ for the adversary matrix $\Gamma$ and every position $j$, they split an auxiliary matrix $\Gamma'$ into $\max_{\mathsf{M}}|A_{\mathsf{M}}|\le \ell$ parts of norm at most $1$ each, so that $\|\Gamma'\|\le \ell$.
The other steps hold for every feasible solution $\alpha$ of~\eqref{eq:br-dual}, not only for an optimal one: the norm of the adversary matrix is at least $A(\alpha)/\sqrt2$, where $A(\alpha)$ is the objective of~\eqref{eq:br-dual}, using $q\ge2|\mathcal{C}|$ to bound the number of negative inputs from below.
This gives an adversary bound of at least $A(\alpha)/(2\sqrt2\,\ell)$, hence $\Q(\mathrm{ZS}_{\mathcal{C}})\ge c\,A(\alpha)/(4\ell)$ for an absolute constant $c>0$.
The explicit factor $\ell$ is printed at the end of the proof of Belovs and Rosmanis and in Rosmanis's thesis~\cite[p.~103]{rosmanis2014thesis}.

\paragraph*{The layered structure.}
Let $\ell^\ast=2\lfloor \ell/2\rfloor\ge4$, $m^\ast=\ell^\ast/2-1$ and $N=\lfloor n/\ell\rfloor$, and let $\mathcal{C}^L$ be the structure of layered $\ell^\ast$-cycles on parts of size $N$, so $|\mathcal{C}^L|=N^{\ell^\ast}$ and $|A_{\mathsf{M}}|=\ell^\ast$.
The proof of \Cref{thm:lg-barrier}(iv) gives a feasible $\alpha$ with $A(\alpha)=T'/\sqrt2$, where $T'=\lfloor N^{\ell^\ast/(m^\ast+2)}\rfloor$ and $\ell^\ast/(m^\ast+2)=2\ell^\ast/(\ell^\ast+2)=2-2/(\lfloor \ell/2\rfloor+1)$.
With $q=2N^{\ell^\ast}$, the previous paragraph gives $\Q(\mathrm{ZS}_{\mathcal{C}^L})\ge c\,T'/(4\sqrt2\,\ell^\ast)$.

\paragraph*{From residues to integers.}
Identify $\mathbb{Z}_q$ with $\{0,\dots,q-1\}$.
The integer sum of $\ell^\ast$ such values lies in $[0,\ell^\ast(q-1)]$, so it is divisible by $q$ exactly when it equals $jq$ for some $j\in\{0,\dots,\ell^\ast-1\}$.
So $\mathrm{ZS}_{\mathcal{C}^L}$ is the OR of the $\ell^\ast$ problems ``some layered $\ell^\ast$-cycle has total weight exactly $jq$'', with weights in $\{0,\dots,q-1\}$.
Amplifying an algorithm for each of them to error $1/(3\ell^\ast)$ with $O(\log \ell^\ast)$ repetitions shows that one of them, for some explicit $j$, needs $\Q(\mathrm{ZS}_{\mathcal{C}^L})/O(\ell^\ast\log \ell^\ast)$ queries.

\paragraph*{Odd length.}
If $\ell=\ell^\ast+1$, add a part $V_\ell=\{v':v\in V_0\}$ between $V_{\ell^\ast-1}$ and $V_0$.
An arc $(u,v')$ from $V_{\ell^\ast-1}$ gets the old weight of $(u,v)$, an arc $(v',v)$ gets weight $0$, and an arc $(v',z)$ with $z\ne v$ gets weight $t+1$, where $t=jq$ is the target.
A layered $\ell$-cycle through $v'$ and $z$ has the old weight of the corresponding $\ell^\ast$-cycle if $z=v$ and weight at least $t+1$ otherwise, since all weights are non-negative.
Each new weight is a constant or one old weight, and the weights now lie in $\{0,\dots,\max\{q-1,jq+1\}\}$, with $jq+1\le \ell^\ast q$.

\paragraph*{Complete graphs.}
Let $y$ be a layered instance on parts $V_0,\dots,V_{\ell-1}$ with weights in $\{0,\dots,W_0\}$ and target $t\le \ell W_0$.
(a) Directed: give each arc from $V_i$ to $V_{i+1}$ the weight $y+1$ and every other ordered pair the weight $H=t+\ell+1$.
An $\ell$-cycle of weight exactly $t+\ell$ cannot use an arc of weight $H$, because the other $\ell-1$ arcs weigh at least $1$ each; so every arc raises the part index by one modulo $\ell$, the $\ell$ vertices lie in distinct parts, and the cycle is a layered $\ell$-cycle of weight $\sum y+\ell$.
(b) Undirected: give each edge between $V_i$ and $V_{i+1}$ the weight $y+B_i$ with $B_i=(\ell W_0+1)(\ell+1)^i$, and every other pair the weight $t_U+1$ with $t_U=t+\sum_iB_i$.
An $\ell$-cycle of weight exactly $t_U$ uses no pair of the second kind.
If it uses $c_i$ edges between $V_i$ and $V_{i+1}$, then $\sum y-t=\sum_i(1-c_i)B_i$ is a multiple of $\ell W_0+1$ of absolute value at most $\ell W_0$, so it is $0$, and $\sum_ic_i(\ell+1)^i=\sum_i(\ell+1)^i$ with $0\le c_i\le \ell$ forces every $c_i=1$ by the uniqueness of base-$(\ell+1)$ digits.
A closed walk of length $\ell$ that uses every edge of the cycle of parts once is that cycle itself, so the $\ell$ vertices lie in distinct parts and the cycle is a layered $\ell$-cycle of weight $\sum y=t$.
The new weights are at most $(\ell+1)^{\ell+1}(\ell W_0+1)$.
In both cases vertices beyond the $\ell N\le n$ used ones are joined to everything by the blocking weight.
(c) Zero target: the map $w\mapsto \ell w-t'$ multiplies the excess $\sum w-t'$ of every $\ell$-cycle by $\ell$, so ``some $\ell$-cycle has weight exactly $t'$'' becomes ``some $\ell$-cycle has weight exactly $0$'', with weights in $[-\ell W',\ell W']$ when the weights were in $[W']$ and $t'\le \ell W'$.

\paragraph*{Conclusion.}
All reductions are query-local, and for constant $\ell$ they lose constant factors only.
The weights stay $O_\ell(q)=O_\ell(N^{\ell^\ast})=O_\ell(n^{2\lfloor \ell/2\rfloor})$, and $T'=\Theta_\ell(n^{2-2/(\lfloor \ell/2\rfloor+1)})$.
This proves the bound for $\mathrm{EW}_\ell$ with the target produced by (a) or (b), and by (c) for $\mathrm{ZW}_\ell$.
For $\ell=4,5$ the exponent is $4/3$ and for $\ell=6,7$ it is $3/2$.
For odd $\ell$ the subdivision gives a larger exponent than a direct dual solution for $\ell$-cycles, which would give $(2r+1)/(r+2)<2r/(r+1)$ for $\ell=2r+1\ge5$.
\qed

\subsection{Proof of Proposition~\ref{prop:trace-core}}

\begin{restatable}[Trace and Boolean core]{proposition}{proptracecore}
\label{prop:trace-core}
Let $G$ be a digraph without self-loops with weight matrix $W$ and weights in $[M]\cup\{\infty\}$.
(a) $\tau_\ell(W)\ge\MWC(G)$ for every $\ell\ge2$, with equality if some minimum weight cycle has exactly $\ell$ arcs.
(b) $\tau_\ell$ on $n$ vertices reduces to $\Lk$ with $N=n$ at one query per query, and conversely.
(c) $\BT_\ell$ is $\Lk^{\le \ell M}$ restricted to weights in $\{M,\infty\}$, and it is exactly the question ``is the directed girth at most $\ell$'' on $\ell$-layered digraphs.
\end{restatable}

In addition, $\MWC(G)=\min_{2\le j\le n}\tau_j(W)$, and in (b) the layered instance of $\tau_\ell$ has weights in $\{M+1,\dots,2M\}\cup\{\infty\}$, while $\Lk$ with layer size $N$ is $\tau_\ell$ on $\ell N$ vertices.

(a) Let $v_0v_1\cdots v_{\ell-1}v_0$ be a closed walk with $\ell\ge 2$ arcs and finite weight.
If its vertices are distinct, it is a simple cycle.
Otherwise $v_i=v_j$ for some $i<j$, and the walk splits into the closed walks $v_i\cdots v_j$ and $v_0\cdots v_iv_{j+1}\cdots v_0$, each with fewer arcs.
There are no self-loops, so each part has at least two arcs.
By induction, the arc multiset of the walk is a disjoint union of simple cycles $C_1,\dots,C_r$, and since all weights are positive, the walk weighs $\sum_i w(C_i)\ge\min_i w(C_i)\ge\MWC(G)$.
So $\tau_\ell(W)\ge\MWC(G)$, also when either side is $\infty$.
A minimum weight cycle with exactly $\ell$ arcs is itself a closed walk with $\ell$ arcs, which gives equality in that case.
Every simple cycle has between $2$ and $n$ arcs, so $\MWC(G)=\min_{2\le j\le n}\tau_j(W)$.

(b) Let the layered instance have layers $V\times\{i\}$ for $i\in\mathbb{Z}_\ell$, each of size $n$, and give the arc $(u,i)\to(v,i+1)$ the weight $w(u,v)+M\in\{M+1,\dots,2M\}$ if $w(u,v)<\infty$, and $\infty$ otherwise.
An $\ell$-cycle of this instance has the form $(u_0,0)\to(u_1,1)\to\dots\to(u_{\ell-1},\ell-1)\to(u_0,0)$, and it corresponds to the closed walk $u_0u_1\cdots u_{\ell-1}u_0$ of $G$, whose vertices need not be distinct.
This correspondence is a bijection between $\ell$-cycles and closed $\ell$-walks with a marked start, and it adds exactly $\ell M$ to the weight.
Since $w(u,u)=\infty$, no walk uses a self-loop.
So $\Lk=\tau_\ell(W)+\ell M$, and every entry of the layered instance is one entry of $W$ plus a known shift.
Conversely, view an $\Lk$ instance as a digraph on $\ell N$ vertices whose off-layer entries are the known value $\infty$.
Every arc advances the layer index by one modulo $\ell$, so a closed walk with exactly $\ell$ arcs visits every layer once and is a simple $\ell$-cycle, and every $\ell$-cycle is such a walk.
Hence $\tau_\ell=\Lk$ on this digraph, whose weights lie in $\{M,\dots,2M\}\subseteq\{1,\dots,2M\}$.

(c) Map a $\BT_\ell$ instance to an $\Lk$ instance by giving present arcs weight $M$ and absent arcs weight $\infty$.
Each $\ell$-cycle then weighs exactly $\ell M$, so the instance has an $\ell$-cycle if and only if $\Lk\le \ell M$, and each query of the new instance is one query of the old one.
In an $\ell$-layered digraph every closed walk advances the layer index by a multiple of $\ell$, so every cycle has length divisible by $\ell$.
Hence the directed girth is at most $\ell$ if and only if an $\ell$-cycle exists.
Adding $n-\ell N$ isolated vertices and fixing all off-layer entries to ``absent'' embeds this question into directed girth on $n$ vertices at no query cost.
An algorithm for $\Lk$, for $\Lk^{\le \ell M}$, or for ``directed girth at most $\ell$'' with $Q$ queries therefore decides $\BT_\ell$ with $Q$ queries.
\qed

\subsection{Proof of Theorem~\ref{thm:lk-lower}}

\begin{restatable}[Linear lower bounds for $\Lk$]{theorem}{thmlklower}
\label{thm:lk-lower}
Let $\ell\ge3$, $M\ge1$ and $q=\lfloor \ell/3\rfloor$, and restrict the weights to $\{M,M+1\}\cup\{\infty\}$.
(a) The positive-weight adversary bound of $\Lk$ is at least $qN\ge n/5$, so $\Q(\Lk)=\Omega(n)$.
(b) For $t=\ell M+\lfloor(q-1)/2\rfloor$, the positive-weight adversary bound of $\Lk^{\le t}$ is at least $qN/2\ge n/10$, so $\Q(\Lk^{\le t})=\Omega(n)$.
\end{restatable}

\paragraph*{Tools.}
We write $\mathrm{ADV}(f)$ for the positive-weight adversary bound.
It satisfies $\Q_\varepsilon(f)\ge \tfrac{1}{2}\big(1-2\sqrt{\varepsilon(1-\varepsilon)}\big)\,\mathrm{ADV}(f)$ for bounded error $\varepsilon$~\cite[Thm.~1]{hoyer2007negative}.
Ambainis's relational bound~\cite{ambainis2002adversary}, which is a special case of $\mathrm{ADV}$~\cite{spalek2006adversary}, gives $\mathrm{ADV}(f)\ge\sqrt{mm'}$ whenever $X\subseteq f^{-1}(0)$ and $Y\subseteq f^{-1}(1)$ are related so that every $x\in X$ has at least $m$ partners in $Y$, every $y\in Y$ has at least $m'$ partners in $X$, and related inputs differ in exactly one position.
This gives $\mathrm{ADV}(\mathrm{PARITY}_q)\ge q$ (all pairs at Hamming distance one), $\mathrm{ADV}(\mathrm{AND}_m)\ge\sqrt{m}$ ($1^m$ against the $m$ strings with one zero), and, for the threshold function $\mathrm{Th}_{s}$ that tests whether at least $s$ of $q$ bits are $1$, $\mathrm{ADV}(\mathrm{Th}_s)\ge\sqrt{(q-s+1)\,s}$ (weight $s-1$ against weight $s$).
The composition theorem of H{\o}yer, Lee and {\v{S}}palek~\cite[Thm.~12, Cor.~14]{hoyer2007negative} gives $\mathrm{ADV}(f\circ(g_1,\dots,g_q))\ge a\cdot\mathrm{ADV}(f)$ whenever the $g_i$ act on disjoint inputs and $\mathrm{ADV}(g_i)\ge a$ for all $i$.
Negating the output does not change $\mathrm{ADV}$.

\paragraph*{The instance family.}
Let $q=\lfloor \ell/3\rfloor\ge 1$ and fix a vertex $a_i\in V_i$ for every $i$; layer indices are taken modulo $\ell$.
For each block $b\in\{0,\dots,q-1\}$ the instance has three groups of arcs:
\begin{itemize}[leftmargin=*]
  \item $a_{3b}\to v$ with weight $M$, for every $v\in V_{3b+1}$;
  \item $u\to v$ with unknown weight $x_b(u,v)\in\{M,M+1\}$, for every $(u,v)\in V_{3b+1}\times V_{3b+2}$;
  \item $v\to a_{3b+3}$ with weight $M$, for every $v\in V_{3b+2}$.
\end{itemize}
In addition, $a_i\to a_{i+1}$ has weight $M$ for $3q\le i\le \ell-1$, which is an empty range when $3q=\ell$.
All other entries are $\infty$, and all weights lie in $\{M,\dots,2M\}$ since $M\ge 1$.

\paragraph*{The cycles.}
An $\ell$-cycle $c_0\to c_1\to\dots\to c_{\ell-1}\to c_0$ has $c_i\in V_i$.
For each block $b$, the arc $c_{3b}\to c_{3b+1}$ is finite only if $c_{3b}=a_{3b}$, and the arc $c_{3b+2}\to c_{3b+3}$ is finite only if $c_{3b+3}=a_{3b+3}$.
For $3q\le i\le \ell-1$, the arc $c_i\to c_{i+1}$ is finite only if $c_i=a_i$ and $c_{i+1}=a_{i+1}$.
So the $\ell$-cycles are exactly the choices of $u_b\in V_{3b+1}$ and $v_b\in V_{3b+2}$ for each $b$, and such a cycle weighs $\sum_b\big(2M+x_b(u_b,v_b)\big)+(\ell-3q)M=\ell M+\sum_b\big(x_b(u_b,v_b)-M\big)$.
The choices in different blocks are independent, and the minimum of the bits $x_b(u,v)-M$ over $(u,v)$ is their AND.
Hence $\Lk=\ell M+\sum_b\mathrm{AND}_b$, where $\mathrm{AND}_b$ is the AND of the $N^2$ bits of block $b$.

\paragraph*{Part (a).}
The parity of $\Lk-\ell M$ is $h=\mathrm{PARITY}_q\circ\mathrm{AND}_{N^2}$ on the $qN^2$ unknown bits.
All other entries are constant on the family, so every adversary matrix for $h$ is an adversary matrix for $\Lk$ with the same value, and $\mathrm{ADV}(\Lk)\ge\mathrm{ADV}(h)\ge N\cdot\mathrm{ADV}(\mathrm{PARITY}_q)\ge qN$.
For $\ell\ge 3$ we have $q\ge \ell/5$: this holds for $\ell=3,4,5$ directly and for $\ell\ge 5$ because $(\ell-2)/3\ge \ell/5$.
So $qN\ge \ell N/5=n/5$, and $\Q(\Lk)=\Omega(n)$.

\paragraph*{Part (b).}
Let $s=\lfloor (q-1)/2\rfloor+1$ and $t=\ell M+s-1$.
Then $\Lk\le t$ if and only if $\sum_b\mathrm{AND}_b\le s-1$, so $\Lk^{\le t}$ computes $\neg\mathrm{Th}_s\circ\mathrm{AND}_{N^2}$.
Here $s\ge q/2$ and $q-s+1\ge (q+1)/2$, so $\mathrm{ADV}(\mathrm{Th}_s)\ge\sqrt{q(q+1)/4}\ge q/2$.
Composition gives $\mathrm{ADV}(\Lk^{\le t})\ge qN/2\ge n/10$.
\qed

\subsection{Proof of Theorem~\ref{thm:bt-adv}}
\label{app:bt-adv}

The Boolean core $\BT_\ell$ is monotone, so a restriction of it to a subcube can only compute monotone functions, and the construction above gives only $\mathrm{AND}_q\circ\mathrm{OR}_{N^2}$, with adversary bound $\sqrt qN$.
A promise restriction can compute parity: if every block of three layers acts as a permutation of two lanes, an $\ell$-cycle exists exactly when the permutations compose to the identity.

\begin{restatable}[The positive adversary of $\BT_\ell$]{theorem}{thmbtadv}
\label{thm:bt-adv}
Let $\ell\ge3$ and $N\ge2$, and let $n=\ell N$.
The positive-weight adversary bound of $\BT_\ell$ is at least $\lfloor \ell/3\rfloor\lfloor N/2\rfloor\ge n/15$ and at most $n$.
Hence $\Q(\BT_\ell)=\Omega(n)$, and deciding whether an $n$-vertex digraph has directed girth at most $\ell$ needs $\Omega(n)$ quantum queries, already on $\ell$-layered digraphs.
\end{restatable}

We use the spectral form of the positive-weight adversary bound: $\mathrm{ADV}(f)$ is the maximum of $\|\Gamma\|/\max_i\|\Gamma\circ D_i\|$ over non-negative symmetric matrices $\Gamma\ne0$ supported on pairs $(x,y)$ with $f(x)\ne f(y)$, where $D_i[x,y]=1$ if $x_i\ne y_i$ and $0$ otherwise~\cite{hoyer2007negative}.
It is valid for partial functions, and an adversary matrix for a restriction of $f$ in which all other positions are constant is an adversary matrix for $f$ with the same ratio.

\paragraph*{The hard family.}
Let $d=\lfloor \ell/3\rfloor$ and $w=\lfloor N/2\rfloor$, so $2w\le N$.
The instance consists of $d$ \emph{steps}, and step $j\in\{0,\dots,d-1\}$ uses three layers: two vertices $p_j,q_j$ in layer $3j$, two disjoint sets $X^p_j,X^q_j$ of $w$ vertices in layer $3j+1$, and two disjoint sets $Y^p_j,Y^q_j$ of $w$ vertices in layer $3j+2$.
The variable positions of step $j$ form four blocks of $w\times w$ arc slots,
\[
  B^{11}_j=X^p_j\times Y^p_j,\quad B^{12}_j=X^p_j\times Y^q_j,\quad B^{21}_j=X^q_j\times Y^p_j,\quad B^{22}_j=X^q_j\times Y^q_j .
\]
The arcs from $p_j$ to every vertex of $X^p_j$, from $q_j$ to every vertex of $X^q_j$, from every vertex of $Y^p_j$ to $p_{j+1}$ and from every vertex of $Y^q_j$ to $q_{j+1}$ are present.
If $3d=\ell$, then $p_d=p_0$ and $q_d=q_0$.
If $3d<\ell$, layers $3d,\dots,\ell-1$ carry two chains of present arcs $p_d\to p'\to\dots\to p_0$ and $q_d\to q'\to\dots\to q_0$ with one vertex per layer each.
All other positions are absent.
The promise set $\mathcal D$ consists of the inputs in which, for every $j$, either $B^{11}_j$ and $B^{22}_j$ each contain exactly one present arc and $B^{12}_j,B^{21}_j$ are empty (type $\tau_j=0$), or $B^{12}_j$ and $B^{21}_j$ each contain exactly one present arc and $B^{11}_j,B^{22}_j$ are empty (type $\tau_j=1$).

\paragraph*{Claim 1: on $\mathcal D$, $\BT_\ell=1$ if and only if $\sum_j\tau_j$ is even.}
From $p_j$ the only arcs go to $X^p_j$, from $X^p_j$ only through $B^{11}_j$ to $Y^p_j$ and through $B^{12}_j$ to $Y^q_j$, and from $Y^p_j$ and $Y^q_j$ only to $p_{j+1}$ and $q_{j+1}$.
If $\tau_j=0$, the arc of $B^{11}_j$ starts at a vertex that $p_j$ reaches, so $p_{j+1}$ is reachable from $p_j$ in three arcs and $q_{j+1}$ is not; if $\tau_j=1$ the roles are exchanged, and the same holds for $q_j$.
So the step acts on the lanes $\{p,q\}$ as the identity if $\tau_j=0$ and as the transposition if $\tau_j=1$, and the chains keep the lanes.
Every $\ell$-cycle meets layer $0$ once, and only $p_0$ and $q_0$ have arcs there, so an $\ell$-cycle exists if and only if the composed permutation is the identity, that is, if and only if $\sum_j\tau_j$ is even.

\paragraph*{The adversary matrix.}
Let $X$ and $Y$ be the inputs of $\mathcal D$ with odd and even $\sum_j\tau_j$.
Put $\Gamma[x,y]=1$ if $x\in X$ and $y\in Y$ agree on all steps but one and have different types at that step, and $\Gamma[x,y]=0$ otherwise.

\emph{Claim 2: $\|\Gamma\|=dw^4$.}
Every $x$ has exactly $dw^4$ partners: choose the step, whose type is then forced to change, and the two new arcs, $w^2$ choices each; the same holds for every $y$.
Counting the support gives $|X|=|Y|$, so the all-ones vectors show $\|\Gamma\|\ge dw^4$, and $\|\Gamma\|\le\sqrt{\text{max row sum}\cdot\text{max column sum}}=dw^4$.

\emph{Claim 3: $\|\Gamma\circ D_i\|\le w^3$ for every position $i$.}
Positions outside the blocks are constant on $\mathcal D$, so $\Gamma\circ D_i=0$ there.
Let $i$ be a slot of $B^{ab}_j$.
A pair in the support of $\Gamma\circ D_i$ differs only at step $j$, and the two types use disjoint blocks, so exactly one member has the arc at $i$.
Fix the data of all other steps.
The member with the arc at $i$ has its other step-$j$ arc anywhere in the other block of its type ($w^2$ choices), and the other member has both step-$j$ arcs anywhere in its blocks ($w^4$ choices); the pairs form a complete bipartite graph of norm $\sqrt{w^2\cdot w^4}=w^3$.
For fixed data on the other steps the parity decides which member lies in $X$, and different data give disjoint rows and columns, so $\Gamma\circ D_i$ is a direct sum of blocks of norm $w^3$.

\paragraph*{Conclusion.}
Claims 2 and 3 give $\mathrm{ADV}(\BT_\ell)\ge dw$.
We have $\lfloor \ell/3\rfloor\ge \ell/5$ for $\ell\ge3$ (directly for $\ell\le5$, and from $(\ell-2)/3\ge \ell/5$ for $\ell\ge5$), and $\lfloor N/2\rfloor\ge N/3$ for $N\ge2$, so $dw\ge \ell N/15=n/15$.
By~\cite[Theorem~1]{hoyer2007negative}, $\Q(\BT_\ell)=\Omega(n)$, and \Cref{prop:trace-core}(c) embeds $\BT_\ell$ into directed girth at most $\ell$ on $n$ vertices.
For the upper bound, a positive input contains an $\ell$-cycle, whose $\ell$ arcs form a $1$-certificate, and the input has $\ell N^2$ positions, so the ceiling $\sqrt{\min(C_0,C_1)\cdot \ell N^2}$ of {\v S}palek and Szegedy~\cite[Theorem~3.2]{spalek2006adversary} is at most $\sqrt{\ell\cdot \ell N^2}=n$.
\qed

The construction is the query analogue of a permutation branching program: $\BT_\ell$ is monotone, so its restrictions to subcubes compute only monotone functions, while a promise restriction can compute parity.
Restricting the family in the proof of \Cref{thm:lk-lower} to Boolean inputs gives only $\mathrm{AND}_q\circ\mathrm{OR}_{N^2}$ and the bound $\sqrt q\,N$.

\subsection{Positive-adversary ceilings}

\begin{proposition}[Positive-adversary ceilings]
\label{prop:ceilings}
Let $\mathrm{MM}$ be the positive-weight adversary bound, which equals every other positive-weight method~\cite{spalek2006adversary}.
(a) For every $\ell\ge 3$, $M$ and $t$: $\mathrm{MM}(\Lk)\le 2n$ and $\mathrm{MM}(\Lk^{\le t})\le n$.
(b) For \MWC{} on $n$ vertices, directed or undirected, with any weights: $\mathrm{MM}(\MWC)\le 2n^{3/2}$.
(c) For \MWT{} on $n$ vertices with any weights: $\mathrm{MM}(\MWT)\le 2\sqrt3\,n$.
\end{proposition}

We use the minimax form of the positive-weight adversary bound~\cite[Eq.~(3.6), Thm.~3.1]{spalek2006adversary}: for $f:S\to H$ with $S\subseteq G^D$,
\[
\mathrm{MM}(f)=\min_{p}\ \max_{x,y:\,f(x)\ne f(y)}\ \Big(\sum_{i:\,x_i\ne y_i}\sqrt{p_x(i)\,p_y(i)}\Big)^{-1},
\]
where $p$ ranges over families of probability distributions $p_x$ on $[D]$.
The next lemma is a one-sided form of the ceiling of Špalek and Szegedy~\cite[Thm.~3.2]{spalek2006adversary}, with the same proof.

\begin{lemma}[One-sided certificate ceiling]
\label{lem:one-sided}
Let $H$ be totally ordered.
Suppose every $x\in S$ with $f(x)\ne\max H$ has a set $I_x$ of at most $c$ positions such that every $y\in S$ with $y|_{I_x}=x|_{I_x}$ satisfies $f(y)\le f(x)$.
Then $\mathrm{MM}(f)\le 2\sqrt{cD}$.
\end{lemma}

\begin{proof}
For $f(x)\ne\max H$, let $p_x$ be half the uniform distribution on $I_x$ plus half the uniform distribution on $[D]$, and for $f(x)=\max H$ let $p_x$ be uniform on $[D]$.
Take $x,y$ with $f(x)\ne f(y)$, and say $f(x)<f(y)$, so $f(x)\ne\max H$.
If $x$ and $y$ agreed on $I_x$, then $f(y)\le f(x)$, which is false.
So some $j\in I_x$ has $x_j\ne y_j$, and $p_x(j)\ge 1/(2c)$ and $p_y(j)\ge 1/(2D)$.
The sum in the definition is therefore at least $1/(2\sqrt{cD})$ for every such pair, which gives $\mathrm{MM}(f)\le 2\sqrt{cD}$.
\end{proof}

\paragraph*{Part (a).}
The input of $\Lk$ has $D=\ell N^2=n^2/\ell$ entries, and its largest output is $\infty$.
For $\Lk(x)<\infty$, let $I_x$ be the $\ell$ arcs of one minimum-weight $\ell$-cycle of $x$.
Every $y$ that agrees with $x$ on $I_x$ contains that cycle with the same weight, so $\Lk(y)\le\Lk(x)$.
\Cref{lem:one-sided} with $c=\ell$ gives $\mathrm{MM}(\Lk)\le 2\sqrt{\ell\cdot n^2/\ell}=2n$.
For the Boolean function $\Lk^{\le t}$, the $\ell$ arcs of a light cycle form a $1$-certificate, so $\min(C_0,C_1)\le \ell$.
The ceiling $\mathrm{MM}\le\sqrt{\min(C_0,C_1)\cdot D}$ for Boolean functions~\cite[Thm.~3.2]{spalek2006adversary} gives $\mathrm{MM}(\Lk^{\le t})\le n$.

\paragraph*{Part (b).}
The input of $\MWC$ has at most $n^2$ entries, and its largest output is $\infty$ (no cycle).
For $\MWC(x)<\infty$, let $I_x$ be the at most $n$ entries of one minimum weight cycle.
Every $y$ that agrees with $x$ on $I_x$ contains that cycle, so $\MWC(y)\le\MWC(x)$.
\Cref{lem:one-sided} gives $\mathrm{MM}(\MWC)\le 2\sqrt{n\cdot n^2}=2n^{3/2}$.

\paragraph*{Part (c).}
For $\MWT(x)<\infty$, let $I_x$ be the three entries of one minimum weight triangle; every $y$ that agrees with $x$ on $I_x$ has $\MWT(y)\le\MWT(x)$, and \Cref{lem:one-sided} with $c=3$ and $D\le n^2$ gives $2\sqrt3\,n$.
\qed

\subsection{Proof of Corollary~\ref{cor:girth-cgz}}
\label{app:girth-cgz}

\corgirthcgz*

\begin{proof}
Cornelissen, Gilani and Zhou prove that every algorithm that finds a triangle with probability at least $2/3$ in an undirected $N$-vertex graph, given by its adjacency matrix, makes $\Omega(N^{13/12})$ queries~\cite[Theorem~1.1]{cornelissen2026triangle}.
Detection has the same complexity up to a constant factor by the search-to-decision reduction of Cornelissen, Gilani and Patro~\cite[Lemma~3.4]{cornelissen2026cycle}, which CGZ use for this purpose; the elementary reduction that repeatedly removes a quarter of the vertices~\cite[Section~1.2]{cornelissen2026triangle} gives the same bound up to a factor $O(\log N\log\log N)$.
We use the bound as stated and did not check its proof.

Let $H$ be an undirected graph on a vertex set $U$ of size $N$, without loops.
Take $\ell$ copies $V_0,\dots,V_{\ell-1}$ of $U$ and write $u^{(a)}$ for the copy of $u$ in $V_a$.
For $(a,b)\in\{(0,1),(1,2),(\ell-1,0)\}$ the arc $u^{(a)}\to v^{(b)}$ is present if and only if $uv\in E(H)$; for $2\le a\le \ell-2$ the arc $u^{(a)}\to v^{(a+1)}$ is present if and only if $u=v$.
An $\ell$-cycle meets every layer once, so it has the form $u^{(0)}\to v^{(1)}\to w^{(2)}\to w^{(3)}\to\dots\to w^{(\ell-1)}\to u^{(0)}$ with $uv,vw,wu\in E(H)$; since $H$ has no loops, $u,v,w$ are distinct and form a triangle.
Conversely, every triangle $\{u,v,w\}$ gives such a cycle.
Each arc of the first kind is one entry of the adjacency matrix of $H$, and the others are constants, so an algorithm for $\BT_\ell$ on layers of size $N$ detects triangles with the same number of queries.

For $\Lk$ and $\Lk^{\le \ell M}$, give the present arcs weight $M$, the absent arcs between the three $H$-layers weight $M+1$, and every other entry weight $\infty$.
Every $\ell$-cycle uses the identity arcs, so it has the form above with $u,v,w$ arbitrary and weighs $\ell M$ plus the number of its three $H$-arcs that are absent from $H$ (a loop $u^{(0)}\to u^{(1)}$ is absent, since $H$ has none).
So $\Lk\le \ell M$ if and only if $H$ has a triangle.

For directed girth, let $\ell=\lceil\log_2n\rceil$ and $N=\lfloor n/\ell\rfloor$, so $N=n^{1-o(1)}$.
By \Cref{prop:trace-core}(c), adding $n-\ell N$ isolated vertices turns the instance into a digraph on $n$ vertices whose directed girth is at most $\ell$ if and only if it has an $\ell$-cycle, at no query cost.
The reduction gives $\Omega(N^{13/12})=n^{13/12-o(1)}$.
\end{proof}

The bound beats the linear bounds of \Cref{thm:lk-lower,thm:bt-adv} when $(n/\ell)^{13/12}>n$, that is, for $\ell<n^{1/13}$ up to constant factors.

\subsection{Proof of Proposition~\ref{prop:girth-upper}}
\label{app:girth-upper}

\begin{restatable}[Directed girth below the input size]{proposition}{propgirthupper}
\label{prop:girth-upper}
There are absolute constants $C$ and $n_0$ such that for all $n\ge n_0$ and $2\le \ell\le n$, one can decide with bounded error whether an $n$-vertex digraph, given by its adjacency matrix, has a directed cycle with at most $\ell$ arcs, using at most
\[
  C\big(n^{2-2/(L+1)}+n^2/\sqrt{L+1}\big)=O\Big(n^2\sqrt{\frac{\ln\ln n}{\ln n}}\Big)
\]
quantum queries, where $L=\lfloor\ln n/\ln\ln n\rfloor$.
\end{restatable}

\begin{proof}
Let $L=\lfloor\ln n/\ln\ln n\rfloor$, and let $g$ be the directed girth of the input.
We use three tools.
\Cref{prop:explicit-k} decides whether there is a cycle with at most $L$ arcs with $O((n(n-1))^{L/(L+1)})=O(n^{2-2/(L+1)})$ queries and an absolute constant, provided $(4L)^{L+1}\le n(n-1)$, since every positive input has a $1$-certificate on at most $L$ of the $n(n-1)$ arc slots.
Beigi and Taghavi~\cite[Proposition~9(iv)]{beigi2020decision} compute the length of the shortest directed cycle through a given vertex with $O(n^{3/2})$ queries and bounded error, in the adjacency-matrix model of directed graphs.
H{\o}yer, Mosca and de~Wolf~\cite{hoyer2003search} search $m$ items, each given by a bounded-error procedure, with $O(\sqrt m)$ calls to the procedures.

\emph{Step 1.} Decide with error at most $1/10$ whether there is a cycle with at most $\min\{\ell,L\}$ arcs, and output YES if so.
If $\ell\le L$, output the answer of this step and stop.

\emph{Step 2.} If $\ell>L$, choose a uniformly random set $S$ of $s=\min\{n,\lceil3n/(L+1)\rceil\}$ vertices and search $S$, with error at most $1/10$, for a vertex whose shortest cycle has at most $\ell$ arcs. Output YES if one is found and NO otherwise.

\emph{Correctness.}
If $g\le\min\{\ell,L\}$, Step~1 outputs YES with probability at least $9/10$.
If $L<g\le \ell$, a shortest cycle $C$ has $g\ge L+1$ vertices, and each of them lies on a cycle with $g\le \ell$ arcs.
The set $S$ misses $C$ with probability $\binom{n-g}{s}/\binom ns\le(1-g/n)^s\le e^{-3}$, so the output is NO with probability at most $e^{-3}+1/10<1/3$.
If $g>\ell$, no vertex qualifies and every YES is a false positive of one of the two steps, which has probability at most $1/5$.

\emph{Cost.}
Step~2 costs $O(\sqrt{s}\cdot n^{3/2})=O(n^2/\sqrt{L+1})$.
For Step~1, $L+1\le(\ln n+\ln\ln n)/\ln\ln n$ gives $2\ln n/(L+1)\ge2\ln\ln n-2(\ln\ln n)^2/\ln n$, so $n^{2/(L+1)}\ge(\ln n)^2/e$ once $(\ln\ln n)^2\le\ln n/2$; hence Step~1 costs $O(n^2/\ln^2n)$, which is dominated.
Since $L+1\ge\ln n/\ln\ln n$, the total is $O(n^2\sqrt{\ln\ln n/\ln n})$.

\emph{The side condition.}
With $L\le\ln n/\ln\ln n$ and $4L\le4\ln n$,
\[
  (L+1)\ln(4L)\le\Big(\frac{\ln n}{\ln\ln n}+1\Big)(\ln4+\ln\ln n)=\ln n+\frac{\ln4\cdot\ln n}{\ln\ln n}+\ln4+\ln\ln n ,
\]
and this is at most $2\ln n-\ln2\le\ln(n(n-1))$ whenever $(1-\ln4/\ln\ln n)\ln n\ge\ln8+\ln\ln n$, which holds for $\ln n\ge20$.
\end{proof}

The saving is a factor $\Theta(\sqrt{\log n/\log\log n})$, and the method gives no more: pushing $L$ to the limit of the side condition, about $2\ln n/\ln\ln n$, changes only the constant.
Both components are free of logarithmic factors, unlike the weighted analogue, in which minimum finding over weights costs extra factors.

\subsection{The bounds for directed girth}

\Cref{tab:girth} collects the bounds for directed girth.

\begin{table}[t]
  \centering
  \caption{Bounds for deciding whether the directed girth is at most $\ell$, on $\ell$-layered inputs ($\BT_\ell$, input size $n^2/\ell$) and on general $n$-vertex digraphs. The lower bound marked ${}^\dagger$ depends on~\cite{cornelissen2026triangle}.}
  \label{tab:girth}
  \small
  \begin{tabular}{@{}lll@{}}
    \toprule
    & $\ell$-layered ($\BT_\ell$) & general digraphs \\
    \midrule
    upper bound & $O(n^2/\ell)$ (read the input) & $O(n^2\sqrt{\log\log n/\log n})$, \Cref{prop:girth-upper} \\
    lower bound & $\Omega((n/\ell)^{13/12})^\dagger$, \Cref{cor:girth-cgz} & the same, by padding \\
    lower bound & $\Omega(n)$, \Cref{thm:bt-adv} & the same, by padding \\
    positive-weight adversary & $\Theta(n)$, \Cref{thm:bt-adv} & at least $n/15$ \\
    \bottomrule
  \end{tabular}
\end{table}

\subsection{A conjecture for directed graphs}

We believe that directed girth at length $\log n$ is hard, in the following form.

\begin{conjecture}
\label{conj:layered}
Let $\ell=\lceil\log_2n\rceil$, $N=\lfloor n/\ell\rfloor$ and $M\ge2$.
Then $\Lk$ with layers of size $N$ and weights in $\{M,M+1\}\cup\{\infty\}$ requires $n^{2-o(1)}$ quantum queries.
\end{conjecture}

\begin{corollary}
\label{cor:conj-mwc}
If \Cref{conj:layered} holds, then for every $\delta>0$ no quantum algorithm computes \MWC{} of directed $n$-vertex graphs with weights in $\{M,M+1\}\cup\{\infty\}$ with $O(n^{2-\delta})$ quantum queries.
\end{corollary}

\begin{proof}

Suppose an algorithm $\mathcal{A}$ computes $\MWC$ of directed $n$-vertex graphs with weights in $\{M,M+1\}\cup\{\infty\}$ with $O(n^{2-\delta})$ queries, for some $\delta>0$ and some fixed $M\ge 2$.
Let $\ell=\lceil\log_2 n\rceil$ and $N=\lfloor n/\ell\rfloor$, and take an $\Lk$ instance with weights in $\{M,M+1\}\cup\{\infty\}$.
View it as a digraph on $\ell N\le n$ vertices whose off-layer entries are the known value $\infty$, and add $n-\ell N$ isolated vertices.
Run $\mathcal{A}$ on this digraph, answering each query to a layered arc with one query to the $\Lk$ input and every other query without a query.
Output the value $W$ returned by $\mathcal{A}$ if $W\le \ell(M+1)$, and $\infty$ otherwise.

Every cycle of the digraph has length divisible by $\ell$.
An $\ell$-cycle weighs at most $\ell(M+1)$, and any other cycle has at least $2\ell$ arcs and weighs at least $2\ell M$.
Since $M\ge 2$, $2\ell M-\ell(M+1)=\ell(M-1)>0$.
If an $\ell$-cycle exists, then $\MWC=\Lk\le \ell(M+1)$ and the output is correct.
If none exists, then $\MWC\ge 2\ell M>\ell(M+1)$ or $\MWC=\infty$, and the output $\infty$ is correct.
So $\Q(\Lk)=O(n^{2-\delta})$, which contradicts \Cref{conj:layered}.
\end{proof}

On a layered input, $\ell$-cycles weigh at most $\ell(M+1)$ and longer cycles at least $2\ell M$, so \MWC{} determines $\Lk$, and the reductions run in one direction only.
For $\BT_\ell$, \Cref{prop:trace-core}(c) maps an instance to an $\Lk$ instance with weights in $\{M,\infty\}$, which is allowed in \Cref{conj:layered}.
So $\Q(\Lk)\ge\Q(\BT_\ell)$ for the same $\ell$ and $N$, and the conjecture $\Q(\BT_\ell)=n^{2-o(1)}$ implies \Cref{conj:layered}.
Hence an $O(n^{2-\delta})$-query algorithm for directed girth at most $\lceil\log_2n\rceil$ would refute only that stronger conjecture, and \Cref{prop:girth-upper} refutes neither, since an $o(n^2)$ bound is compatible with $n^{2-o(1)}$.

\subsection{Barriers for the lower-bound methods of 2026: statements}
\label{app:barrier-methods}

Two methods proved superlinear quantum lower bounds for subgraph problems in 2026, and both are natural candidates for $\BT_\ell$ and for weighted problems.
We show that, as far as we can carry them out, neither gives more than \Cref{cor:girth-cgz} for directed girth, and neither gives more than the unweighted bounds for \MWT{} and \MWC{}.
Each statement bounds what a method can certify, not the complexity of a problem, and takes the cited theorems as stated.

\subparagraph*{Certificate search.}
Gilani and Zhou~\cite[Section~3]{gilani2026superlinear} consider a finite set $I$ of coordinates, a known family $\mathcal F$ of $q$-subsets of $I$ (the certificates), and inputs $x\in\{0,1\}^I$ with independent $\mathrm{Bernoulli}(p)$ bits.
An algorithm succeeds if it outputs some $C\in\mathcal F$ with $x_C=1^C$, and $\sigma$ is its success probability averaged over $x$.
For each $C$ one fixes a nonempty, downward-closed \emph{low family} $\mathcal L_C\subseteq2^C$, and puts $\mathcal F(j,S)=\{C\in\mathcal F: S\cap C\in\mathcal L_C,\ (S\cup\{j\})\cap C\notin\mathcal L_C\}$.
Their Theorem~3.1 states that if every low set has at most $d<q$ elements and $|\mathcal F(j,S)|\le\delta\binom{|S|}{i}$ for all $j\in I$ and $S\subseteq I\setminus\{j\}$, then every $t$-query algorithm satisfies
\begin{equation}
\label{eq:gz}
  \sqrt{\frac{\sigma}{|\mathcal F|p^q}}\le\sqrt{\frac{2^q}{|\mathcal F|p^d}}+\sqrt{\frac{2^{2i+2}\binom{q-1}{d}\,\delta}{i!\,|\mathcal F|\,p^{d-i/2}}}\;t^{(i+2)/2}.
\end{equation}
We call the largest $t$ that~\eqref{eq:gz} excludes, for given thresholds, $p$ and $\sigma$, the bound the theorem \emph{certifies}.
For $\BT_\ell$ one restricts the input to subgraphs of a known $\ell$-layered \emph{host} $H$, so $I$ is the arc set of $H$, $\mathcal F$ is the set of all $\ell$-cycles of $H$ and $q=\ell$. A certified bound at success $\sigma\approx1/(2+W)$ then becomes a lower bound for $\BT_\ell$ up to a factor $O(2^\ell\log N\log\log N)$ by a halving search (\Cref{lem:search-decision} below).
Here $W=\sum p_0^{2\ell-|C\cap C'|}$ over ordered pairs of distinct cycles of $H$ that share an arc, with $p_0=|\mathcal F|^{-1/\ell}$, so that a cycle is present with probability at least $1/(2+W)$~\cite[Lemma~2.2]{gilani2026superlinear}.

Gilani and Zhou reach their clique bounds with thresholds that depend only on the shape of $S\cap C$.
For layered hosts the shape of a set of arcs of a cycle is the set of its \emph{positions}, the indices $a$ of the layers $V_a\to V_{a+1}$ it uses, and a \emph{position threshold} is one with $\mathcal L_C=\{A\subseteq C:\mathrm{pos}(A)\in\mathcal L\}$ for a fixed downward-closed family $\mathcal L$ of proper subsets of $\mathbb Z_\ell$.
A pattern $P\notin\mathcal L$ is \emph{minimal high} if all its proper subsets lie in $\mathcal L$.

\begin{restatable}[Position thresholds]{proposition}{propgzposition}
\label{prop:gz-position}
Let $\ell\ge3$ be fixed, $H$ an $\ell$-layered host with $N$ vertices per layer and $\mathcal F$ its set of $\ell$-cycles, and take a position threshold with parameters $d,i,\delta$ that satisfy the hypotheses of~\cite[Theorem~3.1]{gilani2026superlinear}.
Let $\delta_1$ be the largest number of cycles of $H$ that contain $C|_Q$, the arcs of $C$ at the positions in $Q$, over $C\in\mathcal F$ and minimal high patterns $Q$.
Then every bound that~\eqref{eq:gz} certifies, at every $p$ and every $\sigma\le1$, is at most $O_\ell(1)\cdot N^{1+\frac{i+1}{i+2}\log_N\delta_1}$.
In particular, if $\delta_1=N^{o(1)}$, as in every application in~\cite{gilani2026superlinear}, the certified bound is at most $N^{1+o(1)}$.
\end{restatable}

The proof (\Cref{app:gz-position}) counts cycles through rigid segments: a segment of a cycle between two layers can be replaced by any host path between its end vertices, and the result is again a cycle of $H$.
The same splicing property also bounds the number of cycles of a host.

\begin{restatable}[Entropy bound for layered hosts]{proposition}{propentropypair}
\label{prop:entropy-pair}
Let $\ell\ge5$, let $H$ be an $\ell$-layered digraph with $N$ vertices per layer and $\mathcal F$ its set of $\ell$-cycles, and let $D$ be the largest number of cycles of $H$ that contain two given arcs at non-adjacent positions.
Then $|\mathcal F|\le N^3D^{(\ell-3)/(\ell-4)}$.
\end{restatable}

The bound is tight for the complete host, where $|\mathcal F|=N^\ell$ and $D=N^{\ell-4}$.
The proof is an entropy argument: the uniform cycle of $H$ is a Markov chain around the cycle once two layers are fixed, because two host paths between the same end vertices can always be exchanged.
The method is close to the entropy method of Kopparty and Rossman~\cite{kopparty2011homomorphism}, and we did not find the statement.
For instance, with $D=N^{2+o(1)}$ the proposition gives $|\mathcal F|\le N^{5+2/(\ell-4)+o(1)}$, so for $\ell\ge7$ there is no layered analogue of the hosts of Gowers and Janzer~\cite{gowers2021generalizations} with $N^{6-o(1)}$ cycles in which every two vertex-disjoint arcs lie in $N^{2+o(1)}$ cycles; such hosts are the ones on which the matching threshold of~\cite[Proposition~4.7]{gilani2026superlinear} with $h=2$ would give its best exponents for $\BT_\ell$.

Thresholds may also depend on the names of the vertices of $C$, which \Cref{prop:gz-position} does not cover.
A single algorithm bounds all of them at once: since~\eqref{eq:gz} holds for every algorithm, an algorithm that finds a cycle quickly at density $p_0$ caps every certified bound (\Cref{lem:gz-cap}).
For directed girth such an algorithm exists on every host.
It searches the cycles with Montanaro's quantum backtracking~\cite{montanaro2018backtracking}, after splitting them into classes and choosing for each class a layer to start from.

\begin{restatable}[Certificate search is capped for $\BT_\ell$]{theorem}{thmgzcap}
\label{thm:gz-cap}
Let $H$ be an $\ell$-layered host with $N\ge2$ vertices per layer, $\mathcal F$ the set of its $\ell$-cycles and $W$ as above.
Consider~\cite[Theorem~3.1]{gilani2026superlinear} for finding a cycle of $\mathcal F$ in a random subgraph of $H$, with any thresholds, position or name-dependent, and any parameters $d,i,\delta$ that satisfy its hypotheses.
\begin{enumerate}[label=(\alph*),leftmargin=*,nosep]
\item If $\ell=4$ and $|\mathcal F|\ge(72(2+W))^4$, every bound that~\eqref{eq:gz} certifies, at every $p$ and every $\sigma\le\min\{1,|\mathcal F|p^4\}$, is $O((2+W)\,N\log^3N)$.
\item If $\ell\ge3$ is fixed and $|\mathcal F|^{1/\ell}\ge2^{\ell+3}(2+W)(\ell\log_2N)^{2^{\ell+1}}$, every such certified bound is at most $(2+W)\,N(\log N)^{O(2^\ell)}$, with the constant in the $O$ depending only on $\ell$.
\end{enumerate}
In particular, on hosts with $W=O(1)$, \cite[Theorem~3.1]{gilani2026superlinear} certifies at most $N^{1+o(1)}$ for $\BT_\ell$ for every fixed $\ell$.
\end{restatable}

\begin{proof}[Proof sketch]
For $\ell=4$, let $L(x_0,x_2)$ and $R(x_2,x_0)$ count the host paths $x_0\to x_1\to x_2$ and $x_2\to x_3\to x_0$.
We search the cycles with $L\le R$ from layer $0$ and the others from layer $2$.
At density $p_0=|\mathcal F|^{-1/4}$ the expected backtracking tree then has $O(N^2\log N)$ vertices, because the $3$-vertex prefixes of the first class number $\sum L\le\sum\sqrt{LR}\le N\sqrt{|\mathcal F|}$ by the Cauchy--Schwarz inequality.
For general $\ell$ we pass to a weakly uniform subfamily of $\mathcal F$ of nearly full size~\cite[Theorem~5]{alon2007partitioning}, and an entropy lemma (\Cref{lem:interval}) gives one layer from which every prefix family is small.
Montanaro's search~\cite{montanaro2018backtracking} then finds a cycle with $(2+W)^{1/2}N\,\mathrm{polylog}\,N$ queries, and \Cref{lem:gz-cap} turns this algorithm into the cap.
\end{proof}

The method of the proof, splitting the input into parts and choosing a separate plan for each part, is that of the submodular width of Marx~\cite[Section~4]{marx2013tractable}, who uniformizes with the same theorem of Alon, Newman, Shen, Tardos and Vereshchagin, and of PANDA~\cite[Example~6.3 and Section~6.3]{abokhamis2025panda}, where the $4$-cycle query is answered with two plans that cut the cycle along the two diagonals.
Those are worst-case statements about joins. The cost model, in which a prefix with $j$ checked arcs is weighted by $p^{j-1}$, and the entropy lemma for cycles that fits it are ours.
The factor $(\log N)^{O(2^\ell)}$ limits part~(b) to $\ell\le(1-\varepsilon)\log_2\log_2N$, so the question for $\ell\approx\log n$ remains open.

\subparagraph*{Comparison of computations.}
Cornelissen, Gilani and Zhou~\cite{cornelissen2026triangle} prove their triangle bound with a different method: they compare the computation on negative inputs, which are $\mathrm{Bernoulli}(p)$ graphs conditioned to be triangle-free, with that on inputs with one planted triangle, through a linear map $\Upsilon$ and an averaging over vertex stars~\cite[Theorem~4.1 and Section~5]{cornelissen2026triangle}.
The natural extension to $\ell$-cycles replaces their four-input map by the $(\ell+1)$-input map $(T_Tf)^y=\sum_{i\in T}f^{y^{\{i\}}}-(\ell-1)f^{y^\emptyset}$, which is forced by the same two conditions, and keeps their star averaging $F_T=(I+H_T/R)^{-1}$ with one parameter $R>0$.
Their exponent is fixed by a calculation with independent bits~\cite[Section~2.4]{cornelissen2026triangle}, which needs planting to be local. For the set $\mathcal F$ of cycles of a host $H$ the natural form of that condition is
\begin{equation}
\label{eq:planting}
  \frac1{|\mathcal F|}\sum_{T\in\mathcal F}\ \sum_{T'\in\mathcal F\setminus\{T\},\,T'\cap T\neq\emptyset}p^{|T'\setminus T|}\le c_0 .
\end{equation}

\begin{restatable}[Comparison cap for $\ell$-cycles]{proposition}{propcgzcap}
\label{prop:cgz-cap}
Let $\ell\ge3$, let $H$ be an $\ell$-layered host with $N\ge2$ vertices per layer and $\mathcal F\neq\emptyset$ its set of $\ell$-cycles, let $0<p\le1/2$, $R>0$ and $b=\lfloor\log_2|\mathcal F|\rfloor+1$, and suppose~\eqref{eq:planting} holds.
In the independent-bits model, every family of constants $\alpha_e,\beta_e$ for which the error bound~\cite[Equation~(4.1)]{cornelissen2026triangle} holds for the scheme above satisfies
\[
  \max_e\alpha_e+\sum_e\beta_e\ \ge\ \min\Big\{\frac{1}{289\,b^2N^2},\ \frac{1}{C\,b^{5/6}(1+c_0)^{1/6}N^{13/6}}\Big\}
\]
for an absolute constant $C$.
Hence the independent-bits calculation of this scheme shows at most $O(bN+b^{5/12}(1+c_0)^{1/12}N^{13/12})$ quantum queries, which is $N^{13/12+o(1)}$ for $\ell\le\log n$.
\end{restatable}

The obstruction is local: the record term at the tail of the queried arc and the planting constraint for cycles that differ from the planted one in a single vertex both live on three consecutive layers, where the $\ell$-cycle problem looks like triangle finding.
For $\ell=3$ on $K_{N,N,N}$ the cap is attained, since there the scheme is that of~\cite{cornelissen2026triangle}.
For $\ell\ge4$ it is not known to be attained: on the host of \Cref{cor:girth-cgz}, with every host arc random, the planting condition forces $p\le N^{-2/3}$ and the scheme shows only $O(N)$.
The exponent $13/12$ of \Cref{cor:girth-cgz} comes from fixing the identity arcs, which changes the negative distribution and is outside the scheme.
The proposition says nothing about the conditioned distributions of the actual proof, about maps that use inputs $y^U$ with $|U|\ge2$, or about other averaging operators.
Cornelissen, Gilani and Zhou name denser or more structured negative inputs as the way past $13/12$~\cite[Section~1.2]{cornelissen2026triangle}, and the barriers above point the same way for cycles.

\subparagraph*{Weighted inputs.}
To use either method for \MWT{} or \MWC{}, the weights must be built from independent bits, and the certificates must be all-ones sets.
For thresholds ``weight at most $t$'' this forces one encoding up to renaming.
Give each pair $e$ a finite set $\Lambda_e$ of \emph{levels} and bits $y_{e,\iota}$ for $\iota\in\Lambda_e$, and put $w(e)=\min\{\iota\in\Lambda_e:y_{e,\iota}=1\}$, or $\infty$ if there is no such $\iota$.

\begin{restatable}[Level encoding]{lemma}{lemlevel}
\label{lem:level}
(a) The minimal certificates of ``some triangle (cycle) has weight at most $t$'' are exactly the sets $\{(e,\iota_e):e\in Z\}$ with $Z$ a triangle (cycle) and $\sum_e\iota_e\le t$; each has one bit per pair of $Z$.
(b) Under independent bits the weights are independent.
(c) A query to $w(e)$ costs $O(\sqrt{|\Lambda_e|}\log(1/\eta))$ bit queries at error $\eta$, and every procedure that is correct with probability $2/3$ on every value of the block $y_{e,\cdot}$ needs $\Omega(\sqrt{|\Lambda_e|})$ bit queries.
\end{restatable}

So levels multiply the bit-query bound that a method can certify and the cost of simulating a weight query by the same factor, and the two effects cancel.

\begin{restatable}[Levels do not help certificate search]{proposition}{proplevelgz}
\label{prop:level-gz}
For a level-encoded \MWT{} instance on $n$ vertices with at most $L$ levels per pair, searched with its full family of minimal certificates, every bound that~\eqref{eq:gz} certifies is at most $C\,n\sqrt L$ bit queries, for every choice of thresholds and parameters.
With \Cref{lem:level}(c), every lower bound for \MWT{} obtained this way, through a simulation that is correct on every block, is $O(n)$ weight queries.
The same holds for weighted graph collision on $a$ vertices with $O(\sqrt a)$ in place of $O(n)$.
\end{restatable}

\begin{restatable}[Levels do not help the comparison accounting]{proposition}{proplevelcgz}
\label{prop:level-cgz}
Consider the independent-bits accounting of~\cite[Section~2]{cornelissen2026triangle} for a level-encoded \MWT{} instance on $n$ vertices with at most $L$ levels per pair, planted from its full certificate family, with the averaging of~\cite{cornelissen2026triangle} over level-blind vertex stars and its planting condition.
For every $R>0$ the per-query error it allows is at least $c\,n^{-13/6}/L$, and the terms that give this bound are attained.
So the accounting certifies at most $C\,n^{13/12}\sqrt L$ bit queries, that is, $C\,n^{13/12}$ weight queries.
\end{restatable}

Without weights, the bound $n^{13/12}$ for every family of triangles is the remark of Cornelissen, Gilani and Zhou~\cite[Section~1.2]{cornelissen2026triangle} that $K_{n,n,n}$ is the best host.
\Cref{prop:level-cgz} says that weights do not relax it: the level copies of a pair all count as candidates through it, so the planting condition stays as tight.
A gain for \MWT{} needs negatives denser than planting allows, a level-aware averaging operator, or certificates with several bits of one pair, and we found none.

For exact \MWC{} the only certificate structures known to exceed $n^{3/2}$ are large cliques~\cite[Theorem~1.1]{gilani2026superlinear}, which give $\Q(\text{$K_r$-detection})\ge n^{\lambda_r-o(1)}$ with $\lambda_r$ increasing in $r$ and $\lambda_r\to2$.
The upper bounds of \Cref{sec:mwc} leave only a narrow window for a reduction from them.

\begin{restatable}[The clique window]{proposition}{propcliquewindow}
\label{prop:clique-window}
Suppose that, for a fixed $r$, $K_r$ detection on $n$ vertices is solved by $Q_0=n^{\lambda_r-\Omega(1)}$ quantum queries plus one call to an exact undirected \MWC{} algorithm on $O(n)$ vertices with positive integer weights at most $\poly(n)$, each of whose weight queries is answered with $n^{o(1)}$ quantum queries to the $K_r$ input.
Then $r\ge78$ if the reduction is to give a bound above $n^{3/2}$ for \MWC, and $r\le118$ because of the $\Ot(n^{833/528})$ algorithm of \Cref{sec:mwc}.
With weights in $\{1,2\}$, $\{1,2,3\}$ or $\{1,\dots,4\}$ the upper end becomes $101$, $108$ or $113$.
\end{restatable}

The numbers come from the exponents of~\cite[Equation~(53)]{gilani2026superlinear}, computed in exact arithmetic: $\lambda_{78}=10522/7007>3/2>\lambda_{77}$ and $\lambda_{119}=6331/4012>833/528\ge\lambda_{118}=4837/3068$.
The reductions from cliques to cycles that we know of~\cite{lincoln2018tight} start from weighted cliques and use polynomially more vertices, so none of them lands in the window.

\subsection{Certificate search: what Theorem 3.1 of Gilani and Zhou can certify}
\label{app:gz-tools}

We keep the notation of \Cref{app:barrier-methods}: $\mathcal F$ is a nonempty family of $q$-subsets of $I$, $I_{\mathrm{used}}$ is the set of coordinates that lie in some member of $\mathcal F$, the thresholds $(\mathcal L_C)_{C\in\mathcal F}$ and the parameters $d,i,\delta$ satisfy the hypotheses of~\cite[Theorem~3.1]{gilani2026superlinear}, and $\mu_p$ is the product distribution with density $p$.
The success probability of every algorithm is at most the probability that some certificate is present, so only targets $\sigma\le\min\{1,|\mathcal F|p^q\}$ matter.
For such $p$ and $\sigma$, the \emph{certified bound} $t^\ast$ is the supremum of the $t$ for which~\eqref{eq:gz} fails for every $t$-query algorithm with success probability $\sigma$.
For hosts we use $p_0=|\mathcal F|^{-1/q}$ and the overlap sum $W$ of \Cref{app:barrier-methods}; Gilani and Zhou show that under $\mu_{p_0}$ some certificate is present with probability at least $1/(2+W)$~\cite[Lemma~2.2]{gilani2026superlinear}.
All statements in this part and the next three take~\cite[Theorem~3.1 and Lemma~2.2]{gilani2026superlinear} as stated; we did not check their proofs.

\begin{lemma}
\label{lem:gz-cap}
Write $c=2^{2i+2}\binom{q-1}{d}/i!$ and $A_0=(q-d+i/2)/q$.
\begin{enumerate}[label=(\alph*),leftmargin=*,nosep]
\item Every $\mathcal L_C$ contains all subsets of $C$ with at most $i$ elements; hence $i\le d$, and $\delta\ge1/\binom di$.
  If $d=i$, then $\delta$ is at least the largest number of certificates that contain a given set of $i+1$ coordinates.
\item $\delta\ge|\mathcal F|/\binom{|I_{\mathrm{used}}|}{i+1}$.
\item For every $p\in(0,1)$ and every $\sigma\le\min\{1,|\mathcal F|p^q\}$, the certified bound satisfies $(t^\ast)^{i+2}\le|\mathcal F|^{A_0}/(c\delta)$.
\item Let $\mathcal A$ be an algorithm with $t_{\mathcal A}$ queries that, under $\mu_{p_0}$, outputs a present member of $\mathcal F$ with probability $\sigma_{\mathcal A}$.
  If $2^qp_0^{q-d}\le\sigma_{\mathcal A}/4$, then every certified bound, at every $p$ and every $\sigma\le\min\{1,|\mathcal F|p^q\}$, is at most $(4/\sigma_{\mathcal A})^{1/(i+2)}t_{\mathcal A}\le2t_{\mathcal A}/\sqrt{\sigma_{\mathcal A}}$.
\end{enumerate}
\end{lemma}

\begin{proof}
(a) Let $A\in\mathcal L_C$ with $|A|<i$ and $j\in C\setminus A$.
If $A\cup\{j\}\notin\mathcal L_C$, then $C\in\mathcal F(j,A)$, while the hypothesis gives $|\mathcal F(j,A)|\le\delta\binom{|A|}{i}=0$; so $A\cup\{j\}\in\mathcal L_C$, and induction from $\emptyset\in\mathcal L_C$ gives all sets with at most $i$ elements.
Since $|C|=q>d$, the set $C$ is not low, so the low sets of size $i$ exist only if $i\le d$, and they do exist.
For a maximal $A\in\mathcal L_C$ and $j\in C\setminus A$ we have $C\in\mathcal F(j,A)$, so $1\le\delta\binom{|A|}{i}\le\delta\binom di$.
If $d=i$, then $\mathcal L_C$ consists exactly of the subsets with at most $i$ elements, and for $|A|=i$ every certificate that contains $A\cup\{j\}$ lies in $\mathcal F(j,A)$, whose size is at most $\delta\binom ii=\delta$.

(b) Order $I_{\mathrm{used}}$ as $j_1,j_2,\dots$ and let $S_\tau=\{j_1,\dots,j_\tau\}$.
For each $C$ the set $S_\tau\cap C$ is low at $\tau=0$ and equals $C$, which is not low, at the end; since $\mathcal L_C$ is downward closed, there is exactly one $\tau$ with $C\in\mathcal F(j_\tau,S_{\tau-1})$.
Summing the hypothesis over $\tau$ gives $|\mathcal F|\le\delta\sum_{\tau\ge1}\binom{\tau-1}{i}=\delta\binom{|I_{\mathrm{used}}|}{i+1}$.

(c) Multiplying~\eqref{eq:gz} by $\sqrt{|\mathcal F|p^q}$ gives
\begin{equation}
\label{eq:gz-mult}
  \sqrt\sigma\le\sqrt{2^qp^{q-d}}+\sqrt{c\delta\,p^{q-d+i/2}}\;t^{(i+2)/2}.
\end{equation}
If~\eqref{eq:gz-mult} fails at $t$, then $c\delta p^{q-d+i/2}t^{i+2}<\sigma$.
Put $\alpha=q-d+i/2>0$ and $\beta=d-i/2\ge0$ (by (a)), so $\alpha+\beta=q$.
Then $t^{i+2}<\min\{p^{-\alpha},|\mathcal F|p^{\beta}\}/(c\delta)$, and the minimum is at most $|\mathcal F|^{\alpha/q}$, because the first term decreases and the second does not decrease in $p$, and both equal $|\mathcal F|^{\alpha/q}$ at $p=p_0$.

(d) Apply~\eqref{eq:gz-mult} to $\mathcal A$ at $p=p_0$.
Its first term is at most $\sqrt{\sigma_{\mathcal A}}/2$, so $c\delta p_0^{\alpha}t_{\mathcal A}^{i+2}\ge\sigma_{\mathcal A}/4$, that is, $|\mathcal F|^{A_0}/(c\delta)=p_0^{-\alpha}/(c\delta)\le4t_{\mathcal A}^{i+2}/\sigma_{\mathcal A}$.
Now use (c), and $(4/\sigma_{\mathcal A})^{1/(i+2)}\le(4/\sigma_{\mathcal A})^{1/2}$.
\end{proof}

Part~(d) is the principle that a lower-bound method that is sound for a distribution cannot certify more than the complexity of finding a certificate under that distribution; we state it because it applies to every choice of thresholds at once.

The next lemma turns certified bounds into lower bounds for $\BT_\ell$ on a host.

\begin{lemma}
\label{lem:search-decision}
Let $H$ be an $\ell$-layered host with $N\ge2$ vertices per layer and $\mathcal F$ its set of $\ell$-cycles.
If $\BT_\ell$, restricted to subgraphs of $H$, is decided with error $1/3$ by $t'$ queries, then there is an algorithm that outputs a present $\ell$-cycle with probability at least $0.9$ on every subgraph of $H$ that has one, using $O(2^\ell\log N\,(\ell+\log\log N))\,t'+\ell$ queries.
Under $\mu_{p_0}$ its success probability is at least $0.9/(2+W)$.
\end{lemma}

\begin{proof}
Repeat the decision algorithm $O(\ell+\log\log N)$ times to make its error at most $1/(10\cdot2^\ell\lceil\log_2N\rceil)$.
Keep a candidate set in every layer, initially $V_a$.
In each round, split every candidate set into two halves and, for each of the $2^\ell$ choices of one half per layer, run the amplified algorithm on the input in which all arcs outside the chosen halves are set to absent; this is again a subgraph of $H$, so the restriction costs no queries.
Keep a choice on which the algorithm says yes.
After $\lceil\log_2N\rceil$ rounds every candidate set has one vertex, and we query the $\ell$ arcs between them.
If the input has an $\ell$-cycle, some choice keeps one in every round, so by a union bound all runs are correct with probability at least $0.9$ and the output is a present $\ell$-cycle of $H$, hence a member of $\mathcal F$.
The last statement follows from~\cite[Lemma~2.2]{gilani2026superlinear}.
\end{proof}

So a bound $t$ that~\eqref{eq:gz} certifies at success $\sigma=0.9/(2+W)$ and $p=p_0$ gives $\Q(\BT_\ell)\ge(t-\ell)/O(2^\ell\log N\,(\ell+\log\log N))$.
The halving step is the one that Cornelissen, Gilani and Zhou describe for triangles~\cite[Section~1.2]{cornelissen2026triangle}.
It matters that $\mathcal F$ is the set of \emph{all} $\ell$-cycles of $H$: otherwise the decision algorithm could be answering about a cycle outside $\mathcal F$.

\subsection{Proof of Proposition~\ref{prop:gz-position}}
\label{app:gz-position}

\propgzposition*

The proof uses that $\mathcal F$ is closed under splicing: if $C\in\mathcal F$ passes through $u\in V_a$ and $v\in V_b$, replacing its segment from $u$ to $v$ by any host path from $u$ to $v$ through the layers $a,a+1,\dots,b$ gives a closed walk with $\ell$ arcs, which meets each layer once and is therefore an $\ell$-cycle of $H$.
Positions are taken in $\mathbb Z_\ell$, and a pattern is \emph{high} if it is not in $\mathcal L$.
Every set of more than $d$ positions is high, since low sets have at most $d$ elements.

\emph{(A) If $J\subseteq\mathbb Z_\ell$ has at most $\ell-d-1$ elements, then $\mathbb Z_\ell\setminus J$ contains a minimal high pattern.}
It has more than $d$ elements, so it is high, and a smallest high subset of it is minimal high.

\emph{(B) $\delta_1\le\delta\binom di$.}
Let $C\in\mathcal F$, let $Q$ be minimal high, $j^\ast\in Q$, $P=Q\setminus\{j^\ast\}$, $S=C|_P$, and let $j$ be the arc of $C$ at $j^\ast$.
For every cycle $C'\supseteq C|_Q$ we have $S\cap C'=S$, with the low pattern $P$, and $(S\cup\{j\})\cap C'=C|_Q$, with the high pattern $Q$; so $C'\in\mathcal F(j,S)$.
Hence the number of such $C'$ is at most $\delta\binom{|P|}{i}\le\delta\binom di$, since $P$ is low and so $|P|\le d$.

\emph{(C) Let $C\in\mathcal F$ and let $J$ be a set of at most $\ell-d-1$ consecutive positions, running from the vertex $u$ of $C$ to the vertex $v$ of $C$. Then $H$ has at most $\delta_1$ paths from $u$ to $v$ through the layers of $J$.}
Each such path, spliced into $C$, gives a cycle of $H$ that agrees with $C$ outside $J$, hence contains $C|_Q$ for the minimal high pattern $Q\subseteq\mathbb Z_\ell\setminus J$ of (A); distinct paths give distinct cycles, and there are at most $\delta_1$ of them.

\emph{(D) Let $w=\ell-d-1$. If $w\ge1$, then $|\mathcal F|\le(N\delta_1)^u$ with $u=\lceil \ell/w\rceil$. In all cases $|\mathcal F|\le N^\ell$.}
Choose layers $0=a_0<a_1<\dots<a_{u-1}<\ell$ whose cyclic gaps are at most $w$, and map each cycle to its vertices in these layers.
There are at most $N^u$ images.
Fix an image and a cycle $C_0$ with that image; every other cycle with the same image is obtained by replacing each of the $u$ segments of $C_0$ by a host path with the same end vertices, and by (C) each segment has at most $\delta_1$ choices.

\emph{The bound.}
By \Cref{lem:gz-cap}(c), $(t^\ast)^{i+2}\le|\mathcal F|^{A_0}/(c\delta)$ with $A_0=(\ell-d+i/2)/\ell$, and by (B), $c\delta\ge c\,\delta_1/\binom di\ge\delta_1/O_\ell(1)$.
Suppose $w\ge1$ and put $A=uA_0$.
We claim $A\le i+2$.
Indeed $u\le(\ell+w-1)/w$ and $\ell-d+i/2=w+1+i/2\le(w+1)(i+2)/2$, so $A/(i+2)\le(\ell+w-1)(w+1)/(2w\ell)$, and $(\ell+w-1)(w+1)\le2w\ell$ is equivalent to $(w-1)(w+1-\ell)\le0$, which holds for $1\le w\le \ell-1$.
By (D), $(t^\ast)^{i+2}\le O_\ell(1)\,N^A\delta_1^{A-1}$.
If $A\ge1$ this is at most $O_\ell(1)N^{i+2}\delta_1^{i+1}$, and if $A<1$ it is at most $O_\ell(1)N^{i+2}$, since $\delta_1\ge1$.
Taking roots gives $t^\ast\le O_\ell(1)\,N\delta_1^{(i+1)/(i+2)}$.
If $w=0$, that is $d=\ell-1$, then $|\mathcal F|\le N^\ell$ and $A_0=(1+i/2)/\ell$ give $(t^\ast)^{i+2}\le O_\ell(1)N^{1+i/2}$, so $t^\ast\le O_\ell(1)N^{1/2}$.
\qed

The constants $O_\ell(1)$ are $2^{O(\ell)}$, so the proposition says nothing sharp at $\ell=\Theta(\log n)$.
It also does not cover thresholds that depend on vertex names, since (B) needs every $C'\supseteq C|_Q$ to see the same low and high patterns as $C$.

\subsection{Proof of Proposition~\ref{prop:entropy-pair}}
\label{app:entropy-pair}

\propentropypair*

Let $C$ be uniform on $\mathcal F$, with vertices $X_0,\dots,X_{\ell-1}$, $X_a\in V_a$, indices modulo $\ell$.
Entropies are measured in units of $\log N$.

\emph{Markov property.}
For layers $b_1<\dots<b_r$ and vertices $u_j\in V_{b_j}$, the cycles of $H$ through all $u_j$ are exactly the concatenations of a host path from $u_1$ to $u_2$, a host path from $u_2$ to $u_3$, and so on, with every combination allowed, by the splicing property of \Cref{app:gz-position}.
So, conditioned on $(X_{b_1},\dots,X_{b_r})$, the $r$ segments of $C$ between consecutive cut layers are independent, and each depends only on its two end vertices.

For a segment of $g$ arcs from layer $a$ to layer $a+g$, let $I(a,g)$ be the entropy of its interior vertices given $X_a$ and $X_{a+g}$, and let $J(g)$ be the average of $I(a,g)$ over $a$.
By the Markov property and the chain rule, a cut at $r$ layers gives
\[
  \log_N|\mathcal F|=H(X_{b_1},\dots,X_{b_r})+\sum_jI(b_j,b_{j+1}-b_j)\le r+\sum_jI(b_j,b_{j+1}-b_j).
\]
Also $I(a,1)=0$, and $I(a,g)\le I(a+1,g-1)+1$: the interior of the segment is $X_{a+1}$ together with the interior of the segment from $a+1$, and given $X_{a+1}$ and $X_{a+g}$ the latter does not depend on $X_a$.
Averaging over $a$, the same relations hold for $J$.

Put $\varphi=\log_N|\mathcal F|$ and $\lambda=\log_ND$.

(i) Take arcs at non-adjacent positions $a$ and $b$, and let $g_1=b-a-1$ and $g_2=\ell-2-g_1$, both at least $1$.
Given the two arcs, that is, $X_a,X_{a+1},X_b,X_{b+1}$, the Markov property leaves two independent segments, from layer $a+1$ to layer $b$ and from layer $b+1$ to layer $a$, so the conditional entropy of $C$ is $I(a+1,g_1)+I(b+1,g_2)$.
For every value of the two arcs there are at most $D$ cycles, so this is at most $\lambda$.
Averaging over $a$ with $g_1$ fixed gives
\begin{equation}
\label{eq:pair}
  J(g_1)+J(g_2)\le\lambda\qquad\text{whenever }g_1+g_2=\ell-2,\ g_1,g_2\ge1.
\end{equation}
(ii) A cut at two layers at distance $g$ gives $\varphi\le2+J(g)+J(\ell-g)$ for $1\le g\le \ell-1$.
(iii) Let $1\le s\le \ell-3$.
By (ii) with $g=s+2$, $J(s+2)+J(\ell-s-2)\ge\varphi-2$, and by~\eqref{eq:pair} with $g_1=s$, $J(s)+J(\ell-s-2)\le\lambda$.
Subtracting, $J(s+2)-J(s)\ge\varphi-2-\lambda$, and with $J(s+2)\le J(s+1)+1$ we get $J(s+1)-J(s)\ge x:=\varphi-3-\lambda$.
From $J(1)=0$, $J(g)\ge(g-1)x$ for $1\le g\le \ell-2$.
(iv) By~\eqref{eq:pair} once more, $\lambda\ge J(g_1)+J(g_2)\ge(g_1+g_2-2)x=(\ell-4)x$.
So $\varphi-3-\lambda\le\lambda/(\ell-4)$, which is the claim.
\qed

\subsection{Proof of Theorem~\ref{thm:gz-cap}}
\label{app:gz-cap}

\thmgzcap*

The proof builds an algorithm that finds a cycle under $\mu_{p_0}$ and applies \Cref{lem:gz-cap}(d); throughout, $\mathcal F$ is the set of all $\ell$-cycles of $H$.
Write $b=\lceil\log_2N\rceil$, and for a family $\mathcal F'\subseteq\mathcal F$, a layer $a$ and $1\le j\le \ell$, let $P'_j$ be the number of restrictions of members of $\mathcal F'$ to the layers $a,a+1,\dots,a+j$.

\paragraph*{Backtracking.}
Montanaro~\cite[Algorithm~1 and Theorem~2]{montanaro2018backtracking} speeds up the classical backtracking algorithm, which explores the tree of partial assignments to $n_{\mathrm v}$ variables over $\{0,1\}$, guided by a predicate $P$ (true, false or indeterminate on partial assignments) and a heuristic $h$ that chooses the next variable and may depend on the partial assignment.
If the tree has at most $T'$ vertices, his search with a known bound $T'$~\cite[Section~2.1 and Lemma~6]{montanaro2018backtracking} evaluates $P$ and $h$ $O(\sqrt{T'}\,n_{\mathrm v}^{3/2}\log n_{\mathrm v}\log(1/\eta))$ times and finds a vertex at which $P$ is true with probability at least $1-\eta$ if one exists; a final classical check of the returned vertex ensures that it never returns a vertex at which $P$ is not true.

For $\mathcal F'$ and $a$ as above, the variables are the vertices $x_a,x_{a+1},\dots,x_{a+\ell-1}$, each written in $b$ bits and assigned in this order.
On a partial assignment, $P$ is false if some arc with both ends assigned is absent or if no completion of the assigned bits is a restriction of a member of $\mathcal F'$ (the host is known, so this part costs no query), true if all vertices are assigned and all $\ell$ arcs are present, and indeterminate otherwise.
One evaluation costs $O(\ell)$ queries, and the vertices where $P$ is true are exactly the present members of $\mathcal F'$.

\begin{lemma}
\label{lem:tree}
Under $\mu_p$ the expected number of vertices of this tree satisfies
\[
  \mathbb E[T]\le3b\Big(N+\sum_{j=1}^{\ell}P'_jp^{j-1}\Big)+1 .
\]
\end{lemma}

\begin{proof}
Every vertex other than the root is a child of a vertex where $P$ is indeterminate, and such a vertex has two children, so $T=1+2T_{\mathrm{ind}}$, where $T_{\mathrm{ind}}$ counts the indeterminate vertices.
An indeterminate vertex with $m\ge1$ fully assigned vertices and $\iota<b$ bits of the next one is a truncation of the restriction of some member of $\mathcal F'$ to the layers $a,\dots,a+m$, so for each $\iota$ there are at most $P'_m$ of them, and they are indeterminate only if the $m-1$ arcs between assigned vertices are present, which has probability $p^{m-1}$.
For $m=0$ there are at most $N$ such vertices for each $\iota$.
Complete assignments are never indeterminate, so $\mathbb E[T]\le1+2b(N+\sum_{m=1}^{\ell-1}P'_mp^{m-1})$, which is at most the stated bound.
\end{proof}

\paragraph*{Part (a): two classes for $\ell=4$.}
For a $4$-layered host let $L(x_0,x_2)$ be the number of host paths $x_0\to x_1\to x_2$ and $R(x_2,x_0)$ the number of host paths $x_2\to x_3\to x_0$.
The cycles with diagonal $(x_0,x_2)$ are the pairs counted by $L$ and $R$, so $|\mathcal F|=\sum_{\mathcal D}LR$ over the set $\mathcal D$ of pairs with $L,R\ge1$.
Let $\mathcal F_\le$ be the cycles whose diagonal has $L\le R$, and $\mathcal F_>$ the others.

\begin{lemma}
\label{lem:two-class}
Let $p_0=|\mathcal F|^{-1/4}$.
The tree whose root chooses the class, and which then searches $\mathcal F_\le$ from layer $0$ and $\mathcal F_>$ from layer $2$, satisfies $\mathbb E[T]\le24bN^2+3$ under $\mu_{p_0}$, and its true vertices are exactly the present $4$-cycles.
\end{lemma}

\begin{proof}
Take $\mathcal F_\le$ and layer $0$.
A path $(x_0,x_1,x_2)$ extends to a member of $\mathcal F_\le$ if and only if $(x_0,x_2)\in\mathcal D$ has $L\le R$ and $x_0\to x_1\to x_2$ is a host path, because any $x_3$ counted by $R$ closes it, and the class depends on the diagonal only.
So $P'_2=\sum L$ over these diagonals, and since $L\le\sqrt{LR}$ there, the Cauchy--Schwarz inequality over at most $N^2$ diagonals gives
\[
  P'_2\le\sum\sqrt{LR}\le\Big(N^2\sum_{\mathcal D}LR\Big)^{1/2}=N\sqrt{|\mathcal F|}.
\]
Also $P'_1\le N^2$ and $P'_3,P'_4\le|\mathcal F|$.
With $p_0=|\mathcal F|^{-1/4}$ and $|\mathcal F|\le N^4$,
\[
  N+P'_1+P'_2p_0+P'_3p_0^2+P'_4p_0^3\le N+N^2+N|\mathcal F|^{1/4}+|\mathcal F|^{1/2}+|\mathcal F|^{1/4}\le4N^2
\]
for $N\ge2$, so \Cref{lem:tree} gives at most $12bN^2+1$ vertices in expectation.
The class $\mathcal F_>$ from layer $2$ is the same computation with $L$ and $R$ exchanged.
Adding the root gives the bound, and every $4$-cycle lies in exactly one class.
\end{proof}

\begin{proof}[Proof of Theorem~\ref{thm:gz-cap}(a)]
Let $\tau=24bN^2+3$ and $T'=20\tau(2+W)$; both are known from the host.
Let $Z$ be the number of present $4$-cycles.
Since $\Pr[Z>0]\ge1/(2+W)$, Markov's inequality conditioned on $Z>0$ gives $\Pr[T>T'\mid Z>0]\le\mathbb E[T]/(\Pr[Z>0]\,T')\le1/20$.
Run Montanaro's search with the bound $T'$ and $\eta=1/20$ on the tree of \Cref{lem:two-class}, and check the returned vertex.
On the event $\{Z>0,\ T\le T'\}$ it outputs a present cycle with probability at least $19/20$, so its success probability is $\sigma_{\mathcal A}\ge(19/20)^2\Pr[Z>0]\ge0.9/(2+W)$.
The tree has $n_{\mathrm v}=4b+1$ binary variables, the class bit included, and each evaluation costs $O(1)$ queries, so the search uses $t_{\mathcal A}=O(\sqrt{(2+W)N^2\log N}\cdot\log^{3/2}N\log\log N)\subseteq O(\sqrt{2+W}\,N\log^3N)$ queries.
For \Cref{lem:gz-cap}(d) we need $2^4p_0^{4-d}\le\sigma_{\mathcal A}/4$.
Since $d\le3$ and $p_0=|\mathcal F|^{-1/4}\le1/(72(2+W))$, we have $16p_0^{4-d}\le16p_0\le16/(72(2+W))<0.9/(4(2+W))$, because $64<0.9\cdot72$.
So every certified bound is at most $2t_{\mathcal A}/\sqrt{\sigma_{\mathcal A}}=O((2+W)N\log^3N)$.
\end{proof}

\paragraph*{Part (b): an entropy lemma and a uniform subfamily.}
Let $\xi$ be a random variable with values in $\mathcal F$, and for a set $S$ of layers let $h(S)$ be the entropy of the restriction $\xi_S$, in units of $\log N$.
Put $f=\log_N|\mathcal F|$, $f'=h(\mathbb Z_\ell)$ and $c=f/\ell$.
Intervals of layers are cyclic: $[a,b]=\{a,a+1,\dots,b\}$, and $[a,a+j]$ has $j$ arcs.

\begin{lemma}[Cross inequality]
\label{lem:cross}
For layers $a\neq b$, with $I=[a,b]$ and $J=[b,a]$, we have $h(I)+h(J)-h(\{a,b\})\le f$.
\end{lemma}

\begin{proof}
Draw $e=\xi_{\{a,b\}}$, and then $\sigma$ and $\tau$ independently from the conditional laws of $\xi_I$ and $\xi_J$ given $e$.
The two agree on $\{a,b\}$, so their union is a closed walk with $\ell$ arcs in $H$, hence a member of $\mathcal F$, and its entropy, which is the left side times $\log N$, is at most $\log|\mathcal F|$.
\end{proof}

The gluing step is where the structure of host cycles enters: for an arbitrary family of $\ell$-tuples the inequality, and the next lemma, can fail.

\begin{lemma}[Interval lemma]
\label{lem:interval}
There is a layer $a$ such that $h([a,a+j])\le2+c(j-1)+(f-f')$ for every $1\le j\le \ell-1$.
\end{lemma}

\begin{proof}
Let $g(S)=h(S)-c|S|$.
Then $g$ is submodular, $g(\mathbb Z_\ell)=f'-f\le0$, and $g(\{x,y\})\le2-2c$ because each layer has $N$ vertices.
Since $|I|+|J|=\ell+2$, \Cref{lem:cross} gives, for $I=[a,b]$ and $J=[b,a]$,
\begin{equation}
\label{eq:cross-g}
  g(I)+g(J)-g(\{a,b\})\le f-c\ell=0 .
\end{equation}
Fix the anchor layer $0$ and define weights by the chain rule along $0,1,\dots,\ell-1$: $w_0=h(\{0\})-c$ and $w_v=h([0,v])-h([0,v-1])-c$ for $1\le v\le \ell-1$.
For a set $S$ of layers let $W(S)=\sum_{v\in S}w_v$, so $W(\mathbb Z_\ell)=f'-f\le0$.

\emph{Claim A: $W(I)\le g(I)$ for every interval $I=[x,y]$.}
If layer $0$ is not in $[x,y]\setminus\{x\}$, the chain rule along $x,\dots,y$ writes $g(I)$ as $h(\{x\})-c\ge w_x$ plus, for each $v\in(x,y]$, the conditional entropy of $\xi_v$ given $\xi_{[x,v-1]}$ minus $c$; since $[x,v-1]\subseteq[0,v-1]$, each of these terms is at least $w_v$.
Otherwise $I=[x,\ell-1]\cup[0,y]$ with $y<x$; then $g([0,y])=W([0,y])$, and since $[0,y]\subseteq[0,x-1]$, the conditional entropy of $\xi_{[x,\ell-1]}$ given $\xi_{[0,y]}$ is at least that given $\xi_{[0,x-1]}$, which is $\sum_{v\ge x}(w_v+c)$.

\emph{Claim B: $g([a,b])\le g(\{a,b\})+W((a,b))+(f-f')$ for $a\ne b$}, where $(a,b)=[a,b]\setminus\{a,b\}$.
By~\eqref{eq:cross-g} and Claim A for $J=[b,a]$, $g([a,b])\le g(\{a,b\})-W(J)$, and $W(J)=W(\mathbb Z_\ell)-W((a,b))=(f'-f)-W((a,b))$.

\emph{Claim C: there is a layer $s$ with $W([s,s+i])\le0$ for all $0\le i\le \ell-1$.}
Let $S_0=0$ and $S_i=w_0+\dots+w_{i-1}$, so $S_\ell=f'-f\le0$, and let $s$ maximize $S_i$ over $0\le i\le \ell-1$.
If $s+i+1\le \ell-1$, then $W([s,s+i])=S_{s+i+1}-S_s\le0$; if $s+i+1=\ell$, it is $S_\ell-S_s\le S_\ell-S_0\le0$; and if $s+i+1>\ell$, it is $S_\ell-S_s+S_{s+i+1-\ell}\le S_\ell\le0$, since $s+i+1-\ell\le s$.

Take $a=s-1$.
For $j=1$ the bound reads $h([a,a+1])\le2+(f-f')$, which holds since two layers have entropy at most $2$.
For $2\le j\le \ell-1$, $(a,a+j)=[s,s+j-2]$, so $W((a,a+j))\le0$ by Claim C, and Claim B gives $g([a,a+j])\le2-2c+(f-f')$; adding $c(j+1)$ gives the bound.
\end{proof}

At the complete host with the uniform distribution the lemma holds with equality for every layer.
To pass from entropies to counts we use weak uniformity.
A set $S\subseteq V_0\times\dots\times V_{\ell-1}$ is weakly $c'$-uniform if $c'|S|\ge m(A)\max(\bar A|A)$ for every set $A$ of coordinates, where $m(A)$ is the number of projections of $S$ to $A$ and $\max(\bar A|A)$ the largest number of elements of $S$ with a given projection to $A$.
Alon, Newman, Shen, Tardos and Vereshchagin show that if $\xi$ is uniform on a weakly $c'$-uniform $S$, then $\log m(A)-\log c'\le H(\xi_A)\le\log m(A)$ for every $A$~\cite[Lemma~1 and its proof]{alon2007partitioning}, and that with $K=2^\ell-2$ every finite $S$ has a weakly $c'$-uniform subset of size at least $|S|/(\log_2|S|)^K$ with $c'<2^{2K+2}$~\cite[Theorem~5]{alon2007partitioning}.

\begin{lemma}
\label{lem:uniform-layer}
Let $\ell\ge3$, $|\mathcal F|\ge4$ and $K=2^\ell-2$.
There are a family $\mathcal F'\subseteq\mathcal F$ with $|\mathcal F'|\ge|\mathcal F|/(\log_2|\mathcal F|)^K$ and a layer $a$ such that $P'_j\le2^{2K+2}(\log_2|\mathcal F|)^K\,N^2|\mathcal F|^{(j-1)/\ell}$ for $1\le j\le \ell-1$.
\end{lemma}

\begin{proof}
Let $\mathcal F'$ be the weakly uniform subset of~\cite[Theorem~5]{alon2007partitioning} and $\xi$ uniform on it.
\Cref{lem:interval}, applied to $\xi$, gives a layer $a$ with $h([a,a+j])\le2+(f/\ell)(j-1)+(f-f')$, and $N^{f-f'}=|\mathcal F|/|\mathcal F'|\le(\log_2|\mathcal F|)^K$.
The lower bound on entropies for weakly uniform sets gives $P'_j\le2^{2K+2}N^{h([a,a+j])}$.
\end{proof}

\begin{proof}[Proof of Theorem~\ref{thm:gz-cap}(b)]
Take $\mathcal F'$ and $a$ from \Cref{lem:uniform-layer}, and put
\[
\rho=|\mathcal F'|/|\mathcal F|\ge(\log_2|\mathcal F|)^{-K}.
\]
At $p_0$, \Cref{lem:uniform-layer} gives $P'_jp_0^{j-1}\le2^{2K+2}(\log_2|\mathcal F|)^KN^2$ for $j\le \ell-1$, and $P'_\ell p_0^{\ell-1}\le|\mathcal F|^{1/\ell}\le N$, so by \Cref{lem:tree} the backtracking tree for $\mathcal F'$ from layer $a$ has $\mathbb E[T]\le N^2(\log N)^{O(2^\ell)}$, with the implied factor depending only on $\ell$.
Let $Z'$ count the present members of $\mathcal F'$.
Then $\mathbb E[Z']=\rho$ and, splitting ordered pairs into equal, arc-disjoint and arc-sharing ones, $\mathbb E[Z'^2]\le\rho+\rho^2+W$, so by the Cauchy--Schwarz inequality $\Pr[Z'>0]\ge\rho^2/(\rho+\rho^2+W)\ge\rho^2/(2+W)$.
Run the search of part (a) on this tree with $T'=20\,\mathbb E[T](2+W)/\rho^2$, which is known from the host.
It outputs a present member of $\mathcal F'\subseteq\mathcal F$ with probability $\sigma_{\mathcal A}\ge0.9\rho^2/(2+W)$, using $t_{\mathcal A}=O(\ell^{5/2}\sqrt{T'}\log^3N)=\sqrt{2+W}\,N(\log N)^{O(2^\ell)}$ queries, because $1/\rho$, $2^{2K+2}$ and $(\log_2|\mathcal F|)^K\le(\ell\log_2N)^K$ are all $(\log N)^{O(2^\ell)}$ for fixed $\ell$.
Since $\ell-d\ge1$ and $1/\rho^2\le(\ell\log_2N)^{2K}$, the hypothesis gives $2^\ell p_0^{\ell-d}\le2^\ell p_0\le0.9\rho^2/(4(2+W))\le\sigma_{\mathcal A}/4$, and \Cref{lem:gz-cap}(d) gives the cap $2t_{\mathcal A}/\sqrt{\sigma_{\mathcal A}}=(2+W)N(\log N)^{O(2^\ell)}$.
\end{proof}

Since \Cref{lem:interval} uses counts only on the $\ell(\ell-1)$ proper intervals, running the halving procedure of~\cite{alon2007partitioning} over those sets alone improves the loss to $(\log N)^{O(\ell^2)}$; this is still $N^{o(1)}$ only for $\ell=o((\log N/\log\log N)^{1/2})$.
The hypothesis on $|\mathcal F|$ excludes only the sparsest hosts: if $|\mathcal F|$ is polylogarithmic in $N$, querying all arcs of all cycles decides $\BT_\ell$ on $H$ with $\ell|\mathcal F|$ queries, so such hosts carry no superlinear bound anyway.
On hosts with large $W$ the theorem says little; Gilani and Zhou's transfer to detection (\Cref{lem:search-decision}) also loses the factor $2+W$ there.

\subsection{Proof of Proposition~\ref{prop:cgz-cap}}
\label{app:cgz-cap}

\propcgzcap*

\paragraph*{The scheme.}
We recall the independent-bits model of~\cite[Section~2]{cornelissen2026triangle}, which we take as stated.
For a bit with density $p$ let $|\omega\rangle=\sqrt{1-p}\,|0\rangle+\sqrt p\,|1\rangle$ and $|\eta\rangle=\sqrt p\,|0\rangle-\sqrt{1-p}\,|1\rangle$.
For $S\subseteq I$, the \emph{record state} $|S\rangle$ has $|\eta\rangle$ on the coordinates of $S$ and $|\omega\rangle$ elsewhere; the negative distribution $\nu=\mathrm{Bernoulli}(p)^{\otimes I}$ corresponds to $|\emptyset\rangle$.
A query to $e$ is the phase $(-1)^{x_e}$, and on one bit $Q|\omega\rangle=(1-2p)|\omega\rangle+2\sqrt{p(1-p)}\,|\eta\rangle$.
The averaging operator is diagonal in the record basis: for a cycle $T$ let $h_T(i)$ be the number of endpoints of the arc $i$ that lie on $T$, $\ell_T(S)=\sum_{i\in S}h_T(i)$, and $F_T|S\rangle=\frac{R}{R+\ell_T(S)}|S\rangle$, which is $(I+H_T/R)^{-1}$ for the star operator $H_T$ of~\cite[Equation~(5.14)]{cornelissen2026triangle}.
For the planted cycle $T$ the bits of $T$ are $1$, and $T_T$, written as a functional on these $\ell$ bits, maps $|S\rangle$ to $c_{|S\cap T|}|S\setminus T\rangle$ with
\[
  c_m=-m\Big(\frac p{1-p}\Big)^{(m-2)/2}+(1-m)\Big(\frac p{1-p}\Big)^{m/2},
\]
so $c_0=1$, $c_1=-\sqrt{(1-p)/p}$ and $c_2=-2-p/(1-p)$, the values of~\cite[Equation~(2.4)]{cornelissen2026triangle}; the coefficients do not depend on $\ell$.
They follow from $\langle0|/\sqrt{1-p}=\langle\omega|+\sqrt{p/(1-p)}\langle\eta|$ and $\langle1|/\sqrt p=\langle\omega|-\sqrt{(1-p)/p}\langle\eta|$, and the map is the unique combination of $y^\emptyset$ and the $y^{\{i\}}$ with coefficient sum $1$ that matches the phase $-1$ of a query to each arc of $T$.
With $\Upsilon=|\mathcal F|^{-1/2}\bigoplus_TT_TF_T$, the error of a query to $e$ on a workspace vector $f$ is $\frac1{|\mathcal F|}\sum_T\|g_T\|^2$ with
\[
  g_T=-T_TF_T(I+Q_e)f\ \ (e\in T),\qquad g_T=T_T[Q_e,F_T]f\ \ (e\notin T),
\]
because the positive query on an arc of $T$ is the constant $-1$, and $T_T$ commutes with $Q_e$ for $e\notin T$.
The second expression vanishes unless $T$ contains an endpoint of $e$, and in a layered host a cycle that contains both endpoints of $e$ contains $e$.
The constants of~\cite[Equation~(4.1)]{cornelissen2026triangle} must bound this error by $\alpha_e\|f\|^2+\beta_e\|f\|_\infty^2$ for every $f$, so $\Phi=\max_e\alpha_e+\sum_e\beta_e$ is at least the error of every $f$ with $\|f\|=\|f\|_\infty=1$.

\paragraph*{(a) The initial state.}
Let $f$ be the state with the query register on $e=(u,v)$ and $|\emptyset\rangle$ on the input.
Then $Q_ef=(1-2p)|\emptyset\rangle+2\sqrt{p(1-p)}\,|\{e\}\rangle$.
If $T$ contains exactly one endpoint of $e$, then $h_T(e)=1$ and $g_T=2\sqrt{p(1-p)}\,(1-\frac R{R+1})|\{e\}\rangle$, of squared norm $4p(1-p)/(R+1)^2$.
If $e\in T$, then $h_T(e)=2$ and
\[
  g_T=-\Big[(2-2p)+2\sqrt{p(1-p)}\cdot\frac R{R+2}\cdot c_1\Big]|\emptyset\rangle=-\frac{4(1-p)}{R+2}|\emptyset\rangle .
\]
Writing $M_1(u)$ for the number of cycles through $u$ and $m(e)$ for the number through $e$, the components for different $T$ are orthogonal, so
\begin{equation}
\label{eq:init-error}
  \Phi\ge\frac1{|\mathcal F|}\Big[(M_1(u)+M_1(v)-2m(e))\frac{4p(1-p)}{(R+1)^2}+m(e)\frac{16(1-p)^2}{(R+2)^2}\Big].
\end{equation}
Since $16(1-p)^2\ge4p(1-p)$ for $p\le1/2$, every cycle through $u$ contributes at least $4p(1-p)/(R+2)^2$, and the cycles through $e$ contribute $16(1-p)^2/(R+2)^2$ each.

\paragraph*{(b) Records in a star.}
Let $R\ge32$, $s=\lfloor(R-2)/(4p)\rfloor$ and $e=(y,z)$.
For an arc $i=(x,y)$ into $y$ let $m(e,i)$ be the number of cycles through the path $x\to y\to z$, and let $S$ be the $s$ arcs into $y$ with the largest $m(e,i)$, or all of them if there are fewer.
We show $\Phi\ge\mathrm{top}_s(e)/(40|\mathcal F|)$, where $\mathrm{top}_s(e)=\sum_{i\in S}m(e,i)$.
Let the workspace hold copies of the bits of $S$, so that $f^x=|x_S\rangle$ and $\|f\|=\|f\|_\infty=1$.
On each $i\in S$ the joint state of the copy and the input bit is $n_i\otimes|\omega\rangle+r_i\otimes|\eta\rangle$ with $n_i=(1-p)|0\rangle+p|1\rangle$ and $r_i=\sqrt{p(1-p)}(|0\rangle-|1\rangle)$, so $\|r_i\|^2=2p(1-p)=:q$ and $\|n_i\|^2=1-q$, and $f=\sum_{S'\subseteq S}a_{S'}\otimes|S'\rangle$ with $a_{S'}=\bigotimes_{i\in S'}r_i\otimes\bigotimes_{i\in S\setminus S'}n_i$.

Fix $T\ni e$, and let $i_T$ be its arc into $y$.
Every other arc of $S$ starts outside $T$, so $\ell_T(S')=|S'|+[i_T\in S']$.
For $S''\subseteq S\setminus\{i_T\}$ with $|S''|=\ell''$, the components $S''$ and $S''\cup\{i_T\}$ of $g_T$ both land on $|S''\rangle$, and a direct computation with $c_0,c_1,c_2$ gives the amplitude $\alpha_0a_{S''}+\alpha_1a_{S''\cup\{i_T\}}$ with
\begin{align*}
  \alpha_0&=-\frac{4(1-p)R}{(R+\ell'')(R+\ell''+2)},\\
  \alpha_1&=2\Big[(1-p)^{3/2}p^{-1/2}\frac R{R+\ell''+2}+\sqrt{p(1-p)}\Big(2+\frac p{1-p}\Big)\frac R{R+\ell''+4}\Big].
\end{align*}
Write $a_{S''}=n_{i_T}\otimes\varrho$ and $a_{S''\cup\{i_T\}}=r_{i_T}\otimes\varrho$.
The amplitude has norm at least $(|\alpha_1|\|r\|-|\alpha_0|\|n\|)\|\varrho\|$, where $|\alpha_1|\|r\|\ge2\sqrt2(1-p)^2R/(R+\ell''+2)$ and $|\alpha_0|\|n\|\le4/R$.
If $\ell''+2\le R$, then with $p\le1/2$ and $R\ge32$ this is at least $2\sqrt2\cdot\frac14\cdot\frac12-\frac18>0.228$, so the squared norm is at least $\|\varrho\|^2/20$.
The states $|S''\rangle$ are orthonormal, and $\sum_{S''}\|\varrho_{S''}\|^2[\ell''+2\le R]=\Pr[\mathrm{Bin}(|S|-1,q)\le R-2]\ge1/2$ by Markov's inequality, since $q(|S|-1)\le2ps\le(R-2)/2$.
Hence $\|g_T\|^2\ge1/40$ whenever $i_T\in S$, and summing over the cycles $T\ni e$ gives the claim.

\paragraph*{(c) Combination.}
Fix a position $a$ and let $\mathcal P$ be the set of paths $x\to y\to z$ with $y\in V_a$ that lie on at least one cycle, with cycle counts $m(x,y,z)\ge1$, so that $\sum_{\mathcal P}m=|\mathcal F|$.

\emph{Step 1.}
Split $\mathcal P$ into the classes $\mathcal P_j=\{2^j\le m<2^{j+1}\}$, $0\le j<b$.
Some $j$ has $\sum_{\mathcal P_j}m\ge|\mathcal F|/b$, hence $|\mathcal P_j|2^{j+1}\ge|\mathcal F|/b$.
For an arc $e=(y,z)$ let $n_e$ be the number of $x$ with $(x,y,z)\in\mathcal P_j$; some class $E_r$ of arcs with $\lfloor\log_2n_e\rfloor=r$ has $\sum_{E_r}n_e\ge|\mathcal P_j|/b$.

\emph{Step 2} ($R\ge32$).
If $2^r\ge s$, every $e\in E_r$ has at least $s$ arcs $i$ with $m(e,i)\ge2^j$, so $\mathrm{top}_s(e)\ge s2^j\ge s|\mathcal F|/(2b|\mathcal P_j|)$, and (b) gives $\Phi\ge s/(80b|\mathcal P_j|)\ge R/(640pb|\mathcal P_j|)$, using $s\ge R/(8p)$.
If $2^r<s$, some $e\in E_r$ has $n_e\ge|\mathcal P_j|/(bN^2)$, as there are at most $N^2$ arcs at position $a$, and $n_e<2s$, so $\mathrm{top}_s(e)\ge n_e2^j/2\ge|\mathcal F|/(4b^2N^2)$ and $\Phi\ge1/(160b^2N^2)$.

\emph{Step 3.}
Choose $u\in V_a$ with $M_1(u)\ge|\mathcal F|/N$; by~\eqref{eq:init-error}, $\Phi\ge4p(1-p)/(N(R+2)^2)\ge p/(NR^2)$ for $R\ge32$.

\emph{Step 4 (planting).}
For a cycle $T$ through $(x,y,z)\in\mathcal P_j$ and a vertex $y'\ne y$ with $(x,y',z)\in\mathcal P_j$, replacing $y$ by $y'$ gives a cycle $T'$ with $|T'\setminus T|=2$.
Let $n_2(x,z)$ be the number of such $y'$, including $y$.
Restricting~\eqref{eq:planting} to these pairs gives $2^jp^2\sum_{\mathcal P_j}(n_2(x,z)-1)\le c_0|\mathcal F|\le2c_0b|\mathcal P_j|2^j$.
By the Cauchy--Schwarz inequality over the at most $N^2$ pairs $(x,z)$, $\sum_{\mathcal P_j}n_2(x,z)=\sum_{(x,z)}n_2(x,z)^2\ge|\mathcal P_j|^2/N^2$, hence
\begin{equation}
\label{eq:pj}
  |\mathcal P_j|\le N^2(1+2c_0b)/p^2,
\end{equation}
and trivially $|\mathcal P_j|\le N^3$.

\emph{Step 5.}
If $R<32$, take an arc $e$ at position $a$ with $m(e)\ge|\mathcal F|/N^2$; then~\eqref{eq:init-error} gives $\Phi\ge4/(34^2N^2)=1/(289N^2)$.
If $R\ge32$ and the second case of Step~2 holds, $\Phi\ge1/(160b^2N^2)$.
Otherwise $\Phi\ge\max\{p/(NR^2),\,R/(640pb|\mathcal P_j|)\}\ge(p/N)^{1/3}(640pb|\mathcal P_j|)^{-2/3}$, because $\max\{A/R^2,BR\}\ge A^{1/3}B^{2/3}$ for every $R>0$.
So $\Phi^{-1/2}\le(640b)^{1/3}N^{1/6}p^{1/6}|\mathcal P_j|^{1/3}$.
With $|\mathcal P_j|\le N^3$ this is at most $(640b)^{1/3}p^{1/6}N^{7/6}$, and with~\eqref{eq:pj} it is at most $(640b)^{1/3}(1+2c_0b)^{1/3}p^{-1/2}N^{5/6}$.
The smaller of the two is at most their geometric mean with weights $3/4$ and $1/4$, in which $p$ cancels: $(640b)^{1/3}(1+2c_0b)^{1/12}N^{13/12}\le C^{1/2}b^{5/12}(1+c_0)^{1/12}N^{13/12}$.
In all three cases the stated lower bound on $\Phi$ holds, and the bound $\sqrt\sigma\le(t+v)\sqrt\Phi$ of~\cite[Theorem~4.1]{cornelissen2026triangle} is vacuous once $t\ge\Phi^{-1/2}$.
\qed

The calculation is in the independent-bits model, to which~\cite[Theorem~4.1]{cornelissen2026triangle} does not apply directly, since there the negative inputs may contain cycles; it bounds the calculation that fixes the exponent in~\cite[Section~2.4]{cornelissen2026triangle}, not the scheme under the conditioned distributions.
For $\ell\ge4$ the cap is not attained on the host of \Cref{cor:girth-cgz} with all host arcs random: for a planted $T=(x_b,x_{b+1},x_{b+2},\dots)$, the $(N-1)^2$ cycles that change the two block vertices after $x_b$ share the identity arcs with $T$ and need three new arcs, so~\eqref{eq:planting} forces $p=O(N^{-2/3})$; then (a) applied to an identity arc, which lies on $N^2$ cycles, and (b) applied to a block arc give $\Phi^{-1/2}=O(N)$.

\subsection{Weighted inputs: proofs}
\label{app:levels}

\lemlevel*

\begin{proof}
(a) A triangle (cycle) $Z$ has weight at most $t$ if and only if $\sum_{e\in Z}w(e)\le t$; take $\iota_e=w(e)$ for one direction and use $w(e)\le\iota_e$ when $y_{e,\iota_e}=1$ for the other.
For minimality, set exactly the bits of one such set to $1$: removing any of them sends that pair to weight $\infty$, and the remaining pairs form a path, which contains no cycle.
(b) is immediate.
(c) Finding the least level whose bit is $1$ is minimum finding over $|\Lambda_e|$ bits~\cite{durr1996minimum}, amplified to error $\eta$.
For the lower bound, $w(e)=\infty$ if and only if the OR of the block is $0$, and $\Q(\mathrm{OR}_L)=\Omega(\sqrt L)$~\cite{bennett1997strengths}.
\end{proof}

We also use that the levels used by a triangle form a small cube.
Let $\Delta_2$ be the largest number of minimal certificates that contain two given coordinates.
For a triangle $T=\{e_1,e_2,e_3\}$ the set of level triples with sum at most $t$ is a down-set in each coordinate, so if a level $\iota_1$ of rank $r$ in $\Lambda_{e_1}$ occurs with $(\iota_2,\iota_3)$, then so do the $r$ lower levels, and $r+1\le\Delta_2$.
Hence a coordinate lies in at most $(n-2)\Delta_2^2$ certificates, $|\mathcal F|\le n^3\Delta_2^3$, and $\Delta_2\le L$, because two coordinates of one triangle leave at most $L$ choices for the third level.

\proplevelgz*

\begin{proof}
Here $q=3$, $|\mathcal F|\le n^3\Delta_2^3$ and $|I_{\mathrm{used}}|\le n^2L/2$.
By \Cref{lem:gz-cap}(a), $i\le d\le2$, and by \Cref{lem:gz-cap}(c), $(t^\ast)^{i+2}\lesssim|\mathcal F|^{1-(d-i/2)/3}/\delta$, with constants depending only on $(d,i)$.
If $i=0$, \Cref{lem:gz-cap}(b) gives $\delta\ge|\mathcal F|/|I_{\mathrm{used}}|$, so $(t^\ast)^2\lesssim|I_{\mathrm{used}}|\le n^2L$.
If $(d,i)=(1,1)$, \Cref{lem:gz-cap}(a) gives $\delta\ge\Delta_2$, so $(t^\ast)^3\lesssim|\mathcal F|^{5/6}/\Delta_2\le n^{5/2}\Delta_2^{3/2}$ and $t^\ast\lesssim n^{5/6}\sqrt L$.
If $(d,i)=(2,1)$, then $\delta\ge1/2$ and $(t^\ast)^3\lesssim|\mathcal F|^{1/2}$; if $(d,i)=(2,2)$, then $\delta\ge1$ and $(t^\ast)^4\lesssim|\mathcal F|^{2/3}$; in both cases $t^\ast\lesssim|\mathcal F|^{1/6}\le n^{1/2}\sqrt L$.
The worst case is $C\,n\sqrt L$.
An \MWT{} algorithm with $T_0$ weight queries gives a certificate-search algorithm with $O(T_0\sqrt L\log T_0)+O(\sqrt L)$ bit queries and success probability smaller by $o(1)$, and a simulation that is correct on every block pays $\Omega(\sqrt L)$ per weight query by \Cref{lem:level}(c), so the transferred bound is $O(n)$.
For weighted graph collision on $a$ vertices, with coordinates (vertex, level) and $q=2$, the same cases give $t^\ast\lesssim\sqrt{aL}$: for $i=0$ from $|I_{\mathrm{used}}|\le aL$, and for $(d,i)=(1,1)$ from $\delta\ge1$ and $|\mathcal F|\le(aL)^2$.
\end{proof}

\proplevelcgz*

\begin{proof}
We take the estimates~\cite[Equations~(2.16)--(2.18)]{cornelissen2026triangle} as given.
For a family of triangles, with $\delta$ the largest number of candidates through a coordinate, $D$ the number of candidates through $u$ that avoid the queried pair $uv$, and $\Delta_{\mathcal F}$ the largest number of candidate neighbours of a vertex, the derivation of~\cite[Equation~(2.19)]{cornelissen2026triangle} bounds the squared error by $\frac c{|\mathcal F|}[R/p+\delta/R^2+Dp/R^2+(\delta+\Delta_{\mathcal F})/R]$.
For a level-encoded instance two changes occur: in~(2.13) a coordinate $(uw,\iota')$ is now shared by up to $\Delta_2$ candidates through the queried coordinate, which multiplies the record term by $\Delta_2$, and planting~\cite[Equation~(5.5)]{cornelissen2026triangle} must hold for the number $\delta'$ of candidates through a coordinate, $3\delta'p^2\le0.03$.
We keep only the terms $\Delta_2R/p$ and $D'p/R^2$.
Their sum over $R$ is at least $\Delta_2^{2/3}D'^{1/3}p^{-1/3}$.
We use four counts: $D'\ge|\mathcal F|/n$, $|\mathcal F|\le n^2L\delta'/6$, $p^{-1/3}\ge c\,\delta'^{1/6}$ from planting, and $\delta'\le n\Delta_2^2$.
For the first, take a vertex $u$ on $D_u\ge3|\mathcal F|/n$ candidates.
If $D_u>\Delta_2$, these candidates use at least three coordinates at $u$, because two candidates that use the same two coordinates at $u$ differ only in the level of the third pair; each candidate uses two coordinates at $u$, so one of them lies on at most $2D_u/3$ candidates, and querying it leaves $D'\ge D_u/3\ge|\mathcal F|/n$ candidates at $u$ that avoid it.
Otherwise $|\mathcal F|\le n\Delta_2/3$, and the terms $\Delta_2R/p+\delta'/R^2$ alone give an error of at least $c\,\Delta_2^{2/3}/|\mathcal F|\ge c/(nL)$, which is more than we need.
Together,
\[
  \frac{c\,\Delta_2^{2/3}}{|\mathcal F|}\Big(\frac{|\mathcal F|}{n}\Big)^{1/3}\delta'^{1/6}\ge c\,\Delta_2^{2/3}n^{-1/3}(n^2L\delta')^{-2/3}\delta'^{1/6}\ge c\,n^{-13/6}L^{-2/3}\Delta_2^{-1/3}\ge c\,n^{-13/6}/L .
\]
The two kept terms are attained for the level-blind star averaging, in which the star of $w$ contains every coordinate $(e,\iota)$ with $w\in e$.
For the second this already holds at the initial state, as in \Cref{app:cgz-cap}(a).
For the first, take a queried coordinate $e$ and a workspace state that records $R$ coordinates $(uw_j,\iota'_j)$, each on $\Delta_2$ candidates through $e$; then $F_T$ multiplies the state by at least $1/3$, and on each of the $R\Delta_2$ candidates the error applies the functional $\langle1|/\sqrt p-\langle0|/\sqrt{1-p}$ to a recorded coordinate, of squared norm $1/(p(1-p))$ on $|\eta\rangle$; the candidate components are orthogonal.
Hence the bound cannot be improved within this accounting, the per-query error is at least $c\,n^{-13/6}/L$, the certified number of bit queries is at most $C\,n^{13/12}\sqrt L$, and \Cref{lem:level}(c) divides it by $\Omega(\sqrt L)$.
\end{proof}

For a full cube of $\Lambda$ levels on every pair of an unweighted family the accounting is exactly neutral: with $p=\tilde p/\Lambda$, the bracket for the lifted family divided by its size is $1/\Lambda$ times the unweighted bracket at density $\tilde p$, so the certified weight-query bound is the unweighted one.

\propcliquewindow*

\begin{proof}
Replace the \MWC{} call by the algorithm of \Cref{sec:mwc}, amplified to error $1/100$, and answer each of its weight queries by computing the weight with $n^{o(1)}$ queries, copying it and uncomputing.
By the hybrid argument the error stays below $1/3$, so $K_r$ detection costs $Q_0+n^{o(1)}\cdot\Ot(n^{e})$ queries, where $e=833/528$ for general weights and $e=31/20$, $281/180$, $113/72$ for weights in $\{1,2\}$, $\{1,2,3\}$, $\{1,\dots,4\}$.
Gilani and Zhou prove that $K_r$ detection needs $n^{\lambda_r-o(1)}$ queries~\cite[Theorem~1.1]{gilani2026superlinear}, so $Q_0=n^{\lambda_r-\Omega(1)}$ forces $\lambda_r\le e$.
Conversely, since $Q_0$ is smaller, the reduction shows that \MWC{} needs $n^{\lambda_r-o(1)}$ queries, which is above $n^{3/2}$ only if $\lambda_r>3/2$.
The exponents $\lambda_r$ of~\cite[Equation~(53)]{gilani2026superlinear} increase with $r$; computed in exact arithmetic, $\lambda_r>3/2$ first at $r=78$ ($\lambda_{78}=10522/7007$), $\lambda_r>833/528$ first at $r=119$ ($\lambda_{119}=6331/4012$, $\lambda_{118}=4837/3068$), and $\lambda_r$ exceeds $31/20$, $281/180$ and $113/72$ first at $r=102$, $109$ and $114$.
\end{proof}

%% file: sections/appendix-code.tex
\section{The computer-assisted steps and how to reproduce them}
\label{app:code}

Each item gives a number of the paper, the folder of \texttt{anc/} and the command that reproduces it; run every command from its own folder.
The folders \texttt{impl\_a} to \texttt{impl\_g} hold independent implementations: \texttt{impl\_a} and \texttt{impl\_e} are the programs with which the searches were found, and the others were written without reading them (\texttt{anc/mwc\_game/README.md} says which program was written without reading which).

\begin{sloppypar}
\begin{itemize}[leftmargin=*,itemsep=1pt]
\item The $823$ feasible patterns and the maximum $19/12$ of \Cref{lem:patterns}: \texttt{anc/pattern\_enumeration}, \texttt{python3 mix\_enum.py} and \texttt{python3 exact\_check.py}; also \texttt{anc/mwc\_game/impl\_b}, \texttt{python3 k7\_list.py 6}.
\item The $27131$ patterns, $3048$ feasible ones, the five patterns $\Pi_1,\dots,\Pi_5$ and the bound $7667/4860$ for the others of \Cref{lem:k7-list}: \texttt{anc/mwc\_game/impl\_f}, \texttt{python3 klist7.py}; also \texttt{anc/mwc\_game/impl\_a}, \texttt{impl\_b} and \texttt{impl\_c}, \texttt{python3 k7\_list.py 7}, \texttt{anc/mwc\_game/impl\_d}, \texttt{python3 klist.py 7 1.57}, and \texttt{anc/mwc\_game/impl\_g}, \texttt{python3 klist7.py}.
\item The main exponent $833/528$, the game of $\Pi_4$ in \Cref{lem:games}: \texttt{anc/mwc\_game/impl\_f}, \texttt{python3 run\_game.py C4,C4,C3,C2,T,T 833/528 full} (all $16$ orders unsatisfiable above $833/528$, about two minutes) and \texttt{python3 point.py} (the extremal point, value $833/528$); \texttt{anc/mwc\_game/impl\_e}, \texttt{python3 run\_00211\_2.py} (the value of every order, \Cref{tab:pi4-orders}, and $683/432$ without stored slots); \texttt{anc/mwc\_game/impl\_g}, \texttt{python3 run\_check.py C2-C3-T-C4-T-C4 833/528 1 only} for each order. The game of $\Pi_5$: \texttt{anc/mwc\_game/impl\_e}, \texttt{python3 run\_pattern.py C4,C3,T,T,T nested}, and \texttt{anc/mwc\_game/impl\_f}, \texttt{python3 run\_values.py C4,C3,T,T,T}.
\item The prices of \Cref{tab:path-prices}: \texttt{anc/mwc\_game/impl\_d}, \texttt{python3 thm8.py C5 P6 P2+P5 P3+P4 P2+P3+P3 P2+P2+P4 P2+P2+P2+P3 5P2}; \texttt{anc/mwc\_game/impl\_c}, \texttt{python3 forest\_opt.py 2 5} (and the other gap lists); \texttt{anc/mwc\_game/impl\_f}, \texttt{python3 thm8.py 1,2} for the forest $(1,2)$ (and the other forests, outputs \texttt{out\_forest\_*.txt}); \texttt{anc/mwc\_game/impl\_e}, \texttt{sh run\_forests.sh 1,2} (and the other forests); \texttt{anc/mwc\_game/impl\_g}, \texttt{python3 prices.py 1.2} (and the other forests, written with dots); the bounds for the path $(6)$ in \texttt{impl\_f/out\_p7\_*.txt} and \texttt{impl\_g/p7\_bound.py}.
\item The game values $4391/2788$, $568/363$, $26243/16764$ and $6313/4020$ of \Cref{lem:games}: \texttt{anc/mwc\_game/impl\_d}, \texttt{python3 run\_max.py N1 path} (and \texttt{N2}, \texttt{A1}, \texttt{A2}, \texttt{K1}, \texttt{K2}), \texttt{python3 run\_full.py N1 4391/2788} for every long corner, and \texttt{python3 clean\_point.py N1 4391/2788} for the extremal point; the second encoding is \texttt{anc/mwc\_game/impl\_c}, \texttt{python3 run\_forest\_unsat.py N1 4391/2788}. The value $151/96$ for $\Pi_1$: \texttt{anc/mwc\_game/core}, \texttt{python3 certify\_core.py}.
\item The packing constants $9$ and $39$ of \Cref{lem:packing}: \texttt{anc/mwc\_game/impl\_b}, \texttt{python3 sep\_check.py}, and \texttt{anc/mwc\_game/impl\_c}, \texttt{python3 packing\_lp.py}; the constants $57$ and $17$: \texttt{anc/mwc\_game/impl\_e} and \texttt{impl\_f}, \texttt{python3 packing.py}, and \texttt{anc/mwc\_game/impl\_g}, \texttt{python3 packing\_vertices.py}.
\item The exponents $41/29$, $125/83$ and $329/209$ of \Cref{prop:exponents}: \texttt{anc/lp\_exponents}, \texttt{python3 eval\_thm8.py}; also \texttt{anc/mwc\_game/impl\_b}, \texttt{python3 thm8\_eval.py}.
\item The exponents $31/20$, $281/180$ and $113/72$ of \Cref{thm:small-m}: \texttt{anc/mwc\_game/smallM}, \texttt{python3 smallgame.py M 10 none split} for $M=2,3,4$.
\item The adjacency-list exponents after \Cref{prop:list}: \texttt{anc/mwc\_game/listmodel}, \texttt{perl listmodel.pl}.
\item The rows of \Cref{tab:approx-counted}: \texttt{anc/approx/python}, \texttt{python3 certify2.py 7 10/9} (and the other rows), and \texttt{anc/approx/perl}, \texttt{perl approx.pl 7 10/9}.
\item The window $78\le r\le118$ of \Cref{prop:clique-window}: \texttt{anc/clique\_window}, \texttt{python3 window.py}.
\item A brute-force classical simulation of the combinatorial core of \Cref{thm:astar} on small graphs: \texttt{anc/simulation}, \texttt{python3 sim\_astar.py}.
\end{itemize}
\end{sloppypar}